\documentclass{article}
\usepackage{latexsym}
\usepackage{booktabs}
\usepackage{amssymb}
\usepackage{amsmath,amsthm}
\usepackage[numbers,sort&compress]{natbib}
\usepackage{color}
\usepackage{amsfonts,amssymb}
\usepackage{mathrsfs}
\usepackage{dsfont}
\usepackage{graphicx}
\usepackage{subfigure}
\usepackage{float}
\usepackage{ulem}
\usepackage{color}
\usepackage{bm}
\usepackage{ytableau}

\newcommand {\I}{\mathrm{i}}

\newtheorem{prop}{Proposition}
\newtheorem{rmk}{Remark}
\theoremstyle{definition}%%%% to make the content of the theorem to display ordinarily.
\newtheorem{theo}{Theorem}

\newtheorem{lem}{Lemma}
\begin{document}
	\title{\bf Higher-order lump patterns and special polynomials associated with Painlev\'e equations in the hyperbolic Toda lattice and its variant}
	\author{Wei-Kang Xie and Guo-Fu Yu \footnote{Corresponding author. Email address: gfyu@sjtu.edu.cn}  \\
		School of Mathematical Sciences, CMA-Shanghai, Shanghai Jiao Tong University, \\
		Shanghai 200240, PR China\\}
	\date{}
	\maketitle
	
	\begin{abstract}
%We construct Schur-polynomial Gram determinants for the hyperbolic two-dimensional Toda lattice and its imaginary-shift variant. For the variant lattice, a Schur function indexed by an integer partition describes the large-time center pattern, and conjugation of the partition induces a symmetry of the center locations. We also identify a large-parameter regime on the transformed slice $T=0$. For every rectangular partition $\lambda=((m+1)^\ell)$, a coordinated scaling of the internal parameters reduces the leading center polynomial to the generalized Laguerre polynomial $T_{m,\ell}^{(\mu)}$ associated with rational solutions of Painlev\'e~V. At each simple zero, the translated Toda field converges locally to a fundamental lump, giving an asymptotic formula for its center in the continuously interpolated lattice coordinate. For $\lambda=(3,3,3)$, numerical profiles illustrate how the center pattern changes as the Laguerre parameter varies through a value at which the origin is a triple zero.
We construct Gram determinant representations for higher-order lump solutions of the hyperbolic two-dimensional Toda lattice and its imaginary-shift variant, with matrix elements explicitly expressed in terms of Schur polynomials. For the variant lattice, we investigate the asymptotic patterns of higher-order lumps in both large-time and large-parameter regimes. We show that the lump centers are asymptotically characterized by the zeros of Schur functions indexed by integer partitions, and that conjugation of the partition induces a symmetry of the center locations. In the large-time regime, particular classes of partitions give rise to lump patterns associated with the Yablonskii-Vorob'ev, Wronskian-Hermite, Okamoto and generalized Okamoto polynomials. In the large-parameter regime, suitable choices of the internal parameters yield lump patterns associated with the Umemura, Adler-Moser and generalized Laguerre polynomials. In particular, for every rectangular partition $\lambda=((m+1)^\ell)$, we show that, under a coordinated scaling of the internal parameters at $T=0$ in the transformed coordinates, the Schur function reduces at leading order to a constant multiple of the generalized Laguerre polynomial $\mathcal{L}_{m,\ell}^{(\mu)}$ associated with rational solutions of the fifth Painlev\'e equation.
\end{abstract}
	
	
\section{Introduction}

Localized nonlinear waves, owing to their rich dynamical properties and potential applications in various physical systems, have attracted considerable attention in mathematical physics. Two important classes of such localized structures are rogue waves and lump solutions. Rogue waves are generally characterized by large amplitudes and localized spatiotemporal profiles, appearing unexpectedly from a background and disappearing shortly afterwards. Initially studied in oceanography to describe extreme ocean waves, they have subsequently been investigated in various physical settings, including nonlinear optics, water waves, plasma physics, and superfluid systems \cite{Onorato2013,Chabchoub2011,Solli2007}.

Lump solutions, by contrast, are rational solutions localized in all spatial directions and decaying algebraically at infinity. They play a particularly important role in multidimensional integrable systems, where they describe isolated wave structures and their nonlinear interactions. A classical example is the Kadomtsev-Petviashvili I (KP-I) equation, for which lump solutions and their nonlinear interactions have been extensively studied. In particular, higher-order lump solutions exhibit rich interaction dynamics and various spatial patterns \cite{Manakov1977,Satsuma1979,Ablowitz2000,Ma2015,Chakravarty2022,Yang2022,Chakravarty2023,Yang2025}. Despite their different physical and mathematical characteristics, lumps and rogue waves are both closely tied to rational solutions of integrable nonlinear equations, offering useful settings for studying nonlinear wave localization and pattern formation. In particular, the first experimental observation of KP lump solitons was recently reported in nonlinear optics, where lump structures and their elastic collisions were demonstrated in a photorefractive crystal \cite{Dieli2026}.

The Toda lattice, introduced by Toda to model a one-dimensional chain of particles with an exponential nearest-neighbor interaction \cite{Toda1967}, is a fundamental integrable nonlinear system. Its two-dimensional extension, the two-dimensional Toda lattice (2DTL), involves two continuous independent variables and a discrete lattice index. The hyperbolic-type 2DTL equation considered here reads
\begin{align}\label{TodaE}
    \frac{\partial^2}{\partial x\partial t}
    \log(1+u_n)
    =u_{n+1}-2u_n+u_{n-1},
\end{align}
where $u_n=u_n(x,t)$ and $n\in\mathbb{Z}$. This equation has a rich integrable structure and has been extensively studied via Hirota's bilinear method, inverse scattering transforms, and determinant techniques \cite{Mikhailov1981,Hirota1988}. In particular, Narita \cite{Narita2003} constructed rational and breather solutions of the 2DTL equation.

Under the dependent variable transformation
\begin{align}\label{dvt}
    u_n=\frac{\partial^2}{\partial x\partial t}
    \log\tau_n,
\end{align}
equation \eqref{TodaE} can be rewritten in Hirota's bilinear form
\begin{align}\label{TodaB}
    \left(D_xD_t-4\sinh^2\left(\frac{D_n}{2}\right)\right)
    \tau_n\cdot\tau_n=0.
\end{align}
where Hirota's bilinear differential operator, and the hyperbolic operator are defined as
\begin{align}
	&D_x^nD_t^m f(x,t)\cdot g(x,t)=\frac{\partial ^n}{\partial \epsilon^n }\frac{\partial ^m }{\partial \delta^m} f(x+\epsilon, t+\delta)g(x-\epsilon, t-\delta)\Big|_{\epsilon=0,\delta=0},\\
	& \sinh(\delta D_n)f_n\cdot g_n=\frac{1}{2}(f_{n+\delta}g_{n-\delta}-f_{n-\delta}g_{n+\delta}).
\end{align}
This bilinear form of 2DTL is particularly useful for constructing exact solutions through Gram-type determinant representations. A typical Gram-type solution of the tau function is
\begin{align}\label{Gram}
    \tau_n=\det_{1\leq j,k\leq N}(m_{jk}^{(n)}),
    \qquad
    m_{jk}^{(n)}
    =c_{jk}+\int^x\phi_j(n)\psi_k(n)\,\mathrm{d}x,
\end{align}
where $c_{jk}$ are constants and the auxiliary functions $\phi_j(n)$ and $\psi_k(n)$ satisfy the following linear dispersion relations:
\begin{align}
    &\partial_x\phi_j(n)=\phi_j(n+1),
    \qquad
    \partial_t\phi_j(n)=-\phi_j(n-1),\label{dif-phi}\\
    &\partial_x\psi_k(n)=-\psi_k(n-1),
    \qquad
    \partial_t\psi_k(n)=\psi_k(n+1).\label{dif-psi}
\end{align}
Consequently, the matrix elements satisfy
\begin{align}
    \partial_x m_{jk}^{(n)}
    =\phi_j(n)\psi_k(n),\qquad
    \partial_t m_{jk}^{(n)}
    =\phi_j(n-1)\psi_k(n+1).
\end{align}
These dispersion relations ensure that the Gram determinant \eqref{Gram} satisfies the bilinear 2DTL equation \eqref{TodaB}, providing a systematic framework for constructing rational solutions and investigating the patterns of localized waves.

It is worth noting that lump solutions have also been studied in other versions of the two-dimensional Toda lattice. For instance, Sun et al. constructed several classes of lump solutions for the elliptic Toda equation \cite{Sun2020}, while Liu et al. investigated the non-degeneracy of a traveling lump solution to the elliptic $2+1$ Toda lattice \cite{LiuWei2018}. These equations involve an elliptic differential operator and differ from the hyperbolic-type equation \eqref{TodaE} considered here. Therefore, we restrict our attention to the hyperbolic 2DTL equation and its variant form.

Recently, Liu et al. \cite{Liu2024} introduced a class of trigonometric-type Hirota bilinear operators, providing an effective approach to constructing new integrable variants of discrete nonlinear equations. In particular, they proposed several integrable variants of the Toda lattice and demonstrated that these equations admit various types of exact solutions, including solitons, breathers, lumps, and rogue waves. The trigonometric-type Hirota operators are defined as follows:
\begin{align}
    \sin(\delta D_n)
    =\sum_{j=0}^{\infty}
    \frac{(-1)^j(\delta D_n)^{2j+1}}{(2j+1)!},\quad
    \cos(\delta D_n)
    =\sum_{j=0}^{\infty}
    \frac{(-1)^j(\delta D_n)^{2j}}{(2j)!}.
\end{align}
Following this approach, we consider the following variant form of the hyperbolic 2DTL equation:
\begin{align}\label{vTodaB}
    \left(D_xD_t+4\sin^2\left(\frac{D_n}{2}\right)\right)
    \tau_n\cdot\tau_n=0.
\end{align}
Together with the dependent variable transformation \eqref{dvt}, equation \eqref{vTodaB} yields nonlinear form
\begin{align}\label{vTodaE}
    \frac{\partial^2}{\partial x\partial t}
    \log(1+u_n)
    =u_{n+\mathrm{i}}+u_{n-\mathrm{i}}-2u_n.
\end{align}
In contrast to the original hyperbolic Toda lattice, the variant equation involves imaginary shifts in the discrete lattice direction. These shifts are understood through the analytic continuation of the dependent variable or, equivalently, through the corresponding formal shift-operator representation. Moreover, the bilinear equation \eqref{vTodaB} implies
\begin{align}
    1+u_n=
    \frac{\tau_{n+\mathrm{i}}\tau_{n-\mathrm{i}}}{\tau_n^2},
\end{align}
which explicitly reveals the underlying determinant structure of the variant equation. The introduction of imaginary lattice shifts leads to different dispersion relations and, consequently, new structures in the associated rational solutions.

	In \cite{Liu2024}, Liu et al. derived a bilinear B\"acklund transformation (BT) for the equation \eqref{vTodaE}, given by
	\begin{equation}\label{vTodaBT}
		\begin{split}
			&\left(\I D_x+\lambda^{-1}e^{-\I D_n}+\mu\right)\tau_n\cdot g_n=0,\\
			&\left(\I D_t e^{-\frac{\I}{2}D_n}+\lambda e^{\frac{\I}{2}D_n}-\nu e^{-\frac{\I}{2}D_n}\right)\tau_n\cdot g_n=0,
		\end{split}
	\end{equation}
	where $\lambda$, $\mu$ and $\nu$ are arbitrary constants. Setting
	\begin{align*}
		\phi_n=\frac{g_n}{\tau_n},
		\qquad
		v_n=\ln \tau_n,
	\end{align*}
	and substituting into BT \eqref{vTodaBT}, we obtain the following Lax pair
	\begin{equation}\label{vTodaLax}
		\begin{split}
			\I\phi_{n,x}&=\lambda^{-1}e^{v_{n+\I}+v_{n-\I}-2v_n}\phi_{n+\I}+\mu\phi_n,\\
			\I\phi_{n,t}&=\I(v_{n-\I,t}-v_{n,t})\phi_n+\lambda\phi_{n-\I}-\nu\phi_n.
		\end{split}
	\end{equation}
	We set $\mu=\nu=0$ and introduce
	\begin{align*}
		\Phi_n=\begin{pmatrix}\phi_n\\ \phi_{n-\I}\end{pmatrix}.
	\end{align*}
	Then the Lax pair can be written in the following \(2\times2\) matrix form
	\begin{align}
		\begin{aligned}
			\I\Phi_{n,x}
			&=\lambda^{-1}
			\begin{pmatrix}
				A_n&0\\
				0&A_{n-\I}
			\end{pmatrix}\Phi_{n+\I}\equiv \lambda^{-1}\mathcal{A}_n\Phi_{n+\I},\\
			\I\Phi_{n,t}
			&=\I
			\begin{pmatrix}
				B_n&0\\
				0&B_{n-\I}
			\end{pmatrix}\Phi_n
			+\lambda\Phi_{n-\I}\equiv \I\mathcal{B}_n\Phi_n+\lambda\Phi_{n-\I},
		\end{aligned}
		\label{vTodaMatrixLax}
	\end{align}
	where $A_n=1+u_n$ and $B_n=v_{n-\I,t}-v_{n,t}$. The compatibility condition $\Phi_{n,xt}=\Phi_{n,tx}$ 
	leads to the nonlinear coupled equations
	\begin{align*}
		&\mathcal{B}_{n,x}-\mathcal{A}_{n-\I}+\mathcal{A}_n=0,\\
		&\mathcal{A}_{n,t}+\mathcal{A}_n\mathcal{B}_{n+\I}-\mathcal{B}_n\mathcal{A}_n=0.
	\end{align*}
    Eliminating $B_n$ from these two coupled nonlinear equations and substituting $A_n=1+u_n$, we recover the original variant Toda lattice equation \eqref{vTodaE}.

Another important aspect of localized nonlinear waves is the formation of higher-order patterns. Recent progress has clarified how the spatial distributions of wave peaks are related to the zero structures of special polynomials associated with Painlev\'e equations. Yang and Yang first connected higher-order rogue-wave patterns in the nonlinear Schr\"odinger equation with the roots of the Yablonskii-Vorob'ev polynomial hierarchy, showing that these roots determine the geometric arrangements of fundamental rogue waves in suitable large-parameter regimes \cite{Yang2021a}. They then demonstrated the universality of such polynomial-related patterns in several integrable systems, including the generalized derivative nonlinear Schr\"odinger, Boussinesq and Manakov equations \cite{Yang2021b}, and extended the approach to higher-order lump solutions of the KP-I equation, where the large-time patterns and their transformations are characterized by the roots of Yablonskii-Vorob'ev and Wronskian-Hermite polynomials \cite{Yang2022}. New types of rogue-wave patterns associated with the zero distributions of Okamoto polynomial hierarchies, related to rational solutions of the fourth Painlev\'e equation, were also established \cite{Yang2023}.

In a related development, Chakravarty and Zowada \cite{Chakravarty2023} connected higher-order multi-lump solutions of the KP-I equation, integer partitions and special polynomial hierarchies, showing that the spatial patterns corresponding to different integer partitions are described by the roots of Yablonskii-Vorob'ev, Okamoto and generalized Okamoto polynomials associated with rational solutions of the second and fourth Painlev\'e equations. Yang and Yang \cite{Yang2025} further studied the large-time patterns of general higher-order KP-I lumps, revealing concentric-ring structures and the role of Wronskian-Hermite polynomial roots in determining the spatial distributions of lump peaks, and extended this connection to the third Painlev\'e equation via the zero distributions of Umemura polynomials \cite{Yang2026}. These results show that the zero distributions of special polynomials arising from rational Painlev\'e solutions provide an effective analytical description of the geometric structures and asymptotic distributions of higher-order rogue waves and lump solutions.

Li, Xie and Yu \cite{LiXieYuLeznov} used integer partitions and Schur functions to locate higher-order lumps of the variant Leznov lattice. Their analysis identified patterns associated with the Yablonskii--Vorob'ev, Umemura, Wronskian--Hermite, Okamoto and generalized Okamoto polynomials, and proposed the Toda lattice as a further application. The two models share a bilinear equation: after reversing one continuous variable, the first equation of the Leznov bilinear system has the form of the variant Toda bilinear equation above. The Leznov system imposes a second bilinear constraint. This common structure motivates our use of the partition method and explains why several polynomial families recur in the Toda examples.

The question addressed here is whether an entire family of Toda center patterns can be prescribed by the generalized Laguerre polynomials associated with rational solutions of Painlev\'e~V \cite{Clarkson2024}. We prove such a result for every rectangular partition $\lambda=((m+1)^\ell)$ (Theorem~\ref{prop:rectLag}). The construction selects a slice $T=0$ in transformed coordinates and scales the internal parameters together. In this regime the Schur determinant becomes, to leading order, the Laguerre determinant \eqref{gLP-det}. A local expansion of the full Toda tau function then shows that each simple Laguerre zero yields a fundamental lump and specifies its center to leading order. This rectangular-family result and its simple-zero localization extend the list of polynomial patterns established in the Leznov study. Whether the same specialization also satisfies the additional Leznov constraint is a separate question.

The remainder of this paper is organized as follows. In Section 2, we construct Gram determinant representations for higher-order lump solutions of both Toda equations in terms of Schur polynomials. In Section 3, we investigate the large-time lump patterns of the variant Toda lattice and establish their symmetry under conjugation of integer partitions. In Section 4, we explore the connections between lump patterns and the zero distributions of several families of special polynomials in both large-time and large-parameter regimes, with particular emphasis on the generalized Laguerre polynomials associated with rectangular partitions. Finally, Section 5 is devoted to conclusions and discussions.

\section{Lump solutions of 2D Toda lattice and its variant}\label{sec2}

In this section, we construct the lump solutions of the original and the variant Toda lattice equation by the Schur polynomials. The Schur polynomials $S_j(\mathbf{x})$ are defined by
\begin{align*}
    \exp(\sum_{j=1}^\infty x_j\lambda^j)=\sum_{k=0}^{\infty}S_k(\mathbf{x})\lambda^k,
\end{align*}
where $\mathbf{x}=(x_1, x_2,\ \cdots)$. For instance, the first ones are
\begin{align*}
    S_0(\mathbf{x})=1,\ S_1(\mathbf{x})=x_1,\ S_2(\mathbf{x})=\frac{1}{2}x_1^2+x_2,\ S_k(\mathbf{x})=\sum_{l_1+2l_2+\cdots+ml_m=k}\left( \prod_{j=1}^{m} \frac{x_j^{l_j}}{l_j!} \right).
\end{align*}

To obtain the lump solutions of the Toda lattice equation \eqref{TodaE}, we introduce
\begin{align*}
    \phi(n)=p^{n}e^\eta,\quad \psi(n)=\left(-\frac{1}{q}\right)^{n}e^\xi,\quad m(n)=\frac{1}{p+q}\left(-\frac{p}{q}\right)^{n}e^{\eta+\xi},
\end{align*}
where $\eta=p x-p^{-1}t+\eta_0$, $\xi=qx-q^{-1}t+\xi_0$. Then we introduce the differential operators
\begin{align*}
    A_j=\frac{1}{j!}(p\partial_p)^j,\quad B_k=\frac{1}{k!}(q\partial_q)^k,
\end{align*}
we have
\begin{align}\label{phipsi}
    \phi_j(n)=A_j\phi(n),\quad \psi_k(n)=B_k\psi(n),\quad m_{jk}(n)=A_jB_km(n).
\end{align}
One can verify that \eqref{phipsi} is satisfy the linear differential equation \eqref{dif-phi} and \eqref{dif-psi}. To represent the lump solution by Schur polynomials, we define the differential operator $\mathcal{G}=\exp(\kappa\partial_{\ln p}+\lambda\partial_{\ln q})$. For arbitrary function $F(p, q)$, we have $\mathcal{G}F(p, q) = F(e^{\kappa}p,e^\lambda q)$. Applying this operator to $m(n)$ and taking parameters $\eta_0=\sum_{l=1}^\infty a_l^+\ln^l(p)$, $\xi_0=\sum_{l=1}^\infty a_l^-\ln^l(q)$, we have
\begin{equation}
    \begin{split}
        \frac{1}{m(n)}\mathcal{G}m(n)=&\frac{1}{m(n)}\cdot\frac{1}{e^\kappa p+e^\lambda q}\left(-\frac{e^\kappa p}{e^\lambda q}\right)^{n}\exp\left(e^{\kappa}px-e^{-\kappa}p^{-1}t+\eta_0(e^\kappa p)\right)\\
        &\times\exp\left(e^{\lambda}qx-e^{-\lambda}q^{-1}t+\xi_0(e^\lambda q)\right)\\
        =&\frac{p+q}{e^\kappa p+e^\lambda q}e^\mathcal{H},
    \end{split}
\end{equation}
where
\begin{equation}
    \begin{split}
        \mathcal{H}=&n(\kappa-\lambda)+(e^{\kappa}-1)px+(e^{\lambda}-1)qx-(e^{-\kappa}-1)p^{-1}t-(e^{-\lambda}-1)q^{-1}t+\eta_0(e^\kappa p)-\eta_0(p)+\xi_0(e^\lambda q)-\xi_0(q)\\
        =&n(\kappa-\lambda)+\sum_{l=1}^\infty\frac{\kappa^l}{l!}\left(px-\frac{(-1)^l}{p}t\right)+\sum_{l=1}^\infty\frac{\lambda^l}{l!}\left(qx-\frac{(-1)^l}{q}t\right)+\sum_{l=1}^\infty(a_l^+\kappa^l+a_l^-\lambda^l).
    \end{split}
\end{equation}
Note that
\begin{equation}
    \begin{split}
        \frac{p+q}{e^\kappa p+e^\lambda q}&=\frac{(p+q)^2}{(e^\kappa p+q)(e^\lambda q+p)}\times\frac{1}{1-\frac{(e^\kappa p-p)(e^\lambda q-q)}{(e^\kappa p+q)(e^\lambda q+p)}}\\
        &=\frac{(p+q)^2}{(e^\kappa p+q)(e^\lambda q+p)}\sum_{\nu=0}^\infty\left(\frac{pq\kappa\lambda}{(p+q)^2}\right)^\nu\left(\frac{p+q}{p\kappa}\frac{e^\kappa p-p}{e^\kappa p+q}\right)^\nu\left(\frac{q+p}{q\lambda}\frac{e^\lambda q-q}{e^\lambda q+p}\right)^\nu\\
        &=\sum_{\nu=0}^\infty\left(\frac{pq\kappa\lambda}{(p+q)^2}\right)^\nu\times\exp\left(\sum_{r=1}^\infty(\nu s_r^+-b_r^+)\kappa^r+(\nu s_r^- -b_r^-)\lambda^r\right),
    \end{split}
\end{equation}
where
\begin{align*}
    \ln\left(\frac{p+q}{p\kappa}\frac{e^\kappa p-p}{e^\kappa p+q}\right)=\sum_{r=1}^\infty s_r^+\kappa^r,\quad \ln\left(\frac{e^\kappa p+q}{p+q}\right)=\sum_{r=1}^\infty b_r^+\kappa^r,\\
    \ln\left(\frac{p+q}{q\lambda}\frac{e^\lambda q-q}{e^\lambda q+p}\right)=\sum_{r=1}^\infty s_r^-\lambda^r,\quad \ln\left(\frac{e^\lambda q+p}{p+q}\right)=\sum_{r=1}^\infty b_r^-\lambda^r.
\end{align*}
Consequently, we can state the following theorem.
\begin{theo}\label{theo-1}
    The Toda lattice equation \eqref{TodaE} admits lump solutions $u_n=\frac{\partial^2}{\partial x\partial t}\ln\tau_n$ with
    \begin{align}
        \tau(n)=\det_{1\le i,j\le N}(m_{ij}),
    \end{align}
    where
    \begin{align}
        m_{ij}=\sum_{\nu=0}^{\min(k_i,k_j)}\left(\frac{pq}{(p+q)^2}\right)^\nu S_{k_i-\nu}(\mathbf{x}^++\nu\mathbf{s}^+)S_{k_j-\nu}(\mathbf{x}^{-}+\nu\mathbf{s}^-).
    \end{align}
    Here, $S_j(\mathbf{x})$ denotes the Schur polynomial, and the vectors are defined as $\mathbf{x}^\pm=(x_1^\pm,x_2^\pm,\cdots)$, $\mathbf{s}^\pm=(s_1^\pm,s_2^\pm,\cdots)$. The elements $x_i^\pm$ are defined by
    \begin{align*}
        &x_l^+=\delta_{1,l}n+\frac{1}{l!}\left(px-\frac{(-1)^l}{p}t\right)+\hat{a}_l^+,\quad \hat{a}_l^+=a_l^+-b_l^+,\\
        &x_l^-=-\delta_{1,l}n+\frac{1}{l!}\left(qx-\frac{(-1)^l}{q}t\right)+\hat{a}_l^-,\quad \hat{a}_l^-=a_l^- -b_l^-.
    \end{align*}
\end{theo}

For example, by taking $N=1$, $k_1=1$, $p=q^*=\alpha+\I\beta$ and $\hat{a}_1^\pm=0$, we have
\begin{equation}\label{rs}
    \begin{split}
        \tau_n=m_{11}&=\left(n+px+\frac{1}{p}t\right)\left(-n+qx+\frac{1}{q}t\right)+\frac{pq}{(p+q)^2}\\
        &\equiv X^2+Y^2+\frac{\alpha^2+\beta^2}{4\alpha^2},
    \end{split}
\end{equation}
where $X=\alpha x+\frac{\alpha}{\alpha^2+\beta^2}t$, $Y=-\I n+\beta x-\frac{\beta}{\alpha^2+\beta^2}t$. The one-lump solution $u_n$ is given by
\begin{align}\label{lumplike}
    u_n=\frac{-2\left(X^2-Y^2\right)+\dfrac{\alpha^2-\beta^2}{2\alpha^2}}{\left(X^2+Y^2+\dfrac{\alpha^2+\beta^2}{4\alpha^2}\right)^2}.
\end{align}
According to the expression \eqref{lumplike}, the exact lump solution $u_n$ of the Toda lattice equation \eqref{TodaE} exists as a nontrivial localized wave if and only if the discrete index satisfies $n=0$.

For the variant Toda lattice equation \eqref{vTodaE}, we consider a Gram-type determinant representation of the tau function:
\begin{align}\label{vGram}
    \tau_n=\det_{1\leq i,j\leq N}(m_{ij}(n)),
    \qquad
    m_{ij}(n)=c_{ij}+\int^x\phi_i(n)\psi_j(n)\,\mathrm{d}x,
\end{align}
where $c_{ij}$ are constants, and the auxiliary functions
$\phi_i(n)$ and $\psi_j(n)$ satisfy the following linear dispersion relations:
\begin{align}
    &\partial_x\phi_i(n)=\I\phi_i(n-\I),\quad ~~~~\partial_t\phi_i(n)=\I\phi_i(n+\I),\label{dif-phiv}\\
    &\partial_x\psi_j(n)=-\I\psi_j(n+\I),\quad \partial_t\psi_j(n)=-\I\psi_j(n-\I).\label{dif-psiv}
\end{align}
Following a similar procedure as above and imposing the complex conjugate reduction $p=q^*=\alpha+\mathrm{i}\beta$, we obtain the following theorem for lump solutions of the variant Toda lattice equation \eqref{vTodaE}.

\begin{figure}
\begin{center}
\begin{tabular}{ccc}
\includegraphics[height=0.220\textwidth,angle=0]{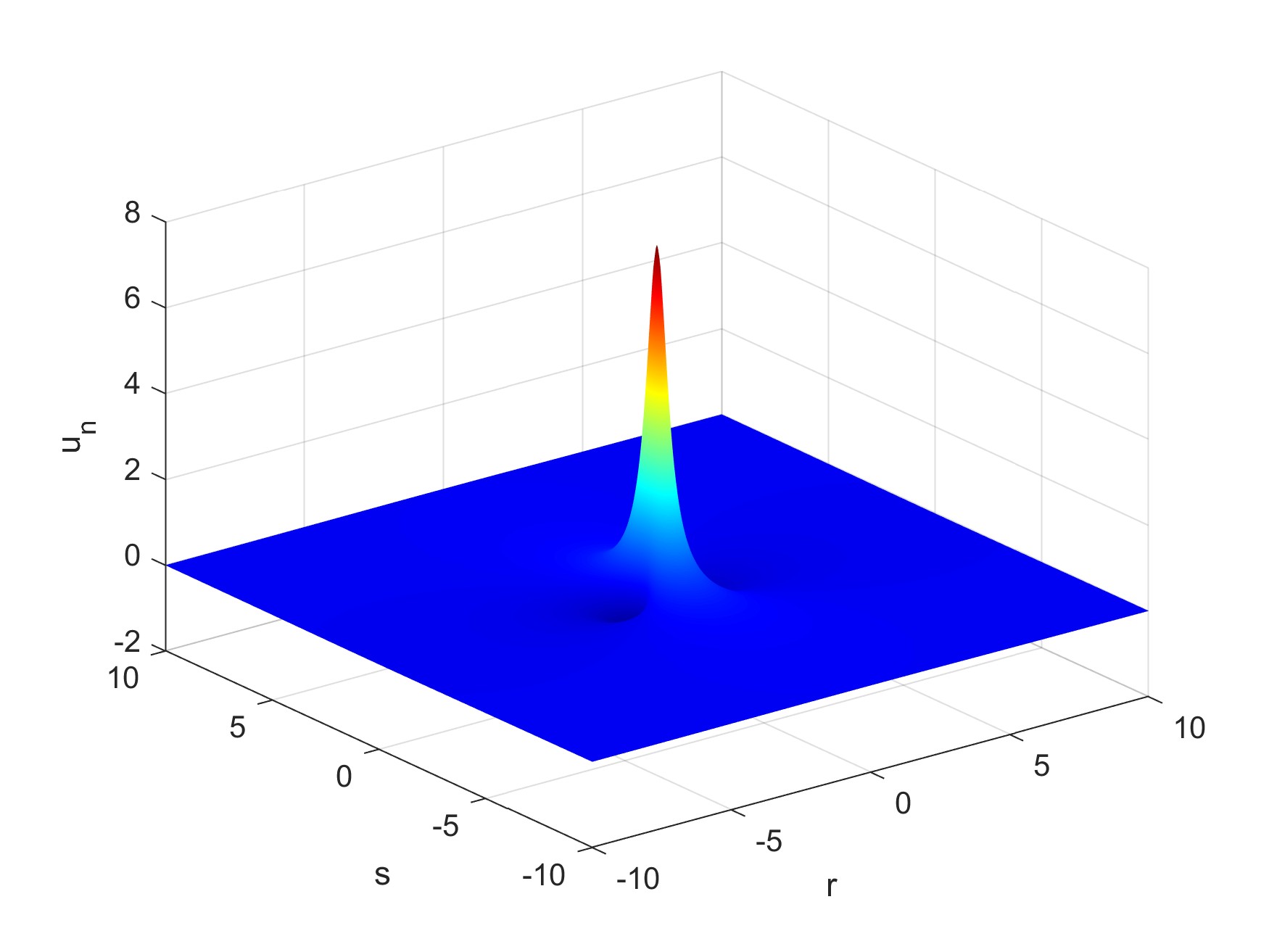} &
\includegraphics[height=0.220\textwidth,angle=0]{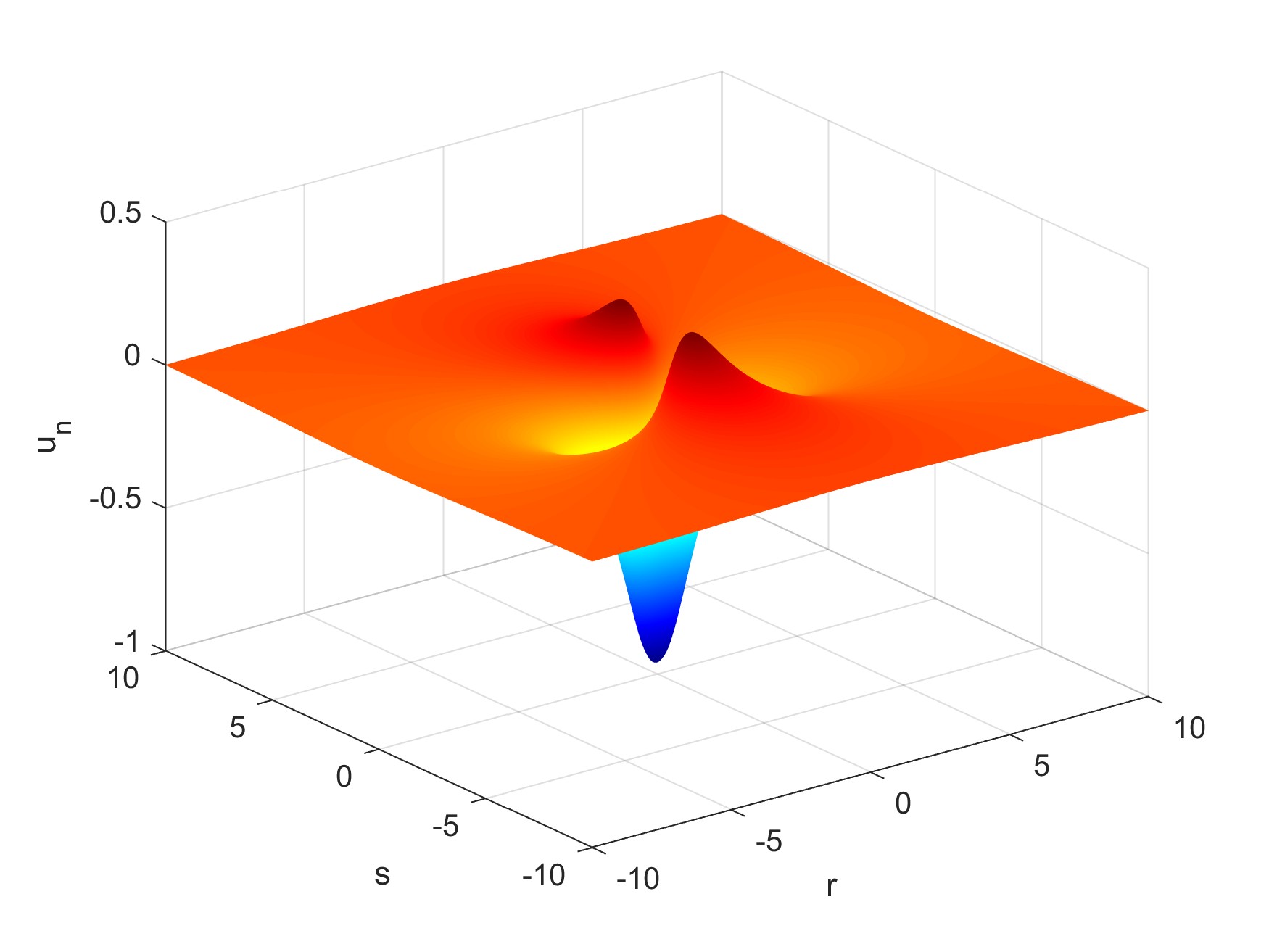} &
\includegraphics[height=0.220\textwidth,angle=0]{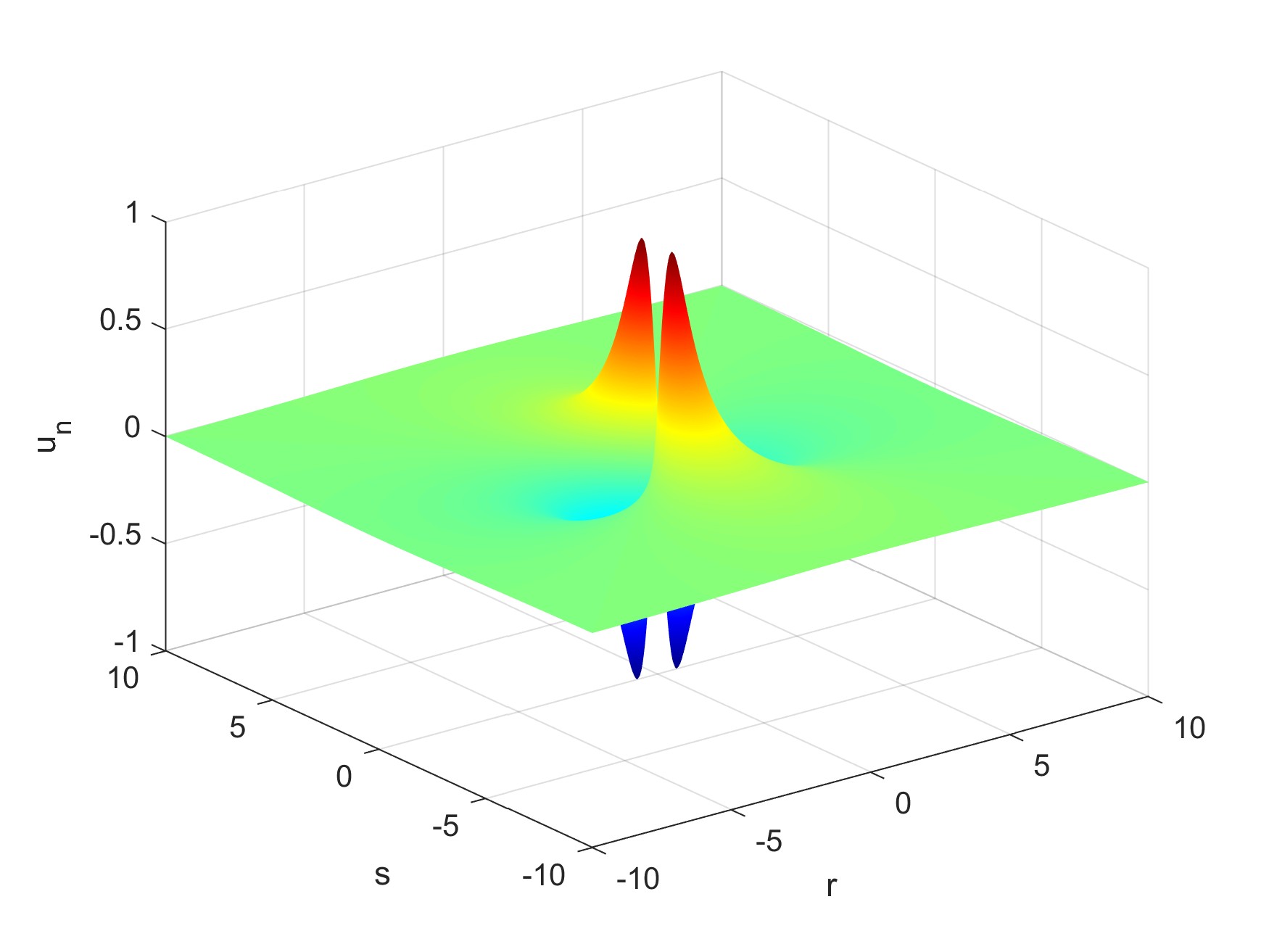} \\
(a) Bright lump  & \quad  (b) Dark lump & \quad (c) Bi-model lump
\end{tabular}
\end{center}
\caption{
Lump solution $u_n$ with parameters: (a) $\alpha=0,~\beta=1$; (b) $\alpha=2,~\beta=1$; (c) $\alpha=\beta=1$.}\label{fig1}
\end{figure}

\begin{figure}
\begin{center}
\begin{tabular}{ccc}
\includegraphics[height=0.220\textwidth,angle=0]{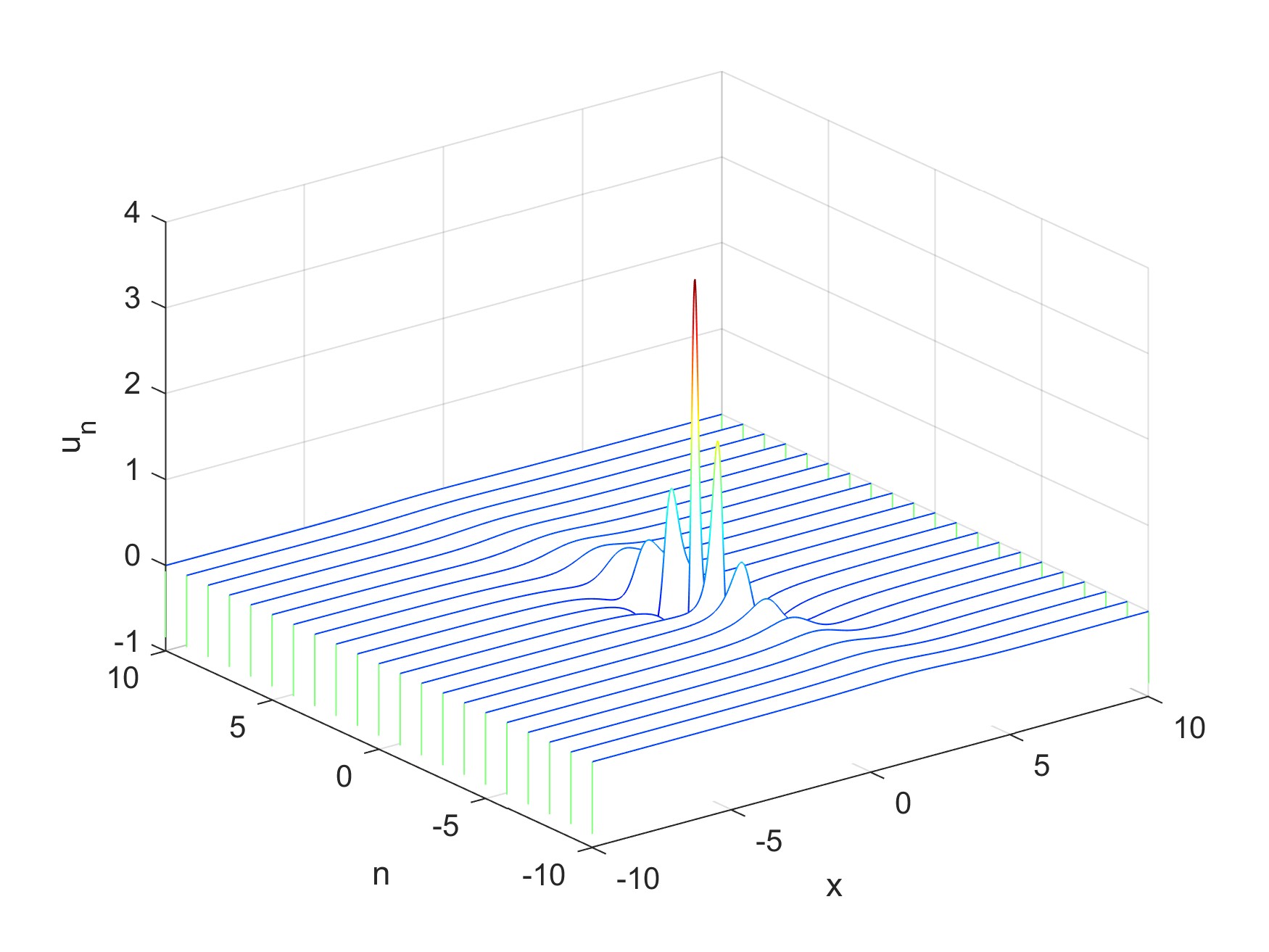} &
\includegraphics[height=0.220\textwidth,angle=0]{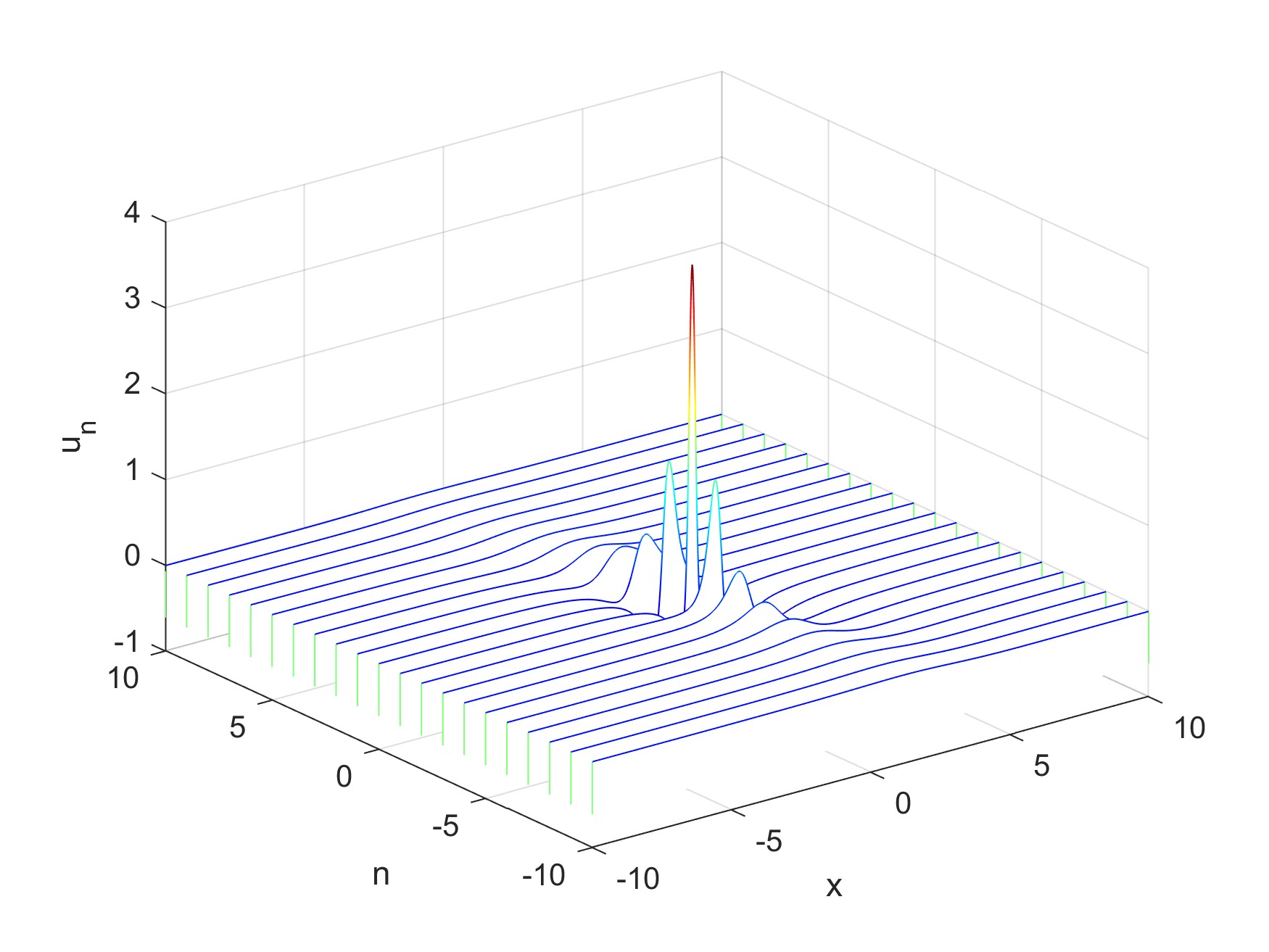} &
\includegraphics[height=0.220\textwidth,angle=0]{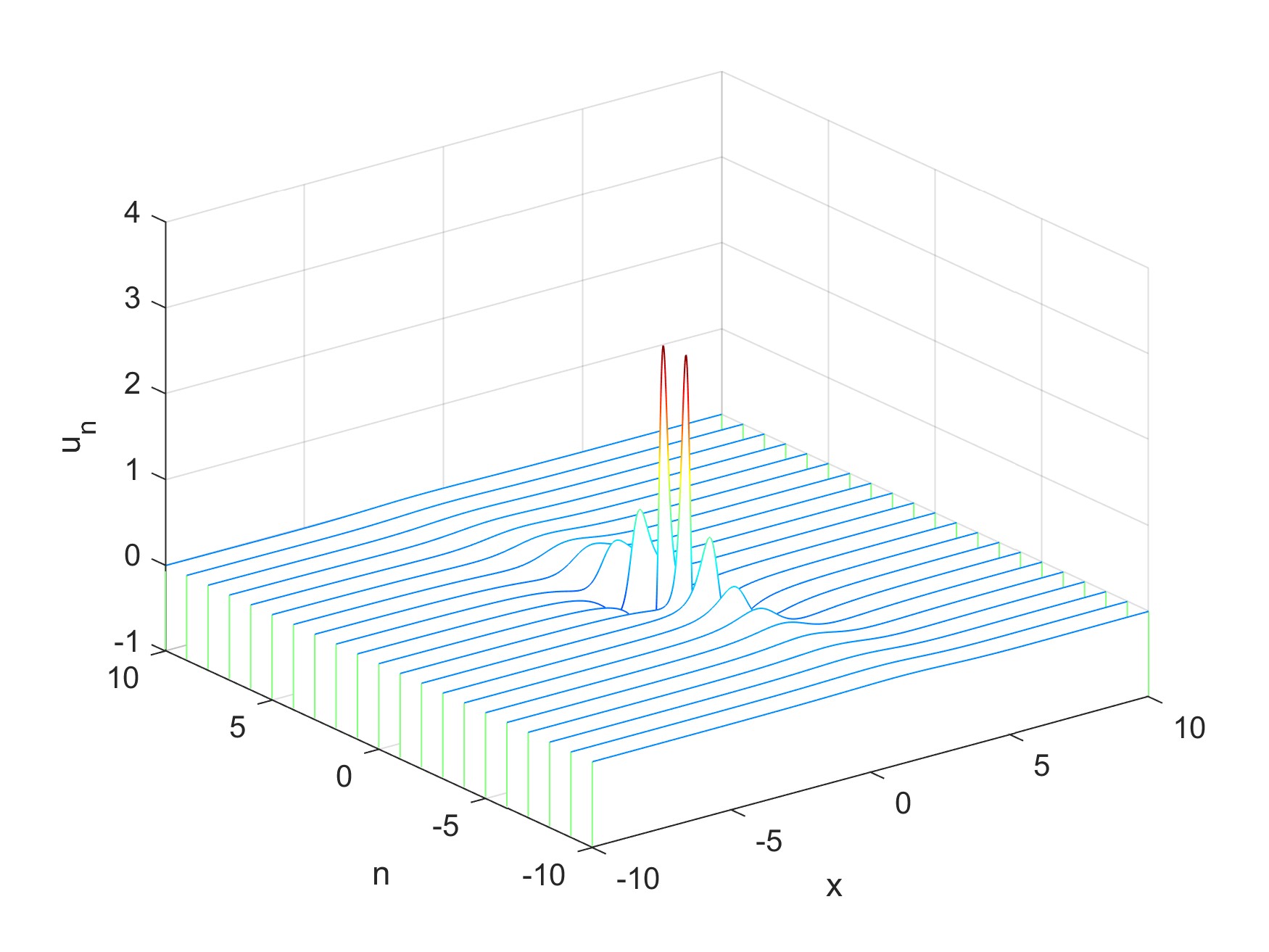} \\
(a) $t=-3$  & \quad  (b) $t=-\frac{5}{2}$ & \quad  (c) $t=-\frac{5}{4}$\\
\includegraphics[height=0.220\textwidth,angle=0]{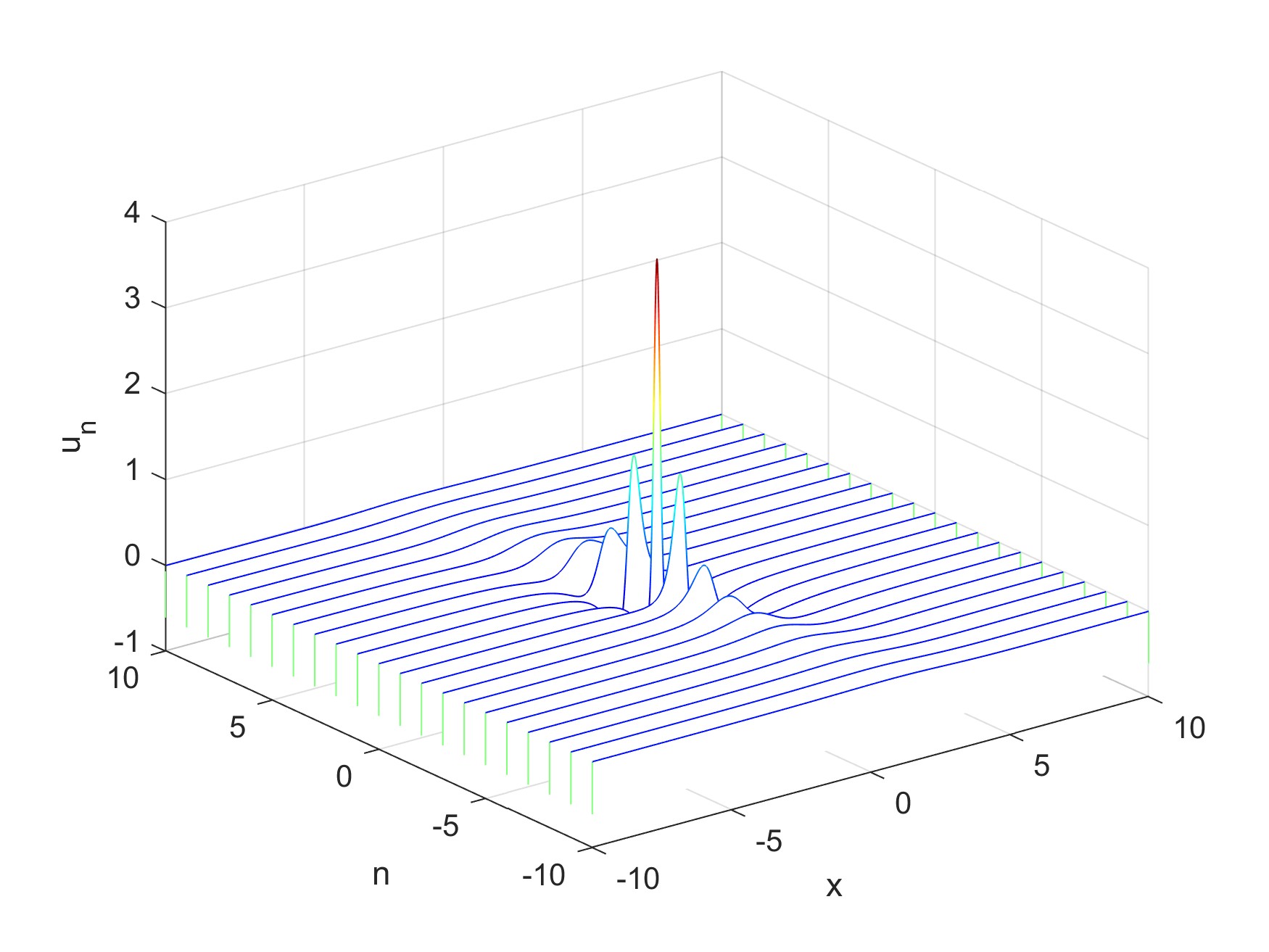} &
\includegraphics[height=0.220\textwidth,angle=0]{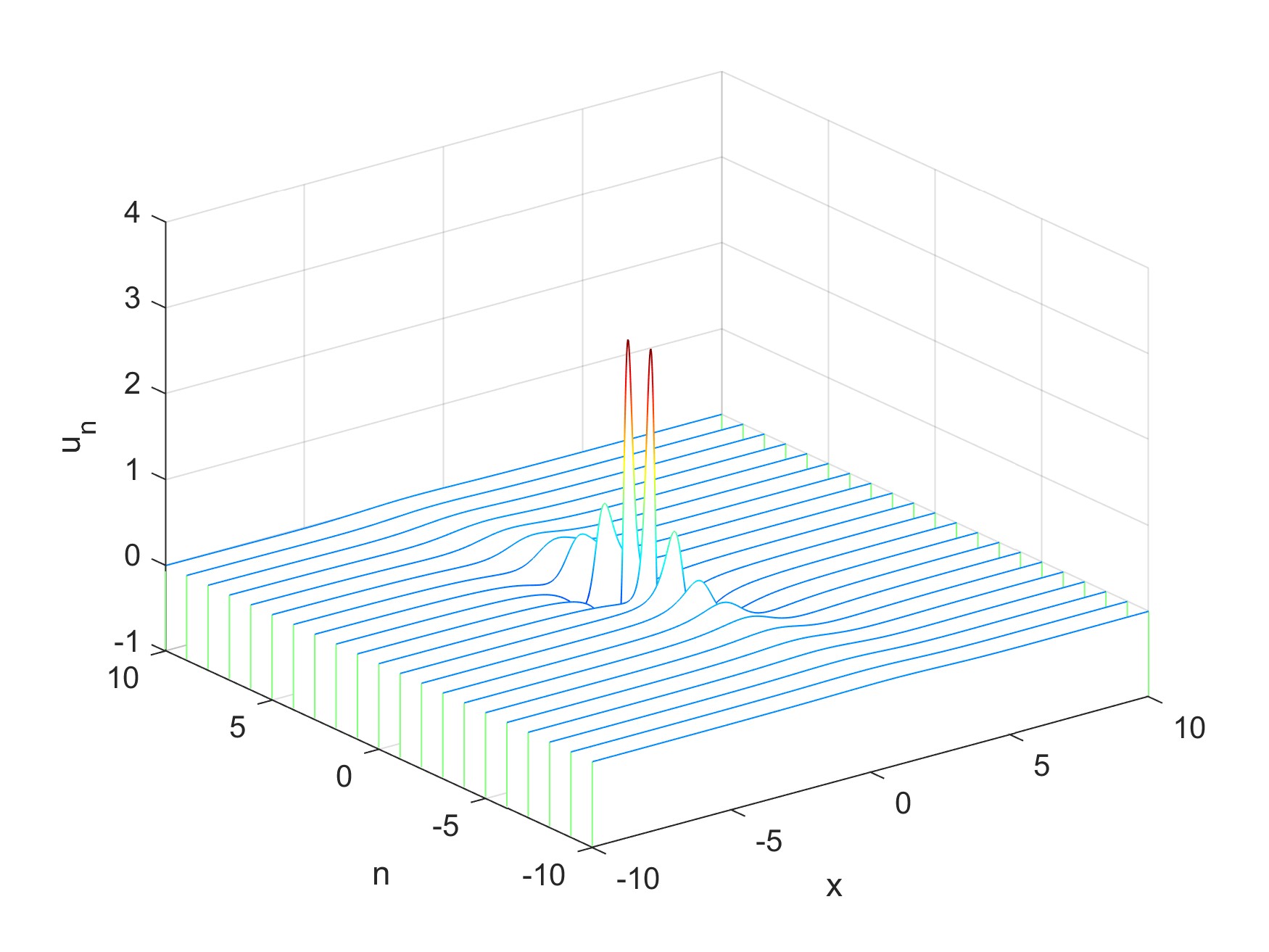} &
\includegraphics[height=0.220\textwidth,angle=0]{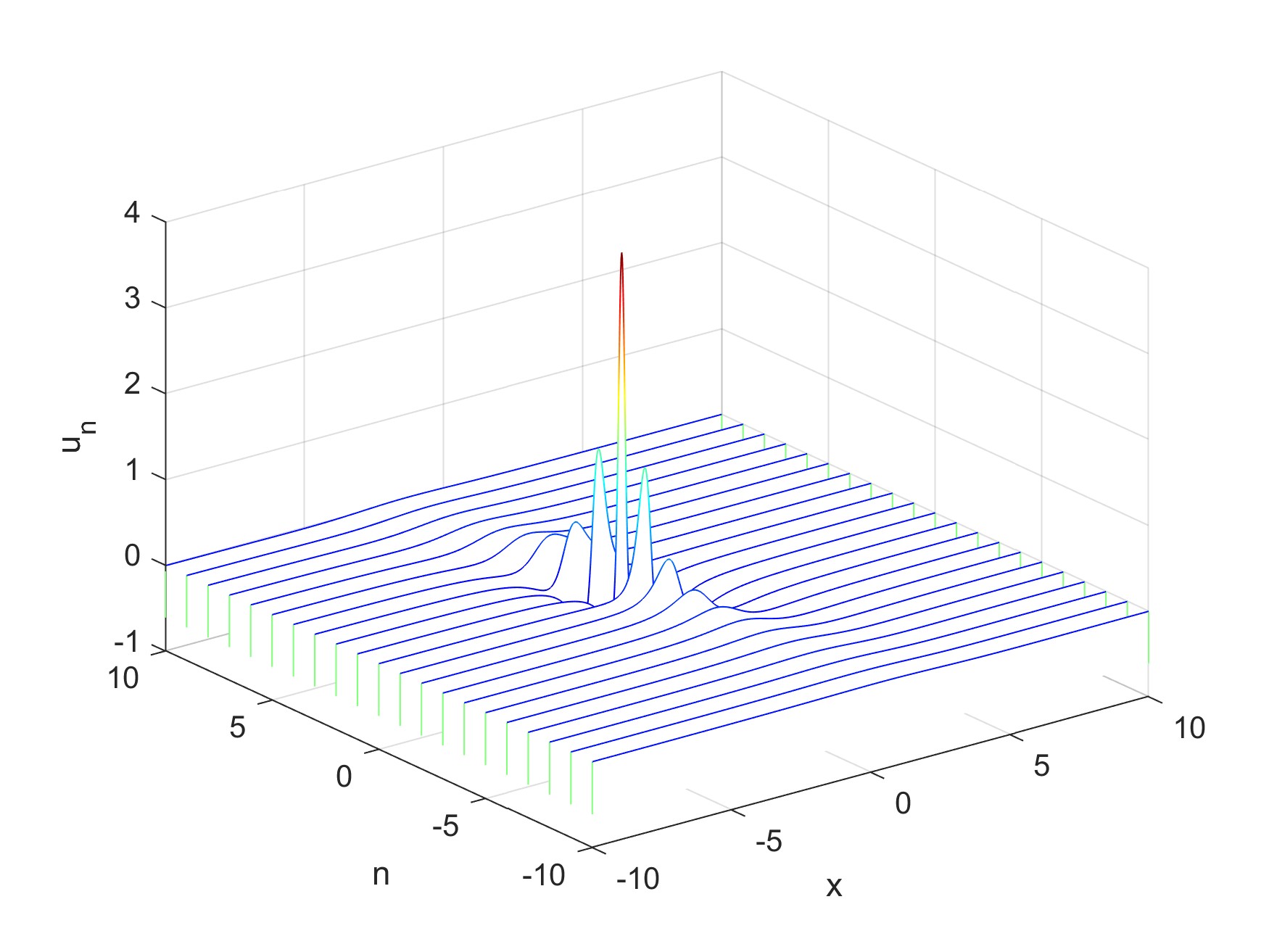} \\
(d) $t=0$  & \quad  (e) $t=\frac{5}{4}$  & \quad  (f) $t=\frac{5}{2}$
\end{tabular}
\end{center}
\caption{
Bright lump solutions $u_n$ with parameters: $\alpha=1$, $\beta=2$.}\label{fig-discrete}
\end{figure}

\begin{theo}\label{theo2}
    The variant Toda lattice equation \eqref{vTodaE} admits lump solutions $u_n=\frac{\partial^2}{\partial x\partial t}\ln\tau_n$ with
    \begin{align}
        \tau(n)=\det_{1\le i,j\le N}(m_{ij}),
    \end{align}
    where
    \begin{align}
        m_{ij}=\sum_{\nu=0}^{\min(k_i,k_j)}\left(-\frac{|p|^2}{(p-p^*)^2}\right)^\nu S_{k_i-\nu}(\mathbf{x}+\nu\mathbf{s})S_{k_j-\nu}(\mathbf{x}^{*}+\nu\mathbf{s}^*).
    \end{align}
    Here, $S_j(\mathbf{x})$ denotes the Schur polynomial, and the vectors are defined as $\mathbf{x}=(x_1,x_2,\cdots)$, $\mathbf{s}=(s_1,s_2,\cdots)$. The elements $x_l$ and $s_l$ are defined by
    \begin{align*}
        &x_l=\I\delta_{1,l}n+\frac{1}{l!}\left(\I px+\frac{(-1)^l}{p}\I t\right)+\hat{a}_l,\quad \hat{a}_l=a_l-b_l,\\
        &\ln \left( \frac{p - q}{p \kappa} \frac{e^{\kappa} p - p}{e^{\kappa} p - q} \right) = \sum_{r=1}^{\infty} s_r \kappa^r,\quad \ln \left( \frac{e^{\kappa} p - q}{p - q} \right)= \sum_{r=1}^{\infty} b_r \kappa^r,\\
        &\eta_0=\xi_0^*=\sum_{l=1}^\infty a_l\ln^l(p).
    \end{align*}
\end{theo}
For example, by taking $N=1$, $k_1=1$ and $\hat{a}_1=0$, we have
\begin{equation}
    \begin{split}
        \tau_n=m_{11}&=\left(\I n+\I px-\frac{\I}{p}t\right)\left(-\I n-\I p^*x+\frac{\I}{p^*}t\right)+\frac{-|p|^2}{(p-p^*)^2}\\
        &\equiv r^2+s^2+\frac{\alpha^2+\beta^2}{4\beta^2},
    \end{split}
\end{equation}
where
\begin{align}\label{rs2}
    r=-\beta x-\frac{\beta}{\alpha^2+\beta^2}t,\quad s=n+\alpha x-\frac{\alpha}{\alpha^2+\beta^2}t.
\end{align} 
The one-lump solution $u_n$ is given by
\begin{align}\label{onelump}
    u_n=\frac{2\left(s^2-r^2\right)+\dfrac{\beta^2-\alpha^2}{2\beta^2}}{\left(r^2+s^2+\dfrac{\alpha^2+\beta^2}{4\beta^2}\right)^2}.
\end{align}
The solution $u_n$ corresponds to a dark lump for $|\alpha|\ge\sqrt{3}|\beta|$, to a bright lump for $|\alpha|\le\frac{\sqrt{3}}{3}|\beta|$, and to a bi-model lump for intermediate values of $|\alpha|$. The lump solutions $u_n$ of the variant Toda lattice equation \eqref{vTodaE} obtained with different parameters are shown in Fig.~\ref{fig1}. From \eqref{onelump}, we see that $(r,s)=(0,0)$ corresponds to a maximum, a minimum, or a saddle point of the lump, depending on the parameters. Thus, the point at which $r$ and $s$ vanish is regarded as the center of the lump. For instance, with $\alpha=1$ and $\beta=2$, the center
of $u_n$ in the continuously interpolated coordinates is
given by $(n,x)=\left(\frac{2}{5}t,-\frac{1}{5}t\right)$,
which moves along the straight line $n=-2x$.
Since $n$ is discrete, the continuous center coincides
with a lattice site only at $t=5k/2$, $k\in\mathbb{Z}$,
at which the lump attains its maximum amplitude at
$(n,x)=(k,-k/2)$.
At intermediate times, the actual peak occurs at the
integer lattice site nearest to $2t/5$, as illustrated
in Fig.~\ref{fig-discrete}.
In particular, when $2t/5$ is a half-integer, two
adjacent lattice sites exhibit peaks of equal height.
Thus, the continuously interpolated center provides
a natural description of the motion of the discrete
lump. In what follows, we regard $n$ and $s$ as
continuous variables when analyzing and visualizing
the lump patterns.

\begin{figure}
\begin{center}
\begin{tabular}{ccc}
\includegraphics[height=0.220\textwidth,angle=0]{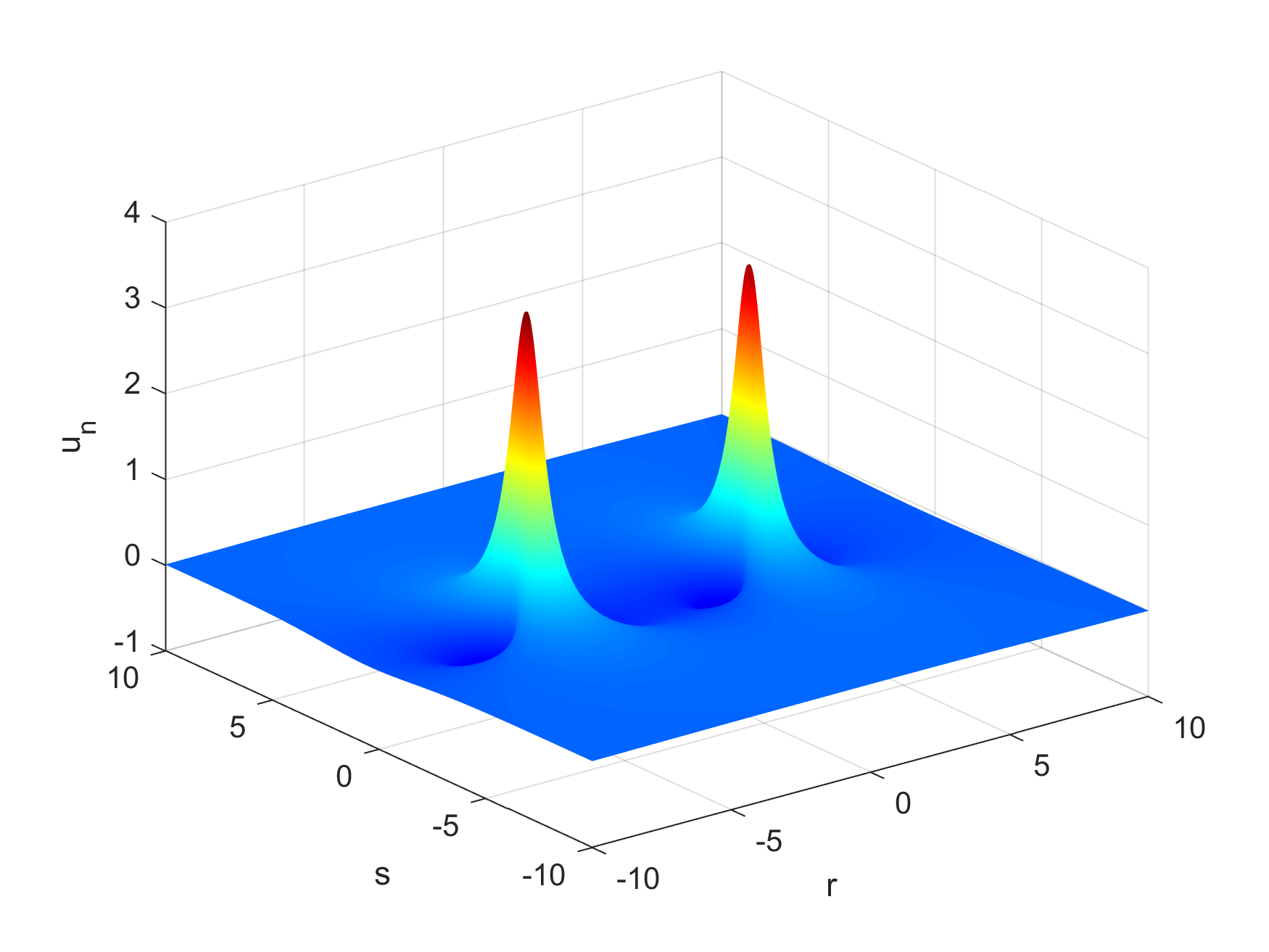} &
\includegraphics[height=0.220\textwidth,angle=0]{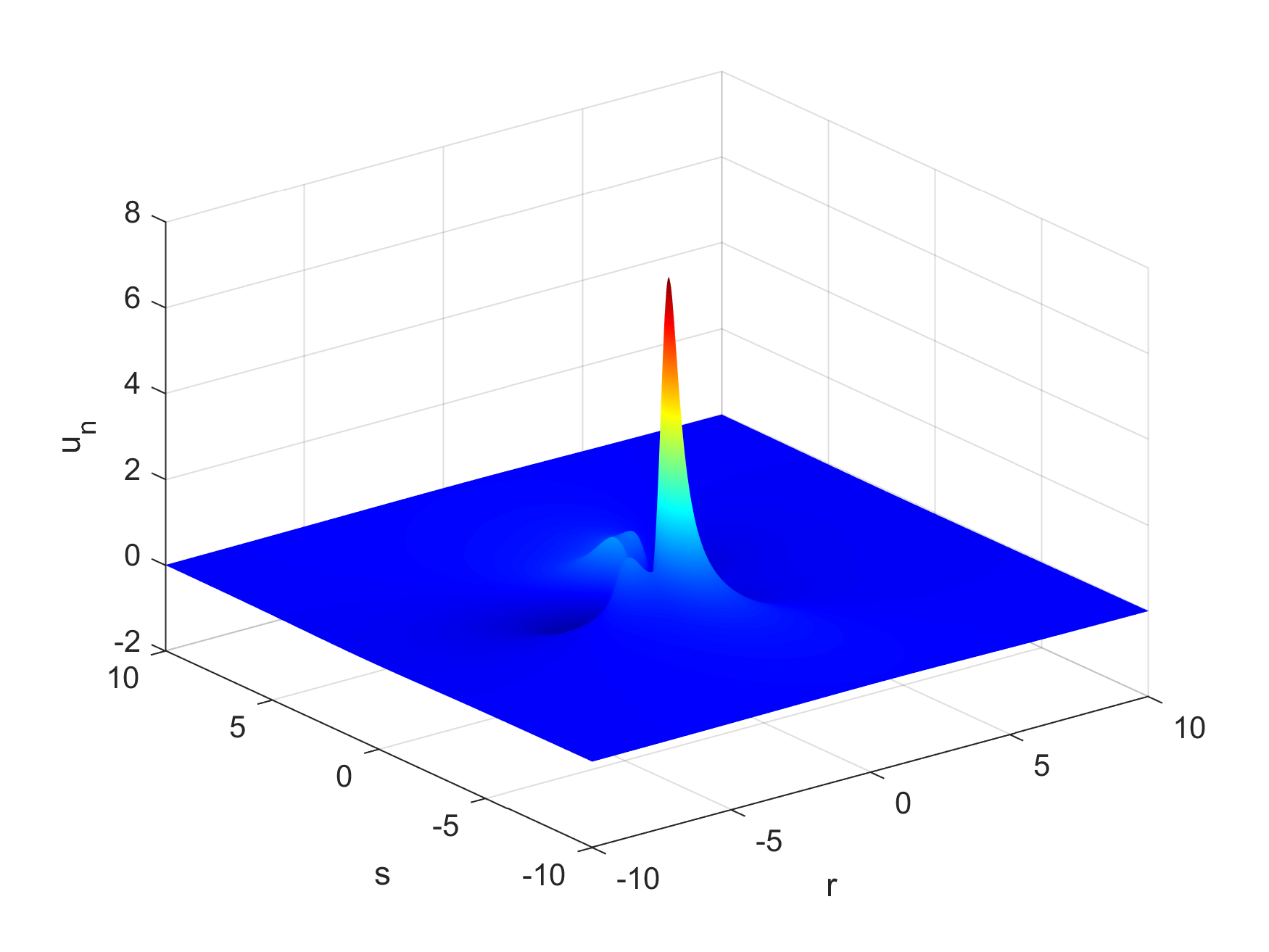} &
\includegraphics[height=0.220\textwidth,angle=0]{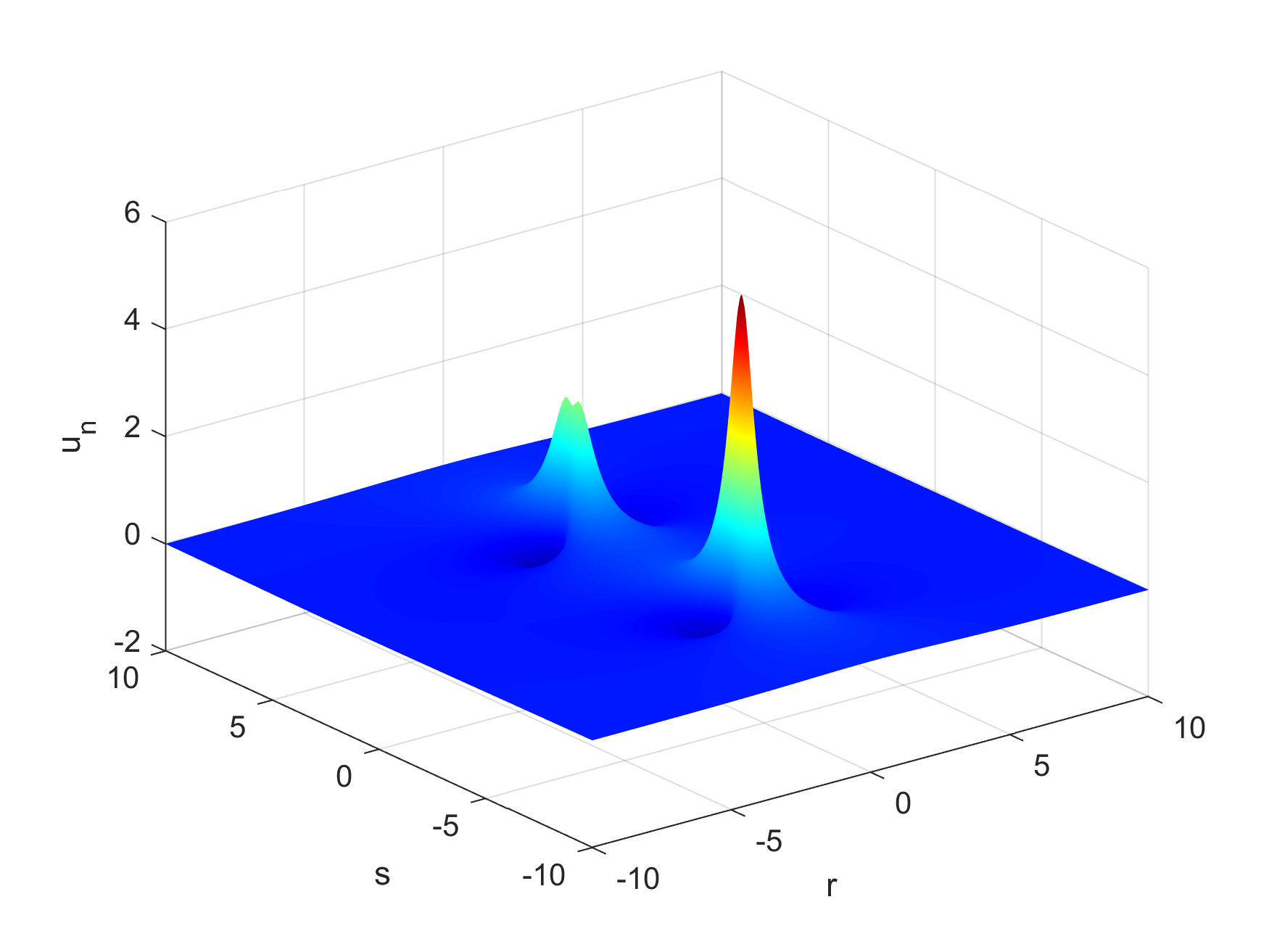} \\
(a) $t=-20$  & \quad  (b) $t=0$ & \quad (c) $t=20$
\end{tabular}
\end{center}
\caption{
2-lump solution $u_n$ with parameters: $\alpha=1$, $\beta=2$, $N=1$, $k_1=2$.}\label{fig3}
\end{figure}

\begin{figure}
\begin{center}
\begin{tabular}{ccc}
\includegraphics[height=0.220\textwidth,angle=0]{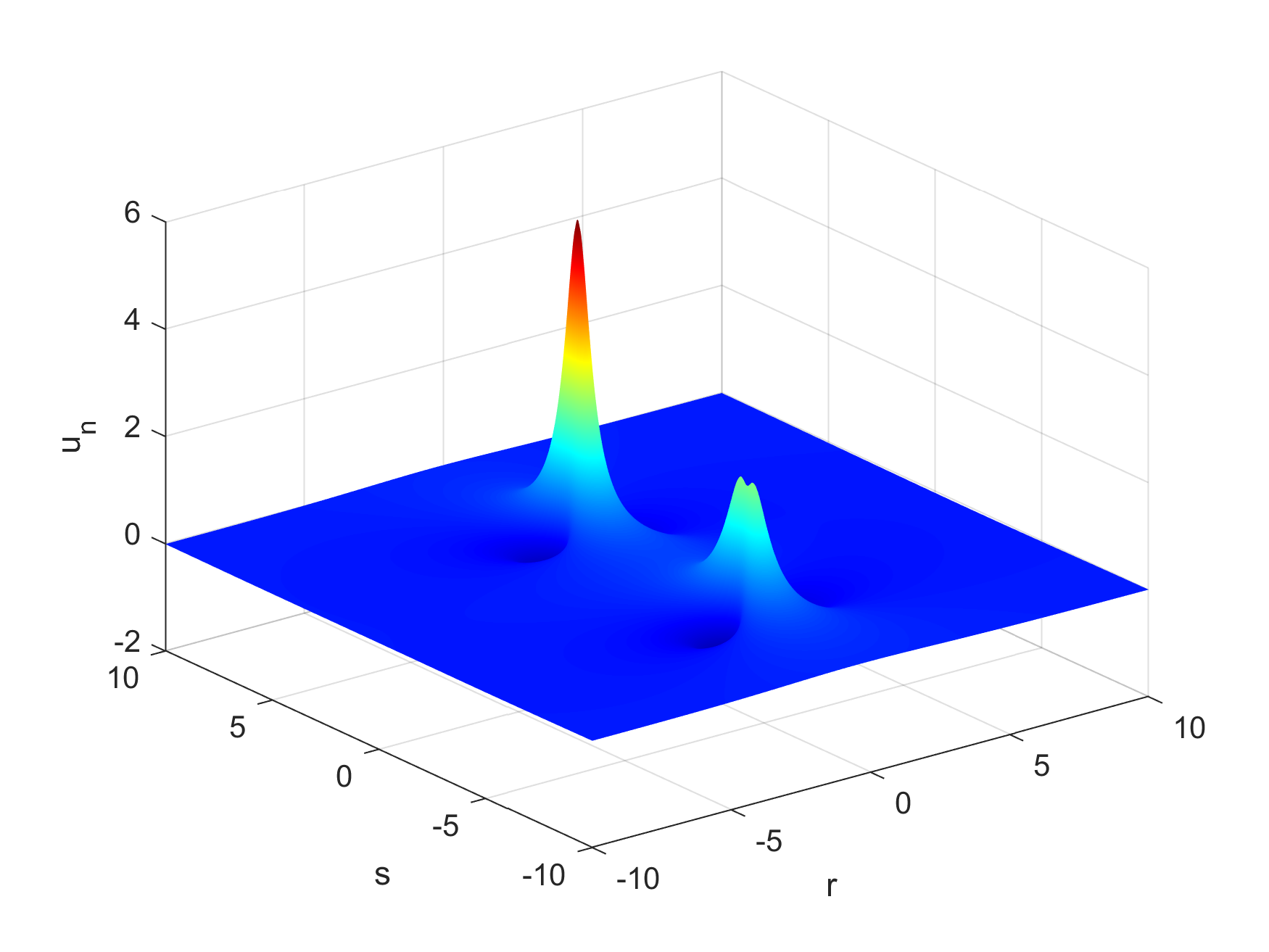} &
\includegraphics[height=0.220\textwidth,angle=0]{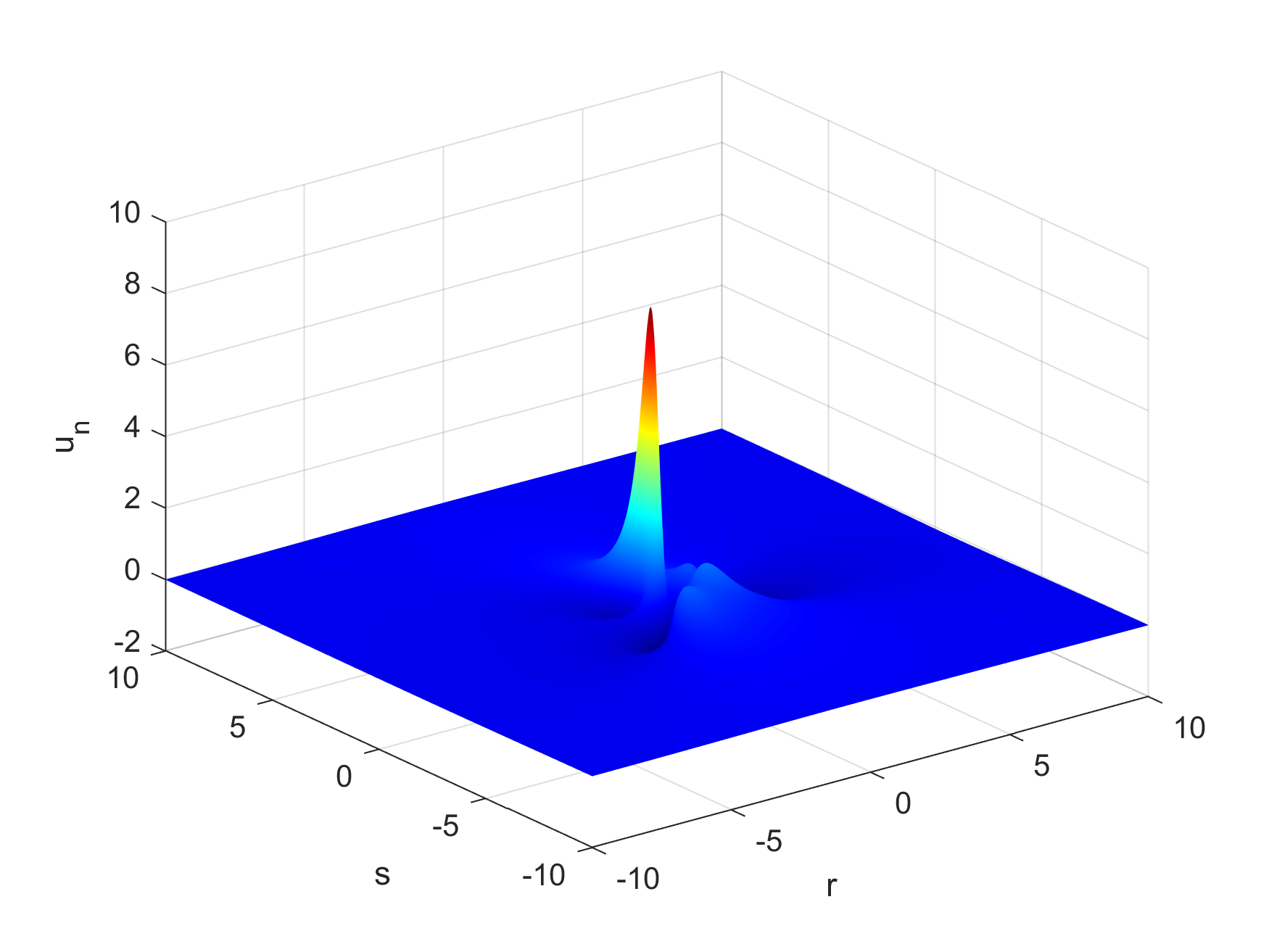} &
\includegraphics[height=0.220\textwidth,angle=0]{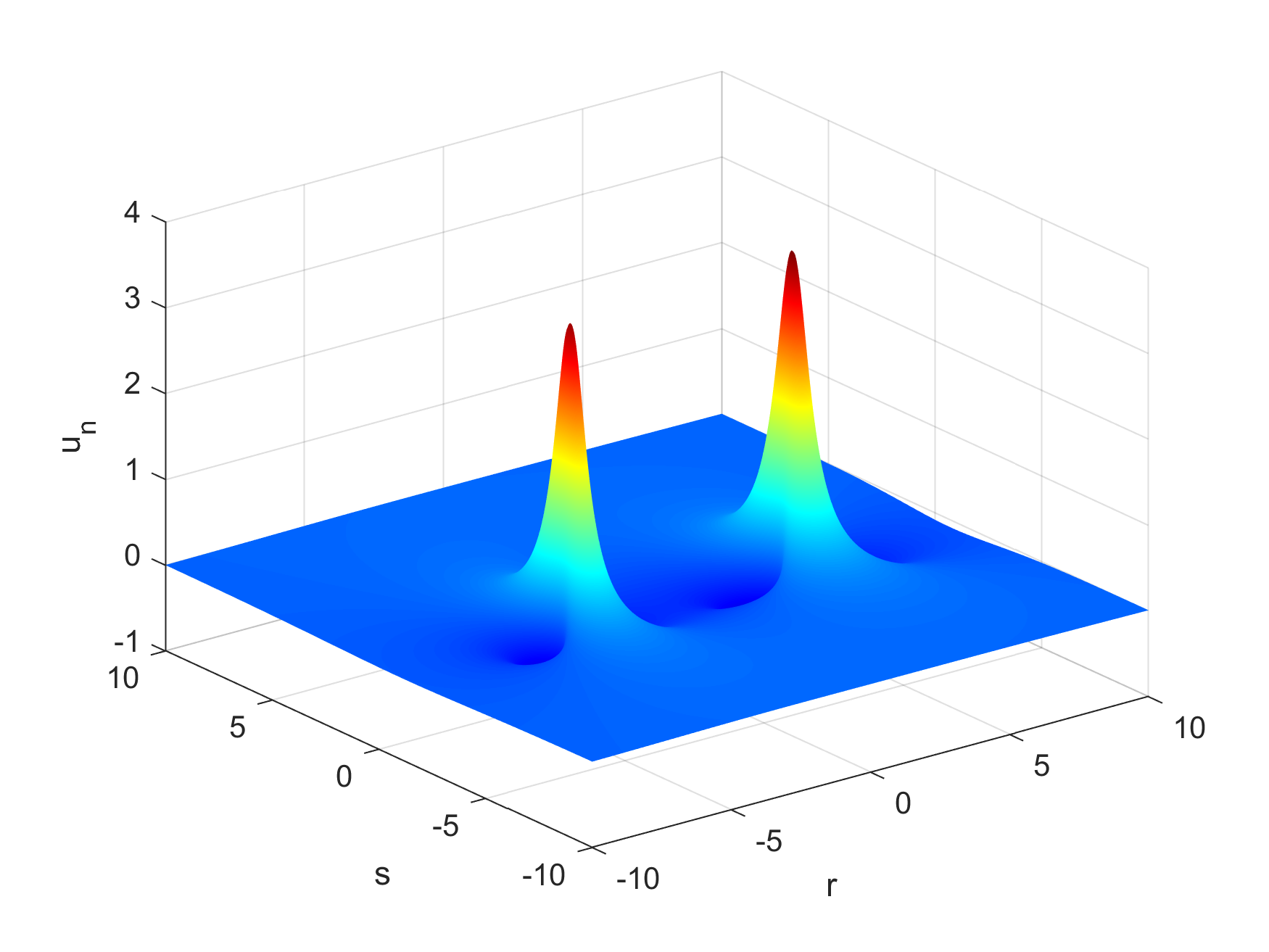} \\
(a) $t=-20$  & \quad  (b) $t=0$ & \quad (c) $t=20$
\end{tabular}
\end{center}
\caption{
2-lump solution $u_n$ with parameters: $\alpha=1$, $\beta=2$, $N=2$, $k_1=1$, $k_2=2$.}\label{fig4}
\end{figure}

To derive the 2-lump solution, the parameters may be selected as either $\alpha=1,\ \beta=2,\ N=1,\ k_1=2$ or $\alpha=1,\ \beta=2,\ N=2,\ k_1=1,\ k_2=2$, with the resulting solutions displayed in Fig. \ref{fig3} and \ref{fig4}, respectively. The expression of the lump solutions $u_n$ is too involved and is omitted herein. Inspection of these figures reveals that the two solutions are approximately symmetric to each other. To analyze the symmetric relationship between Fig. \ref{fig3} and \ref{fig4}, we denote the tau functions corresponding to Theorem \ref{theo2} in Fig. \ref{fig3} and \ref{fig4} as $\tilde{\tau}_n$ and $\bar{\tau}_n$, respectively, which can be expressed as
\begin{align}\label{lambda=2}
    \tilde{\tau}_n=\frac{5}{16}\left(r^{2}+\left(s+\frac{1}{4}\right)^{2}+\frac{5}{16}\right)+\left(\frac{2}{5}t+\frac{r}{2}+\frac{r^{2}}{2}-\frac{s^{2}}{2}\right)^{2}+\left(\frac{r}{4}-sr\right)^{2},
\end{align}
and
\begin{align}\label{lambda=11}
    \bar{\tau}_n=\frac{25}{256} \left(r^{2}+s^{2}+\frac{5}{16}\right)+\frac{5}{16} \left(\frac{r^{2}}{2}-\frac{r}{2}-\frac{\left(s+\frac{1}{4}\right)^{2}}{2}-\frac{2}{5}t+\frac{1}{32}\right)^{2}+\frac{5}{16} \left(rs+\frac{r}{2}\right)^{2}.
\end{align}
By the variable transformation \eqref{rs2}, the lump solution $u_n$ can be expressed in terms of $r,s$ as
\begin{align}\label{un-rs}
    u_n=\left(\frac{\beta^2}{\alpha^2+\beta^2}\frac{\partial^2}{\partial r^2}-\frac{\alpha^2}{\alpha^2+\beta^2}\frac{\partial^2}{\partial s^2}-\beta \frac{\partial^2}{\partial r \partial t} + \alpha \frac{\partial^2}{\partial s \partial t}\right)\ln(\tau_n).
\end{align}
From \eqref{lambda=2} and \eqref{lambda=11}, we can find that $\tilde{\tau}_n=\frac{16}{5}\bar{\tau}_n$ by performing the variable substitutions
\begin{align*}
    t\to -t+\frac{5}{64},\quad r\to-r,\quad s\to-s-\frac{1}{4}.
\end{align*}
This implies that, as $|t|\to\infty$, the two sets of lump solutions obtained in Fig. \ref{fig3} and \ref{fig4} can be regarded as symmetric.

\begin{figure}
\begin{center}
\begin{tabular}{ccc}
\includegraphics[height=0.220\textwidth,angle=0]{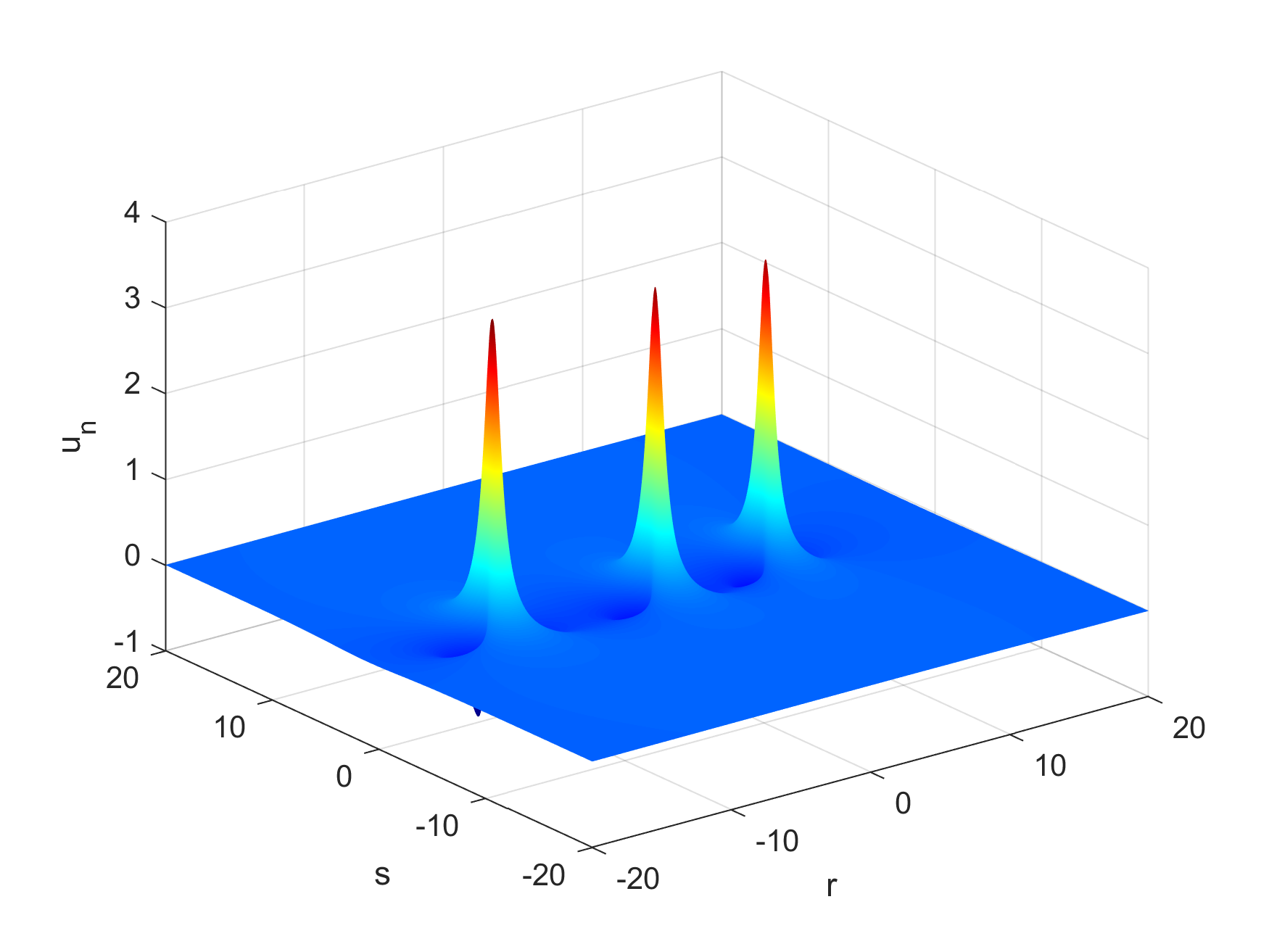} &
\includegraphics[height=0.220\textwidth,angle=0]{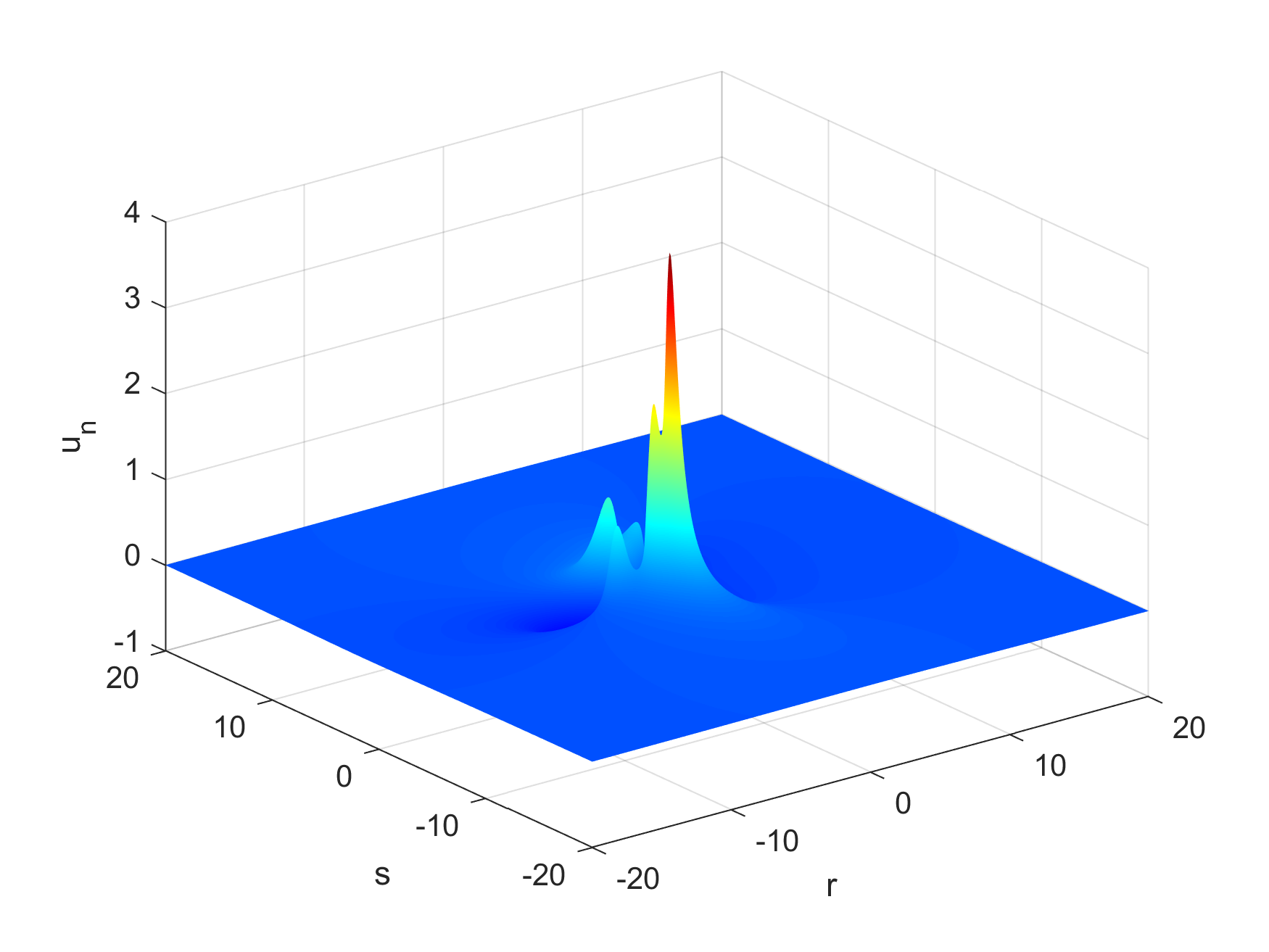} &
\includegraphics[height=0.220\textwidth,angle=0]{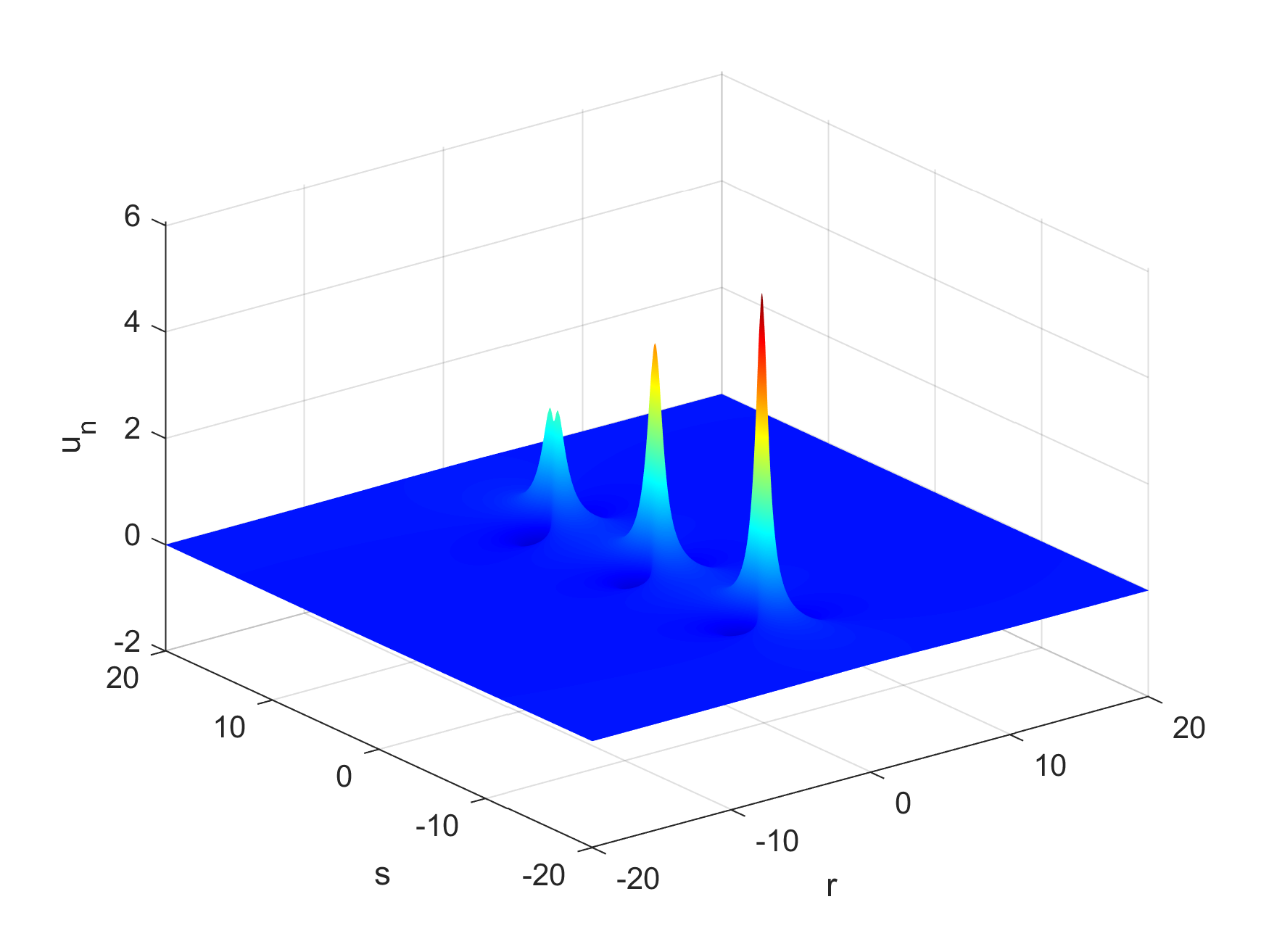} \\
(a) $t=-40$  & \quad  (b) $t=0$ & \quad (c) $t=40$
\end{tabular}
\end{center}
\caption{
3-lump solution $u_n$ with parameters: $\alpha=1$, $\beta=2$, $N=1$, $k_1=3$.}\label{fig5}
\end{figure}

\begin{figure}
\begin{center}
\begin{tabular}{ccc}
\includegraphics[height=0.220\textwidth,angle=0]{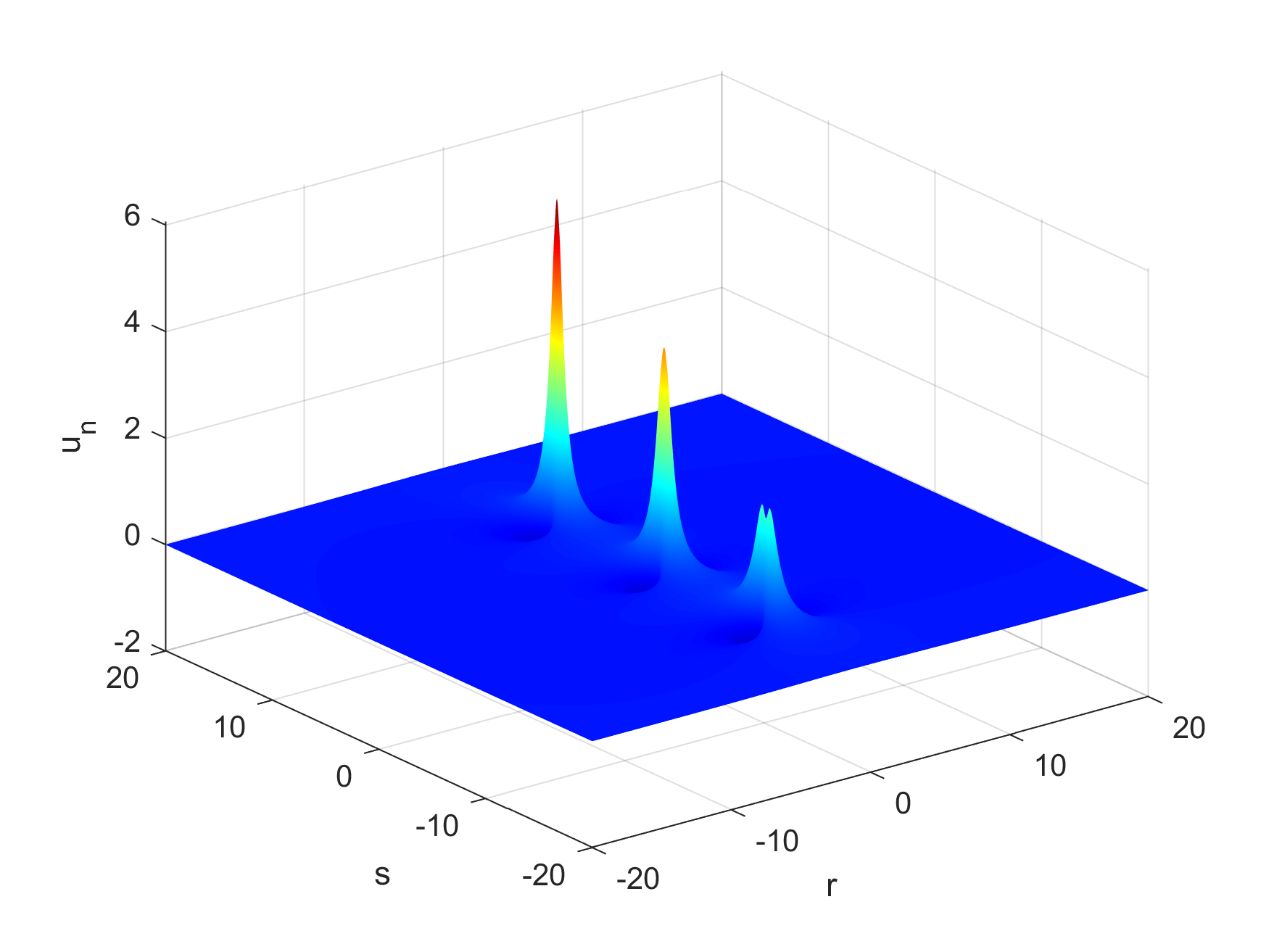} &
\includegraphics[height=0.220\textwidth,angle=0]{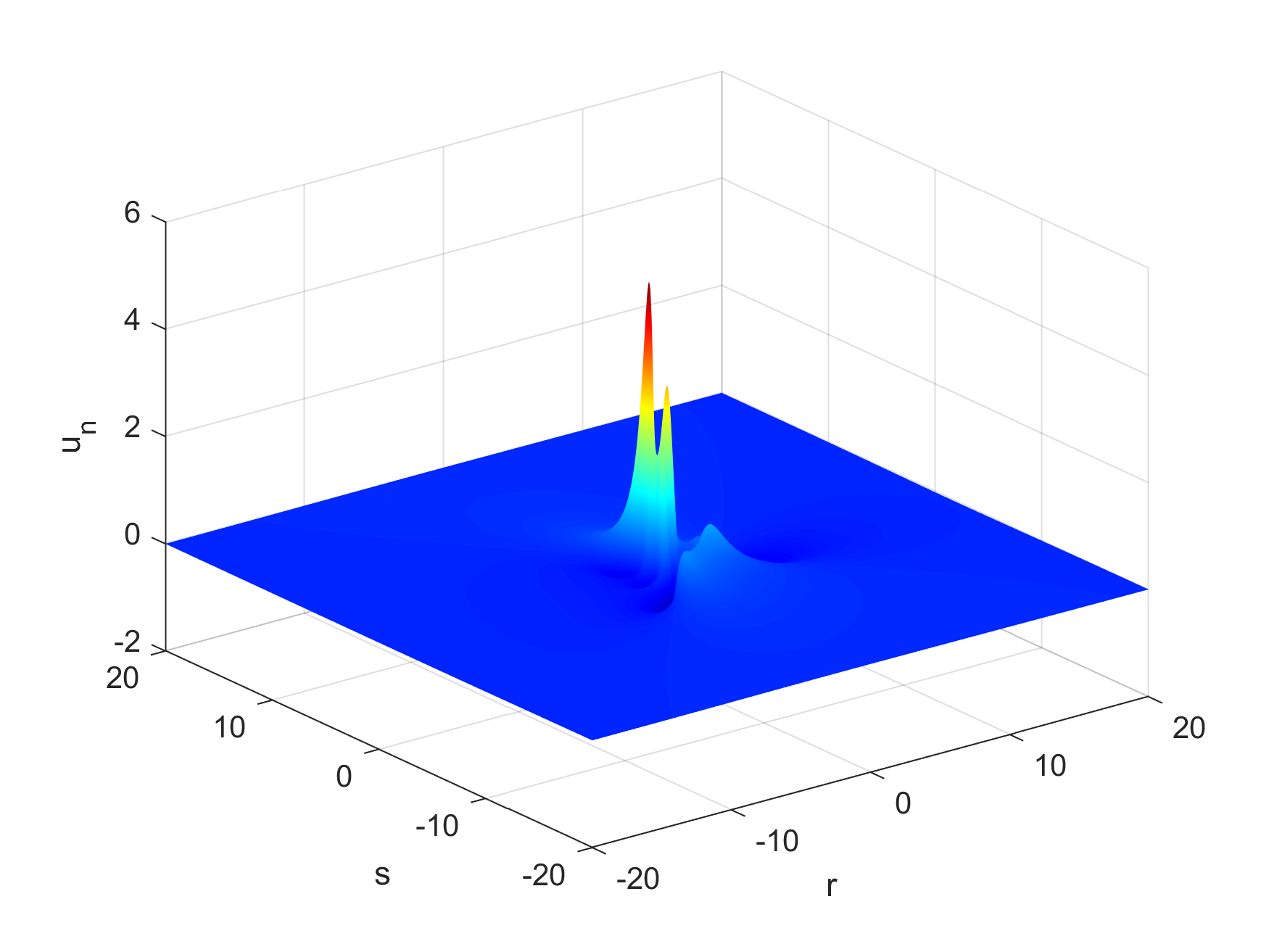} &
\includegraphics[height=0.220\textwidth,angle=0]{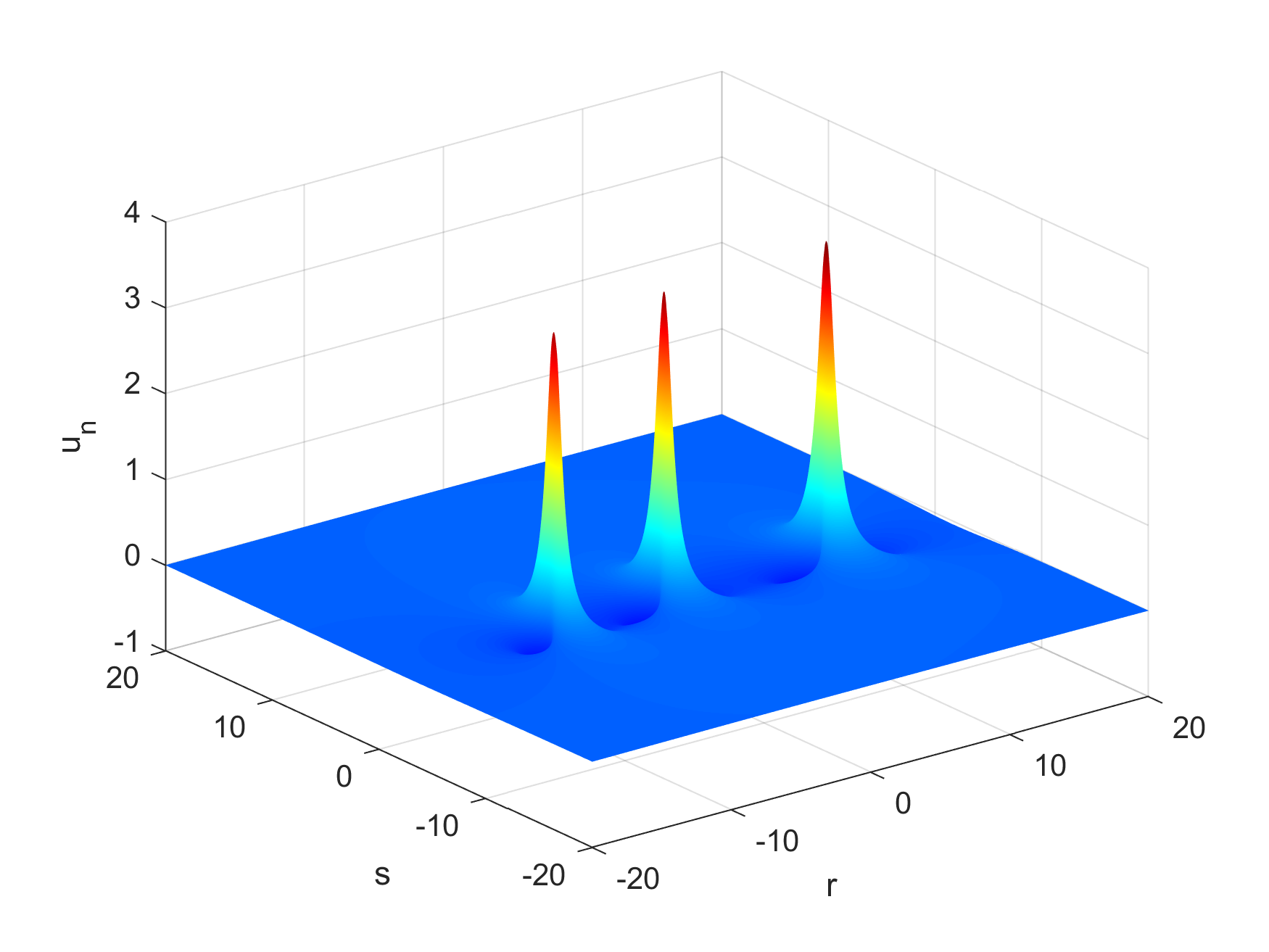} \\
(a) $t=-40$  & \quad  (b) $t=0$ & \quad (c) $t=40$
\end{tabular}
\end{center}
\caption{
3-lump solution $u_n$ with parameters: $\alpha=1$, $\beta=2$, $N=3$, $k_1=1$, $k_2=2$, $k_3=3$.}\label{fig6}
\end{figure}

\begin{figure}
\begin{center}
\begin{tabular}{ccc}
\includegraphics[height=0.250\textwidth,angle=0]{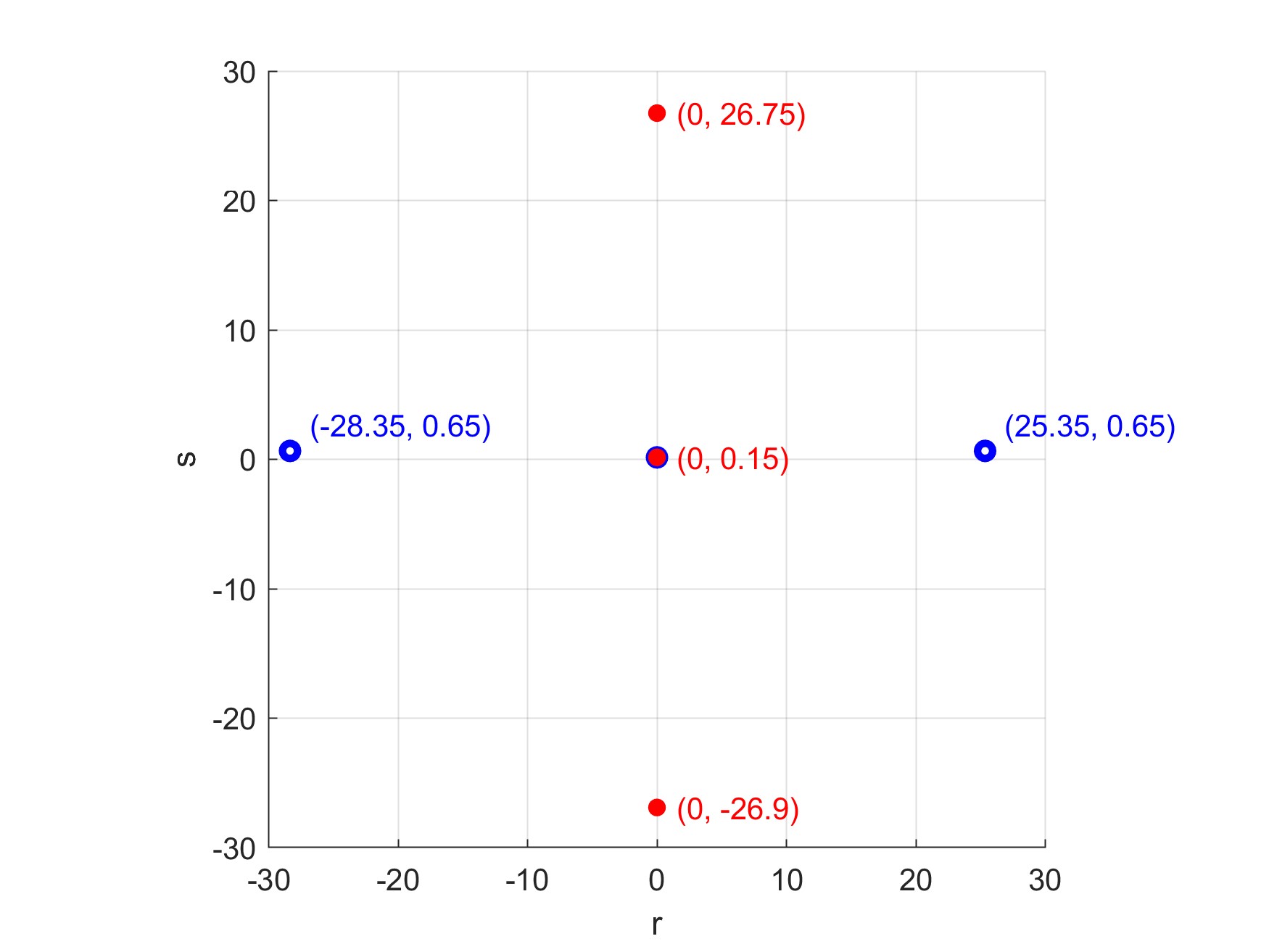} &
\includegraphics[height=0.250\textwidth,angle=0]{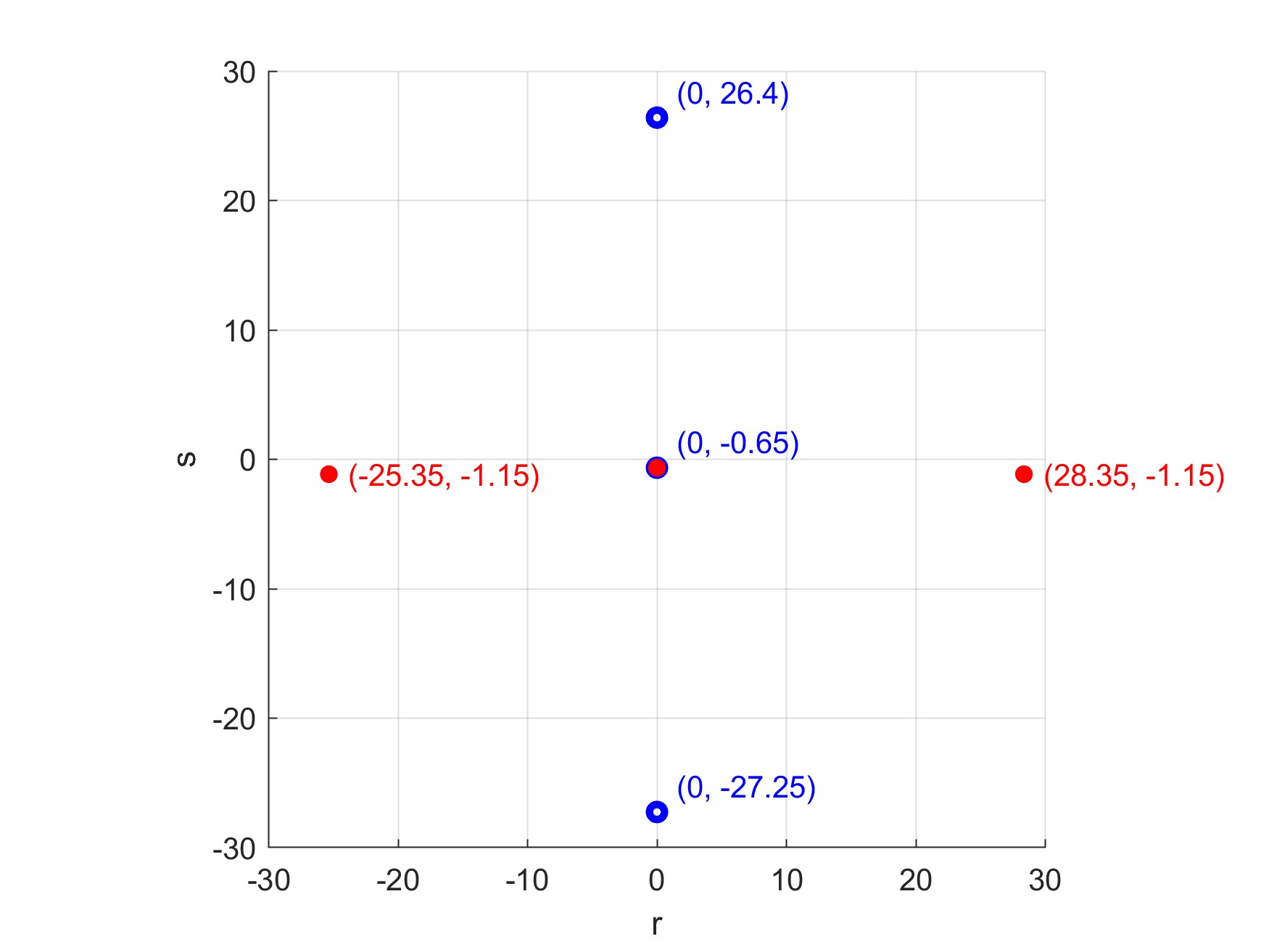} \\
(a) Parameters as Fig. \ref{fig5}  & \quad  (b) Parameters as Fig. \ref{fig6}
\end{tabular}
\end{center}
\caption{
Peak locations of 3-lump solution $u_n$ with $t=\pm 300$. Red dots denote the peak locations at $t=300$, and blue circles denote those at $t=-300$.}\label{fig5-6}
\end{figure}

\begin{figure}
\begin{center}
\begin{tabular}{ccc}
\includegraphics[height=0.220\textwidth,angle=0]{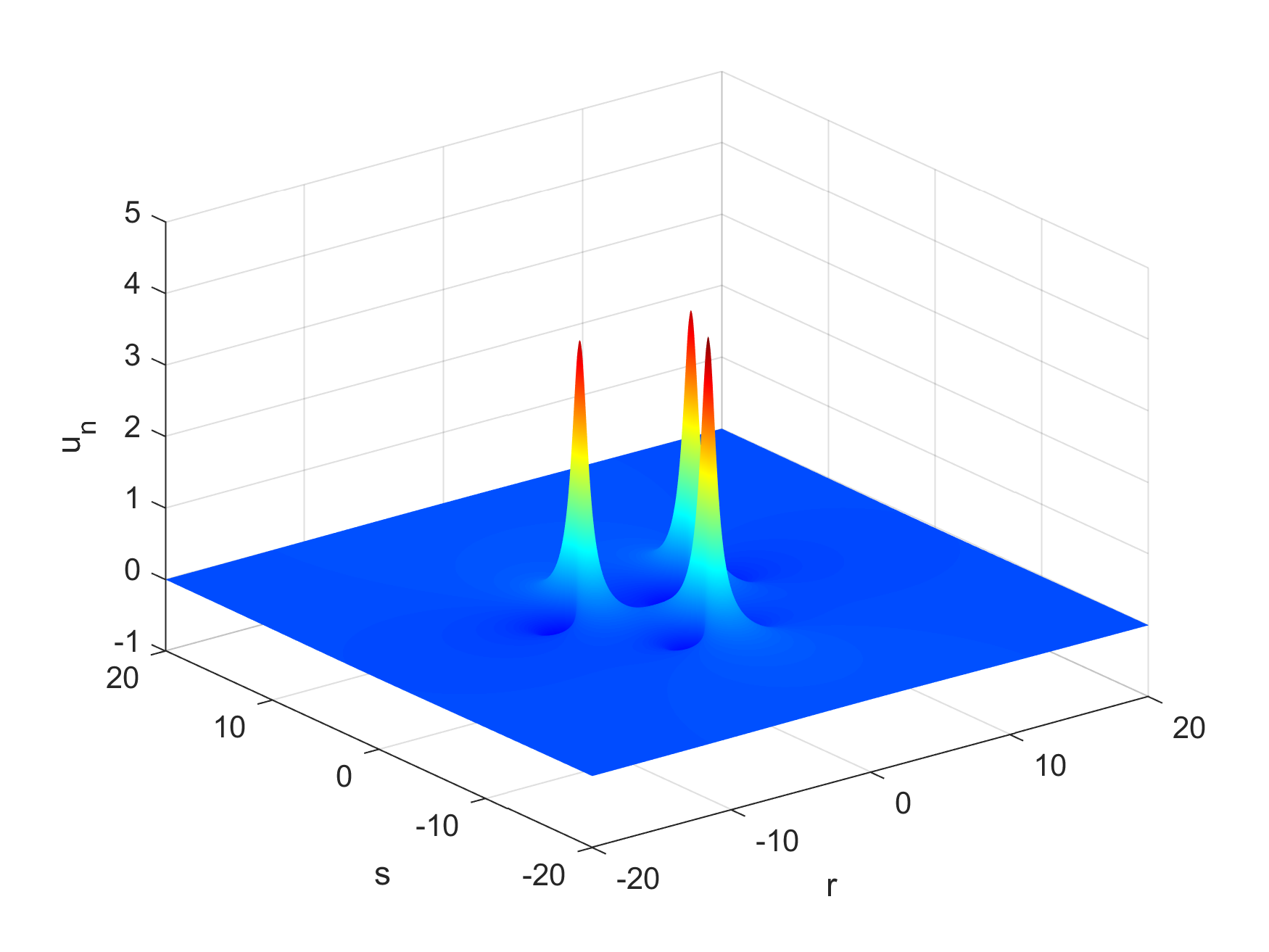} &
\includegraphics[height=0.220\textwidth,angle=0]{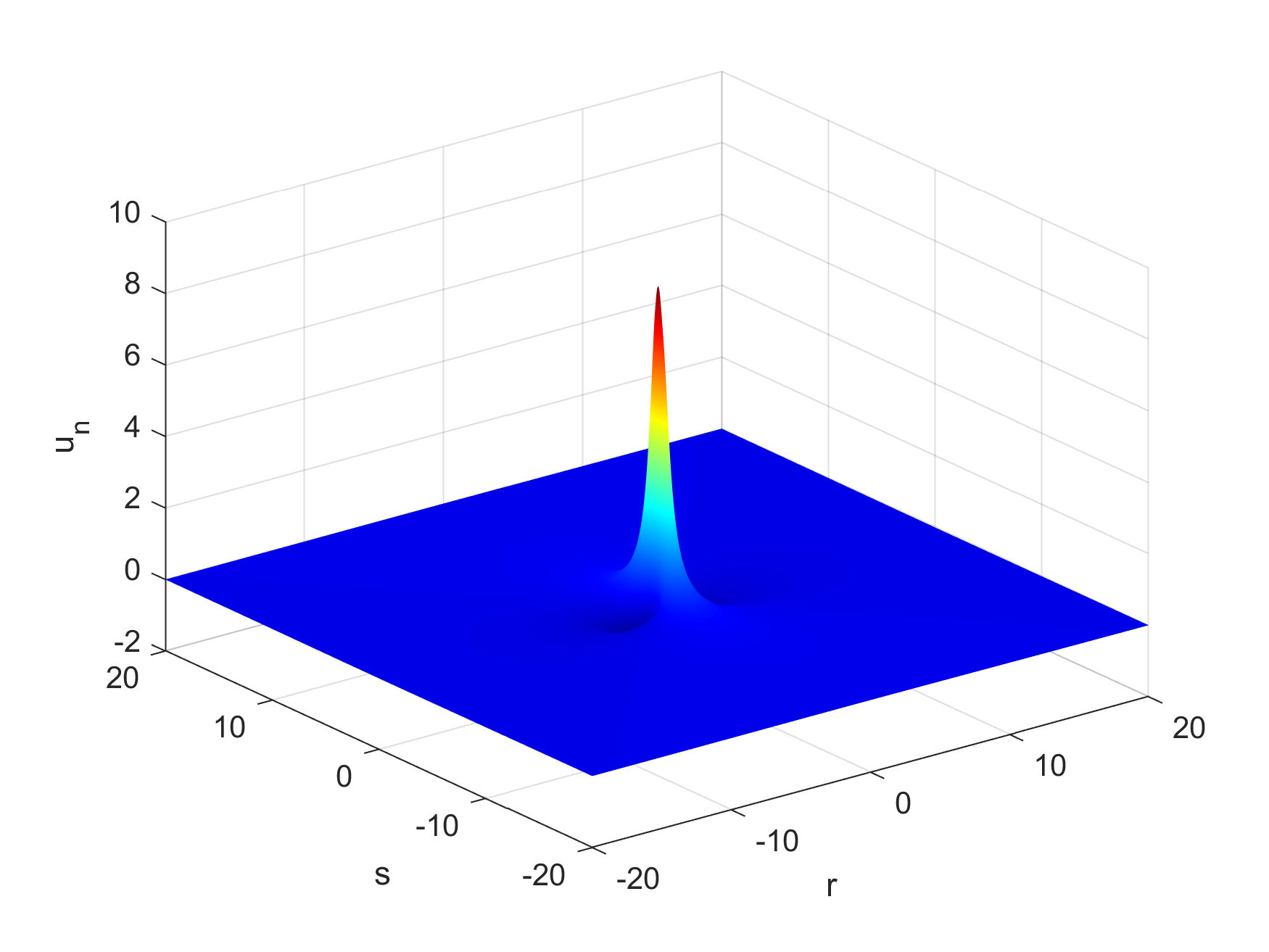} &
\includegraphics[height=0.220\textwidth,angle=0]{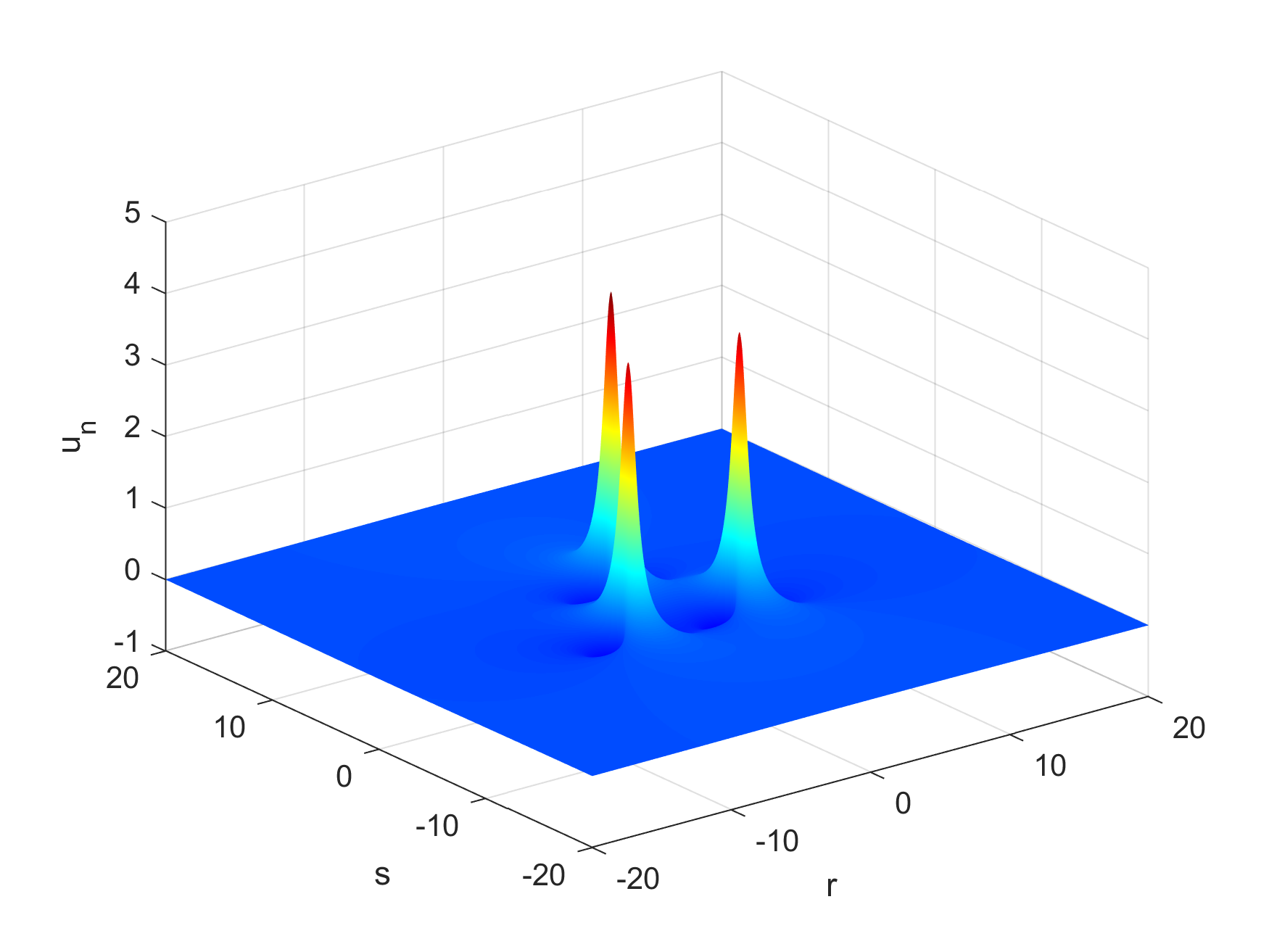} \\
(a) $t=-500$  & \quad  (b) $t=0$ & \quad (c) $t=500$
\end{tabular}
\end{center}
\caption{
$3$-lump solution $u_n$ with parameters: $\alpha=1$, $\beta=2$, $N=2$, $k_1=1$, $k_2=3$.}\label{fig7}
\end{figure}

If the parameters $\alpha=1$, $\beta=2$, $N=1$, $k_1=3$ and $\alpha=1$, $\beta=2$, $N=3$, $k_1=1$, $k_2=2$, $k_3=3$ are chosen, we can obtain the $3$-lump solutions of the variant Toda lattice equation \eqref{vTodaE}, as shown in Fig. \ref{fig5} and \ref{fig6}. Their corresponding tau functions are respectively given by
\begin{align*}
    \tau_n=&\left(-\frac{1}{2} s^{2} r+\frac{1}{6} r^{3}+\frac{1}{4} s r+\frac{1}{2} r^{2}+\frac{2}{5} r t+\frac{1}{6} r\right)^{2}+\left(-\frac{1}{6} s^{3}+\frac{1}{2} s \,r^{2}+\frac{1}{2} s r+\frac{2}{5} s t-\frac{1}{4} r^{2}-\frac{1}{12} r-\frac{1}{15} t\right)^{2}\\
    &+\frac{5}{16}\left(r^{2}s^{2}+\left(-\frac{1}{32}-\frac{1}{4} s-\frac{1}{2} s^{2}+\frac{1}{2} r^{2}+\frac{1}{2} r+\frac{2}{5} t\right)^{2}\right)+\frac{25}{256}\left(r^{2}+\left(s+\frac{1}{2}\right)^{2}\right)+\frac{125}{4096},
\end{align*}
and
\begin{align*}
    \tau_n=&\left(\frac{5}{16}\right)^{3}\left(\left(\frac{r^{3}}{6}-\frac{r^{2}}{2}-r\left(\frac{1}{2}s^2+\frac{3}{4}s+\frac{2}{5}t+\frac{5}{96}\right)\right)^{2}+\left(\frac{r^{2}(1+s)}{2}-\frac{r(3s+2)}{6}-\frac{s^{3}}{6}-\frac{s^{2}}{4}-\left(\frac{3}{32}+\frac{2}{5}t\right)s-\frac{4t}{15}\right)^{2}\right)\\
    &+\left(\frac{5}{16}\right)^{4}\left(\left(\frac{1}{2}r^{2}-\frac{1}{2}r-\frac{1}{2}s^{2}-\frac{2}{5}t-\frac{1}{4}s\right)^{2}+\left(\frac{r(1+2s)}{2}\right)^{2}\right)+\left(\frac{5}{16}\right)^{5}\left(r^{2}+s^{2}\right)+\left(\frac{5}{16}\right)^{6}.
\end{align*}
Unlike the case of the $2$-lump solutions, no suitable variable substitutions can be found here to relate the two distinct 3-lump solutions in Fig. \ref{fig5} and \ref{fig6}; nevertheless, they still exhibit an approximately symmetric relationship, as the figures show. Fig.~\ref{fig5-6} displays the peak locations of these two 3-lump solutions at $t=\pm300$. The coordinates of the peak locations in Fig.~\ref{fig5-6} are listed in Table~\ref{tab-1}. The points near the origin coincide completely. From the figure, when $|t|\to\infty$, the peak locations of the two groups of 3-lumps satisfy the following relation:
\begin{align}\label{trs-3-lump}
    t\to -t,\quad r\to-r,\quad s\to-s-\frac{1}{2}.
\end{align}
Furthermore, choosing the parameters $\alpha=1$, $\beta=2$, $N=2$, $k_1=1$ and $k_2=3$, we obtain another $3$-lump solution of \eqref{vTodaE}, which exhibits a different pattern of peak locations. The plots are demonstrated in Fig. \ref{fig7}. Compared with the cases in Fig. \ref{fig5} and \ref{fig6}, the lump moves much slower here than those in the previous two cases.

\begin{table}[htbp]
\centering
\caption{Peak locations of the 3-lump solutions in Fig.~\ref{fig5-6} at \(t=\pm300\).}
\label{tab-1}
\begin{tabular}{ccccccc}
\toprule
 & \multicolumn{3}{c}{\(N=1,\quad k_1=3\)} & \multicolumn{3}{c}{\(N=3,\quad k_1=1,k_2=2,k_3=3\)} \\
\cmidrule(lr){2-4}\cmidrule(lr){5-7}
\(t=300\)  & \((0,26.75)\) & \((0,0.15)\) & \((0,-26.9)\) & \((-25.35,-1.15)\) & \((0,-0.65)\) & \((28.35,-1.15)\) \\
\(t=-300\) & \((-28.35,0.65)\) & \((0,0.15)\) & \((25.35,0.65)\) & \((0,26.4)\) & \((0,-0.65)\) & \((0,-27.25)\) \\
\bottomrule
\end{tabular}
\end{table}

\section{Pattern and integer partition}\label{sec3}
In this section, we investigate the pattern of the lump solution presented in Theorem \ref{theo2} based on  integer partitions. Without loss of generality, we take $\hat{a}_i=0$, and the tau function $\tau_n$ is decoupled into
\begin{equation}
    \begin{split}
        \tau_n&=\left|\left(\begin{array}{cccc}
        P_{k_1}^{(0)} & P_{k_2}^{(0)} & \cdots & P_{k_N}^{(0)} \\[1mm]
        P_{k_1-1}^{(1)} & P_{k_2-1}^{(1)} & \cdots & P_{k_N-1}^{(1)}\\
        \vdots & \vdots &  & \vdots\\
        P_{k_1-k_N}^{(k_N)} & P_{k_2-k_N}^{(k_N)} & \cdots & P_{0}^{(k_N)}
    \end{array}\right)^\dagger\left(\begin{array}{cccc}
        1 & 0 & \cdots & 0 \\
        0 & \gamma & \cdots & 0 \\
        \vdots & \vdots &  & \vdots\\
        0 & 0 & \cdots & \gamma^{k_N}
    \end{array}\right)\left(\begin{array}{cccc}
        P_{k_1}^{(0)} & P_{k_2}^{(0)} & \cdots & P_{k_N}^{(0)} \\[1mm]
        P_{k_1-1}^{(1)} & P_{k_2-1}^{(1)} & \cdots & P_{k_N-1}^{(1)}\\
        \vdots & \vdots &  & \vdots\\
        P_{k_1-k_N}^{(k_N)} & P_{k_2-k_N}^{(k_N)} & \cdots & P_{0}^{(k_N)}
    \end{array}\right)\right|\\
    &\equiv \left|\mathcal{P}^\dagger\mathcal{CP}\right|,
    \end{split}
\end{equation}
where $\gamma=\frac{-|p|^2}{(p-p^*)^2}$, $P_j^{(v)}=S_j(\mathbf{x}+v\mathbf{s})$, the matrices $\mathcal{P}$ and $\mathcal{C}$ have sizes $(k_N+1)\times N$ and $(k_N+1)\times (k_N+1)$, respectively. Utilizing the Cauchy-Binet formula, we have
\begin{align}\label{taun}
    \tau_n=\sum_{0\le l_1<\cdots<l_N\le k_N}\gamma^{l_1+\cdots+l_N}|\mathcal{P}(l_1\cdots l_N)|^2,
\end{align}
where $\mathcal{P}(l_1\ \cdots\ l_N)$ denotes the $N\times N$ minor of $\mathcal{P}$ corresponding to the rows $(l_1\ \cdots\ l_N)$. We define the quantity $K$ by
\begin{align*}
    K=k_1+k_2+\cdots+k_N-\frac{N(N-1)}{2},
\end{align*}
which denotes both the number of lumps and the degree of the leading term $\mathcal{P}(0\ 1\ \cdots\ N-1)$. To derive the asymptotic distribution of the $K-$lump as $|t|\to\infty$, we set $|x_1|\sim|t|^\frac{1}{l}$ with $2\le l\le 3$. The leading order $|\cdot|^2$ term $\mathcal{P}(0\ 1\ \cdots\ N-1)$ is denoted by $F(\mathbf{x})$, which can be factorized as
\begin{align}
    F(\mathbf{x})=c(x_1-\omega_1)\cdots(x_1-\omega_K),
\end{align}
where $c$ is a complex constant and each $\omega_j$ depends on the remaining variables $x_k$ for $k \ge 2$. Let $x_1\equiv r+\I s$, where $r$ and $s$ denote the real and imaginary parts of $x_1$, respectively. Then, for $x_1$ in the neighborhood of $\omega_j$ with $|t|\to\infty$, we have
\begin{align*}
    F(\mathbf{x})=(x_1-\omega_j)G(\mathbf{x}),
\end{align*}
where $G(\mathbf{x})\sim O(|t|^\frac{K-1}{l})$. Therefore, the first two leading order terms of $\tau_n$ can be expressed as
\begin{align}\label{firstterm}
    \mathcal{P}(0\ 1\ \cdots\ N-1)=(x_1-\omega_j)G(\mathbf{x}),
\end{align}
and
\begin{equation}\label{secondterm}
    \begin{split}
        \mathcal{P}(0\ 1\ \cdots\ N-2\ N)&=\left|\begin{array}{cccc}
        P_{k_1}^{(0)} & P_{k_2}^{(0)} & \cdots & P_{k_N}^{(0)} \\[1mm]
        P_{k_1-1}^{(1)} & P_{k_2-1}^{(1)} & \cdots & P_{k_N-1}^{(1)} \\
        \vdots & \vdots &  & \vdots \\
        P_{k_1-N+2}^{(N-2)} & P_{k_2-N+2}^{(N-2)} & \cdots & P_{k_N-N+2}^{(N-2)} \\[1mm]
        P_{k_1-N}^{(N)} & P_{k_2-N}^{(N)} & \cdots & P_{k_N-N}^{(N)}
    \end{array}\right|\\[1mm]
    &=\left|\begin{array}{cccc}
        P_{k_1}^{(0)} & P_{k_2}^{(0)} & \cdots & P_{k_N}^{(0)} \\[1mm]
        P_{k_1-1}^{(1)} & P_{k_2-1}^{(1)} & \cdots & P_{k_N-1}^{(1)} \\
        \vdots & \vdots &  & \vdots \\
        P_{k_1-N+2}^{(N-2)} & P_{k_2-N+2}^{(N-2)} & \cdots & P_{k_N-N+2}^{(N-2)} \\[1mm]
        P_{k_1-N}^{(N-1)} & P_{k_2-N}^{(N-1)} & \cdots & P_{k_N-N}^{(N-1)}
    \end{array}\right|+O\left(|t|^\frac{K-2}{l}\right)\\
    &=\frac{\partial}{\partial x_1}F(\mathbf{x})+O\left(|t|^{\frac{K-2}{l}}\right)\\
    &=G(\mathbf{x})+O\left(|t|^{\frac{K-2}{l}}\right).
    \end{split}
\end{equation}
Using \eqref{firstterm} and \eqref{secondterm} yields the rational solution $u_n$ in the form
\begin{equation}
    \begin{split}
        u_n&=\frac{\tau_n(\partial_x\partial_t\tau_n)-(\partial_x\tau_n)(\partial_t\tau_n)}{\tau_n^2}\\
        &\sim\frac{2\left(S_j^2-R_j^2\right)+\dfrac{\beta^2-\alpha^2}{2\beta^2}}{\left(R_j^2+S_j^2+\dfrac{\alpha^2+\beta^2}{4\beta^2}\right)^2},
    \end{split}
\end{equation}
where $R_j$ and $S_j$ denote the real and imaginary parts of $x_1-\omega_j$, respectively. Consequently, near $\omega_j$, the rational solution $u_n$ locally behaves as the shifted one-lump solution in \eqref{onelump}. To extract the asymptotic pattern of the $K$-lumps, we therefore set the leading term $\mathcal{P}(0\ 1\ \cdots\ N-1)$ of $\tau_n$ to zero.

Based on the preceding asymptotic analysis, the dynamics of the lump center are mainly governed by the higher-order terms in $F(\mathbf{x})$ that exceed $O(|t|^{\frac{K-2}{\ell}})$. Hence, we take
\begin{equation}\label{Wronski}
    \begin{split}
        F(\mathbf{x})&=\left|\begin{array}{cccc}
        P_{k_1}^{(0)} & P_{k_2}^{(0)} & \cdots & P_{k_N}^{(0)} \\[1mm]
        P_{k_1-1}^{(1)} & P_{k_2-1}^{(1)} & \cdots & P_{k_N-1}^{(1)} \\
        \vdots & \vdots &  & \vdots \\
        P_{k_1-N+2}^{(N-2)} & P_{k_2-N+2}^{(N-2)} & \cdots & P_{k_N-N+2}^{(N-2)} \\[1mm]
        P_{k_1-N+1}^{(N-1)} & P_{k_2-N+1}^{(N-1)} & \cdots & P_{k_N-N+1}^{(N-1)}
    \end{array}\right|\\
    &=\left(1+(N-1)s_1\frac{\partial}{\partial x_1}\right)\left|\begin{array}{cccc}
        P_{k_1}^{(0)} & P_{k_2}^{(0)} & \cdots & P_{k_N}^{(0)} \\[1mm]
        P_{k_1-1}^{(0)} & P_{k_2-1}^{(0)} & \cdots & P_{k_N-1}^{(0)} \\
        \vdots & \vdots &  & \vdots \\
        P_{k_1-N+2}^{(0)} & P_{k_2-N+2}^{(0)} & \cdots & P_{k_N-N+2}^{(0)} \\[1mm]
        P_{k_1-N+1}^{(0)} & P_{k_2-N+1}^{(0)} & \cdots & P_{k_N-N+1}^{(0)}
    \end{array}\right|+O\left(|t|^\frac{K-2}{l}\right)\\
    &\equiv\left(1+(N-1)s_1\frac{\partial}{\partial x_1}\right)W_\lambda(\mathbf{x})+O\left(|t|^\frac{K-2}{l}\right)\\
    &\equiv W_\lambda(\hat{\mathbf{x}})+O\left(|t|^\frac{K-2}{l}\right),
    \end{split}
\end{equation}
where symmetric function $W_\lambda(\mathbf{x})$ is the Wronskian, the subscript $\lambda=(\lambda_1,\lambda_2,\cdots,\lambda_N)$, and $\hat{\mathbf{x}}=(x_1+(N-1)s_1,x_2,x_3,\cdots)$. The quantities $\lambda_i$ are defined by
\begin{align}\label{lambda-i}
    \lambda_i=k_{N-i+1}-(N-i),~~~~~~~~~~ (i=1,\cdots,N)
\end{align}
which satisfy $\lambda_1\ge\lambda_2\ge\cdots\ge\lambda_N$ and $K=\lambda_1+\cdots+\lambda_N$. Thus, $\lambda=(\lambda_1,\lambda_2,\cdots,\lambda_N)$ is a partition of the integer $K$, denoted $\lambda\vdash K$. By the Jacobi-Trudi identity \cite{Macdonald}, the symmetric function $W_\lambda(\mathbf{x})$ is precisely the Schur function associated with the partition $\lambda$, expressed in the power-sum coordinates $x_j=p_j/j$, where $p_j$ denotes the $j$th power-sum symmetric function. This implies that symmetric functions and partitions can be employed to investigate the pattern of lump solutions. Based on the above analysis, we have the following theorem.
\begin{theo}\label{theo3}
    As $|t|\to\infty$, the centers of the lumps are determined by the zeros of the symmetric function $W_\lambda(\hat{\mathbf{x}})$.
\end{theo}

A partition $\lambda$ is often represented by its Young diagram $Y_\lambda$. For instance, $\lambda=(3,1)\vdash 4$, the Young diagram is as follows:
\begin{align*}
    Y_\lambda=\ydiagram{3,1}
\end{align*}
The conjugate of a partition $\lambda$ is the partition $\lambda^\prime$ whose diagram is the transpose of the diagram of $\lambda$. For example, the conjugate of $\lambda=(3,1)\vdash 4$ is $\lambda^\prime=(2,1,1)=(2,1^2)$, with diagram
\begin{align*}
    Y_{\lambda^\prime}=\ydiagram{2,1,1}
\end{align*}
A special partition $\lambda=(N,N-1,\cdots,2,1)$, known as the staircase partition, is self-conjugate. In Section \ref{sec2}, the integral partitions in Fig. \ref{fig5} and \ref{fig6} are $\lambda=(3)$ and $\lambda=(1^3)$, respectively, and the two partitions are conjugate to each other. With the help of \eqref{rs2}, the peak locations of lump solutions in Fig. \ref{fig5} and \ref{fig6} are governed by the roots of
\begin{equation}\label{W3}
    \begin{split}
        W_{(3)}&=x_3+x_1x_2+\frac{x_1^3}{6}\\
        &=-\frac{\I}{15}t+x_1\left(\frac{2}{5}t+\frac{1}{8}(2-\I)(x_1+x_1^*)\right)+\frac{x_1^3}{6}+O(|t|^{\frac{1}{2}}),
    \end{split}
\end{equation}
and
\begin{equation}\label{W111}
    \begin{split}
        W_{(1^3)}&=x_3-(x_1+2s_1)x_2+\frac{(x_1+2s_1)^3}{6}\\
        &=-\frac{\I}{15}t-\left(x_1+\frac{\I}{2}\right)\left(\frac{2}{5}t+\frac{1}{8}(2-\I)(x_1+x_1^*)\right)+\frac{(x_1+\frac{\I}{2})^3}{6}+O(|t|^{\frac{1}{2}}).
    \end{split}
\end{equation}
In the limit $|t|\to\infty$, equations \eqref{W3} and \eqref{W111} satisfy relation \eqref{trs-3-lump} exactly. To better summarize the relationship between the center locations of the lump solutions when the parameters $\lambda$ and $\lambda^\prime$ are conjugate to each other, we present the following lemma and proposition.
\begin{lem}\label{lem1}
    When $\lambda$ and $\lambda^\prime$ are conjugated each other,  we have the relation
    \begin{align}
        %\tau_n^{(\lambda)}=\omega\tau_n^{(\lambda^\prime)},
        W_\lambda(\mathbf{x})=\omega W_{\lambda^\prime}(\mathbf{x}),
    \end{align}
    where the map is defined by $\omega(\mathbf{x})=(x_1,-x_2,\cdots,(-1)^{j+1}x_j,\cdots)$, and $W_\lambda(\mathbf{x})$ is the Schur function.
\end{lem}
The proof of the lemma can be found in \cite{Macdonald} and we omit details here. From Theorem \ref{theo3} and Lemma \ref{lem1}, we have the following proposition.
\begin{prop}
    Let $\lambda=(\lambda_1,\cdots,\lambda_\ell)$ and $\lambda'$ denotes the conjugate of $\lambda$. As $|t|\to\infty$, the center locations of the lump solutions corresponding to $\lambda$ and $\lambda'$ satisfy the following symmetry relation:
    \begin{align*}
        t\to-t, \quad x_1\to-x_1-(\ell+\lambda_1-2)s_1.
    \end{align*}
\end{prop}
\begin{rmk}
    Theorem~\ref{theo3} concerns the large-time regime. For simple roots in a large-parameter regime, the conclusion of the theorem remains valid, and we present the analysis in the next section.
\end{rmk}

\section{The pattern of lumps}\label{}
In this section, we investigate the lump patterns associated with staircase and non-staircase partitions. In particular, we establish the connections between the symmetric function $W_\lambda(\hat{\mathbf{x}})$ and several families of special polynomials arising in the large-time and large-parameter regimes.

Recall that the Schur polynomials admit the weighted homogeneity property
\begin{equation}
    S_j(hx_1,h^2x_2,\ldots,h^kx_k,\ldots)
    =h^jS_j(\mathbf{x}).
\end{equation}
It follows from the determinant representation of $W_\lambda(\mathbf{x})$ that
\begin{equation}\label{W-homogeneity}
    W_\lambda(hx_1,h^2x_2,\ldots,h^kx_k,\ldots)
    =h^K W_\lambda(\mathbf{x}),
\end{equation}
where $K=|\lambda|$. This property allows us to identify the leading-order terms of $W_\lambda(\hat{\mathbf{x}})$ under different scalings by comparing the corresponding generating functions and determinant representations.

\subsection{$\lambda$ as a staircase partition}\label{staircase}

When $\lambda=(N,N-1,\cdots,2,1)$, the symmetric function $W_\lambda(\hat{\mathbf{x}})$ takes the form
\begin{align}
    W_\lambda(\hat{\mathbf{x}})=\left|\begin{array}{cccc}
        S_{1}(\hat{\mathbf{x}}) & S_{3}(\hat{\mathbf{x}}) & \cdots & S_{2N-1}(\hat{\mathbf{x}}) \\[1mm]
        S_{0}(\hat{\mathbf{x}}) & S_{2}(\hat{\mathbf{x}}) & \cdots & S_{2N-2}(\hat{\mathbf{x}}) \\
        \vdots & \vdots &  & \vdots \\
        S_{2-N}(\hat{\mathbf{x}}) & S_{4-N}(\hat{\mathbf{x}}) & \cdots & S_{N}(\hat{\mathbf{x}})
    \end{array}\right|.
\end{align}
According to the property of Schur polynomials, one can verify that
\begin{align}
    \partial_{x_{2k}}W_\lambda(\hat{\mathbf{x}})=\sum_{\ell=1}^N\left|\begin{array}{cccccc}
        S_{1}(\hat{\mathbf{x}}) & S_{3}(\hat{\mathbf{x}}) & \cdots & S_{2\ell-1-2k}(\hat{\mathbf{x}}) & \cdots & S_{2N-1}(\hat{\mathbf{x}}) \\[1mm]
        S_{0}(\hat{\mathbf{x}}) & S_{2}(\hat{\mathbf{x}}) & \cdots & S_{2\ell-2-2k}(\hat{\mathbf{x}}) & \cdots & S_{2N-2}(\hat{\mathbf{x}}) \\
        \vdots & \vdots &  & \vdots & & \vdots\\
        S_{2-N}(\hat{\mathbf{x}}) & S_{4-N}(\hat{\mathbf{x}}) & \cdots & S_{2\ell-N-2k}(\hat{\mathbf{x}}) & \cdots & S_{N}(\hat{\mathbf{x}})
    \end{array}\right|=0,
\end{align}
which implies that $W_\lambda(\hat{\mathbf{x}})$ is independent of $x_{2k}$ for a staircase partition $\lambda$.

\begin{figure}
\begin{center}
\begin{tabular}{cc}
\includegraphics[height=0.220\textwidth,angle=0]{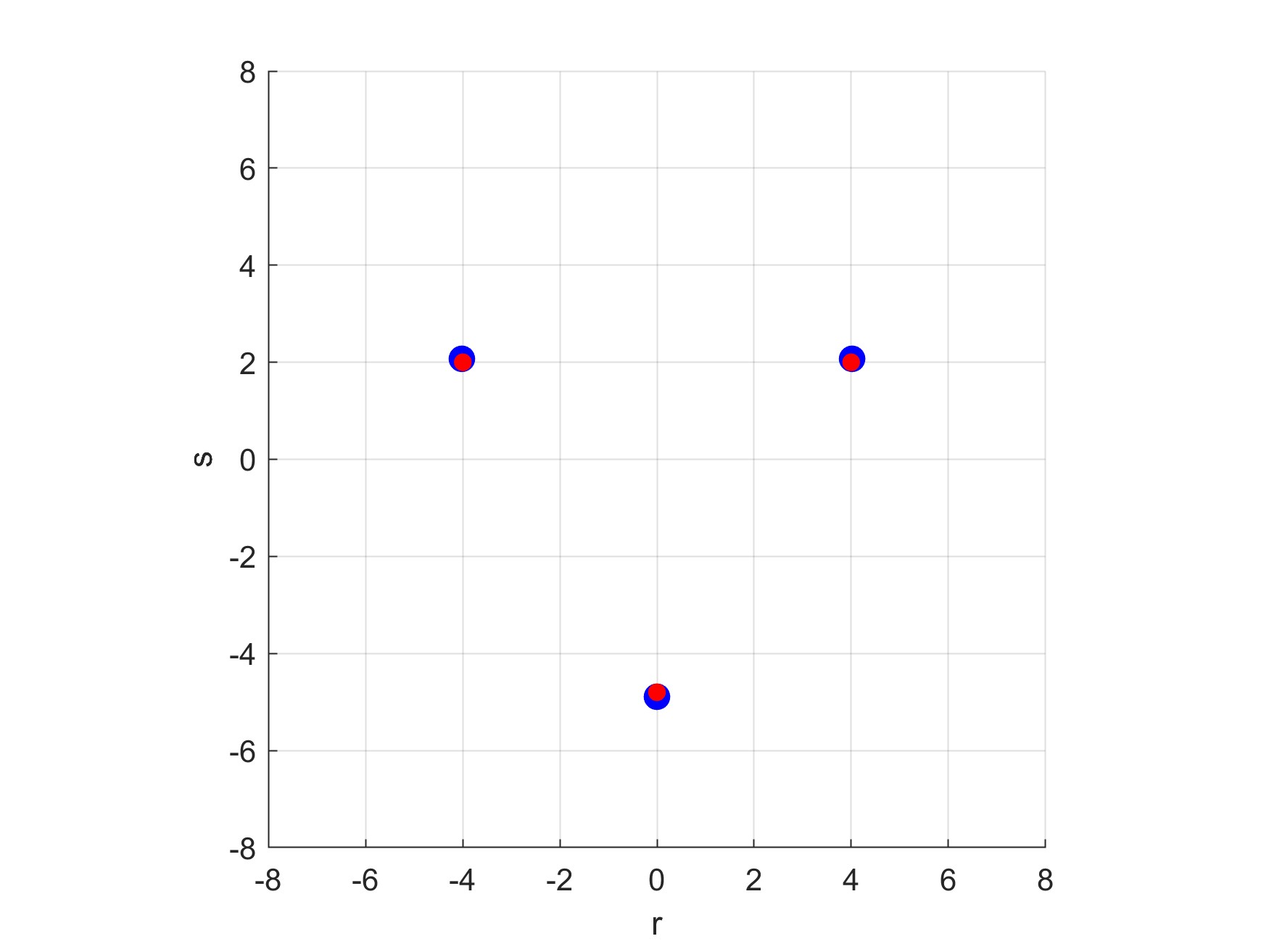} &
\includegraphics[height=0.220\textwidth,angle=0]{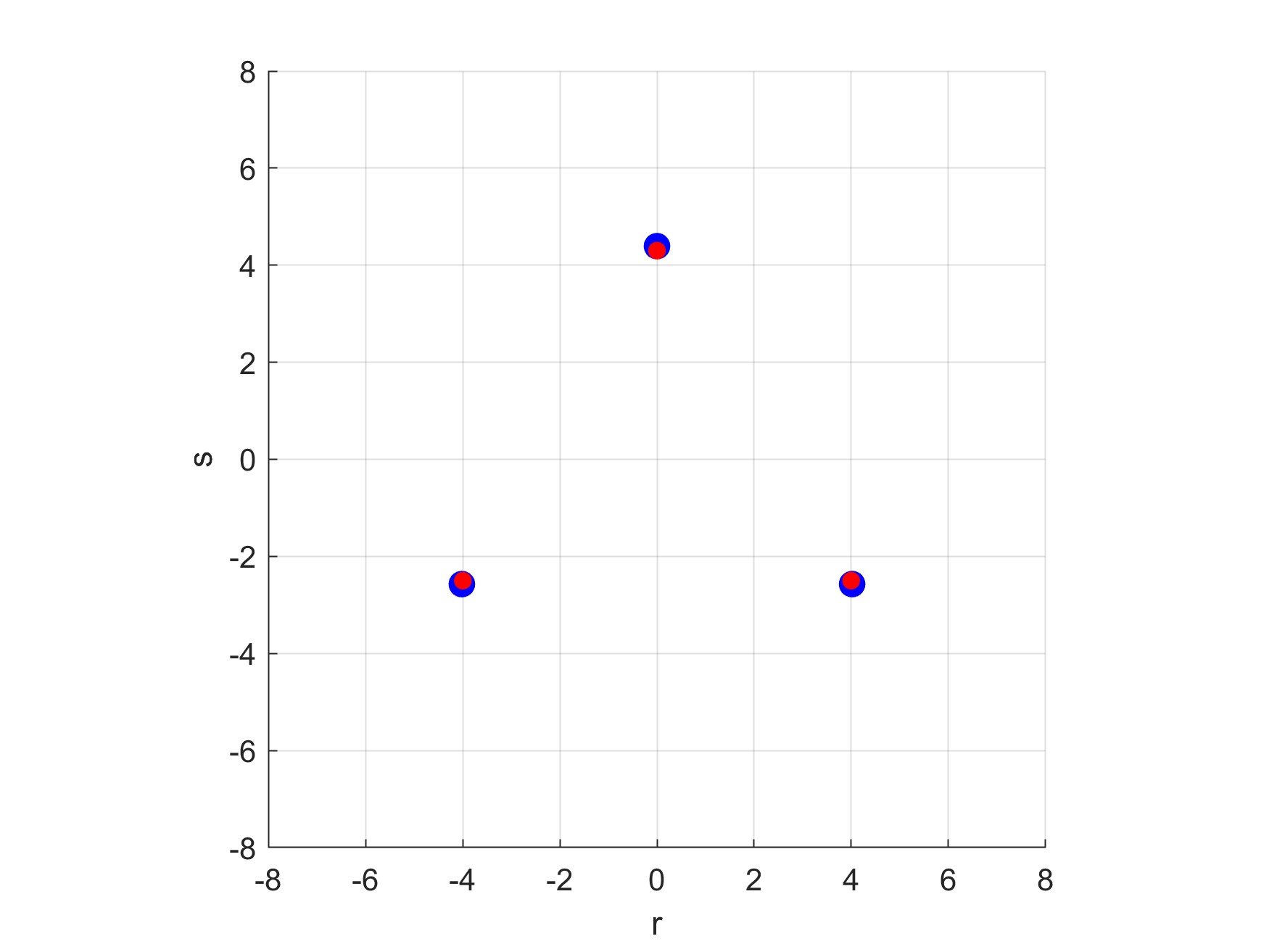} \\
(a) $t=-500$  & \quad  (b) $t=500$
\end{tabular}
\end{center}
\caption{
Center locations of the $3$-lump solution in Fig. \ref{fig7} at $t=-500$ and $t=500$. Red dots: theoretical predictions from the roots of $\mathcal{Y}_2(v)=0$. Blue dots: exact center locations obtained numerically from the solution $u_n$.}\label{point-3-lump}
\end{figure}

To construct the asymptotic behavior of the lumps as $|t|\to\infty$, we set $\hat{a}_i=0$, and
\begin{align}
    x_1=r+\I s,\quad x_3=-\frac{\alpha\I }{3 \alpha^{2}+3 \beta^{2}}t+O\left(|t|^\frac{1}{3}\right),
\end{align}
where $|x_1|=O\left(|t|^{1/3}\right)$. In Section \ref{sec2}, the partition associated with Fig. \ref{fig7} is $\lambda=(2,1)$, a staircase partition. The symmetric function is
\begin{align}
	\begin{split}
    W_\lambda(\hat{\mathbf{x}})=&\frac{1}{3}\hat{x}_1^3-x_3\\
    =&\frac{1}{3}\hat{x}_1^3+\frac{\I}{15}t+O(|t|^\frac{1}{3})\\
    =&\frac{\I}{60}t\left(v^3+4\right)+O(|t|^\frac{1}{3})\\
    =&\frac{\I t}{60} \mathcal{Y}_2(v)+O(|t|^\frac{1}{3}),
    \end{split}
\end{align}
where $v^3=\frac{20\hat{x}_1^3}{\I t}$ and $\mathcal{Y}_2(v)$ denotes the second-order Y-V polynomial. Therefore, the distribution of the lump centers is related to the zeros of the Y-V polynomial. Fig. \ref{point-3-lump} shows the center locations of the three lump solution in the $(r,s)$-plane at $t=-500$ and $t=500$.
\begin{rmk}\label{remark2}
The Y-V polynomials $\mathcal{Y}_N(v)$ are given by \cite{Kajiwara}
\begin{align}
    \mathcal{Y}_N(v)=\mathfrak{c}_N\left|
    \begin{array}{cccc}
        p_1(v) & p_0(v) & \cdots & p_{2-N}(v) \\
        p_3(v) & p_2(v) & \cdots & p_{4-N}(v) \\
        \vdots & \vdots & \vdots & \vdots \\
        p_{2N-1}(v) & p_{2N-2}(v) & \cdots & p_{N}(v) \\
    \end{array}\right|,
\end{align}
where $p_j(v)$ is defined by $\exp(v\epsilon-\frac{4}{3}\epsilon^3)=\sum_{j=0}^\infty p_j(v)\epsilon^j$, and $\mathfrak{c}_N=\prod_{j=1}^N(2j-1)!!$, $p_j=0$ if $j<0$. For example, the first four Y-V polynomials are
\begin{align}
	\begin{split}
    &\mathcal{Y}_1(v)=v,\\
    &\mathcal{Y}_2(v)=v^3+4,\\
    &\mathcal{Y}_3(v)=v^6+20v^3-80,\\
    &\mathcal{Y}_4(v)=v(v^9+60v^6+11200).
    \end{split}
\end{align}
\end{rmk}

\begin{figure}
\begin{center}
\begin{tabular}{ccc}
\includegraphics[height=0.220\textwidth,angle=0]{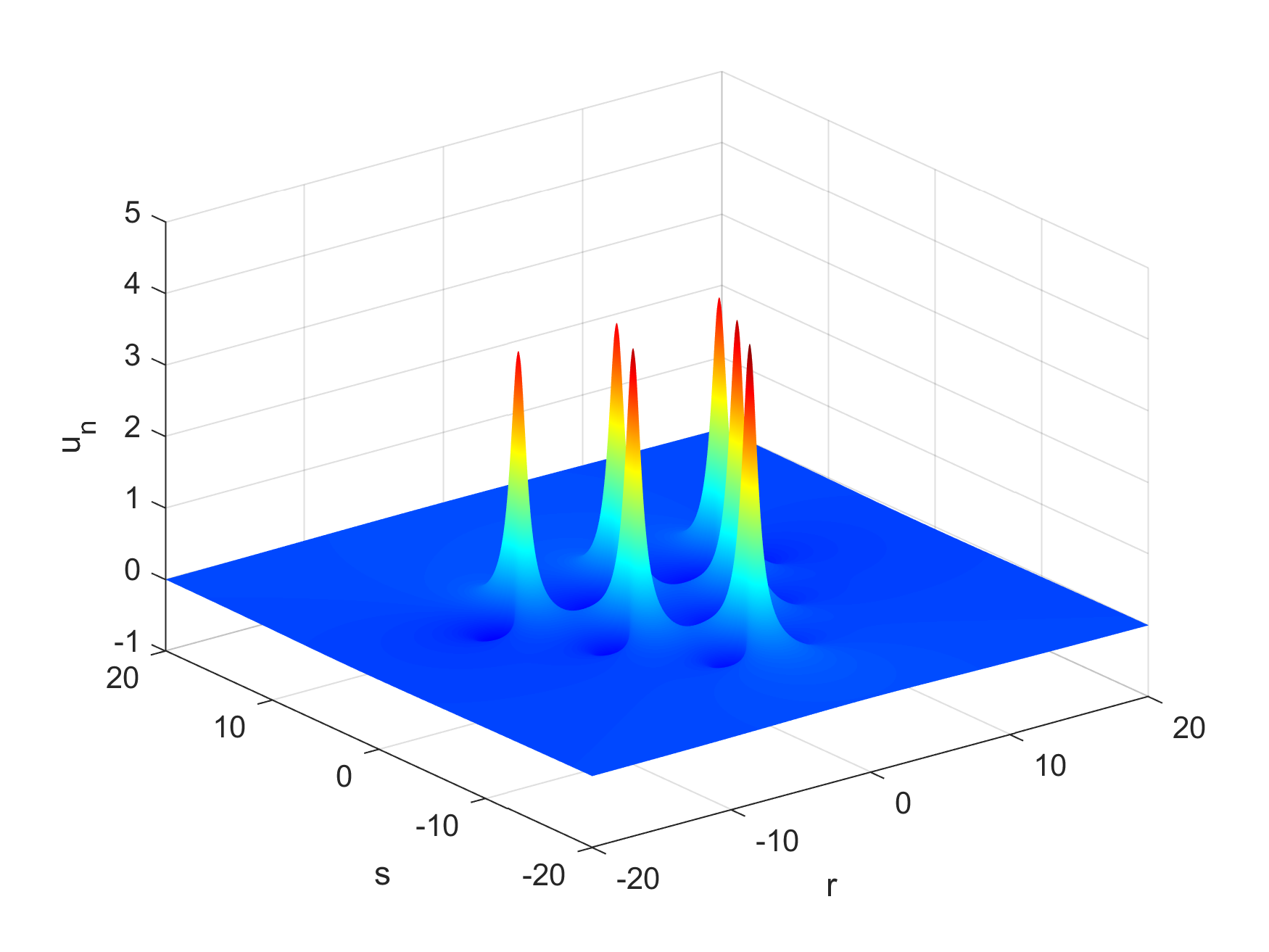} &
\includegraphics[height=0.220\textwidth,angle=0]{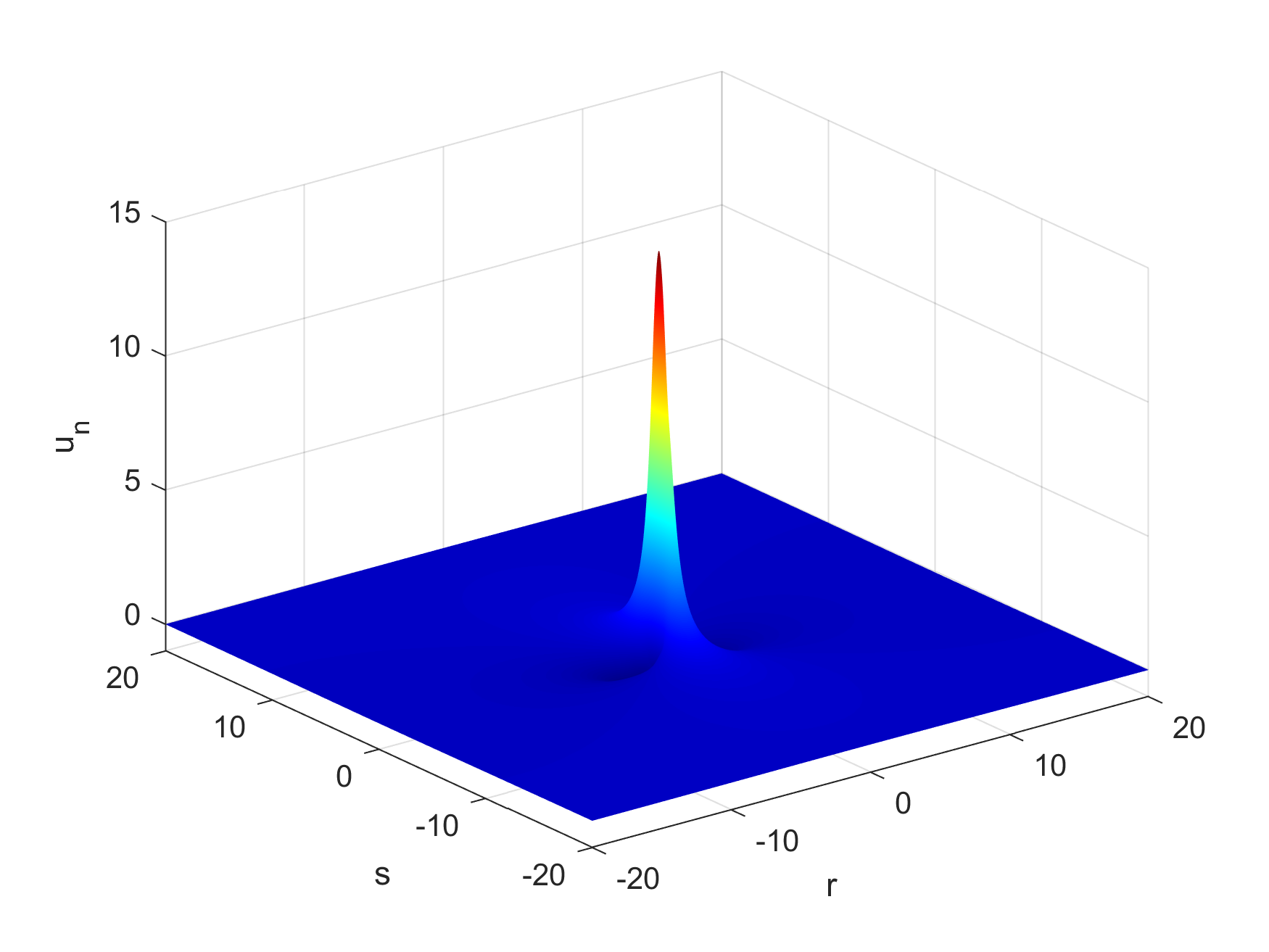} &
\includegraphics[height=0.220\textwidth,angle=0]{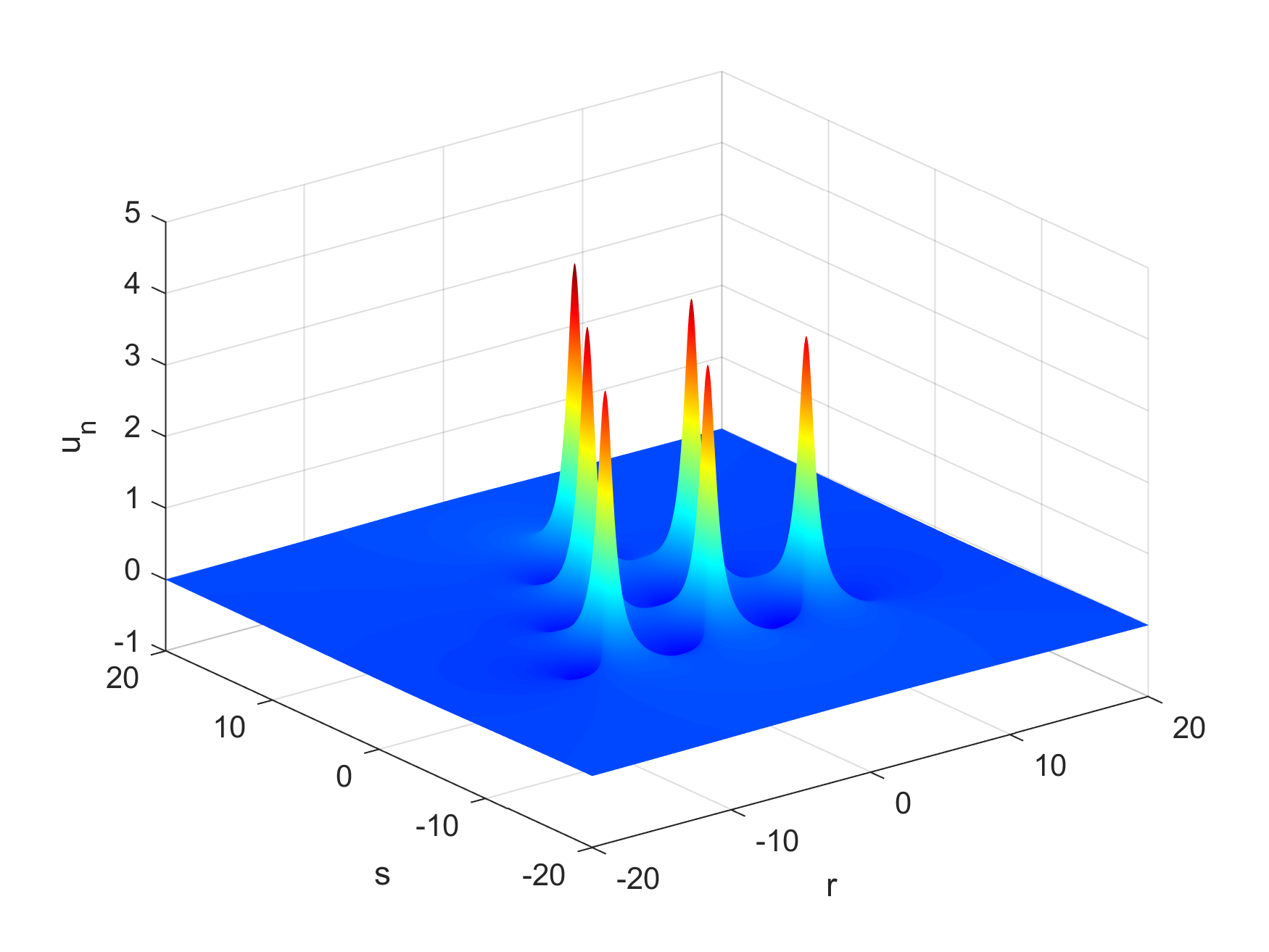} \\
(a) $t=-500$  & \quad  (b) $t=0$ & \quad (c) $t=500$
\end{tabular}
\end{center}
\caption{
$6$-lump solution $u_n$ with parameters: $\alpha=1$, $\beta=2$, $N=3$, $\lambda=(3,2,1)$.}\label{fig8}
\end{figure}

\begin{figure}
\begin{center}
\begin{tabular}{ccc}
\includegraphics[height=0.220\textwidth,angle=0]{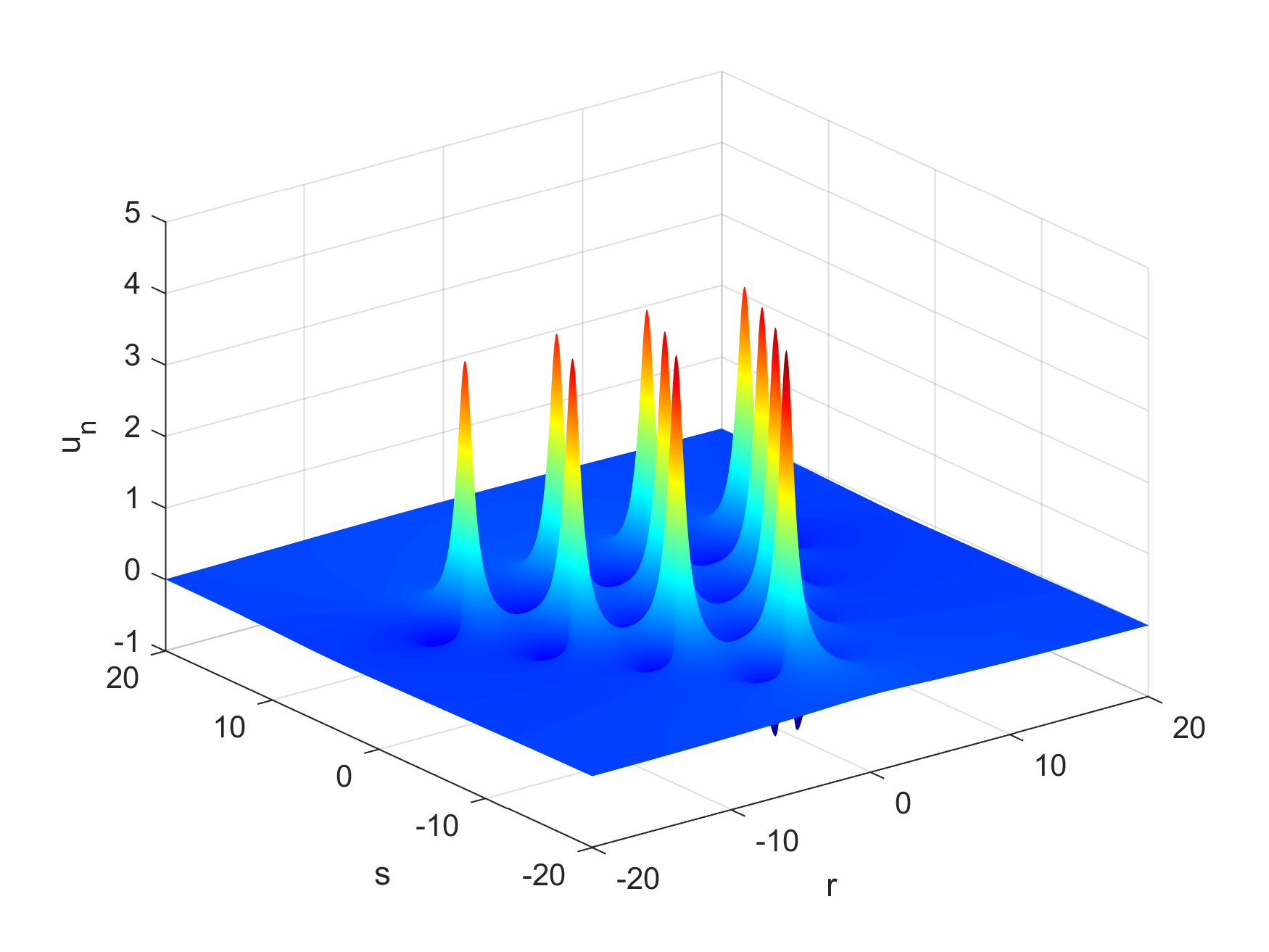} &
\includegraphics[height=0.220\textwidth,angle=0]{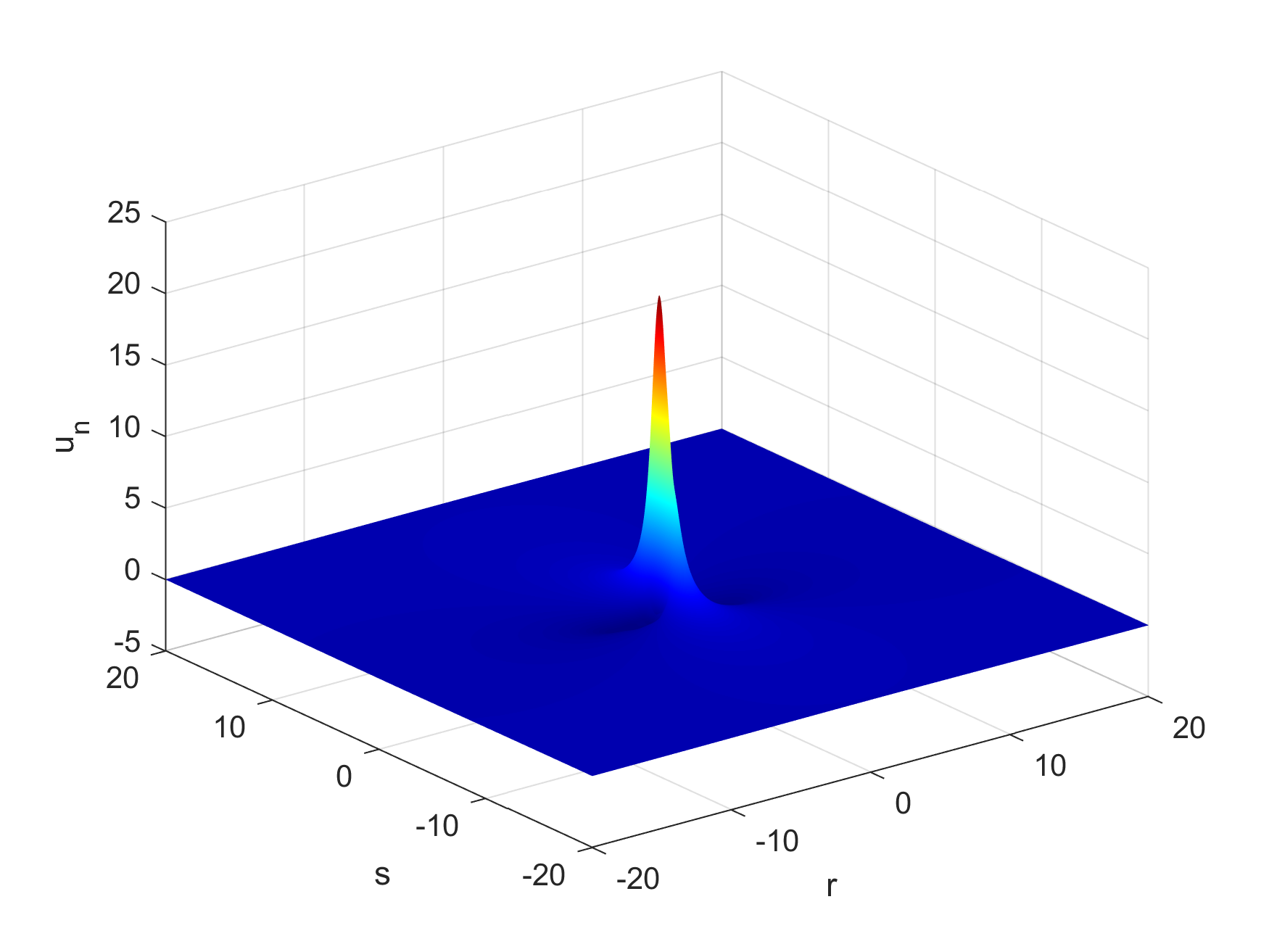} &
\includegraphics[height=0.220\textwidth,angle=0]{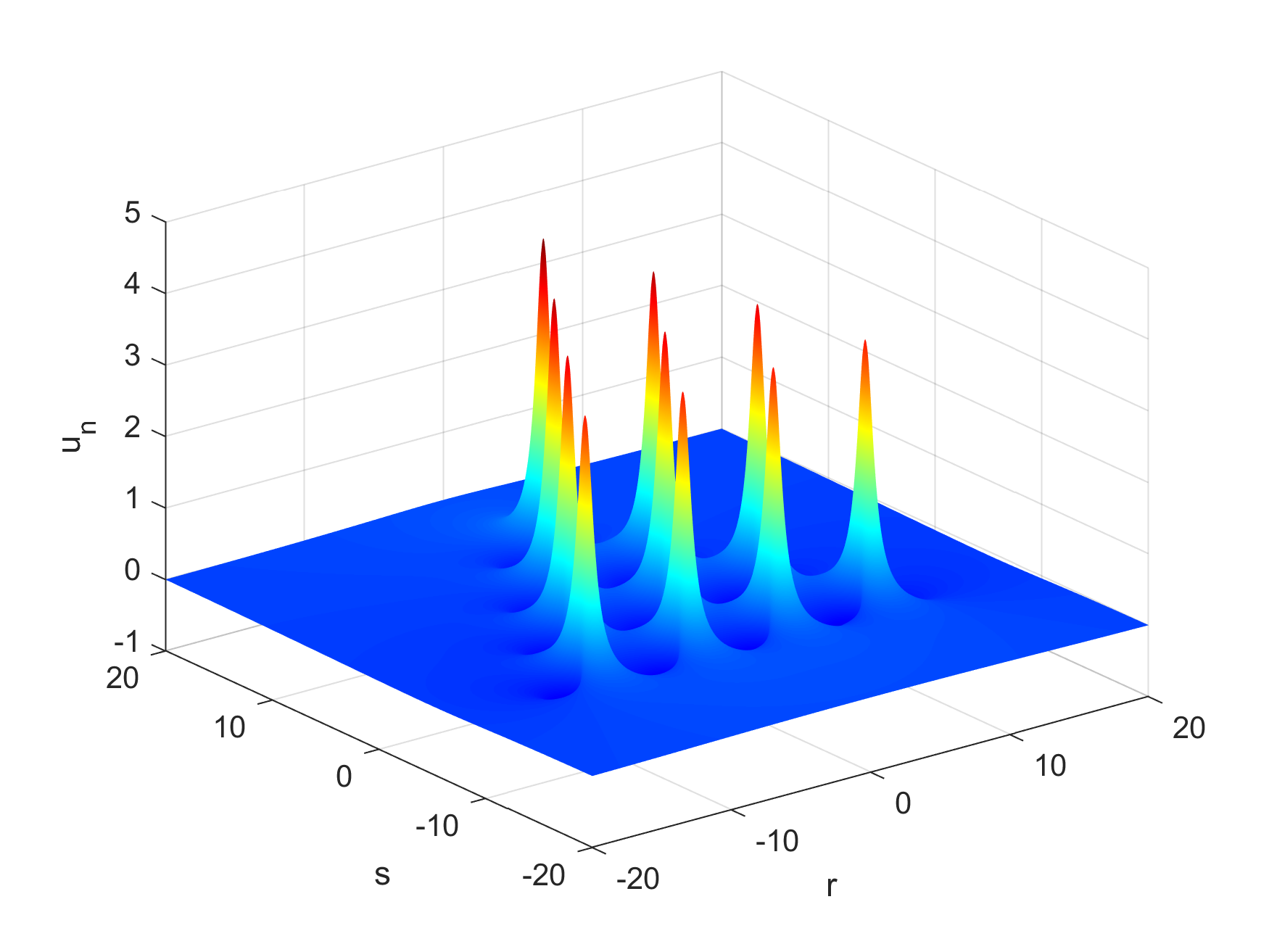} \\
(a) $t=-500$  & \quad  (b) $t=0$ & \quad (c) $t=500$
\end{tabular}
\end{center}
\caption{
$10$-lump solution $u_n$ with parameters: $\alpha=1$, $\beta=2$, $N=4$, $\lambda=(4,3,2,1)$.}\label{fig9}
\end{figure}

\begin{figure}
\begin{center}
\begin{tabular}{cc}
\includegraphics[height=0.220\textwidth,angle=0]{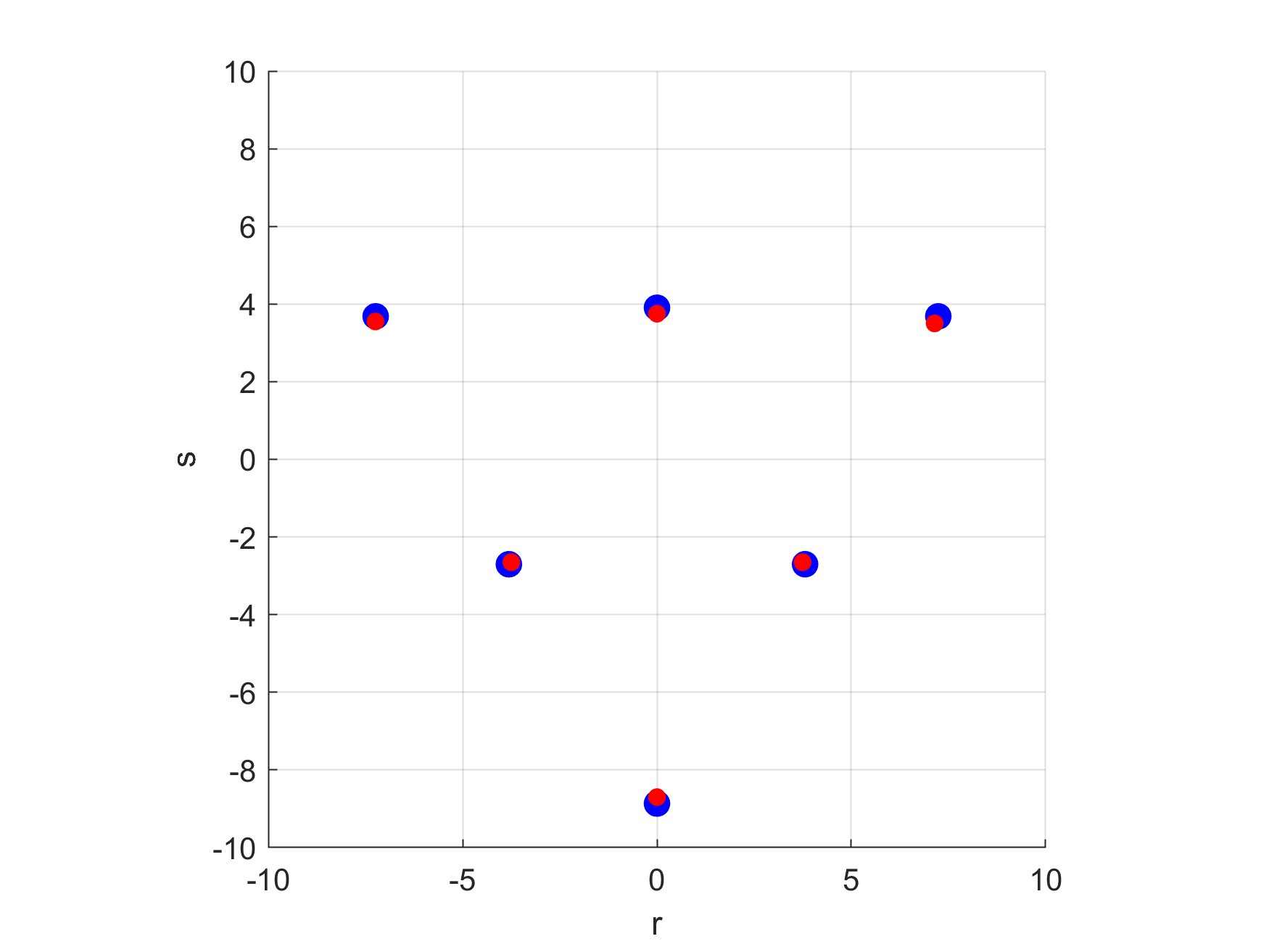} &
\includegraphics[height=0.220\textwidth,angle=0]{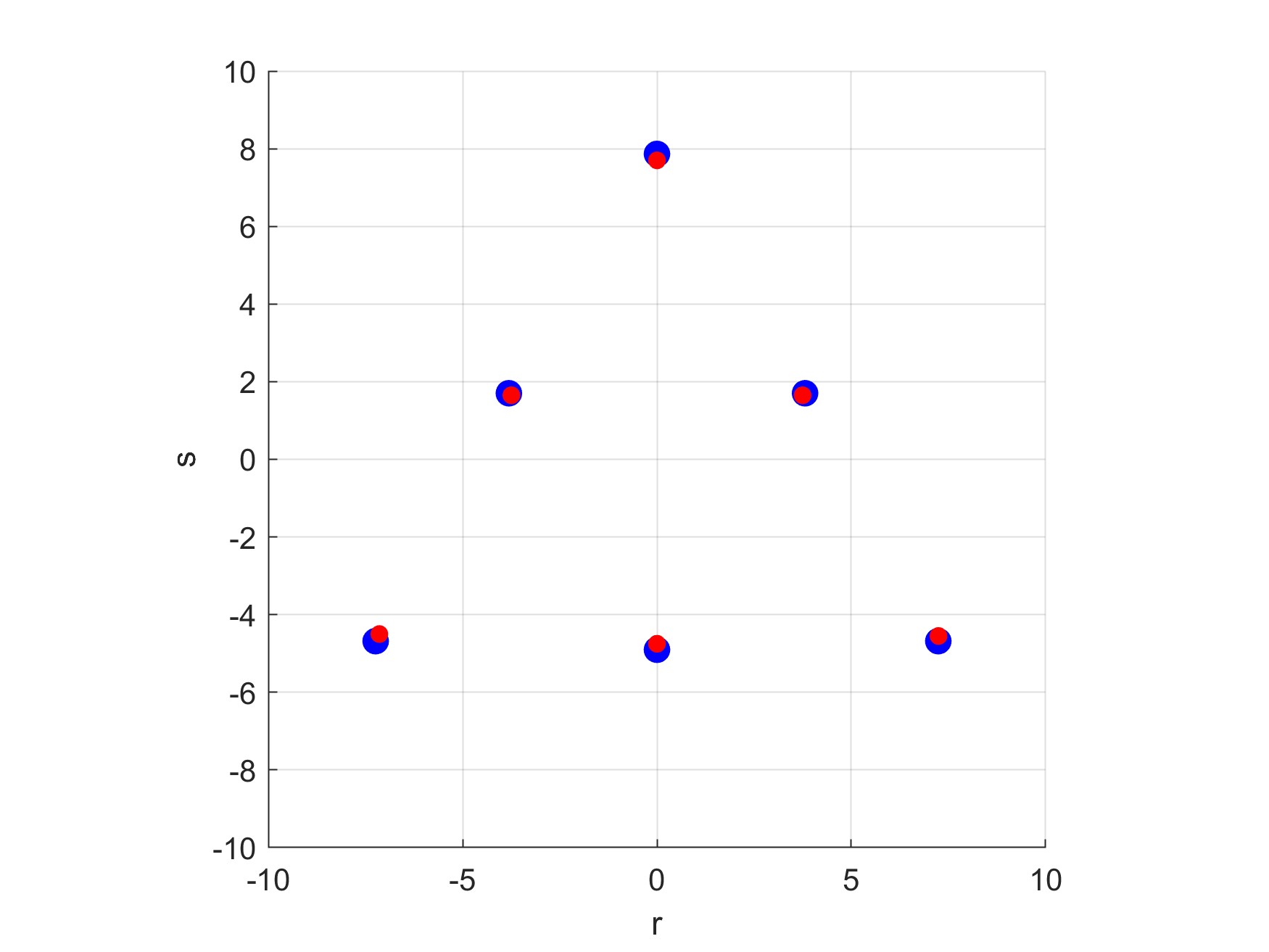} \\
(a) $t=-500$  & \quad  (b) $t=500$
\end{tabular}
\end{center}
\caption{
Center locations of the $6$-lump solution in Fig. \ref{fig8} at $t=-500$ and $t=500$. Red dots: theoretical predictions from the roots of $\mathcal{Y}_3(v)= 0$. Blue dots: exact center locations obtained numerically from the solution $u_n$.}\label{point-6-lump}
\end{figure}

\begin{figure}
\begin{center}
\begin{tabular}{cc}
\includegraphics[height=0.220\textwidth,angle=0]{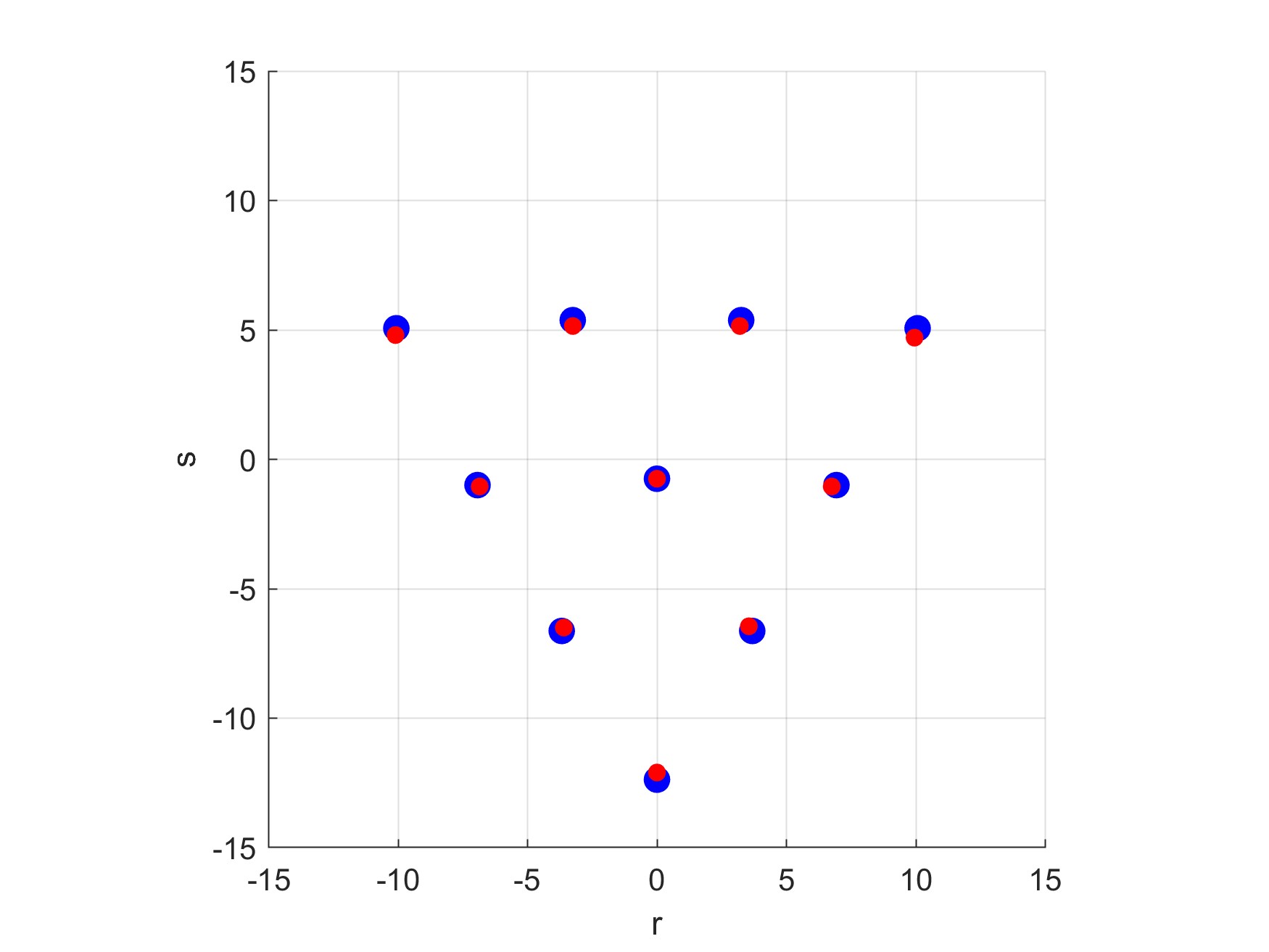} &
\includegraphics[height=0.220\textwidth,angle=0]{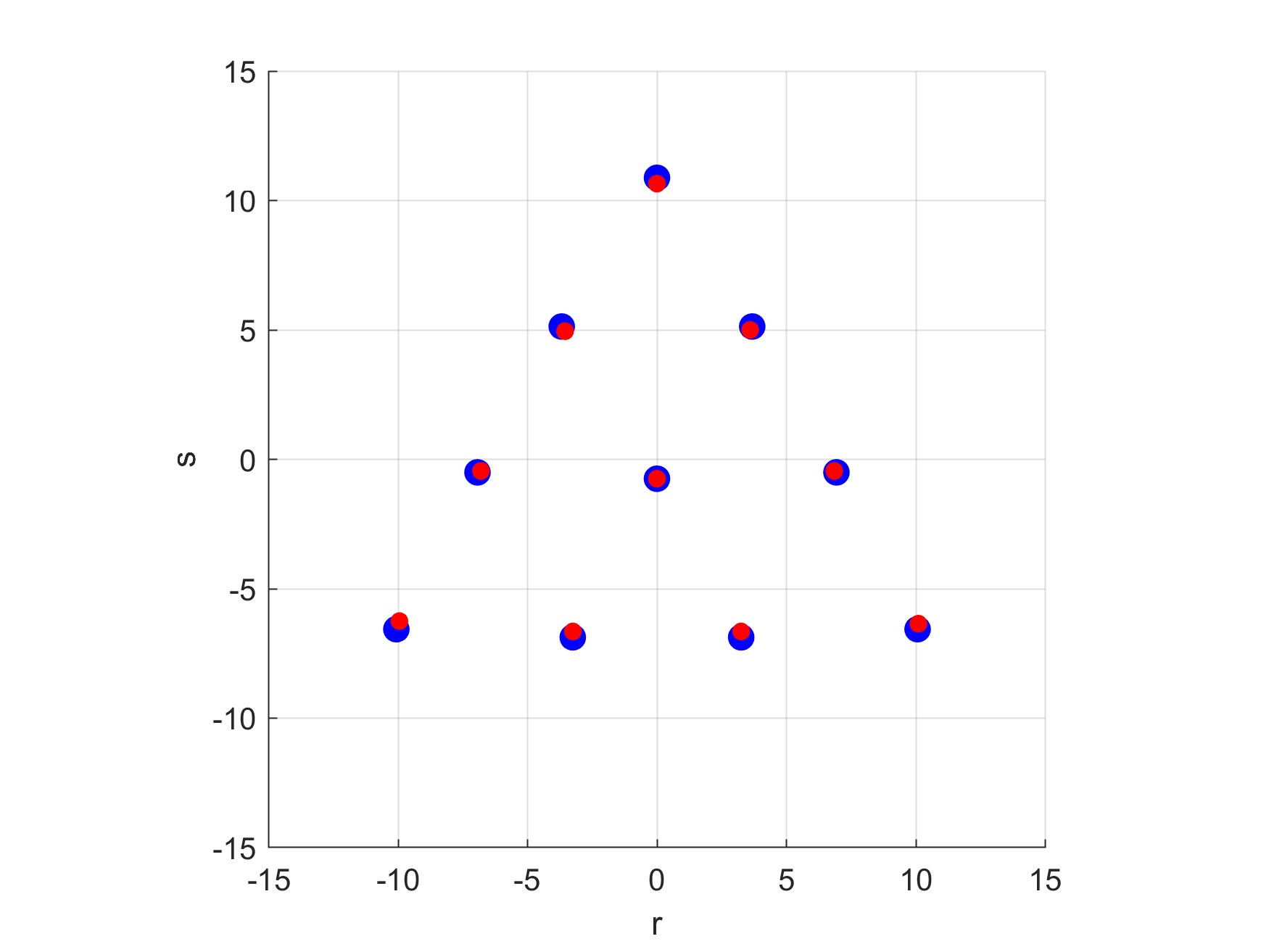} \\
(a) $t=-500$  & \quad  (b) $t=500$
\end{tabular}
\end{center}
\caption{
Center locations of the $10$-lump solution in Fig. \ref{fig9} at $t=-500$ and $t=500$. Red dots: theoretical predictions from the roots of $\mathcal{Y}_4(v)= 0$. Blue dots: exact center locations obtained numerically from the solution $u_n$.}\label{point-10-lump}
\end{figure}

For a staircase partition $\lambda=(N,N-1,\ldots,1)\vdash K$, let
\begin{equation*}
    h^3=\frac{\I\alpha t}{4(\alpha^2+\beta^2)},
    \qquad v=\frac{\hat{x}_1}{h},
\end{equation*}
where $\alpha\neq0$. Since $W_\lambda(\hat{\mathbf{x}})$ is independent of the even-indexed variables, it follows from \eqref{W-homogeneity} that
\begin{align*}
    W_\lambda(\hat{\mathbf{x}})
    &=h^K\left[
    W_\lambda\left(v,0,-\frac43,0,\ldots\right)
    +O\left(|t|^{-\frac{2}{3}}\right)\right]\\
    &=\frac{h^K}{\mathfrak{c}_N}\mathcal{Y}_N(v)
    +O\left(|t|^{\frac{K-2}{3}}\right).
\end{align*}
The second equality follows directly from the generating function and determinant representation in Remark~\ref{remark2}. Consequently, the lump pattern is determined by the zeros of the Y-V polynomial $\mathcal{Y}_N(v)$.
As an illustration, taking $\alpha=1$, $\beta=2$, $N=3$, and $N=4$ yields $6$-lump and $10$-lump solutions,  shown in Fig. \ref{fig8} and \ref{fig9}, its center locations are depicted in Fig. \ref{point-6-lump} and \ref{point-10-lump}.


\begin{figure}
\begin{center}
\begin{tabular}{ccc}
\includegraphics[height=0.220\textwidth,angle=0]{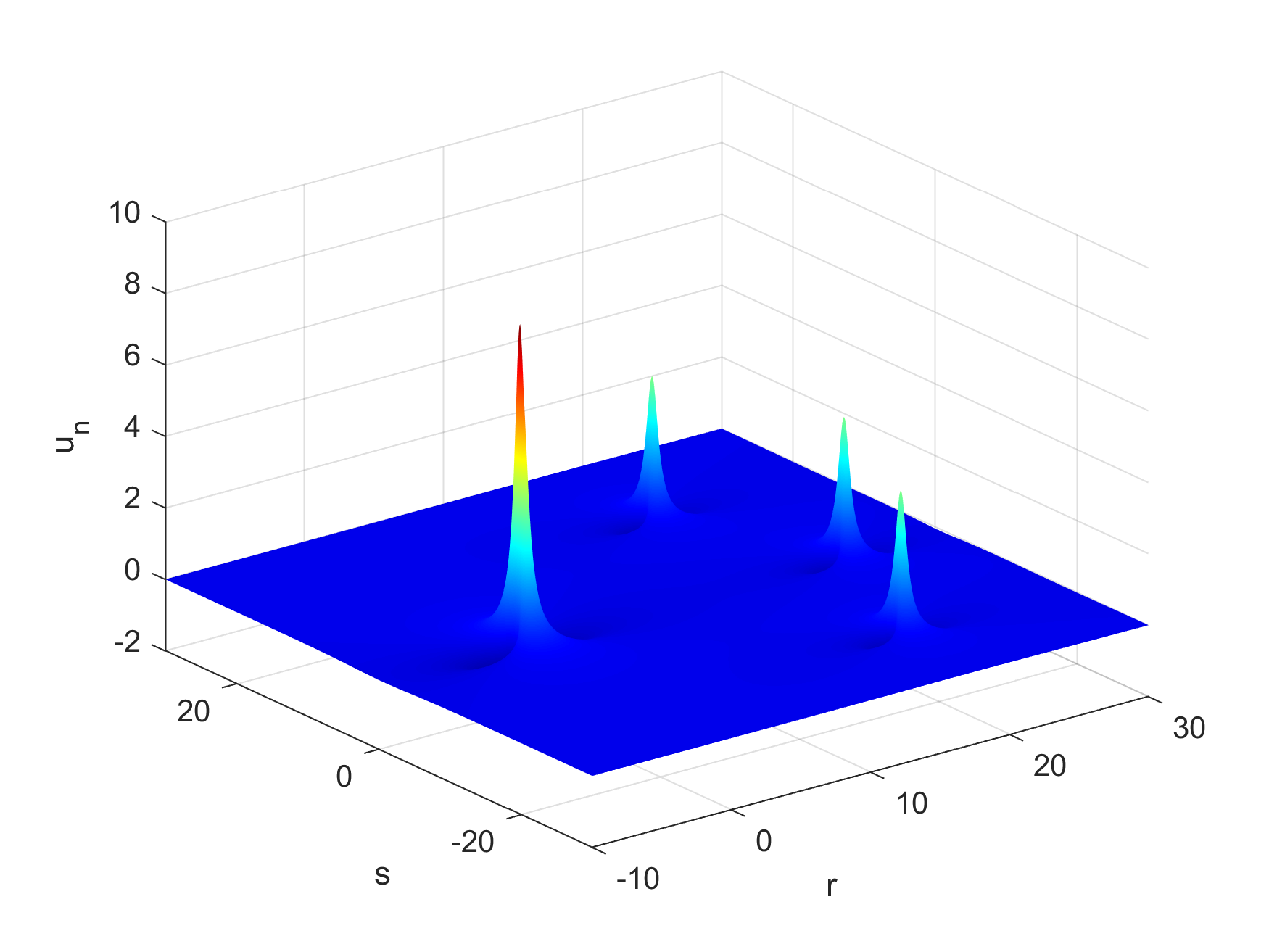} &
\includegraphics[height=0.220\textwidth,angle=0]{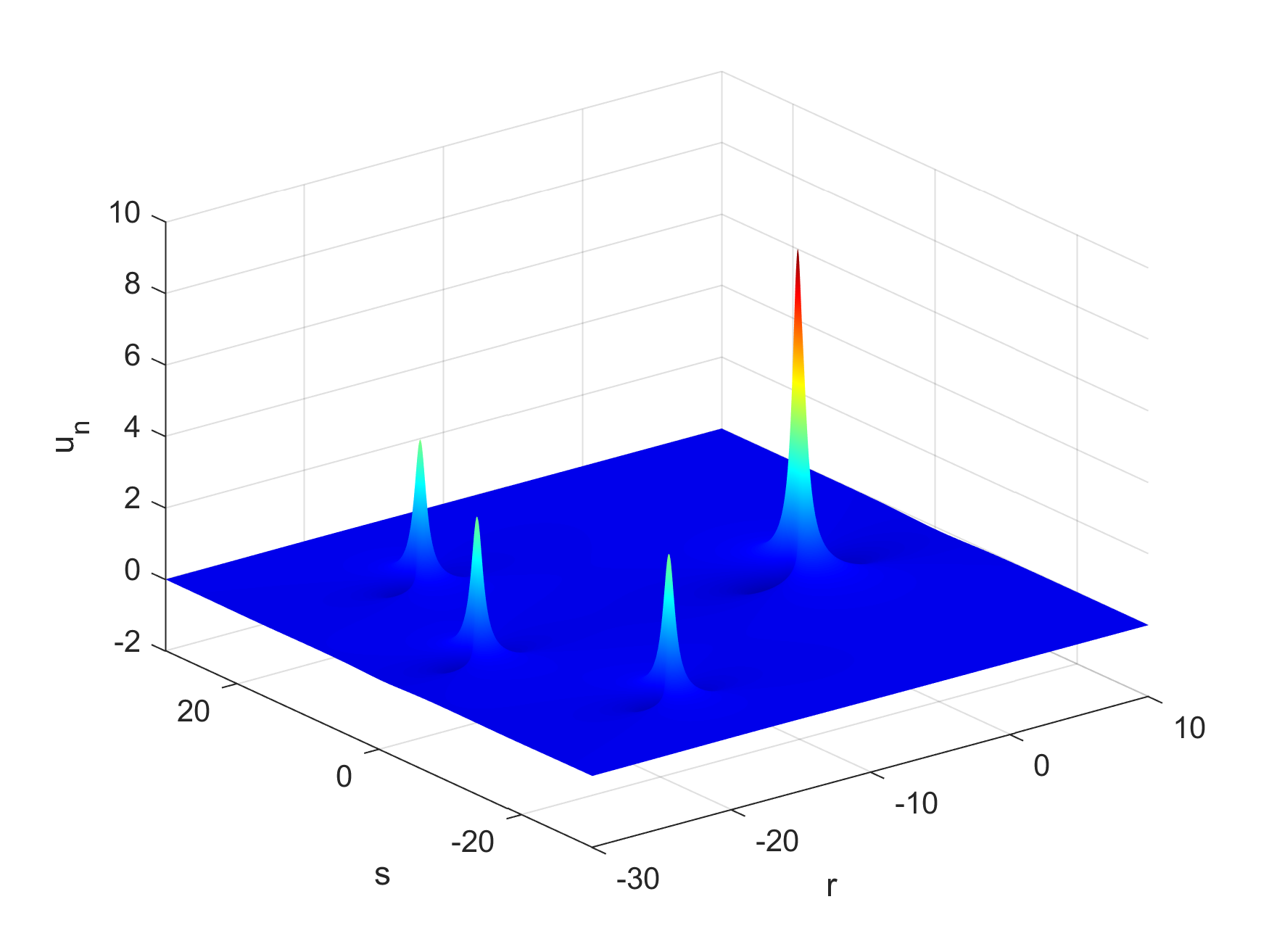} &
\includegraphics[height=0.220\textwidth,angle=0]{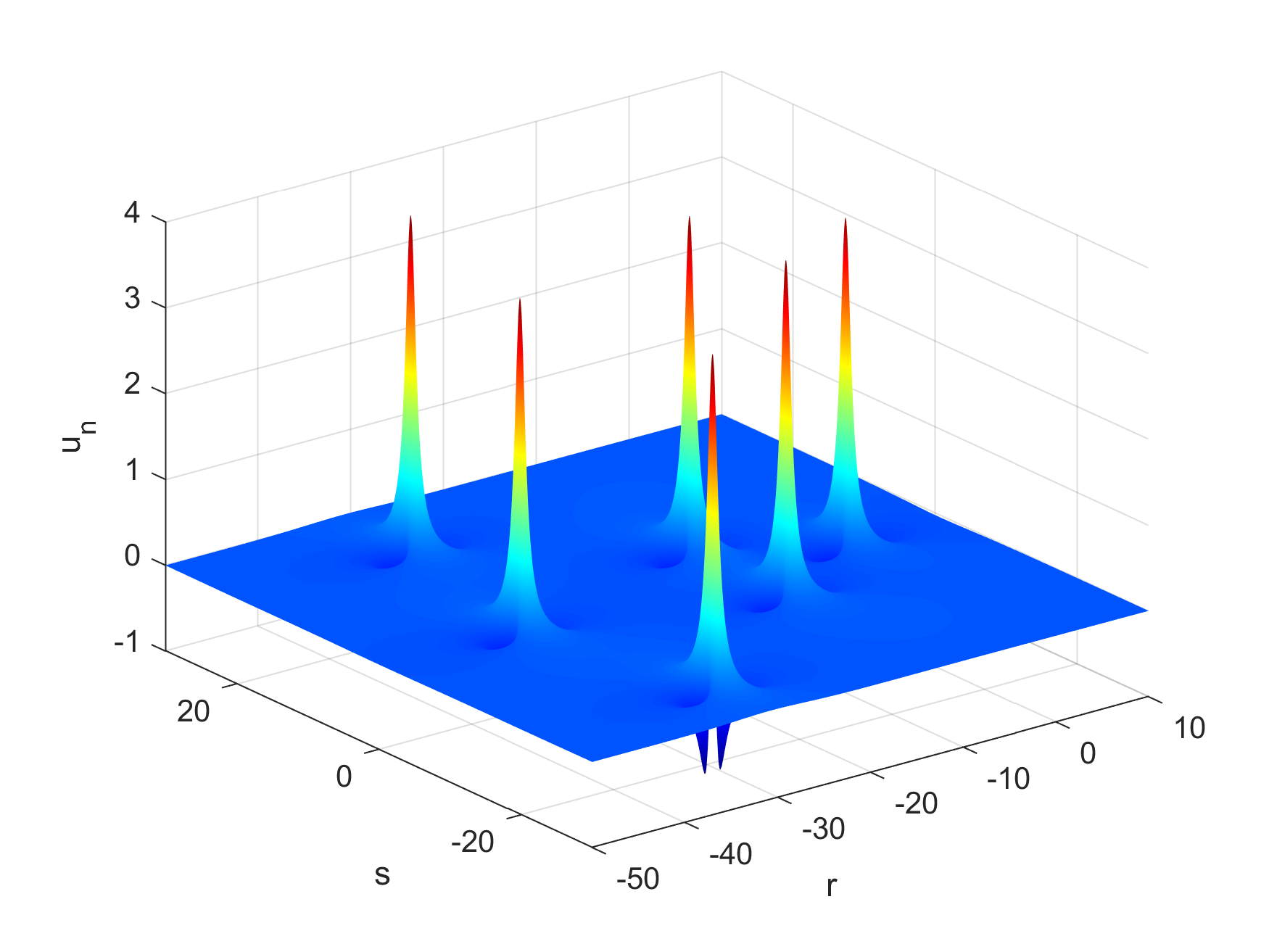} \\
(a) $\mu=-1$  & \quad  (b) $\mu=1$ & \quad (c) $\mu=2$
\end{tabular}
\end{center}
\caption{
Third-order lump solution $u_n$ with the parameters: $\lambda=(3,2,1)$,
$\alpha=1$, $\beta=2$, $t=0$, $A=10$.}\label{fig10}
\end{figure}

\begin{figure}
\begin{center}
\begin{tabular}{ccc}
\includegraphics[height=0.220\textwidth,angle=0]{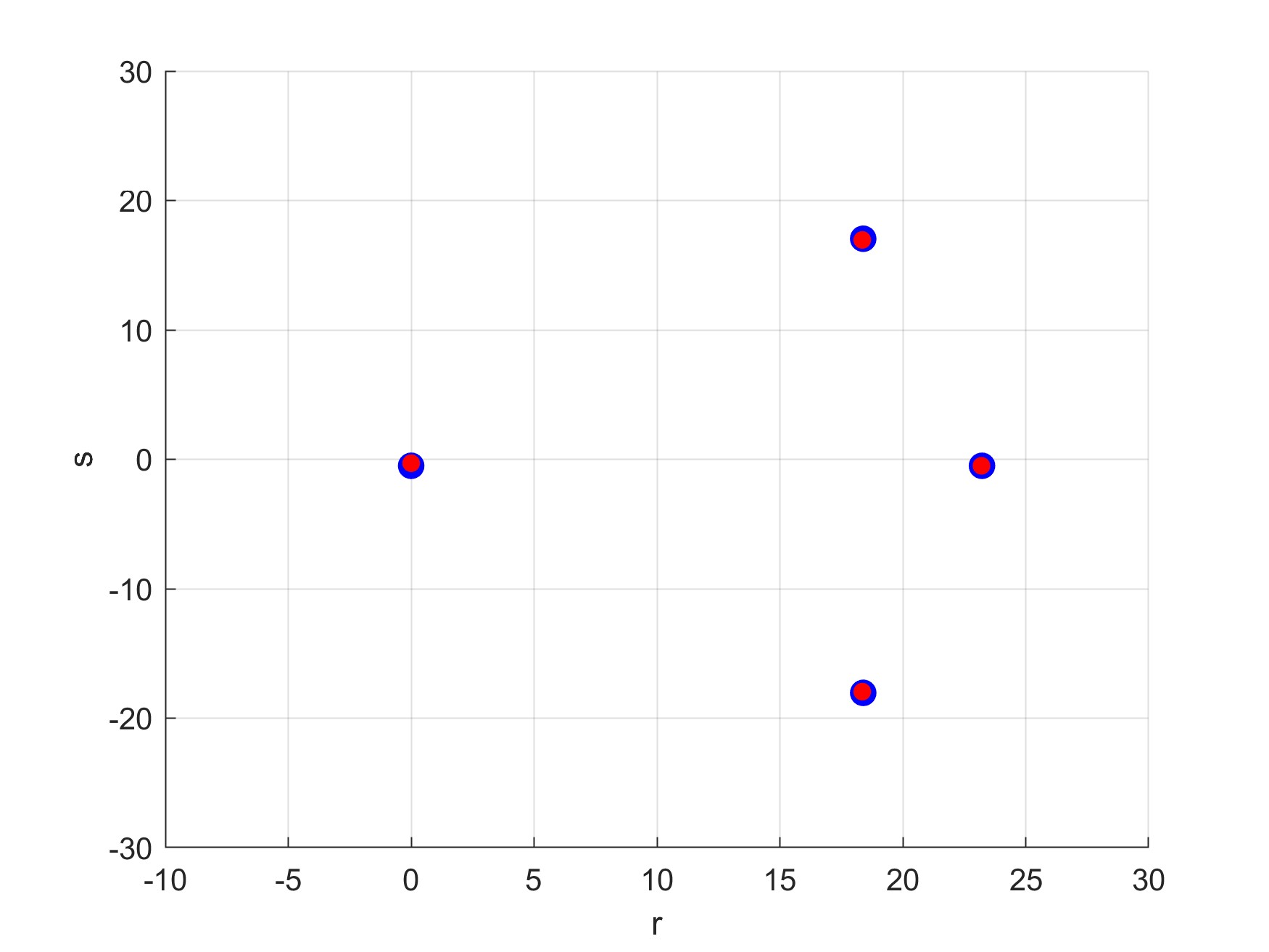} &
\includegraphics[height=0.220\textwidth,angle=0]{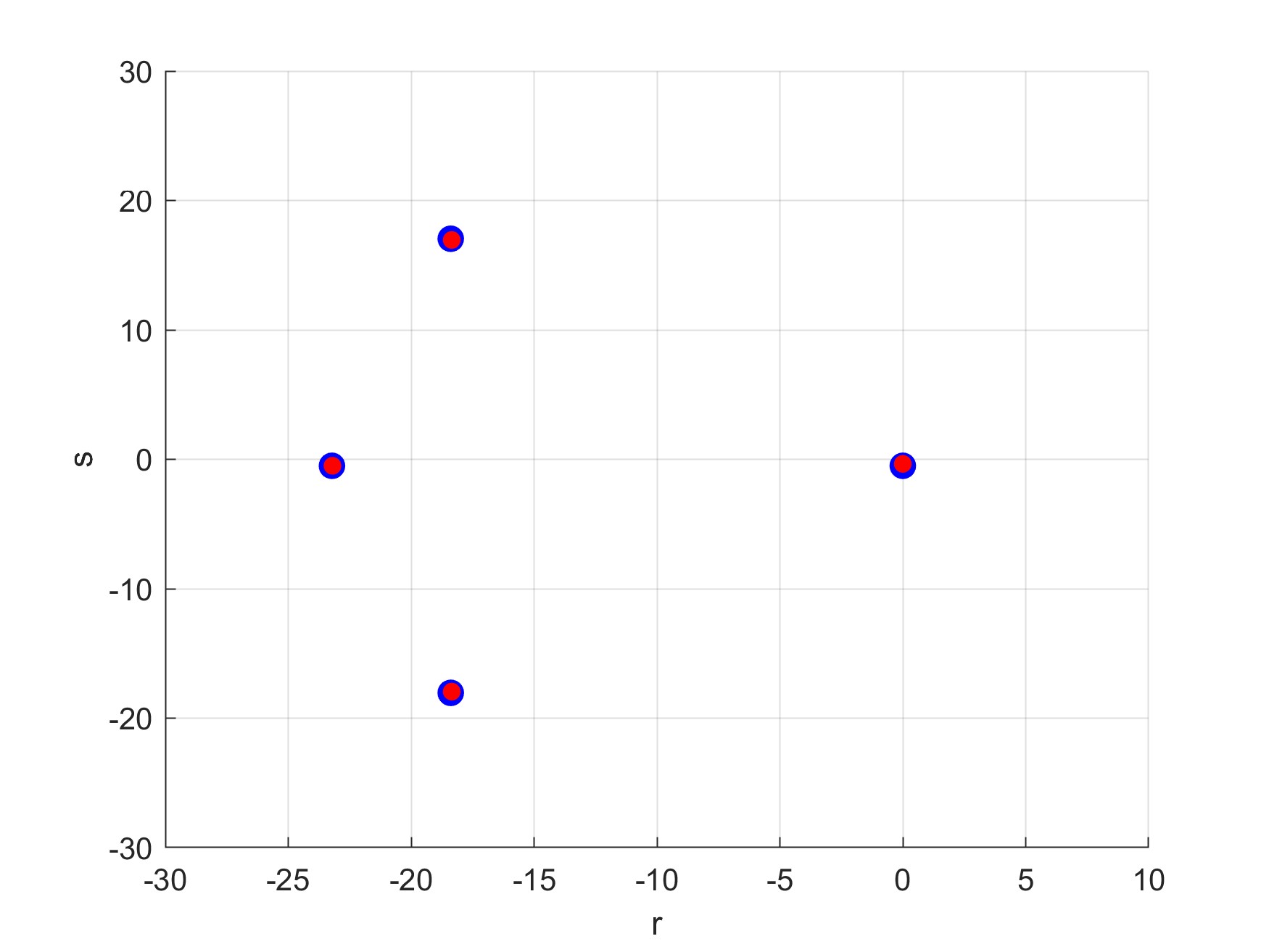} &
\includegraphics[height=0.220\textwidth,angle=0]{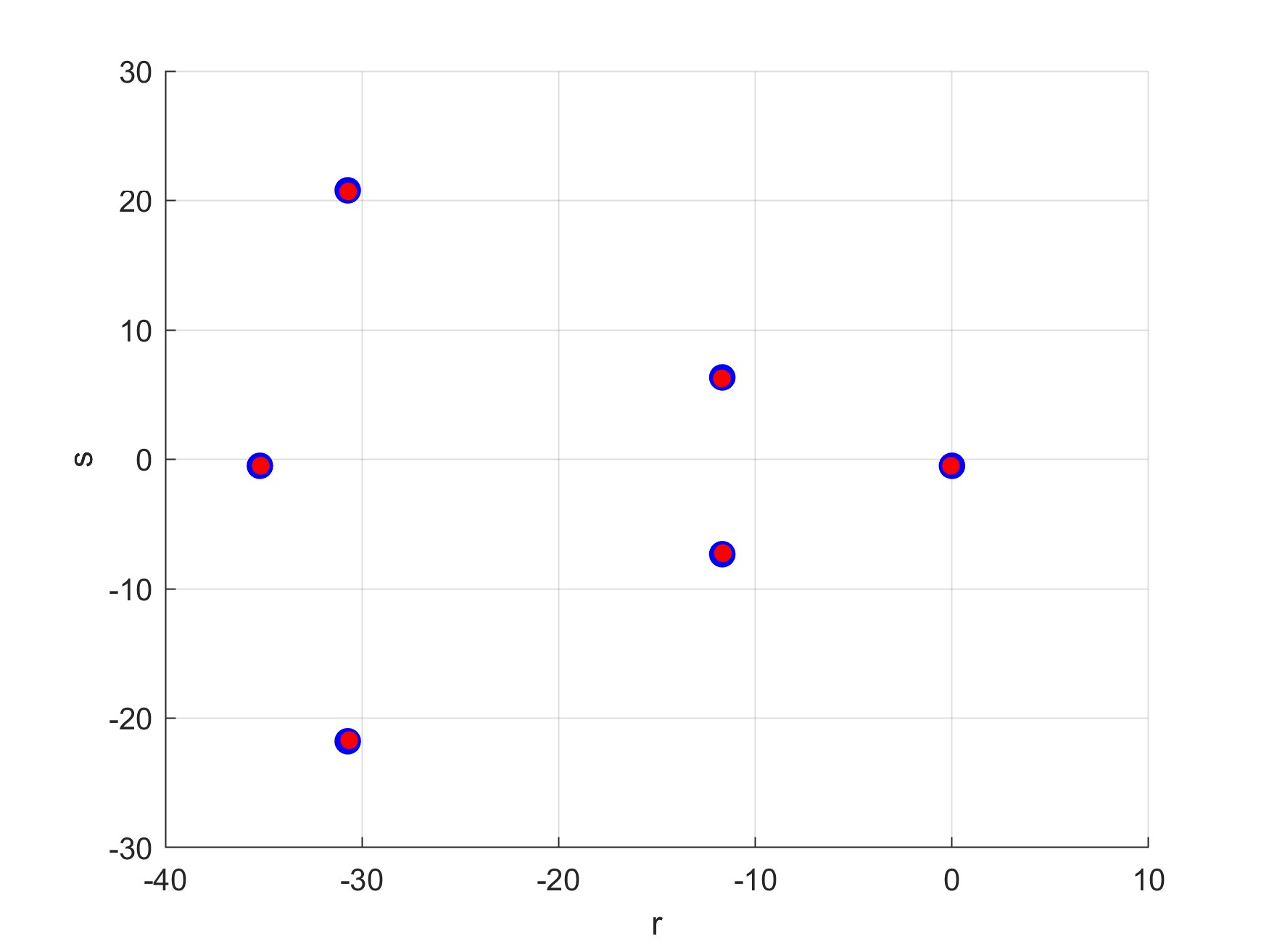} \\
(a) $\mu=-1$  & \quad  (b) $\mu=1$ & \quad (c) $\mu=2$
\end{tabular}
\end{center}
\caption{
Center locations of the third-order lump solution in Fig. \ref{fig10}. Red dots: theoretical predictions from the roots of $U_3(v,\mu)= 0$. Blue dots: exact center locations obtained numerically from the solution $u_n$.}\label{point-U3}
\end{figure}

The preceding analysis established the correspondence between lump patterns and Y-V polynomials in the asymptotic limit $|t|\to\infty$. To draw the analogous correspondence with the Umemura polynomials, we now set $t=0$ and let $\hat{a}_\ell$ be given by
\begin{align}\label{hatal}
    \hat{a}_\ell=\frac{(-1)^{\ell+1}\mu}{\ell}A^\ell,\,\ell=1,2,\cdots,
\end{align}
in the limit $|A|\to\infty$, the elements take the form:
\begin{align}
    \hat{x}_1= w+\mu A,\quad x_j=\hat{a}_j+O(|A|), j=2,3,\cdots,
\end{align}
where $w=r+\I s+(N-1)s_1=O(|A|)$ and $\mu$ is a complex constant. For example, with the parameters $t=0$, $\alpha=1$, $\beta=2$, $A=10$, and $\mu=-1$, $\mu=1$ and $\mu=2$, we obtain third-order lump solutions $u_n$, as shown in Fig. \ref{fig10}. Then, the symmetric function $W_\lambda(\hat{\mathbf{x}})$ takes the form
\begin{align}
    \begin{split}
    W_\lambda(\hat{\mathbf{x}})&=\frac{1}{45}\hat{x}_1^6-\frac{1}{3}\hat{x}_1^3x_3-x_3^2+\hat{x}_1x_5\\
    &=\frac{A^6}{45}\left((v+\mu)^6-5\mu(v+\mu)^3+9\mu(v+\mu)-5\mu^2\right)+O\left(|A|^4\right)\\
        &=\frac{A^6}{45}U_3(v,\mu)+O\left(|A|^{4}\right),
\end{split}
\end{align}
where $v=\frac{w}{A}$, and  $U_3(v,\mu)$ is the third-order Umemura polynomial. When $\mu=\pm 1$, the polynomial $U_3(v,\mu)$ possesses a triple root at $v=0$. As a result, the corresponding solution in Fig. \ref{fig10} (a) and (b) contains only four lumps. Fig. \ref{point-U3} depicts the spatial peak positions of this third-order lump solution.

\begin{rmk}\label{remark3}
    The Umemura polynomial is given by \cite{Yang2026}
    \begin{align}
        U_N(v,\mu)=c_N\left|
    \begin{array}{cccc}
        p_1(v,\mu) & p_0(v,\mu) & \cdots & p_{2-N}(v,\mu) \\
        p_3(v,\mu) & p_2(v,\mu) & \cdots & p_{4-N}(v,\mu) \\
        \vdots & \vdots & \vdots & \vdots \\
        p_{2N-1}(v,\mu) & p_{2N-2}(v,\mu) & \cdots & p_{N}(v,\mu) \\
    \end{array}\right|,
    \end{align}
    where $c_N=\prod_{j=1}^N(2j+1)^{N-j}$, and $p_k(v,\mu)$ is defined by the generating function
    \begin{align}
        \sum_{k=0}^\infty p_k(v,\mu)\epsilon^k=(1+\epsilon)^\mu\exp(v\epsilon),
    \end{align}
    with $p_k(v,\mu)=0$ for $k<0$. The first Umemura polynomials are
    \begin{equation*}
        \begin{aligned}
        U_1(v,\mu) &= v + \mu,\\
        U_2(v,\mu) &= (v + \mu)^3 - \mu,\\
        U_3(v,\mu) &= (v + \mu)^6 - 5\mu(v + \mu)^3 + 9\mu(v + \mu) - 5\mu^2,\\
        U_4(v,\mu) &= (v + \mu)^{10} - 15\mu(v + \mu)^7 + 63\mu(v + \mu)^5 - 225\mu(v + \mu)^3 + 315\mu^2(v + \mu)^2 - 175\mu^3(v + \mu) + 36\mu^2.
        \end{aligned}
    \end{equation*}
\end{rmk}

\begin{figure}
\begin{center}
\begin{tabular}{ccc}
\includegraphics[height=0.220\textwidth,angle=0]{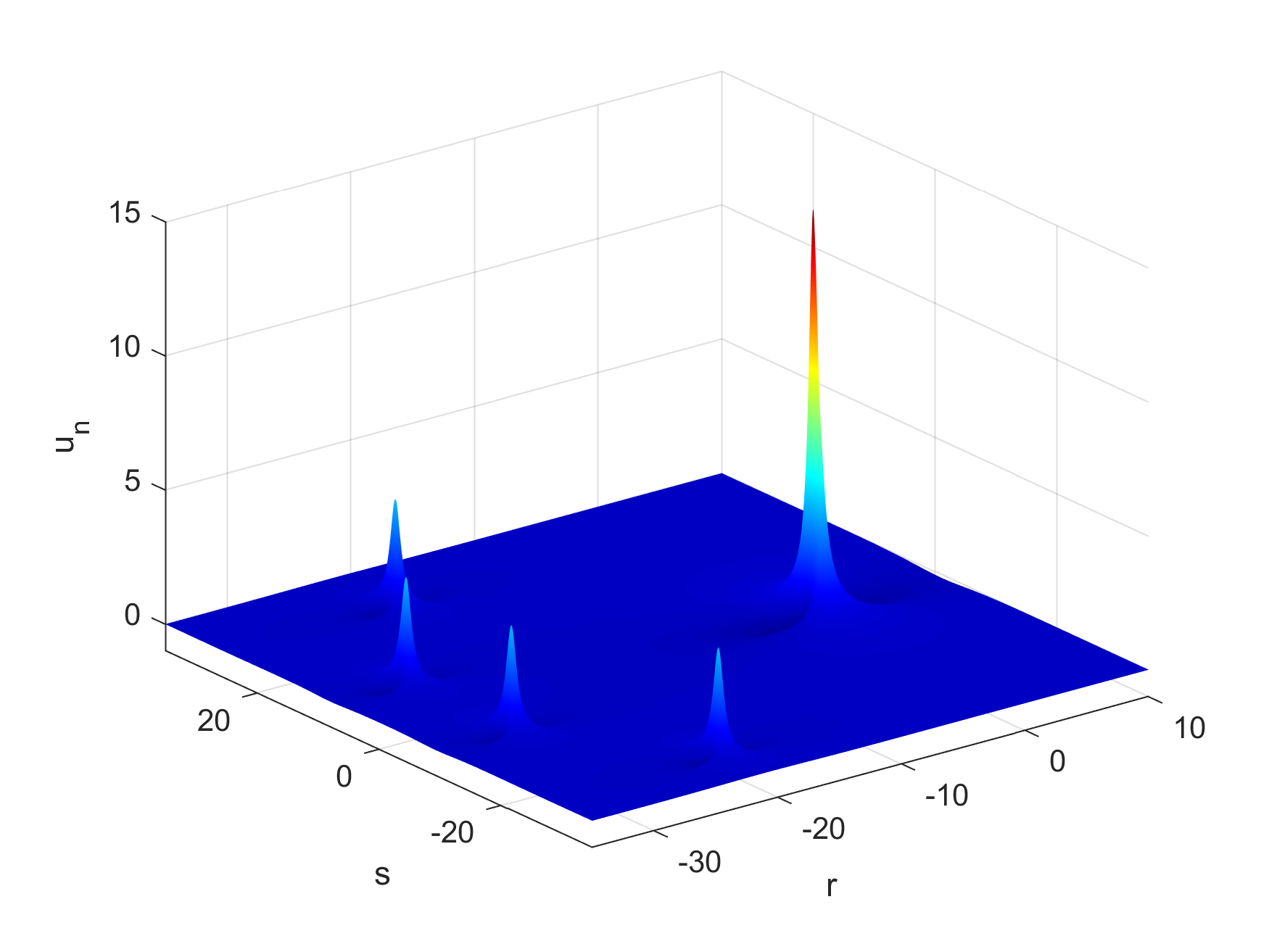} &
\includegraphics[height=0.220\textwidth,angle=0]{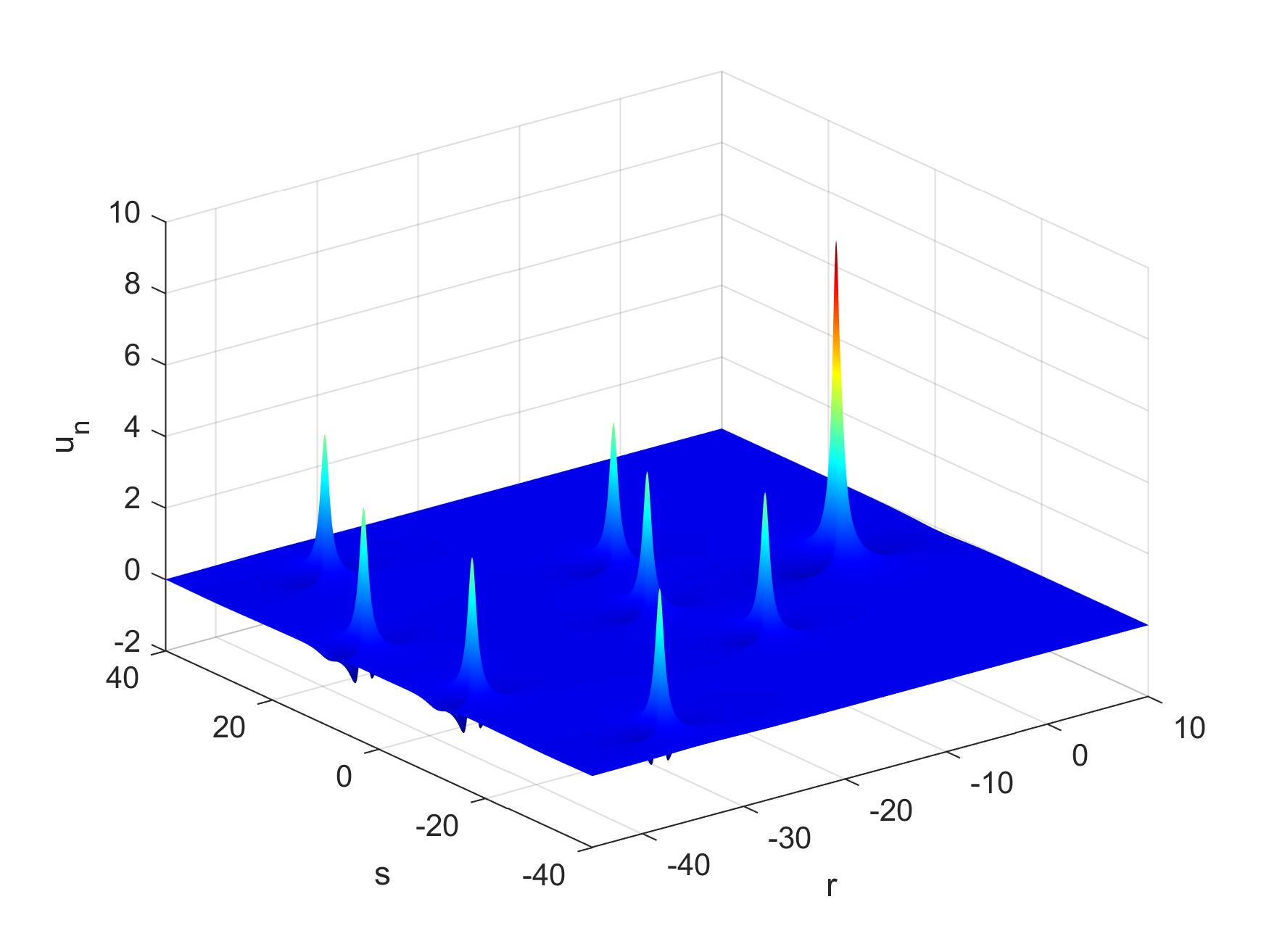} &
\includegraphics[height=0.220\textwidth,angle=0]{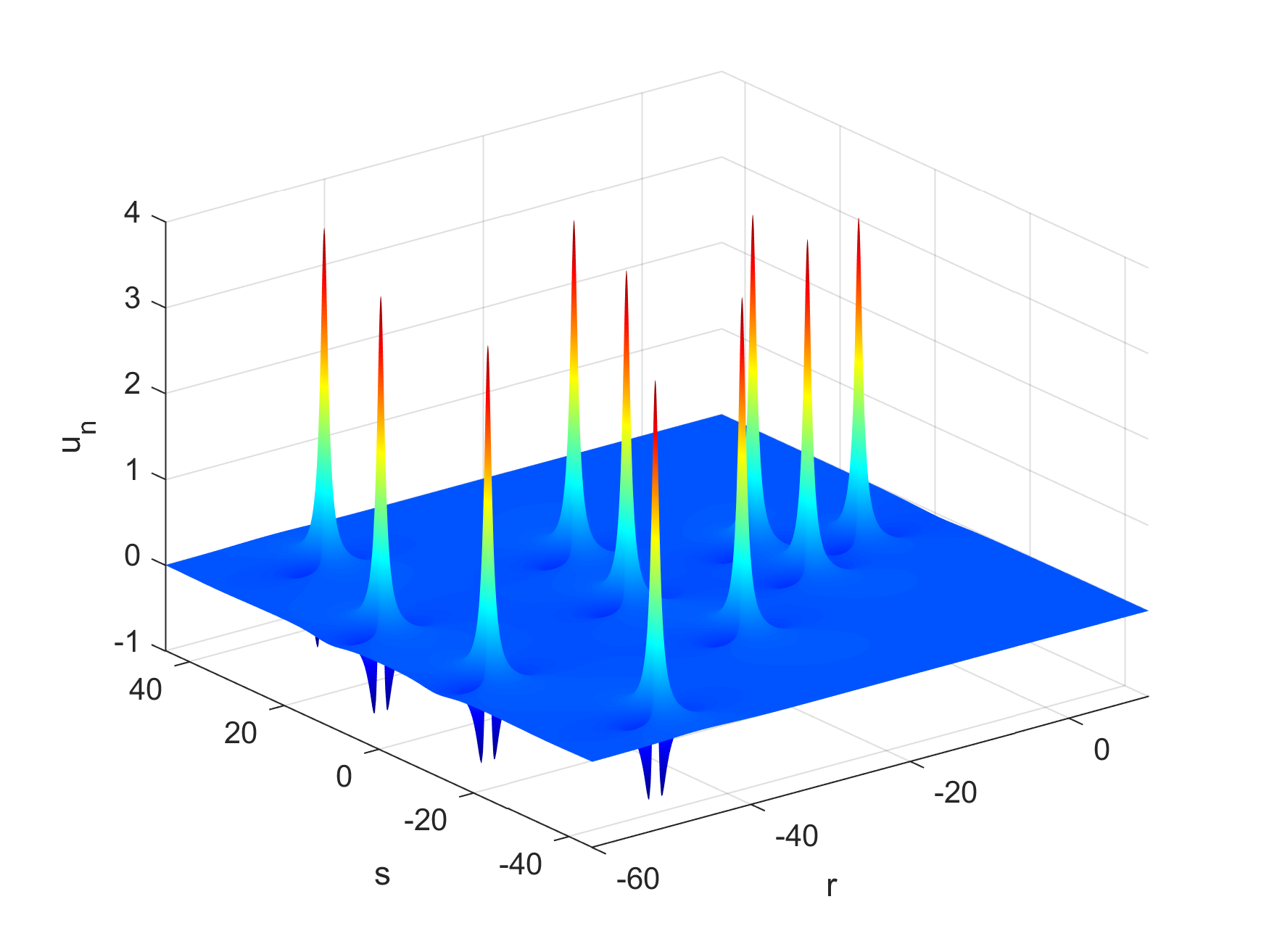} \\
(a) $\mu=1$  & \quad  (b) $\mu=2$ & \quad (c) $\mu=3$
\end{tabular}
\end{center}
\caption{
Fourth-order lump solution $u_n$ with the parameters: $\lambda=(4,3,2,1)$,
$\alpha=1$, $\beta=2$, $t=0$, $A=10$.}\label{fig11}
\end{figure}

\begin{figure}
\begin{center}
\begin{tabular}{ccc}
\includegraphics[height=0.220\textwidth,angle=0]{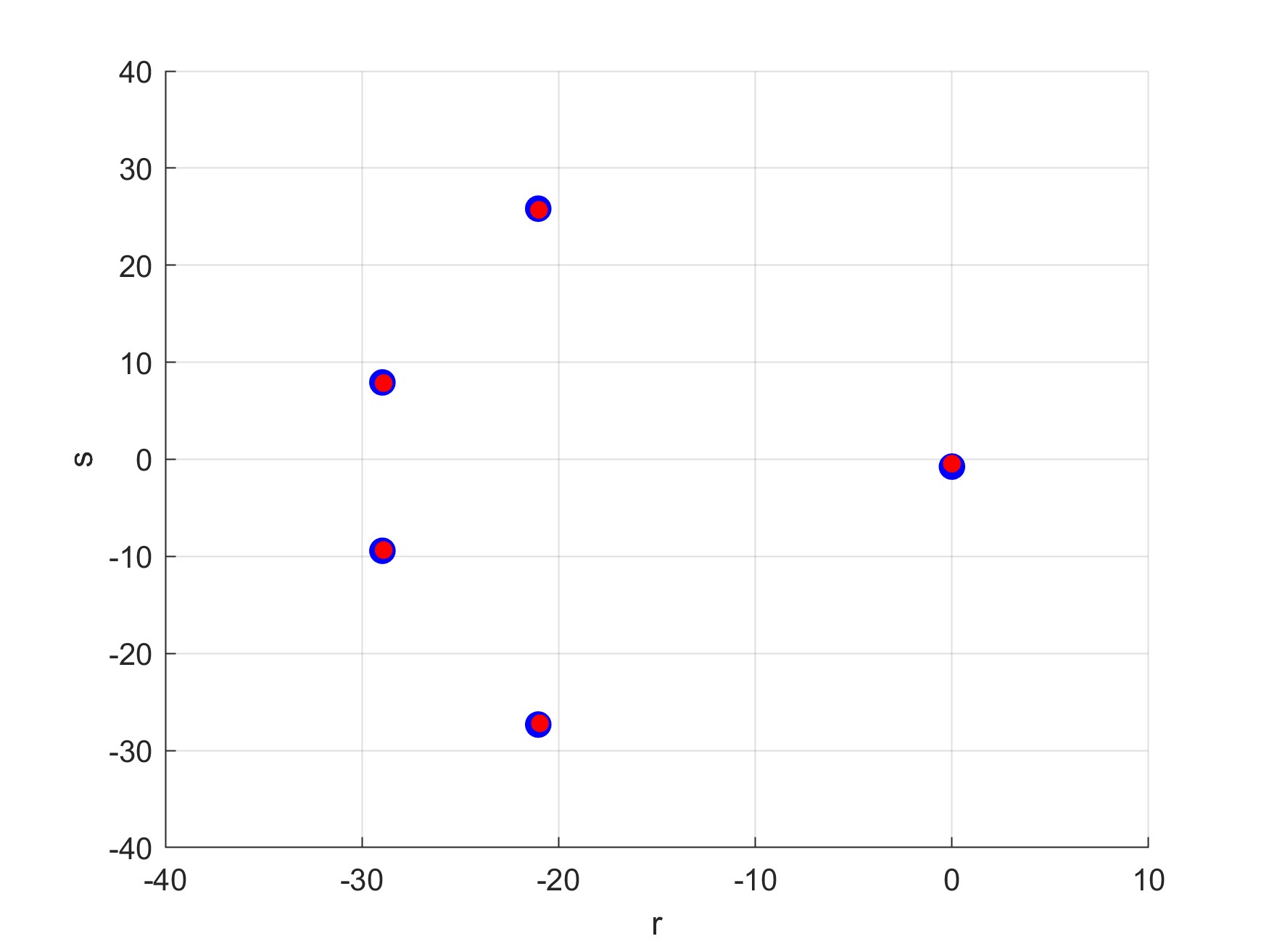} &
\includegraphics[height=0.220\textwidth,angle=0]{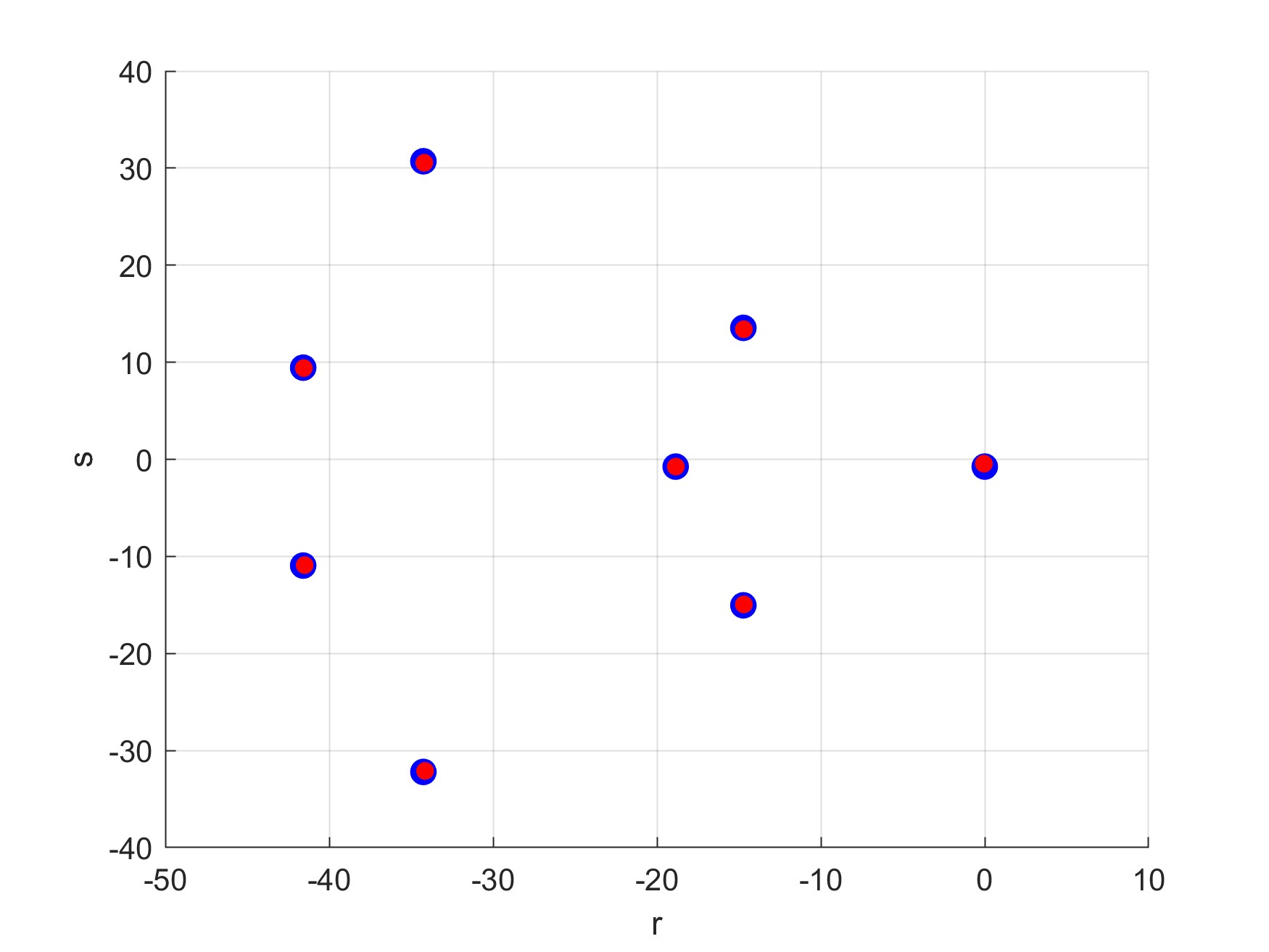} &
\includegraphics[height=0.220\textwidth,angle=0]{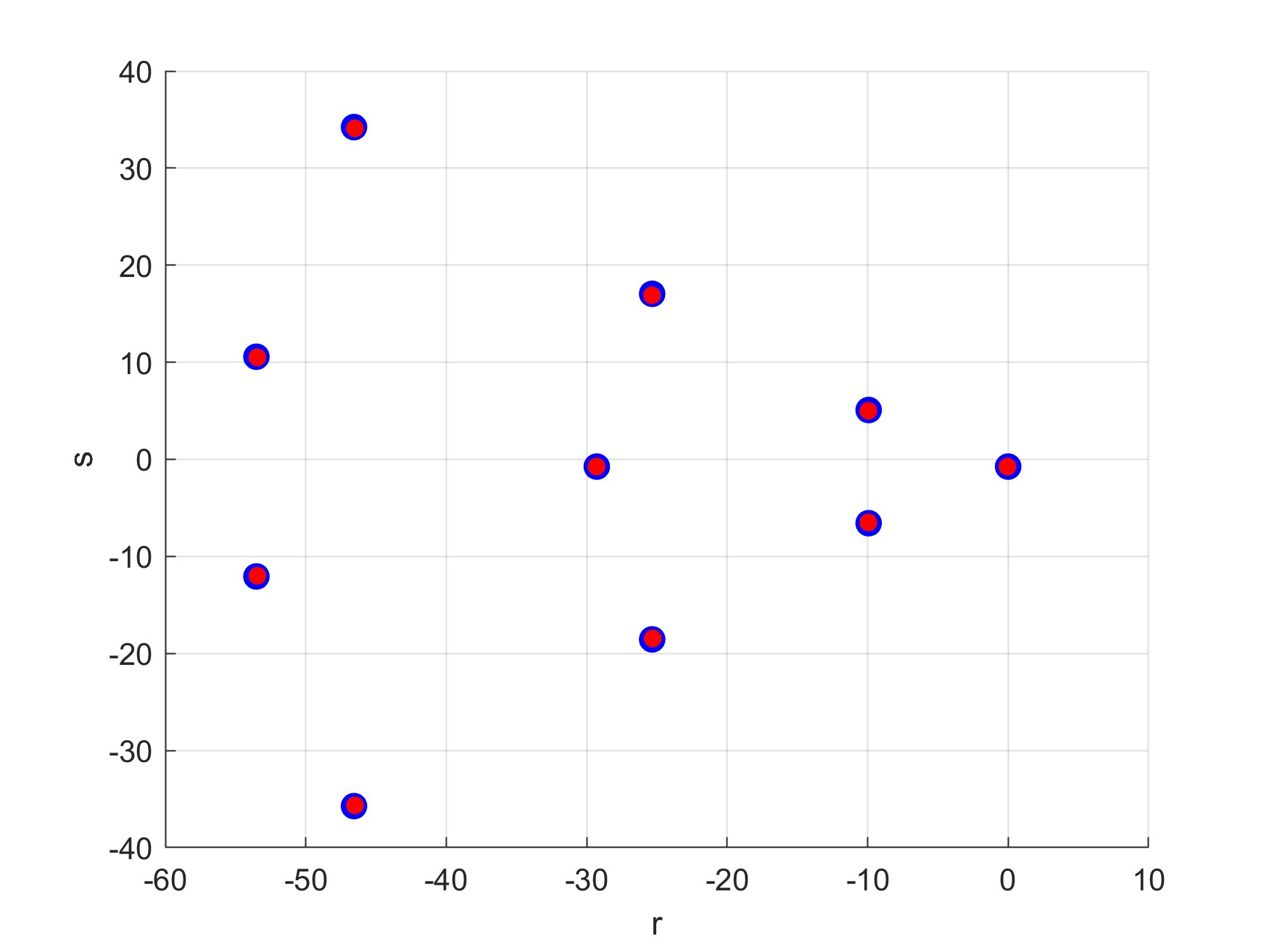} \\
(a) $\mu=1$  & \quad  (b) $\mu=2$ & \quad (c) $\mu=3$
\end{tabular}
\end{center}
\caption{
Center locations of the fourth-order lump solution in Fig. \ref{fig11}. Red dots: theoretical predictions from the roots of $U_4(v,\mu)= 0$. Blue dots: exact center locations obtained numerically from the solution $u_n$.}\label{point-U4}
\end{figure}

More generally, for $\lambda=(N,N-1,\ldots,1)\vdash K$, under the parameter choice in \eqref{hatal}, we have
\begin{equation*}
    \frac{\hat{x}_1}{A}=v+\mu,\qquad
    \frac{x_j}{A^j}
    =\frac{(-1)^{j+1}\mu}{j}
    +O(|A|^{1-j}),\qquad j\geq2,
\end{equation*}
where $v=w/A$. Note that
\begin{equation*}
    \exp\left(v\epsilon+
    \mu\sum_{j=1}^{\infty}
    \frac{(-1)^{j+1}}{j}\epsilon^j\right)
    =(1+\epsilon)^\mu\exp(v\epsilon),
\end{equation*}
and  $W_\lambda$ is independent of the even-indexed variables. We obtain from \eqref{W-homogeneity} and Remark~\ref{remark3} that
\begin{equation}
    W_\lambda(\hat{\mathbf{x}})
    =\frac{A^K}{c_N}U_N(v,\mu)
    +O(|A|^{K-2}).
\end{equation}
Therefore, the lump pattern is governed by the
zeros of the Umemura polynomial $U_N(v,\mu)$. For example, with $\lambda=(4,3,2,1)$, $\alpha=1$, $\beta=2$, $t=0$, $A=10$ and $\mu=1,2,3$, we obtain the fourth-order lump solutions $u_n$ displayed in Fig. \ref{fig11} and \ref{point-U4}. As shown in Fig. \ref{point-U4}, the peak locations of these lump solutions are determined by the fourth-order Umemura polynomial $U_4(v,\mu)$. At the origin $v=0$, the roots are of multiplicity six for $\mu=1$ and of multiplicity three for $\mu=2$. In \cite{Clarkson2023}, Clarkson et al. showed that the multiple roots of the Umemura polynomials can only occur at $v=0$, while all other roots are simple.

\begin{figure}
\begin{center}
\begin{tabular}{ccc}
\includegraphics[height=0.220\textwidth,angle=0]{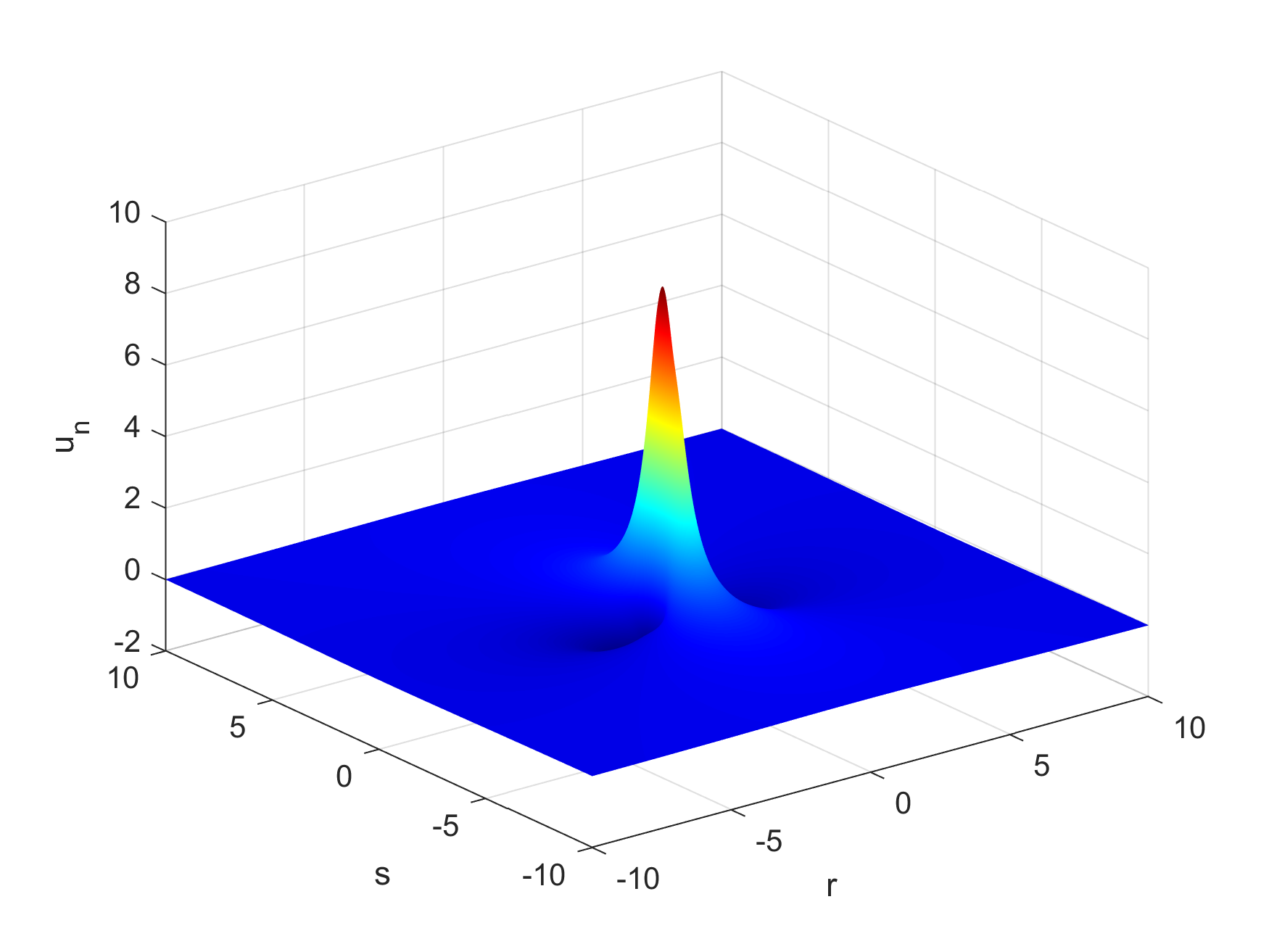} &
\includegraphics[height=0.220\textwidth,angle=0]{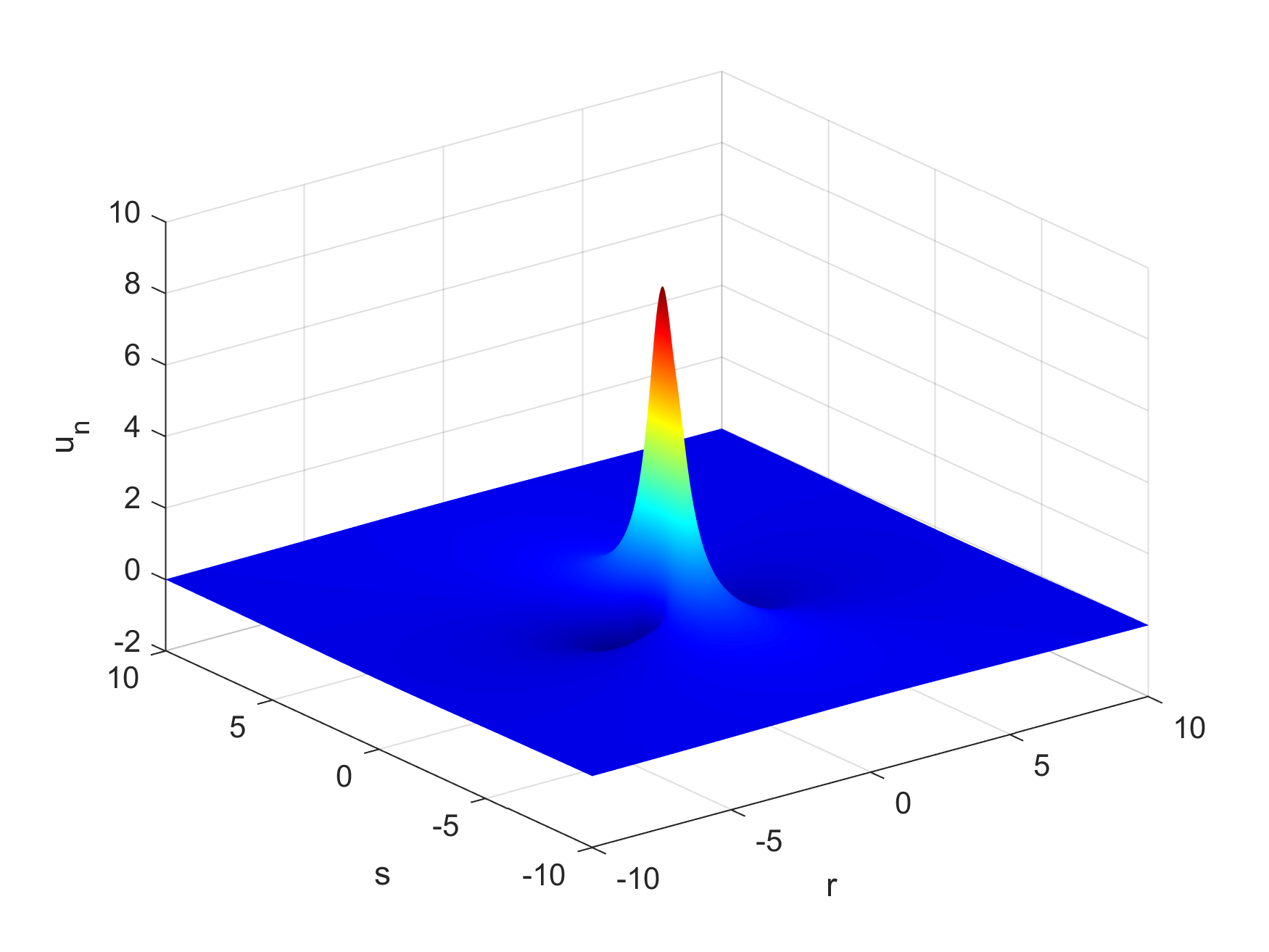} &
\includegraphics[height=0.220\textwidth,angle=0]{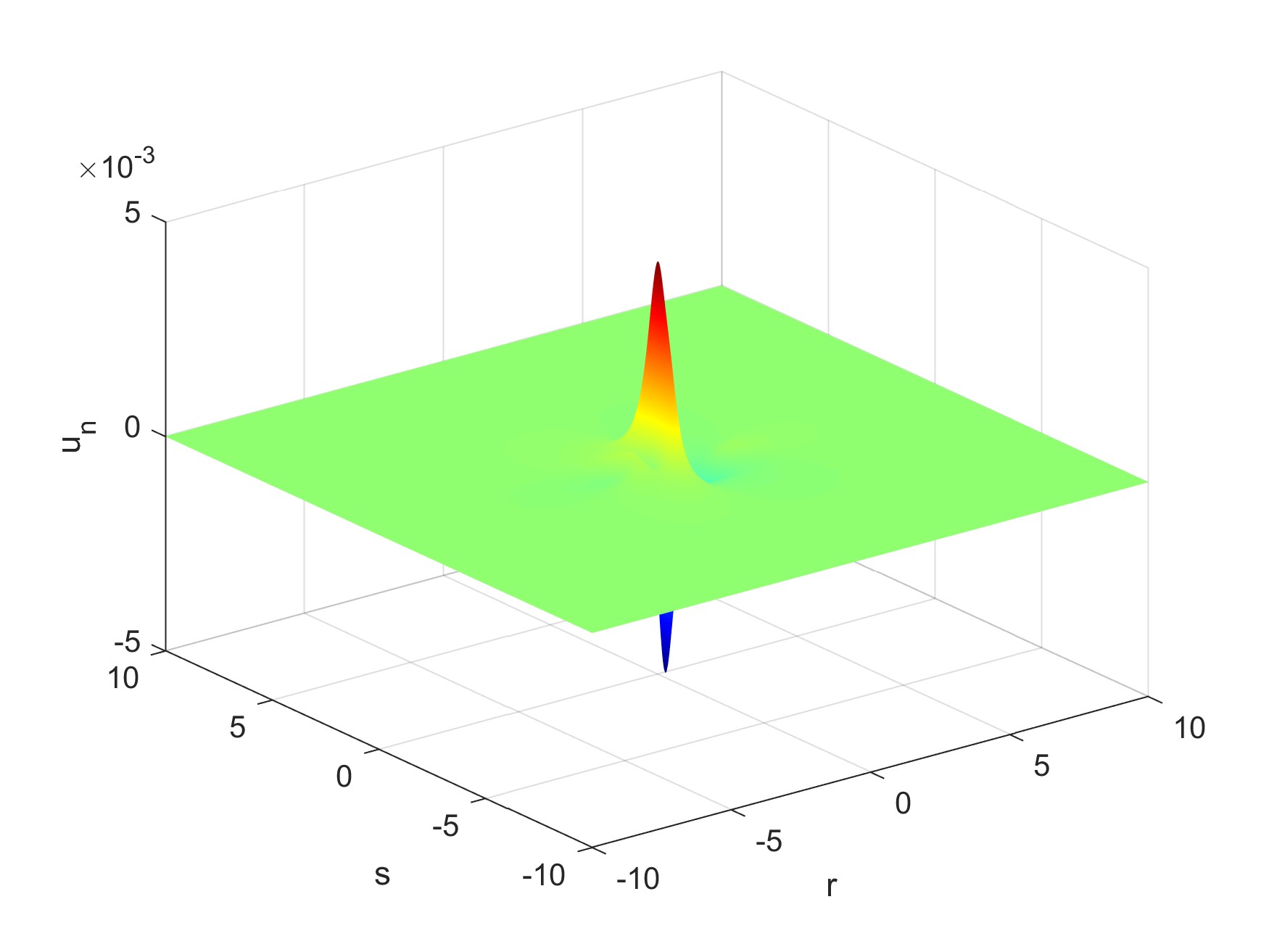} \\
(a) True lump solution  & \quad  (b) Predicted lump solution & \quad (c) Error
\end{tabular}
\end{center}
\caption{
The lump solution $u_n$ near the triple root $v=0$ for $A=1000$, shown in Fig.~\ref{fig10}(b).}\label{predictedU}
\end{figure}

To obtain the approximate expression of the lump near the triple root $v = 0$ in the limit $A\to\infty$ with parameters $\lambda=(3,2,1)$, $t=0$ and $\mu=\pm1$, we take
\begin{align}\label{xellA}
    x_\ell=\frac{2-\I}{4\times \ell!}(w+w^*)+\frac{\mu}{\ell}A^\ell,\quad \ell=3,5,\cdots.
    % x_3=\frac{1}{24}(2-\I)(w+w^*)+\frac{\mu}{3}A^3,\quad
    % x_5=\frac{1}{480}(2-\I)(w+w^*)+\frac{\mu}{5}A^5.
\end{align}
Therefore, we have
\begin{align*}
    &\mathcal{P}(0\ 1\ 2)=\mu\left(\frac{w^{3}}{3}-\frac{s_1^2}{2}w+\frac{1}{6}s_1^3-\left(\frac{1}{12}-\frac{\I}{24}\right)(w+w^*)+s_2w-s_1s_2-s_3\right)A^3+O(A^2),\\
    &\mathcal{P}(0\ 1\ 3)=\mu\left(w^{2}- s_{1}^{2}\right)A^3+O(A^2),\\
    &\mathcal{P}(0\ 1\ 4)=\mu\left(w-s_{1}\right) A^{3}+O(|A|^2),\\
    &\mathcal{P}(0\ 2\ 3)=\mu\left(w+s_{1}\right) A^{3}+O(|A|^2),\\
    &\mathcal{P}(0\ 2\ 4)=\mu A^3+O(|A|^2),
\end{align*}
and $\mathcal{P}(0\ 1\ 5)\sim\mathcal{P}(1\ 2\ 3)\sim O(|A|^2)$. The tau function $\tau_n$ in \eqref{taun} is given by
\begin{equation}\label{Upredict}
    \begin{split}
        \tau_n=&\gamma^{\frac{N(N-1)}{2}}\left(|\mathcal{P}(0\ 1\ 2)|^2+\gamma|\mathcal{P}(0\ 1\ 3)|^2+\gamma^2(|\mathcal{P}(0\ 1\ 4)|^2+|\mathcal{P}(0\ 2\ 3)|^2)\right.\\
        &\hspace{1.5cm}\left.+\gamma^3(|\mathcal{P}(0\ 1\ 5)|^2+|\mathcal{P}(0\ 2\ 4)|^2+|\mathcal{P}(1\ 2\ 3)|^2)\right)+O(|A|^5)\\
        =&\gamma^3\left(\frac{53}{512}+\frac{s^{6}}{9}+\frac{s^{5}}{3}+\frac{\left(48 r^{2}+113\right) s^{4}}{144}+\frac{\left(96 r^{2}-8 r+141\right) s^{3}}{144}+\frac{\left(96 r^{4}+420 r^{2}-24 r+221\right) s^{2}}{288}\right.\\
        &\hspace{0.5mm}\left.+\frac{\left(48 r^{4}+24 r^{3}+177 r^{2}-8 r+48\right) s}{144}+\frac{r^{6}}{9}+\frac{11 r^{4}}{48}+\frac{r^{3}}{12}+\frac{355 r^{2}}{576}-\frac{r}{192}\right)A^6+O(|A|^5).
    \end{split}
\end{equation}
As $A\to\infty$, it follows from \eqref{Upredict} that $\mu=\pm 1$ has no effect on the expression of the solution at the triple root $v=0$. We therefore set $\mu=1$. The predicted lump solution $u_n$ is illustrated in Fig.~\ref{predictedU}(b) via the dependent variable transformations \eqref{un-rs}. We omit its explicit expression here, as it is rather lengthy. The exact solution near the triple root $v=0$ with $A=1000$ is shown in Fig.~\ref{predictedU}(a), while the error between the predicted and exact lump solutions is depicted in Fig.~\ref{predictedU}(c).

\begin{figure}
\begin{center}
\begin{tabular}{ccc}
\includegraphics[height=0.220\textwidth,angle=0]{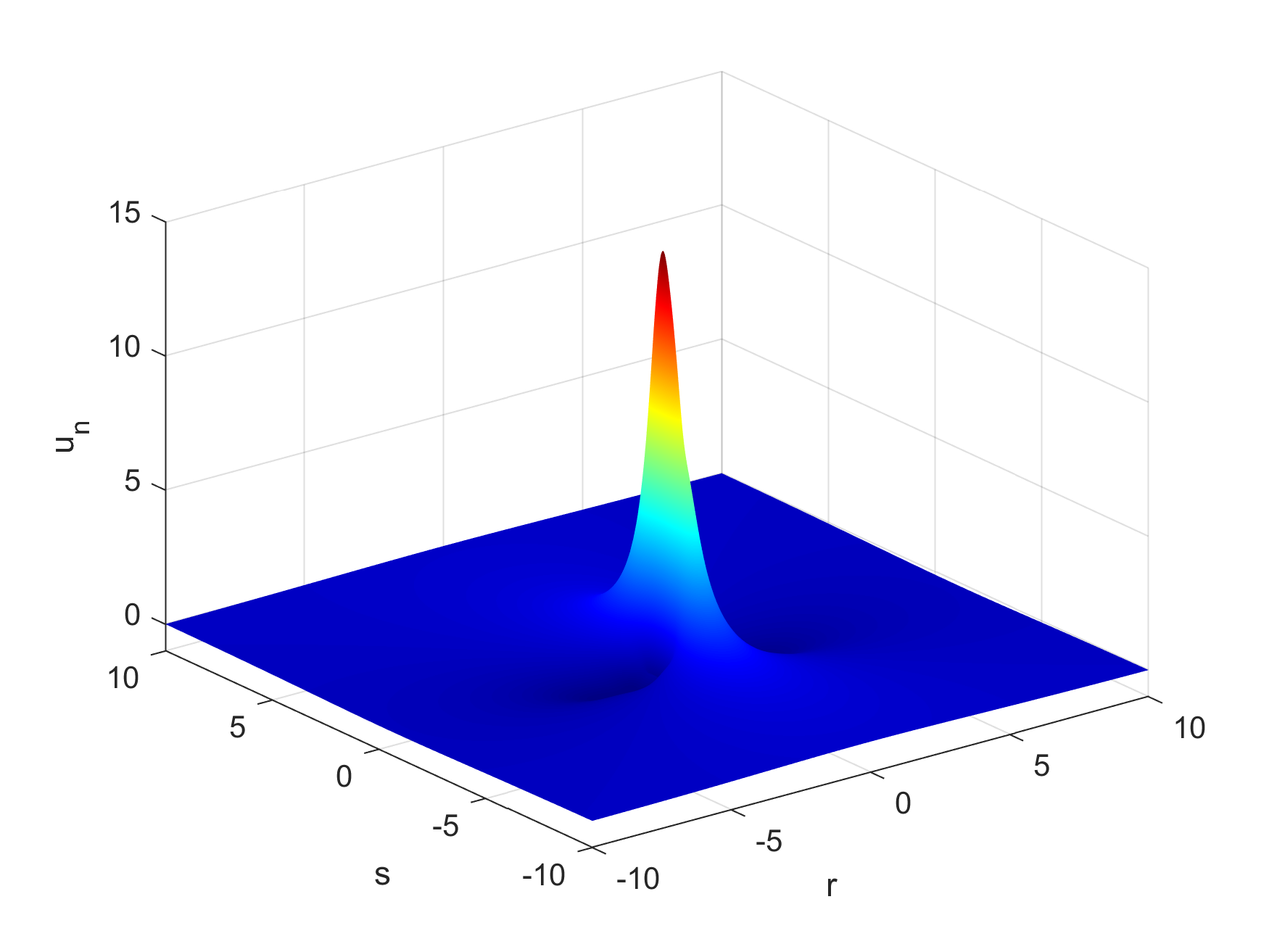} &
\includegraphics[height=0.220\textwidth,angle=0]{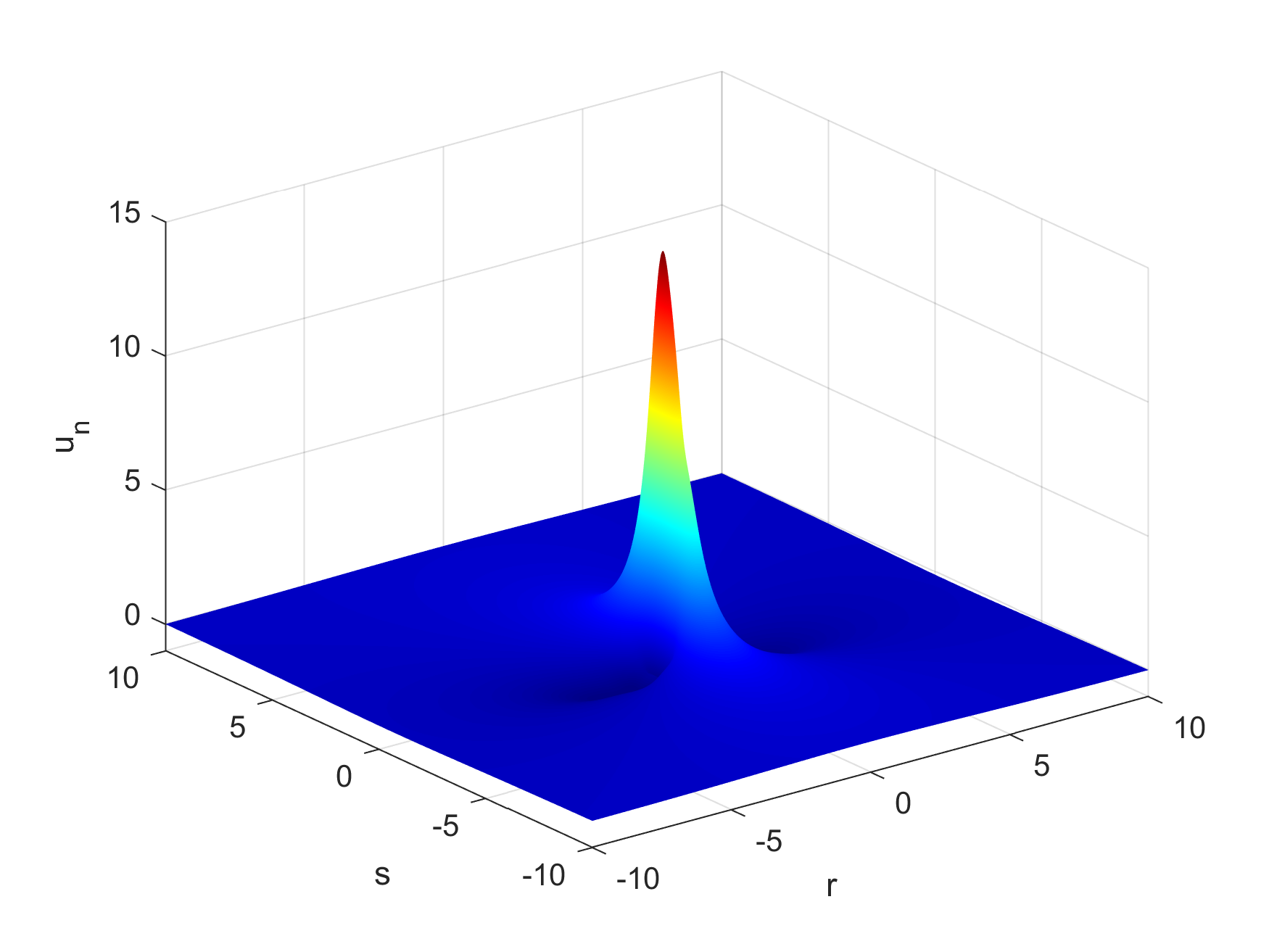} &
\includegraphics[height=0.220\textwidth,angle=0]{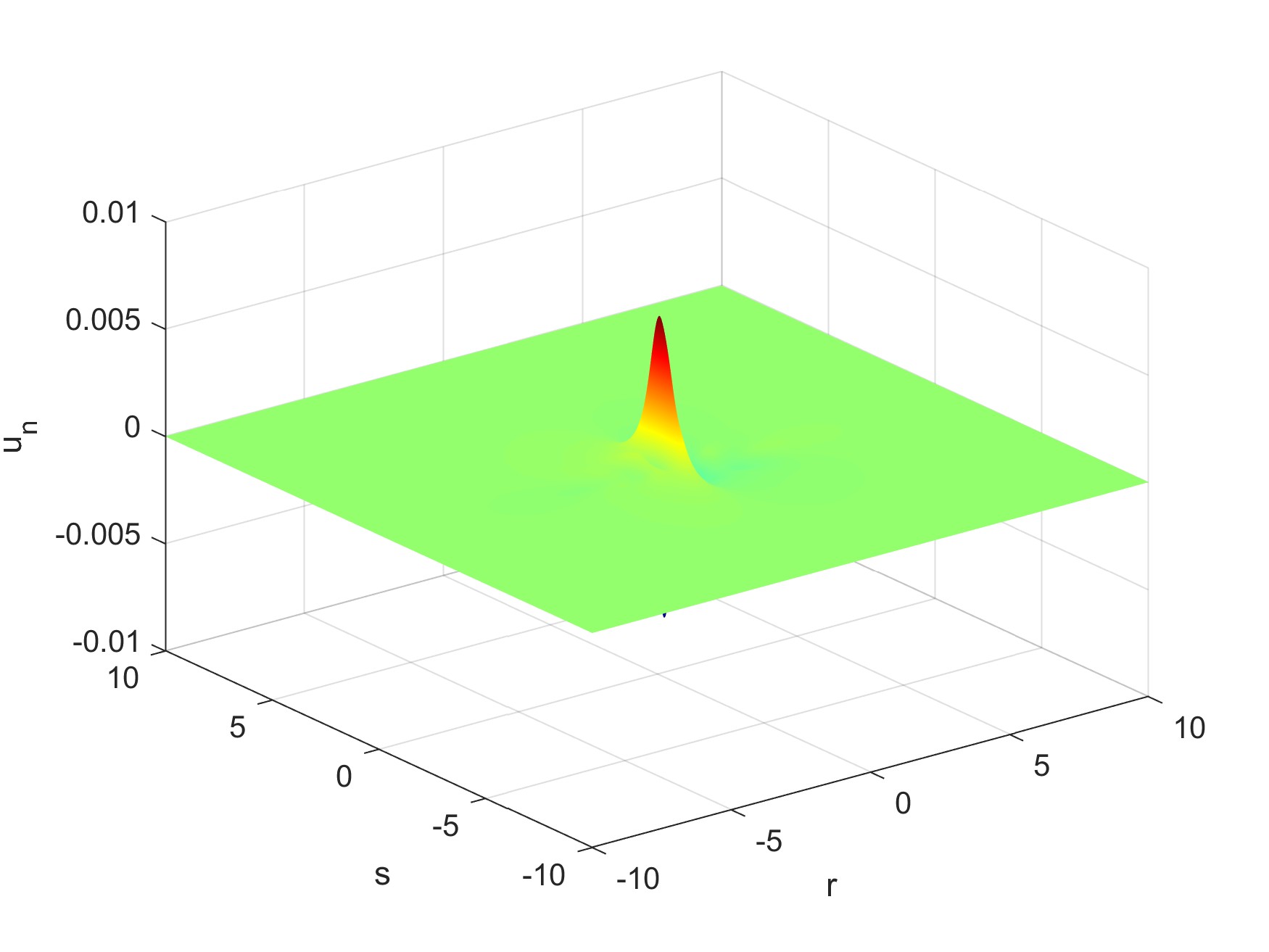} \\
(a) True lump solution  & \quad  (b) Predicted lump solution & \quad (c) Error
\end{tabular}
\end{center}
\caption{
The lump solution $u_n$ near the root $v=0$ of multiplicity six with $A=1000$, as shown in Fig.~\ref{fig11}(a).}\label{predictedU41}
\end{figure}

\begin{figure}
\begin{center}
\begin{tabular}{ccc}
\includegraphics[height=0.220\textwidth,angle=0]{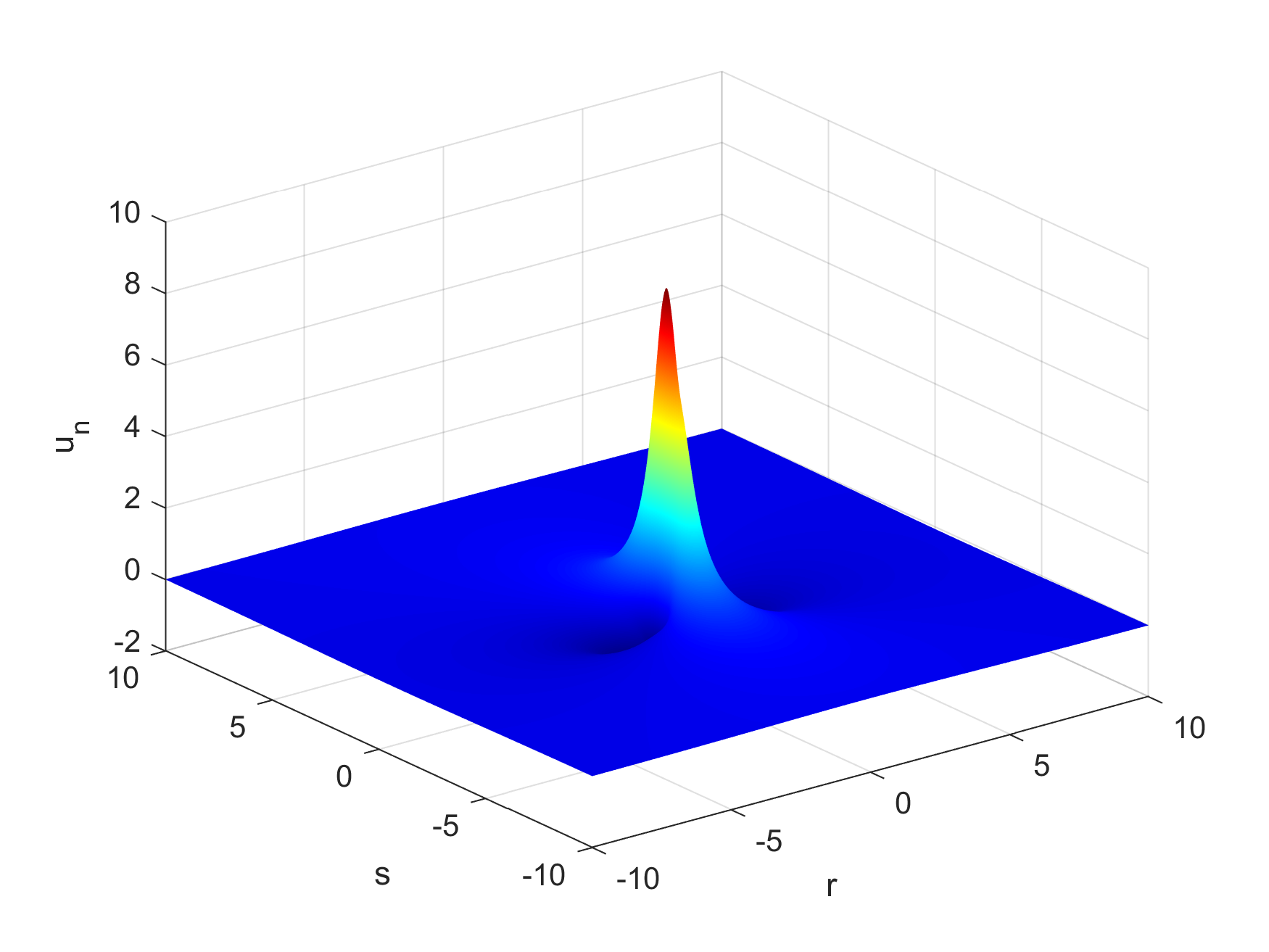} &
\includegraphics[height=0.220\textwidth,angle=0]{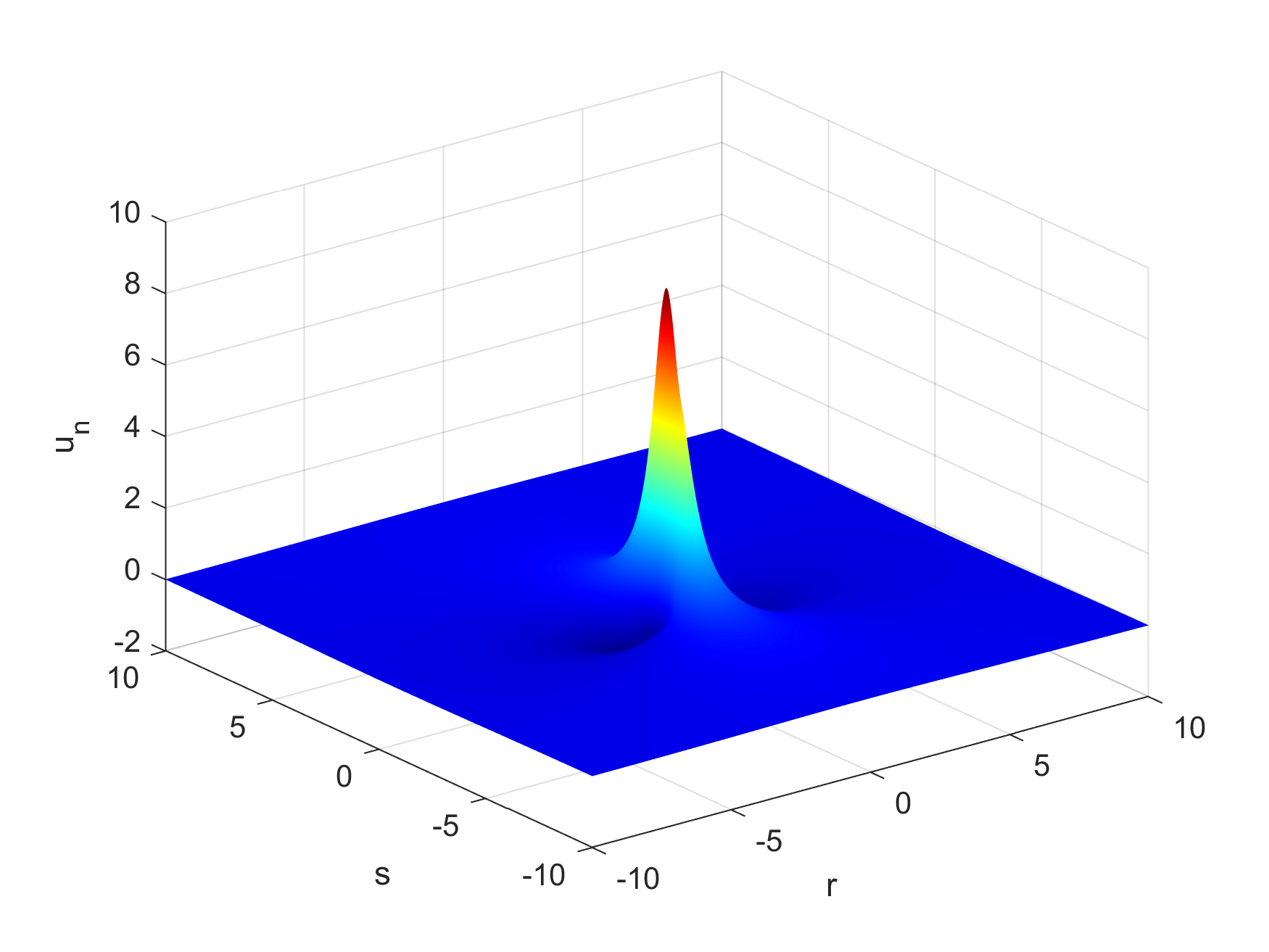} &
\includegraphics[height=0.220\textwidth,angle=0]{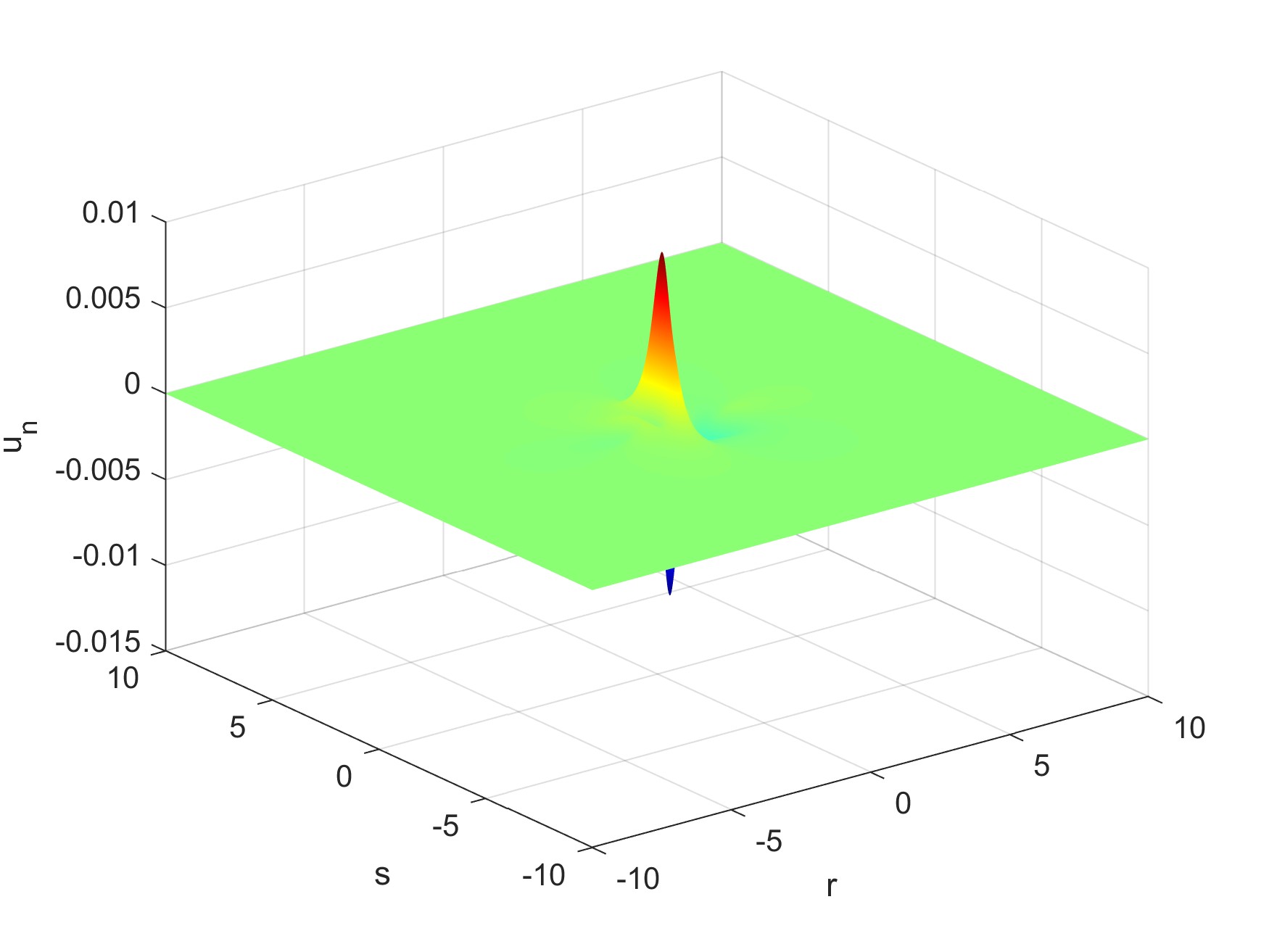} \\
(a) True lump solution  & \quad  (b) Predicted lump solution & \quad (c) Error
\end{tabular}
\end{center}
\caption{
The lump solution $u_n$ near the triple root $v=0$ with $A=1000$, as shown in Fig.~\ref{fig11}(b).}\label{predictedU42}
\end{figure}

For the $N$-th order Umemura polynomial $U_N(v,\mu)$, we state the following proposition.
\begin{prop}\label{prop2}
Let $\mu \in \mathbb{Z}$. Then for all $N > |\mu|$, with $N \ge 1$:
\begin{enumerate}
    \item[(a)] for $U_N(v; \mu)$, $v = 0$ is a root of order $\frac{1}{2}(N - |\mu|)(N - |\mu| + 1)$;
    \item[(b)] $U_N(v; \mu)$ is a monic polynomial of degree $\frac{1}{2}N(N + 1)$;
    \item[(c)] all other roots of $U_N(v; \mu)$ are simple.
\end{enumerate}
\end{prop}
The proof of Proposition \ref{prop2} is omitted here, as it can be found in \cite{Clarkson2023}. Proposition~\ref{prop2} and \eqref{xellA} together show that, for $\lambda=(N,N-1,\cdots,1)$ with $\mu\in\mathbb{Z}$ and $N-1>|\mu|$, the lump solution corresponding to the $k$-fold root $v=0$ is, in the limit $A\to\infty$, governed by those terms in $\tau_n$ exceeding $O(|A|^{K-k-1})$, where $K=\frac{1}{2}N(N+1)$ and $k=\frac{1}{2}(N - |\mu|)(N - |\mu| + 1)$. For instance, the predicted lump solutions corresponding to Fig.~\ref{fig11}(a) and (b) are presented, together with the error between the predicted and exact solutions, as shown in Fig.~\ref{predictedU41} and \ref{predictedU42}.


Analogously to the Umemura case, the symmetric function $W_{\lambda}(\hat{\mathbf{x}})$ can also reduce to the Adler-Moser polynomial, which governs the centers of a second family of lump patterns. To this end, we generalize \eqref{hatal} as
\begin{align}\label{AMhata}
    \hat{a}_{2\ell+1}=\kappa_\ell A^{2\ell+1},(\ell=1,2,\cdots),\quad \hat{a}_1=0,
\end{align}
with $\kappa_\ell$ arbitrary constants. Under this parametrization, the peak distribution of the lump solutions is determined by the roots of the Adler-Moser polynomials.

\begin{figure}
\begin{center}
\begin{tabular}{ccc}
\includegraphics[height=0.220\textwidth,angle=0]{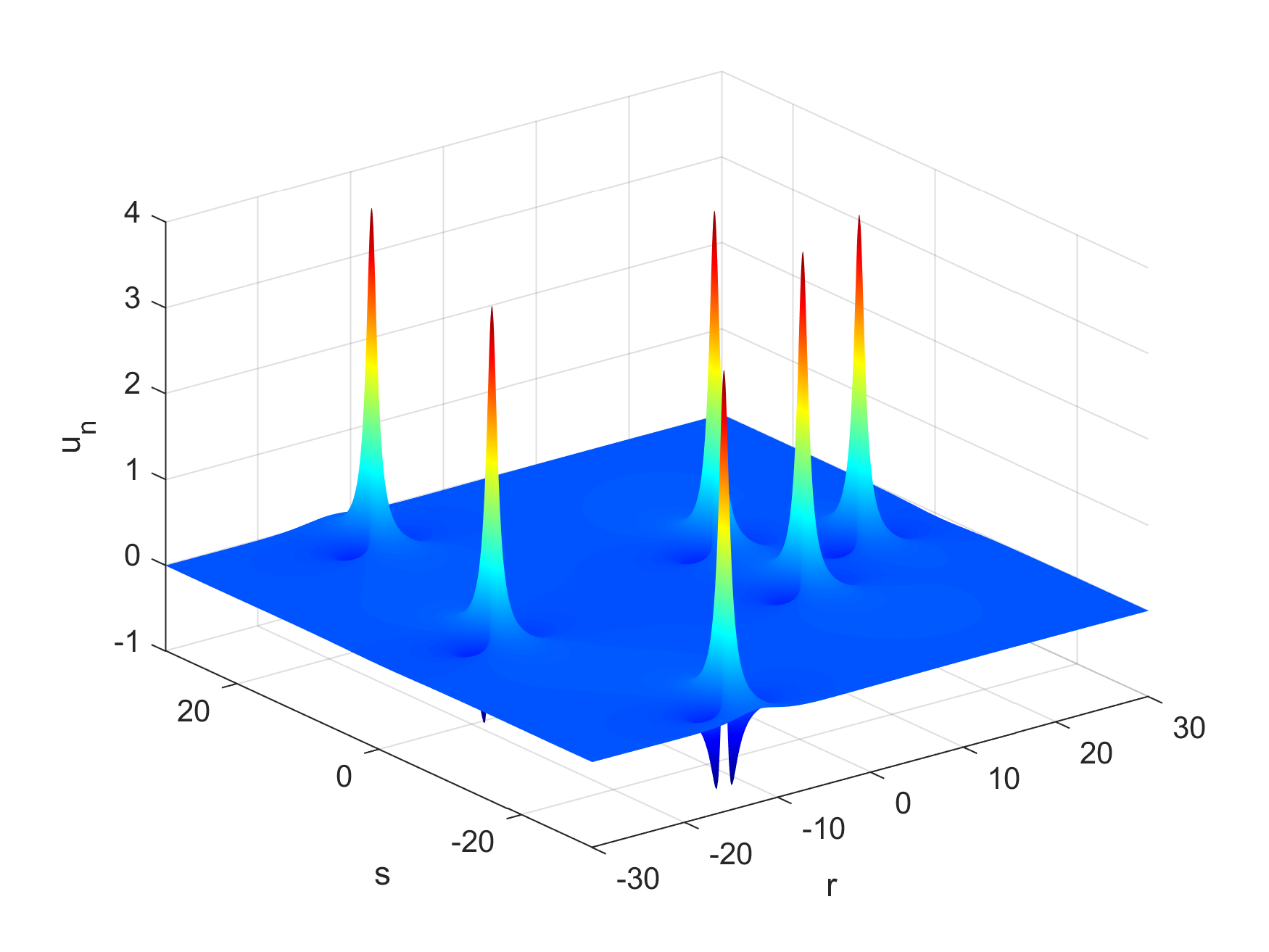} &
\includegraphics[height=0.220\textwidth,angle=0]{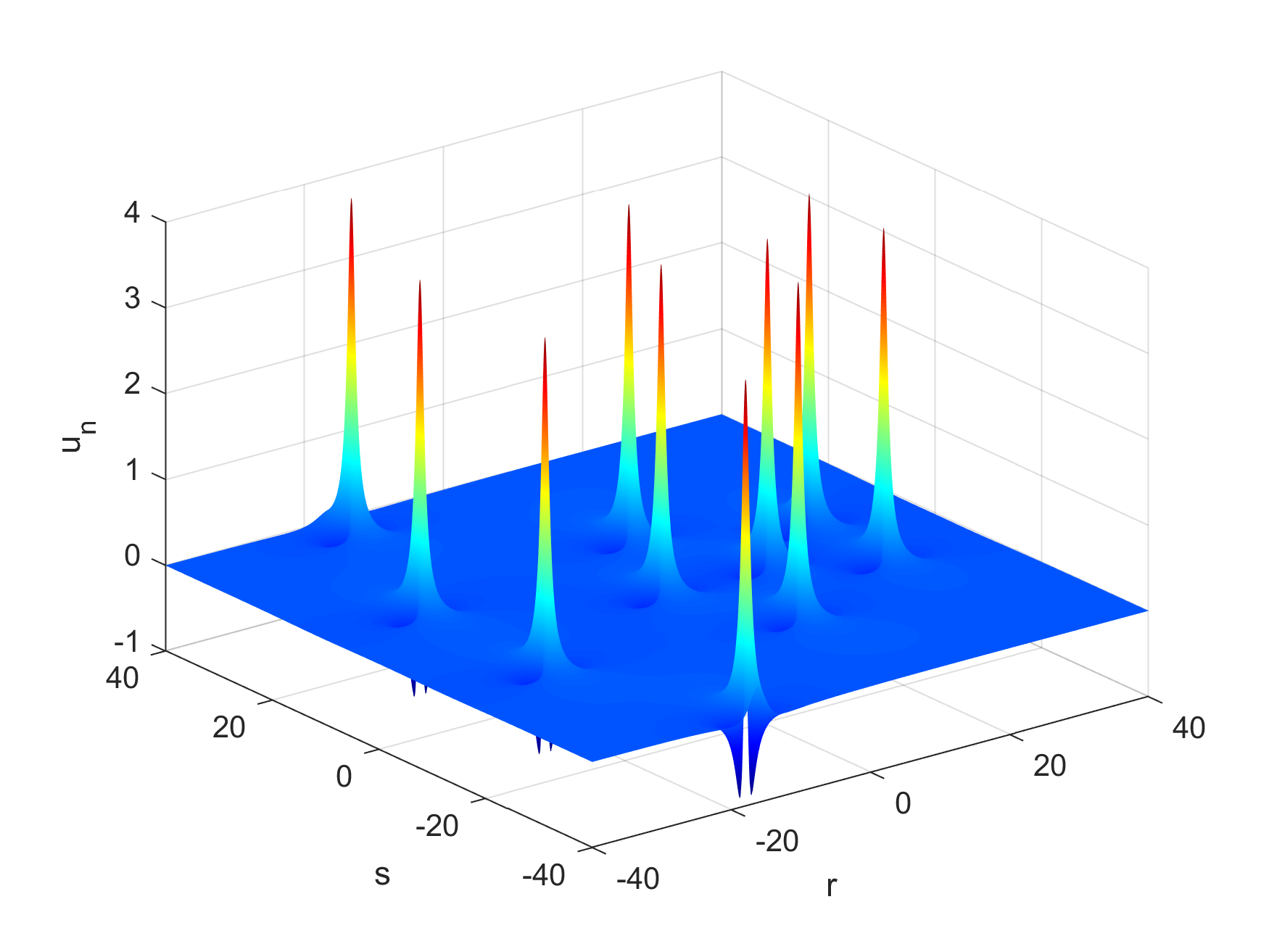} &
\includegraphics[height=0.220\textwidth,angle=0]{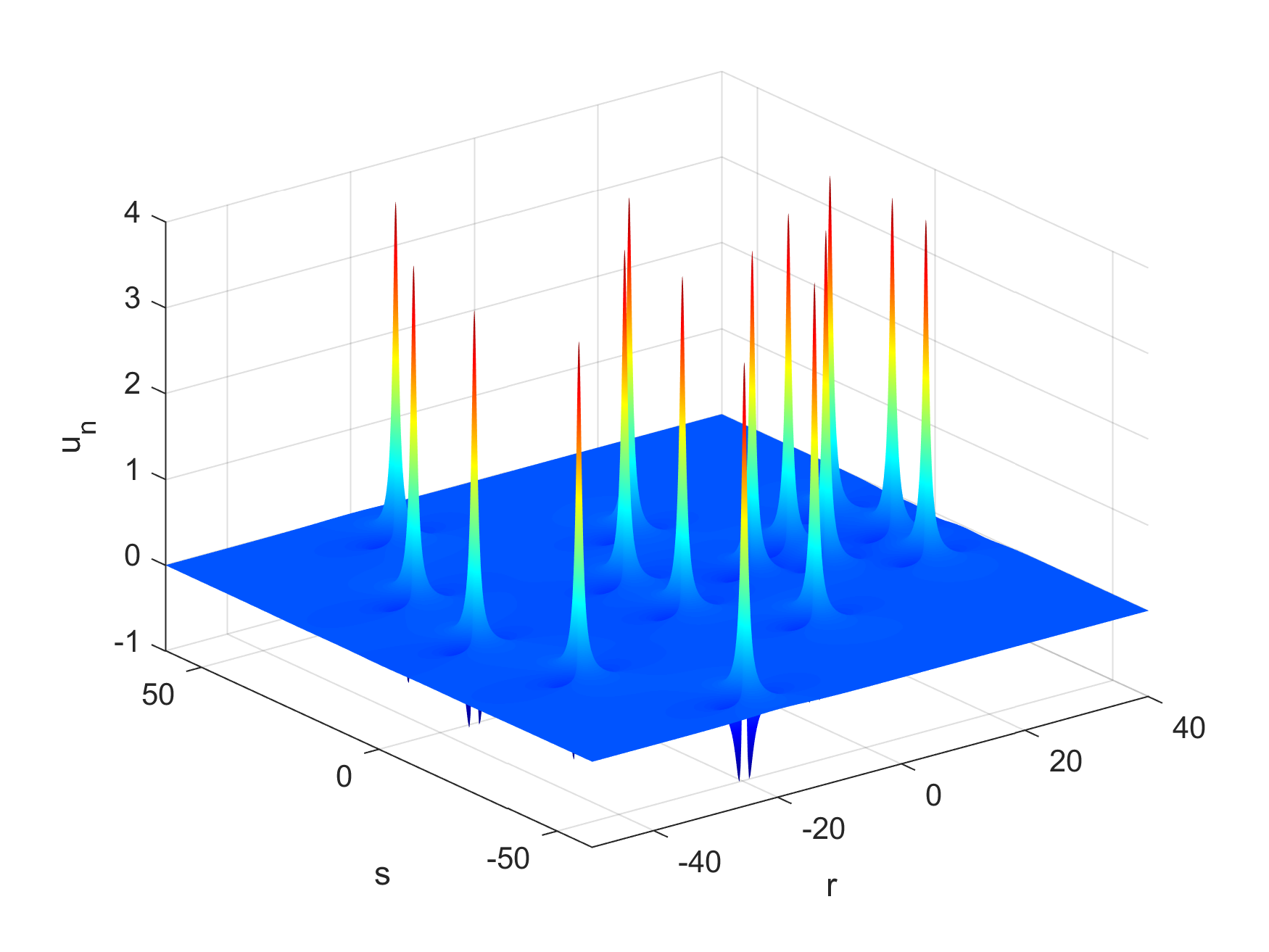} \\
(a) $N=3$  & \quad  (b) $N=4$ & \quad (c) $N=5$
\end{tabular}
\end{center}
\caption{
Higher-order lump solution $u_n$ with the parameters: $\alpha=1$, $\beta=2$, $t=0$, $A=10$ and $\kappa_i=1$, $i=1,2,3,4$.}\label{fig12}
\end{figure}

\begin{figure}
\begin{center}
\begin{tabular}{ccc}
\includegraphics[height=0.220\textwidth,angle=0]{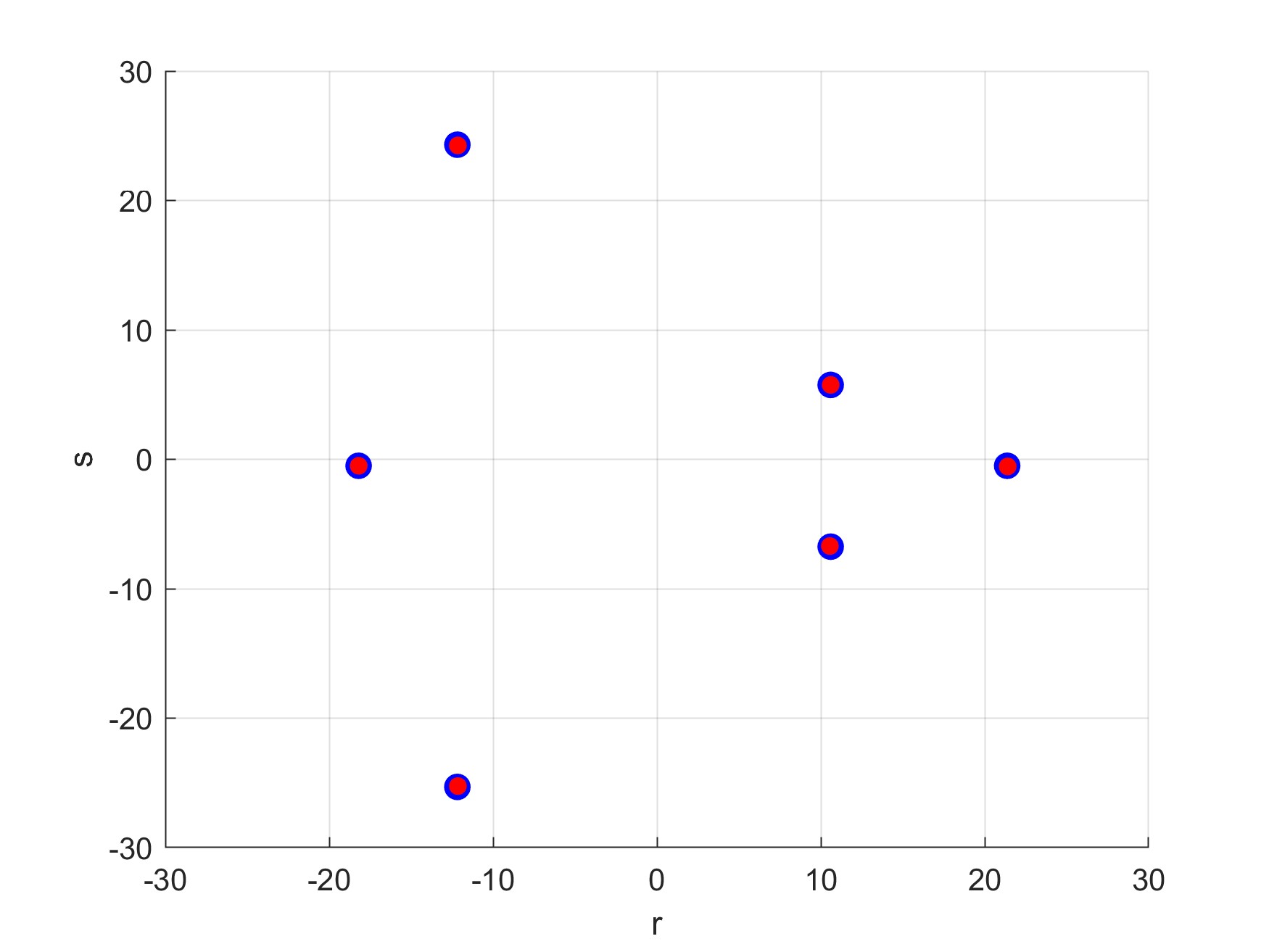} &
\includegraphics[height=0.220\textwidth,angle=0]{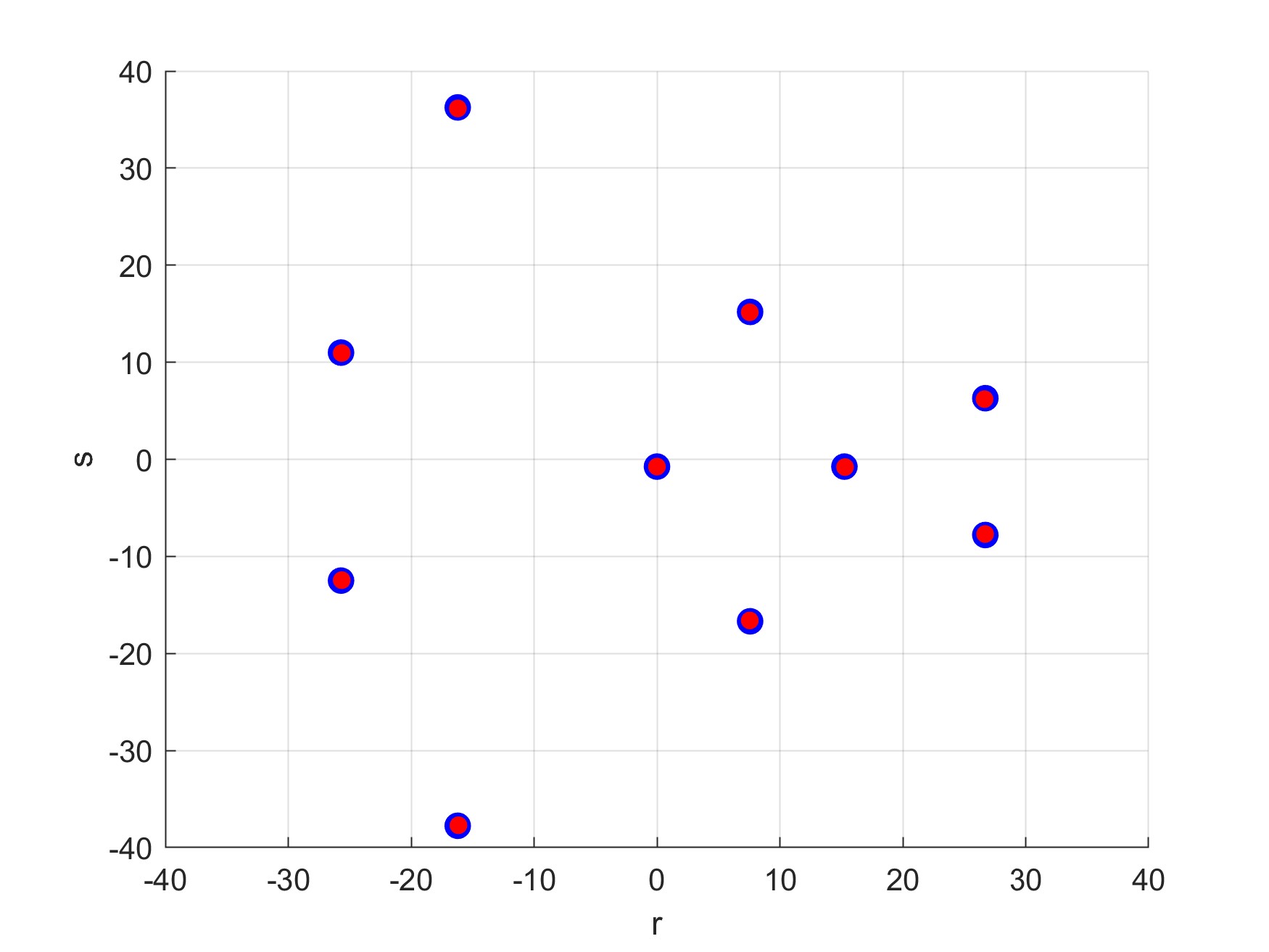} &
\includegraphics[height=0.220\textwidth,angle=0]{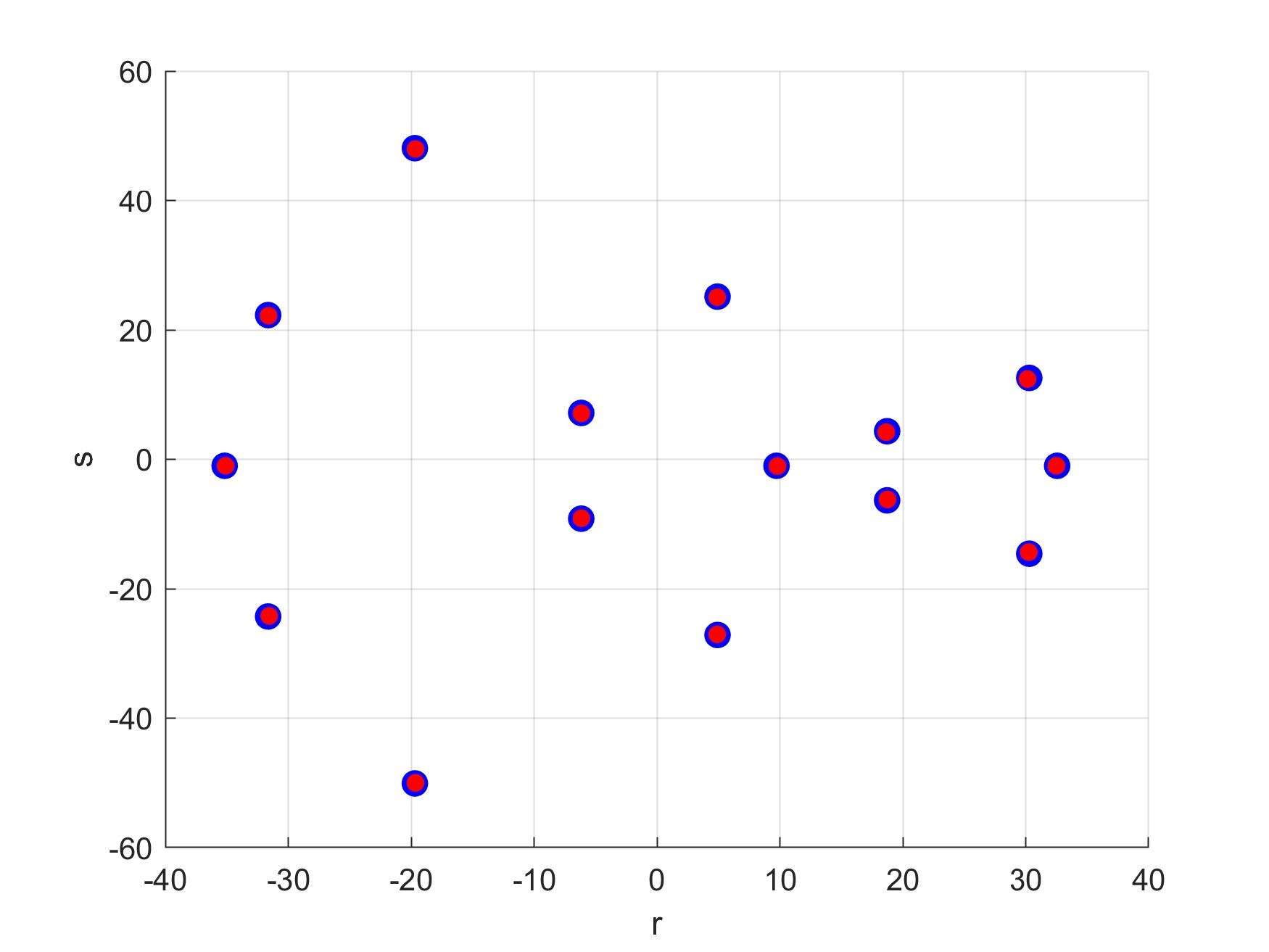} \\
(a) $N=3$  & \quad  (b) $N=4$ & \quad (c) $N=5$
\end{tabular}
\end{center}
\caption{
Center locations of the higher-order lump solution in Fig. \ref{fig12}. Red dots: theoretical predictions from the roots of $\Theta_N(v,\boldsymbol{\kappa})= 0$. Blue dots: exact center locations obtained numerically from the solution $u_n$.}\label{point-AM-1}
\end{figure}

\begin{figure}
\begin{center}
\begin{tabular}{ccc}
\includegraphics[height=0.220\textwidth,angle=0]{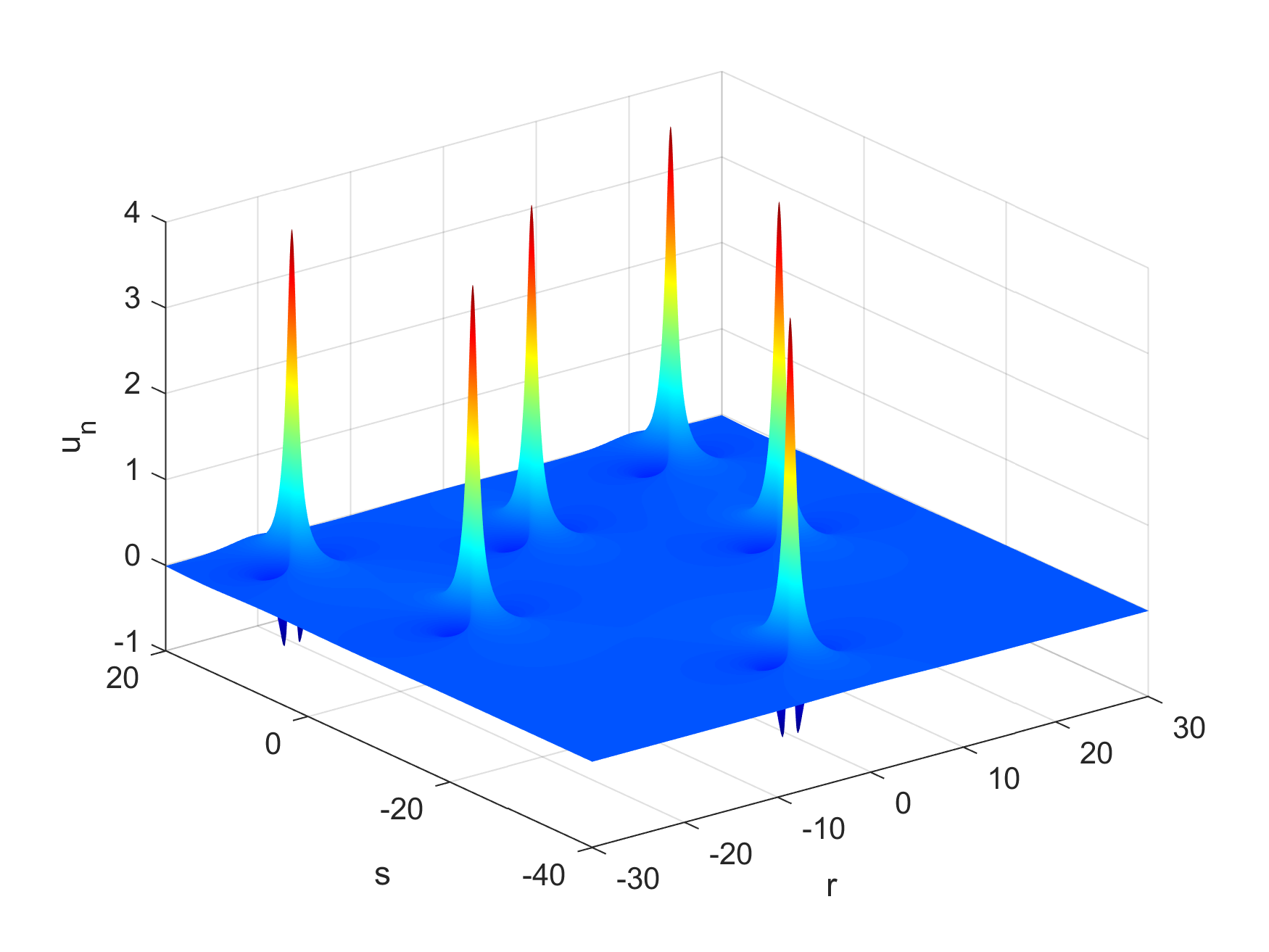} &
\includegraphics[height=0.220\textwidth,angle=0]{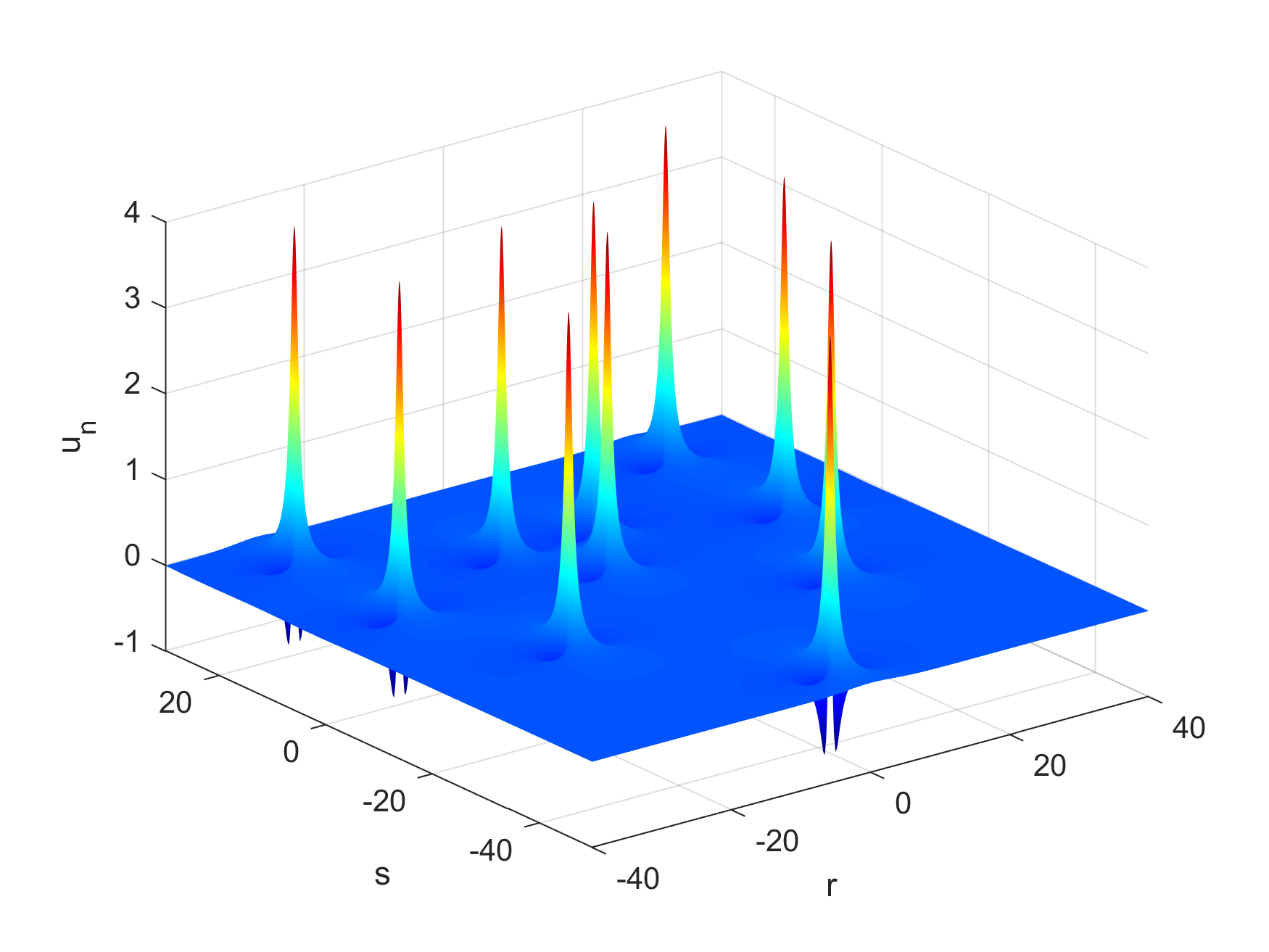} &
\includegraphics[height=0.220\textwidth,angle=0]{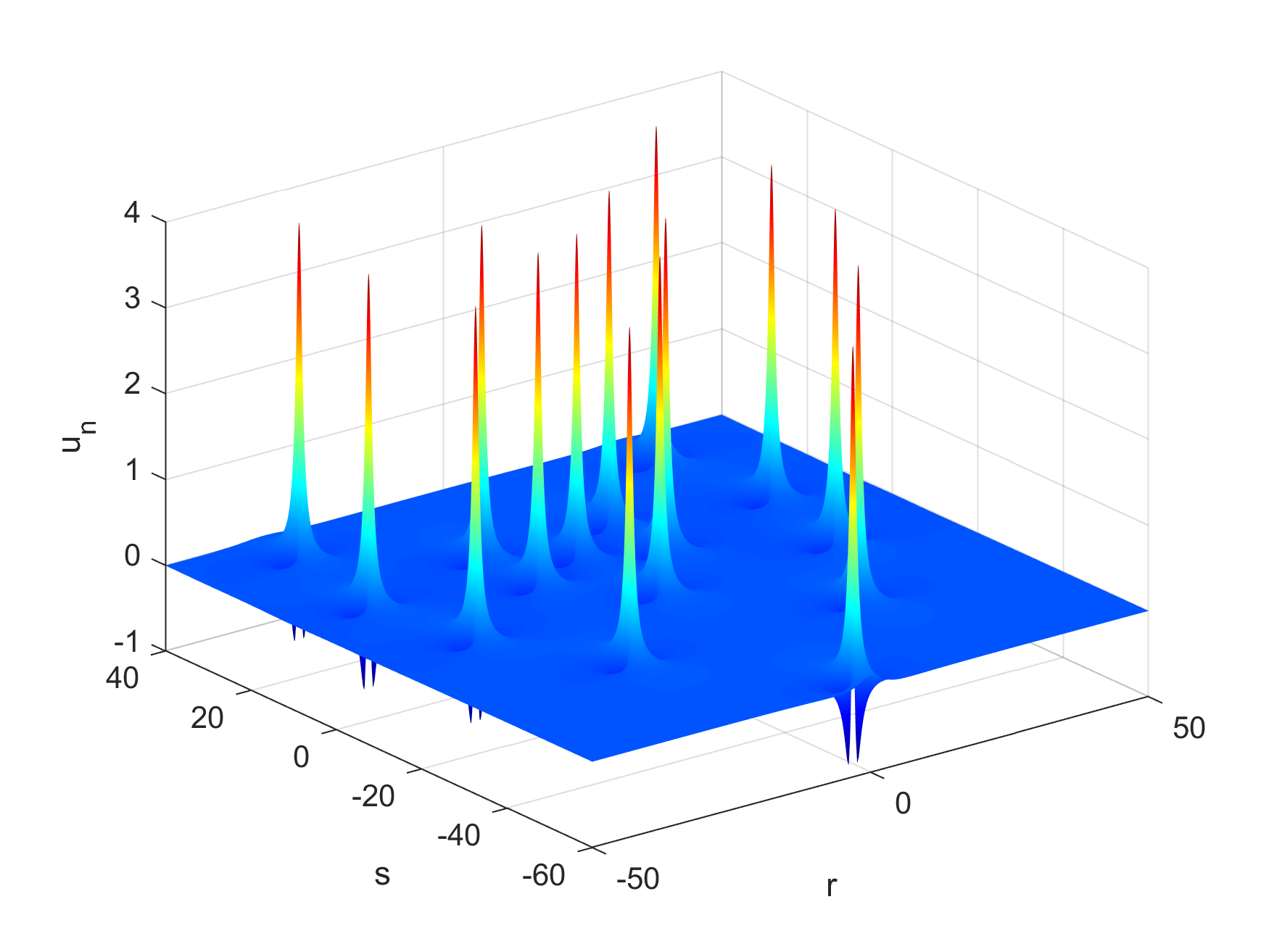} \\
(a) $N=3$  & \quad  (b) $N=4$ & \quad (c) $N=5$
\end{tabular}
\end{center}
\caption{
Higher-order lump solution $u_n$ with the parameters: $\alpha=1$, $\beta=2$, $t=0$, $A=10$ and $\kappa_i=\I$, $i=1,2,3,4$.}\label{fig13}
\end{figure}

\begin{figure}
\begin{center}
\begin{tabular}{ccc}
\includegraphics[height=0.220\textwidth,angle=0]{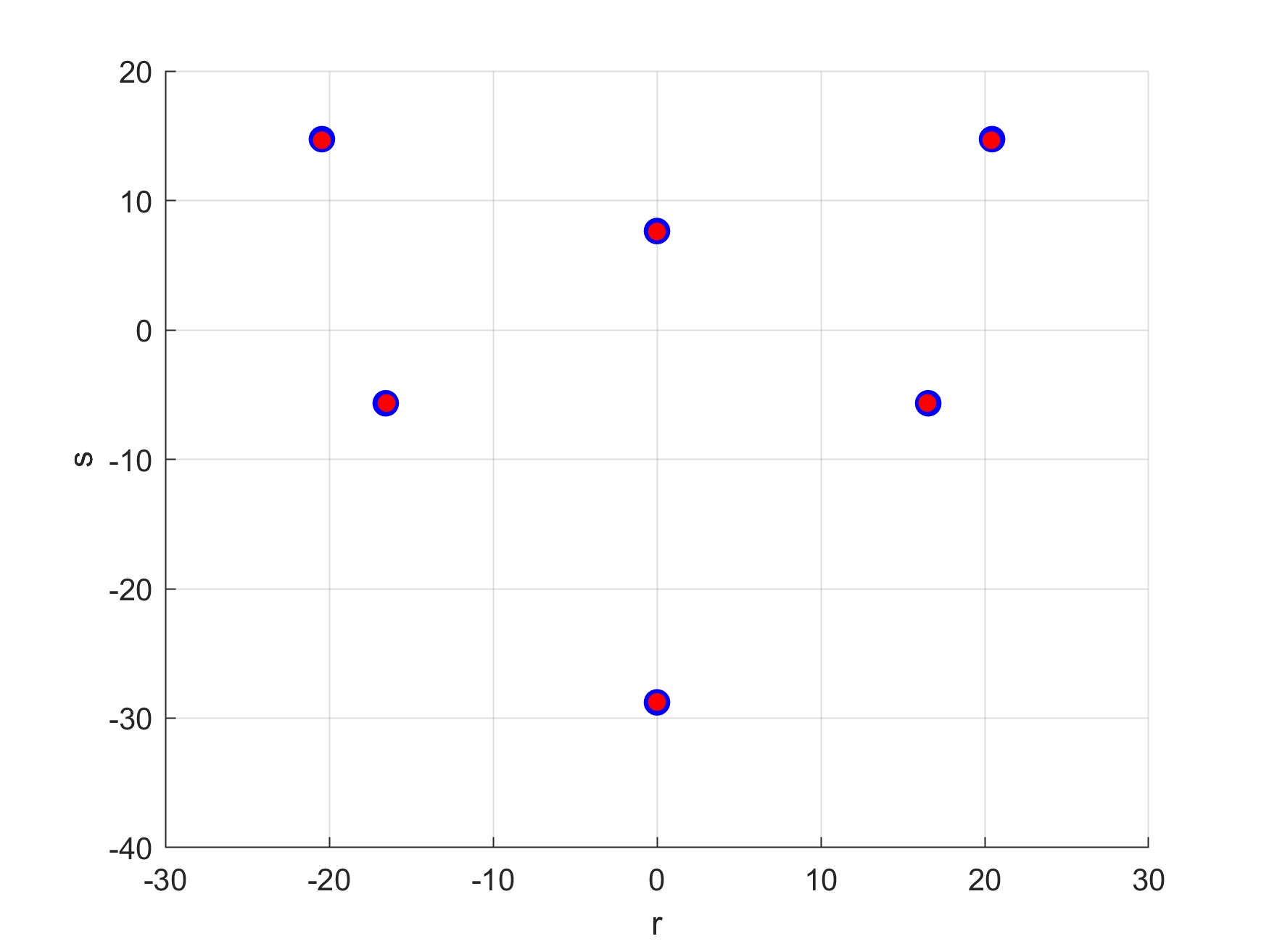} &
\includegraphics[height=0.220\textwidth,angle=0]{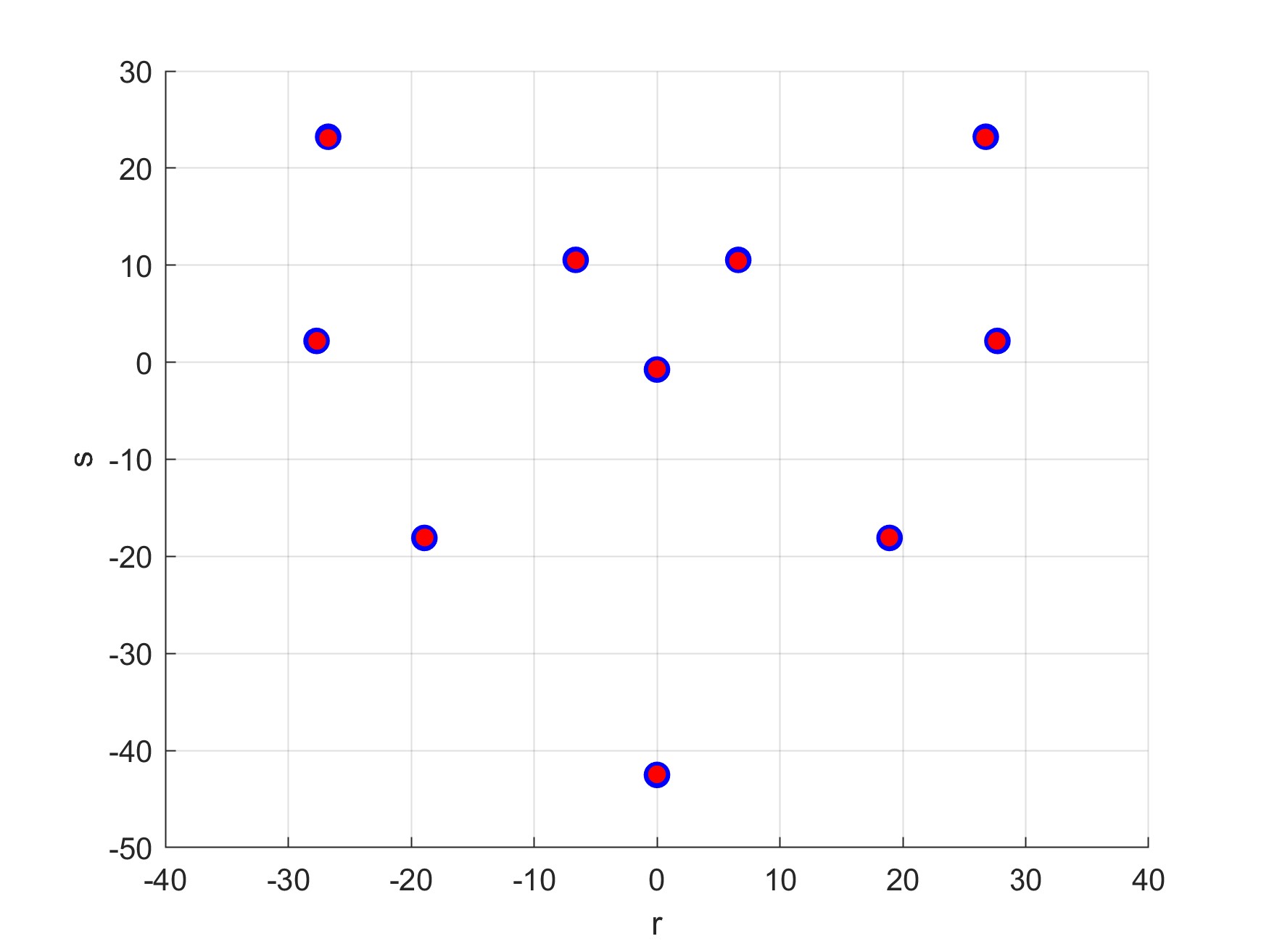} &
\includegraphics[height=0.220\textwidth,angle=0]{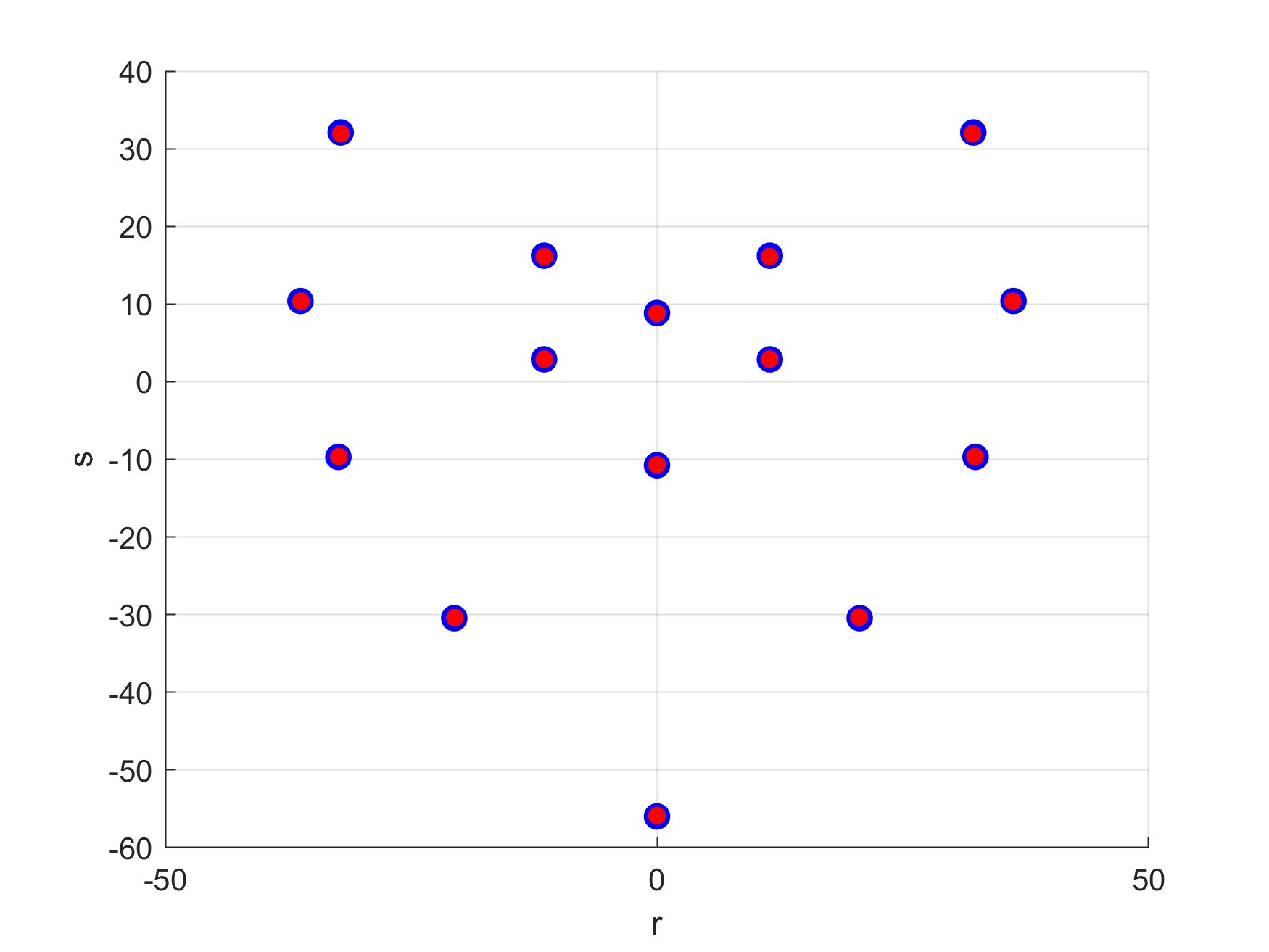} \\
(a) $N=3$  & \quad  (b) $N=4$ & \quad (c) $N=5$
\end{tabular}
\end{center}
\caption{
Center locations of the higher-order lump solution in Fig. \ref{fig13}. Red dots: theoretical predictions from the roots of $\Theta_N(v,\boldsymbol{\kappa})= 0$. Blue dots: exact center locations obtained numerically from the solution $u_n$.}\label{point-AM-i}
\end{figure}

\begin{rmk}
    The Adler-Moser polynomial is given by \cite{Clarkson2009}
    \begin{align*}
        \Theta_N(z,\boldsymbol{\kappa})=c_N\left|
    \begin{array}{cccc}
        \theta_1(z,\boldsymbol{\kappa}) & \theta_0(z,\boldsymbol{\kappa}) & \cdots & \theta_{2-N}(z,\boldsymbol{\kappa}) \\
        \theta_3(z,\boldsymbol{\kappa}) & \theta_2(z,\boldsymbol{\kappa}) & \cdots & \theta_{4-N}(z,\boldsymbol{\kappa}) \\
        \vdots & \vdots & \vdots & \vdots \\
        \theta_{2N-1}(z,\boldsymbol{\kappa}) & \theta_{2N-2}(z,\boldsymbol{\kappa}) & \cdots & \theta_{N}(z,\boldsymbol{\kappa}) \\
    \end{array}\right|,
    \end{align*}
    where $c_N=\prod_{j=1}^N(2j+1)^{N-j}$, and $\theta_k(z,\boldsymbol{\kappa})$ is defined by the generating function
    \begin{align*}
        \sum_{k=0}^\infty \theta_k(z,\kappa)\epsilon^k=\exp\left(z\epsilon+\sum_{j=1}^{\infty}\kappa_j\epsilon^{2j+1}\right),
    \end{align*}
    with $\theta_k(z,\boldsymbol{\kappa})=0$ for $k<0$, $\kappa=(\kappa_1,\kappa_2,\cdots)$. The first Adler-Moser polynomials are
    \begin{equation*}
        \begin{aligned}
        \Theta_2(z,\boldsymbol{\kappa}) &= z^3 - 3\kappa_1,\\
        \Theta_3(z,\boldsymbol{\kappa}) &= z^6 - 15\kappa_1 z^3 + 45\kappa_2 z - 45\kappa_1^2,\\
        \Theta_4(z,\boldsymbol{\kappa}) &= z^{10} - 45\kappa_1 z^7 + 315\kappa_2 z^5 - 1575\kappa_3 z^3 + 4725\kappa_1\kappa_2 z^2 - 4725\kappa_1^3 z + 4725(\kappa_1\kappa_3-\kappa_2^2),\\
        \Theta_5(z,\boldsymbol{\kappa}) &= z^{15}-105\kappa_{1}z^{12}+1260\kappa_{2}z^{10}+1575\kappa_{1}^{2}z^{9}-14175\kappa_{3}z^{8}+14175\kappa_{1}\kappa_{2}z^{7}-33075(\kappa_{1}^{3}-3\kappa_{4})z^{6}\\
        &\quad -297675(\kappa_{2}^{2}+\kappa_{1}\kappa_{3})z^{5}+1488375\kappa_{1}^{2}\kappa_{2}z^{4}-496125(2\kappa_{1}^{4}-3\kappa_{2}\kappa_{3}+3\kappa_{1}\kappa_{4})z^{3}\\
        &\quad +4465125\kappa_{1}(\kappa_{1}\kappa_{3}-\kappa_{2}^{2})z^{2}-1488375(\kappa_{1}^{3}\kappa_{2}+3\kappa_{3}^{2}-3\kappa_{2}\kappa_{4})z\\
        &\quad +1488375(\kappa_{1}^{5}-3\kappa_{2}^{3}+6\kappa_{1}\kappa_{2}\kappa_{3}-3\kappa_{1}^{2}\kappa_{4}).
        \end{aligned}
    \end{equation*}
\end{rmk}
 Similarly, for $\lambda=(N,N-1,\ldots,1)\vdash K$, take $t=0$ and let the
	parameters be as in \eqref{AMhata}. Then, as $|A|\to\infty$ with
	$v:=\hat{x}_1/A=O(1)$,
	\begin{equation*}
		\frac{\hat{x}_1}{A}=v,\qquad
		\frac{x_{2j+1}}{A^{2j+1}}=\kappa_j+O(|A|^{-2j}),
		\qquad j=1,\ldots,N-1 .
	\end{equation*}
	Comparing the resulting expansion of $W_\lambda(\hat{\mathbf{x}})$ with the one
	in Remark~4 and using \eqref{W-homogeneity}, we obtain
	\begin{equation}
		W_\lambda(\hat{\mathbf{x}})
		=\frac{A^K}{c_N}\Theta_N(v,\boldsymbol{\kappa})
		+O(|A|^{K-2}).
	\end{equation}
	Since $\Theta_N$ is of degree $K$ in $v$, the roots of
	$\Theta_N(v,\boldsymbol{\kappa})=0$ give the asymptotic positions of the
	individual lumps, and hence determine the lump configuration.
For instance, by choosing $\kappa_j=1$ and $\kappa_j=\I$ $(j=1,2,3,4)$, we obtain the connection between the peak distribution of the higher-order lump solution and the zeros of the Adler-Moser polynomials, as shown in Fig.~\ref{fig12}-\ref{point-AM-i}, where all zeros of the Adler-Moser polynomials are simple, so each zero corresponds to a first-order lump in its neighborhood. As a concrete example, we take $N=3$ and $\kappa=(1,1)$. Then the symmetric function $W_{(3,2,1)}(\hat{\mathbf{x}})$ takes the form
\begin{align*}
    W_{(3,2,1)}(\hat{\mathbf{x}})&=\frac{1}{45}\hat{x}_1^6-\frac{1}{3}\hat{x}_1^3x_3-x_3^2+\hat{x}_1x_5\\
    &=\frac{A^6}{45}(v^6-15v^3+45v-45)+O(|A|^4),
\end{align*}
where $v=\frac{w}{A}$ and $w=r+\I s+(N-1)s_1$. In this case, the symmetric function $W_{(3,2,1)}(\hat{\mathbf{x}})$ reduces to the third-order Adler-Moser polynomial $\Theta_3(z,\kappa)$, which has six zeros, each corresponding to one lump, as shown in Fig.~\ref{fig12}(a).

\subsection{$\lambda$ as a non-staircase partition}
\begin{figure}
\begin{center}
\begin{tabular}{ccc}
\includegraphics[height=0.250\textwidth,angle=0]{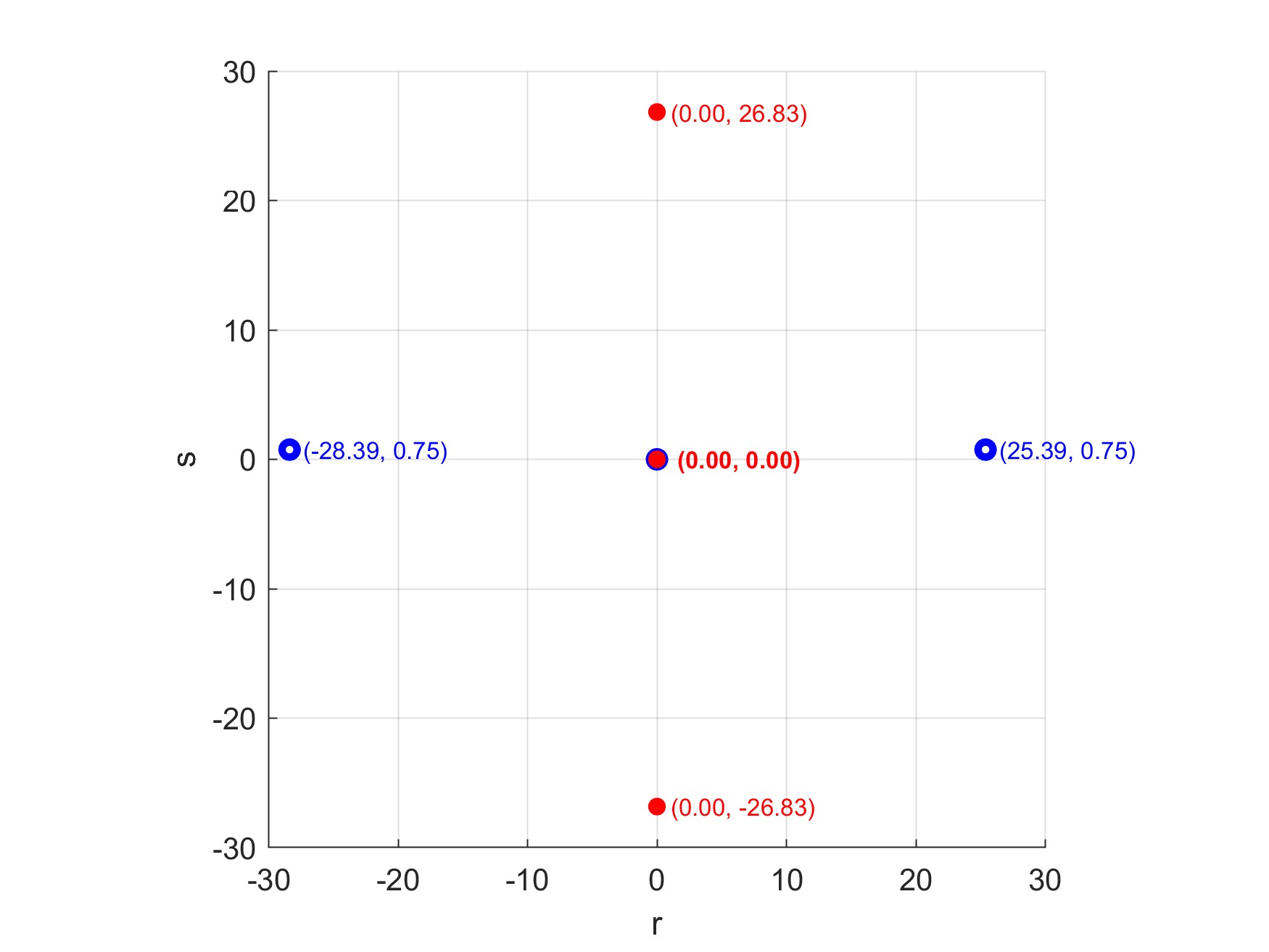} &
\includegraphics[height=0.250\textwidth,angle=0]{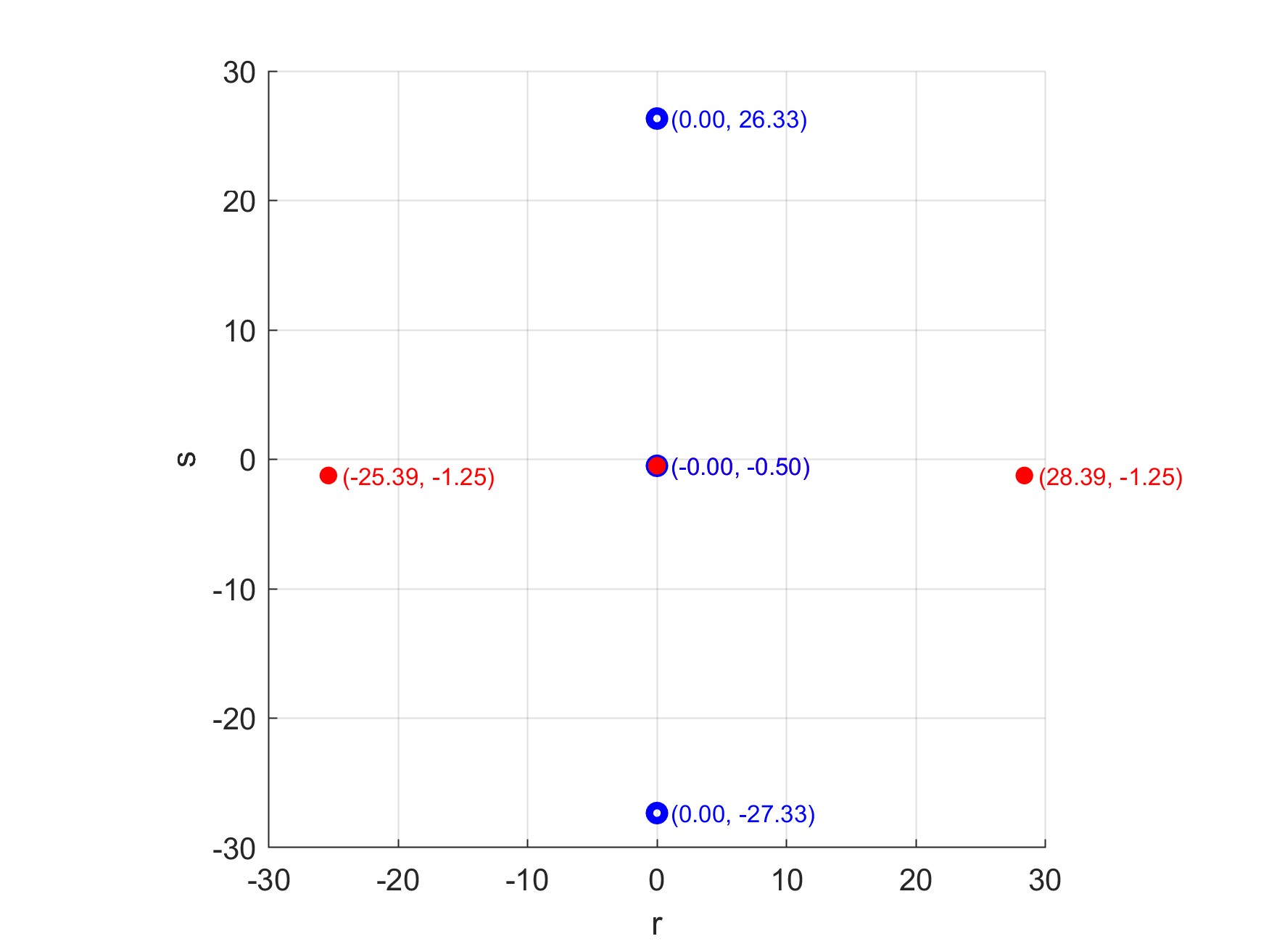} \\
(a) Predicted location corresponding to Fig. \ref{fig5-6}(a)  & \quad  (b) Predicted location corresponding to Fig. \ref{fig5-6}(b)
\end{tabular}
\end{center}
\caption{
Predicted peak locations of 3-lump solution $u_n$ with $t=\pm 300$. Red dots denote the peak locations at $t=300$, and blue circles denote those at $t=-300$.}\label{predicted-fig5-6}
\end{figure}

When $\lambda$ is a non-staircase partition, the symmetric function $W_\lambda(\hat{\mathbf{x}})$ depends on $x_2$ and hence admits the asymptotic form
\begin{align}\label{x2}
    x_2=\frac{\beta}{\alpha^2+\beta^2}t+\frac{\beta-\alpha\I}{2\beta}r=\frac{\beta}{\alpha^2+\beta^2}t+\frac{\beta-\alpha\I}{4\beta}(x_1+x_1^*),
\end{align}
for $\hat{a}_l=0$ and $|t|\to\infty$. By the properties of Schur polynomials and symmetric functions, one obtains
\begin{align}
    \partial_{x_{2}}W_\lambda(\hat{\mathbf{x}})=\sum_{\ell=1}^N\left|\begin{array}{cccccc}
        S_{k_1}(\hat{\mathbf{x}}) & \cdots & S_{k_\ell-2}(\hat{\mathbf{x}}) & \cdots & S_{k_N}(\hat{\mathbf{x}}) \\[1mm]
        S_{k_1-1}(\hat{\mathbf{x}}) & \cdots & S_{k_\ell-1-2}(\hat{\mathbf{x}}) & \cdots & S_{k_N-1}(\hat{\mathbf{x}}) \\
        \vdots &  & \vdots & & \vdots\\
        S_{k_1-N+1}(\hat{\mathbf{x}}) & \cdots & S_{k_\ell-N-1}(\hat{\mathbf{x}}) & \cdots & S_{k_N-N+1}(\hat{\mathbf{x}})
    \end{array}\right|.
\end{align}
Let
\begin{align}
    W_\lambda(\hat{\mathbf{x}})=\delta\left|\begin{array}{cccccc}
        S_{k_{h_1}}(\hat{\mathbf{x}}) & \cdots & S_{k_{h_d}}(\hat{\mathbf{x}}) & S_{k_{g_1}}(\hat{\mathbf{x}}) & \cdots & S_{k_{g_l}}(\hat{\mathbf{x}}) \\[1mm]
        S_{k_{h_1}-1}(\hat{\mathbf{x}}) & \cdots & S_{k_{h_d}-1}(\hat{\mathbf{x}}) & S_{k_{g_1}-1}(\hat{\mathbf{x}}) & \cdots & S_{k_{g_l}-1}(\hat{\mathbf{x}}) \\
        \vdots &  & \vdots & & \vdots\\
        S_{k_{h_1}-N+1}(\hat{\mathbf{x}}) & \cdots & S_{k_{h_d}-N+1}(\hat{\mathbf{x}}) & S_{k_{g_1}-N+1}(\hat{\mathbf{x}}) & \cdots & S_{k_{g_l}-N+1}(\hat{\mathbf{x}})
    \end{array}\right|,
\end{align}
where $\delta\in\{1,-1\}$, and $(k_{h_1},\cdots,k_{h_d})$ and $(k_{g_1},\cdots,k_{g_l})$ collect the terms of $(k_1,\cdots,k_N)$ with odd and even indices, respectively. Without loss of generality, assume $d\ge l$ and $l\neq0$. Setting $\ell=d-l$ yields
\begin{equation}\label{Wmu}
    \begin{split}
        \partial_{x_2}^\rho W_\lambda(\hat{\mathbf{x}})&=c\left|\begin{array}{ccccccccc}
            S_0 & S_1 & S_2 & \cdots & S_{2l-1} & S_{2l+1} & \cdots & S_{2l+2\ell-3} & S_{2l+2\ell-1}\\
                & S_0 & S_1 & \cdots & S_{2l-2} & S_{2l} & \cdots & S_{2l+2\ell-4} & S_{2l+2\ell-2}\\
                &     & S_0 & \cdots & S_{2l-3} & S_{2l-1} & \cdots & S_{2l+2\ell-5} & S_{2l+2\ell-3}\\
                &     &     & \ddots & \vdots & \vdots & \vdots & \vdots & \vdots\\
                &     &     &       & S_0     & S_{2} & \cdots & S_{2\ell-2} & S_{2\ell}\\
                &     &     &       & & S_{1} & \cdots & S_{2\ell-3} & S_{2\ell-1}\\
                &     &     &       &         & \vdots & \vdots & \vdots & \vdots\\
                & & & & & S_{2l-N+3} & \cdots
& S_{2l+2\ell-N-1} & S_{2l+2\ell-N+1}\\
& & & & & S_{2l-N+2} & \cdots
& S_{2l+2\ell-N-2} & S_{2l+2\ell-N}
        \end{array}\right|\\
        &=cW_\mu(\hat{\mathbf{x}}),
    \end{split}
\end{equation}
where $c$ is a constant, $\rho=\frac{1}{2}\left(K-Q\right)$, $Q=\frac{\ell(\ell+1)}{2}$ and $\mu=(\ell,\ell-1,\cdots,1)$ is a partition of $Q$. For the case $l>d$ with $\ell=l-d-1$, the same result as in \eqref{Wmu} holds. This implied that when $|x_1|\sim |t|^{\frac{1}{3}}$, we have
\begin{align}\label{inner}
    W_{\lambda}(\hat{\mathbf{x}})=c x_2^\rho W_{\mu}(\hat{\mathbf{x}})
    +O\left(|t|^{\rho+\frac{Q-1}{3}}\right),
\end{align}
where $W_{\mu}(\hat{\mathbf{x}})$ is the Y-V polynomial in subsection \ref{staircase}. Hence, the distribution of the $Q$-lump is related to the zeros of the Y-V polynomials. We refer to  the region where  $|x_1|\sim |t|^{\frac{1}{3}}$ as the inner region. To obtain the approximate distribution of the $(K-Q)$-lump in the outer region, we set
$|x_1|\sim |t|^{\frac{1}{2}}$. Based on the property of Schur polynomials, we have
\begin{align}\label{outer}
    W_{\lambda}(\hat{\mathbf{x}})= W_{\lambda}(\hat{x}_1,x_2)
    +O(|t|^\frac{K-1}{2}).
\end{align}
Taking $W_{\lambda}(\hat{x}_1,x_2)=0$, one can obtain the $(K-Q)$-lump locations in the outer region. For instance, Section~\ref{sec3} presented the symmetric functions $W_\lambda(\hat{\mathbf{x}})$ for $\lambda=(3)$ and $\lambda=(1^3)$ in \eqref{W3} and \eqref{W111}, whose outer regions are given by $\frac{\hat{x}_1^2}{6}\pm x_2$ and whose inner region is $W_\mu(\hat{\mathbf{x}})=\hat{x}_1$. For $t=\pm 300$, the approximate peak locations are obtained and shown in Fig.~\ref{predicted-fig5-6} and Table~\ref{tab-2}. Compared with Fig.~\ref{fig5-6}, the zeros in Fig.~\ref{predicted-fig5-6} show a noticeable deviation from the true peak locations, which arises from the approximation $|x_1|\sim|t|^{\frac{1}{\ell}}$ used here. For $\ell=2$ or $3$, the approximations \eqref{inner} and \eqref{outer} apply. This is not the same as the result in Section~\ref{sec3}, where the dynamics of the lump center are mainly governed by the higher-order terms in $F(\mathbf{x})$ exceeding $O(|t|^{\frac{K-2}{\ell}})$; indeed, \eqref{inner} and \eqref{outer} hold only beyond $O(|t|^{\rho-\frac{Q-1}{\ell}})$. In fact, in this case the symmetric function $W_\lambda(\hat{\mathbf{x}})$ depends on both $x_2$ and $x_3$. To obtain more accurate peak locations, one should take $2\le\ell<3$. Although dropping $O(|t|^{\rho-\frac{Q-1}{\ell}})$ causes an $O(1)$ deviation in the approximate peak locations, the lump pattern is determined by the leading term $O(|t|^{\frac{K}{\ell}})$. For simplicity, we therefore consider the approximations \eqref{inner} and \eqref{outer} to be reasonable. If we take
\begin{align*}
    x_2=\frac{\beta}{\alpha^2+\beta^2}t+O\left(|t|^{\frac{1}{2}}\right),
\end{align*}
then using $W_{\lambda}(\hat{x}_1,x_2)$, the $(K-Q)$-lump locations in the outer region can be obtained. Since the expression in \eqref{outer} reduces to the Wronskian-Hermite (W-H) polynomials, these locations correspond bijectively to the zeros of the W-H polynomials.

\begin{table}[htbp]
\centering
\caption{Predicted peak locations of the 3-lump solutions in Fig.~\ref{predicted-fig5-6} at \(t=\pm300\).}
\label{tab-2}
\begin{tabular}{ccccccc}
\toprule
 & \multicolumn{3}{c}{\(\lambda=(3)\)} & \multicolumn{3}{c}{\(\lambda=(1^3)\)} \\
\cmidrule(lr){2-4}\cmidrule(lr){5-7}
\(t=300\)  & \((0,26.83)\) & \((0,0)\) & \((0,-26.83)\) & \((-25.39,-1.25)\) & \((0,-0.5)\) & \((28.39,-1.25)\) \\
\(t=-300\) & \((-28.39,0.75)\) & \((0,0)\) & \((25.39,0.75)\) & \((0,26.33)\) & \((0,-0.5)\) & \((0,-27.33)\) \\
\bottomrule
\end{tabular}
\end{table}

\begin{rmk}
The W-H polynomials $W_\Lambda(v)$ are given by \cite{Yang2022}
\begin{align}
    W_\Lambda(v)=\left|
    \begin{array}{cccc}
        q_{n_1}(v) & q_{n_1-1}(v) & \cdots & q_{n_1-N+1}(v) \\
        q_{n_2}(v) & q_{n_2-1}(v) & \cdots & q_{n_2-N+1}(v) \\
        \vdots & \vdots & \vdots & \vdots \\
        q_{n_N}(v) & q_{n_N-1}(v) & \cdots & q_{n_N-N+1}(v) \\
    \end{array}\right|,
\end{align}
where the entries $q_j(v)$ are defined via the generating function $\exp(v\epsilon+\epsilon^2)=\sum_{j=0}^{\infty}q_j(v)\epsilon^j$, with $q_j(v)=0$ for $j<0$, and the index vector $\Lambda=(n_1,n_2,\dots,n_N)$ consists of strictly increasing positive integers.
\end{rmk}

\begin{figure}
\begin{center}
\begin{tabular}{cc}
\includegraphics[height=0.220\textwidth,angle=0]{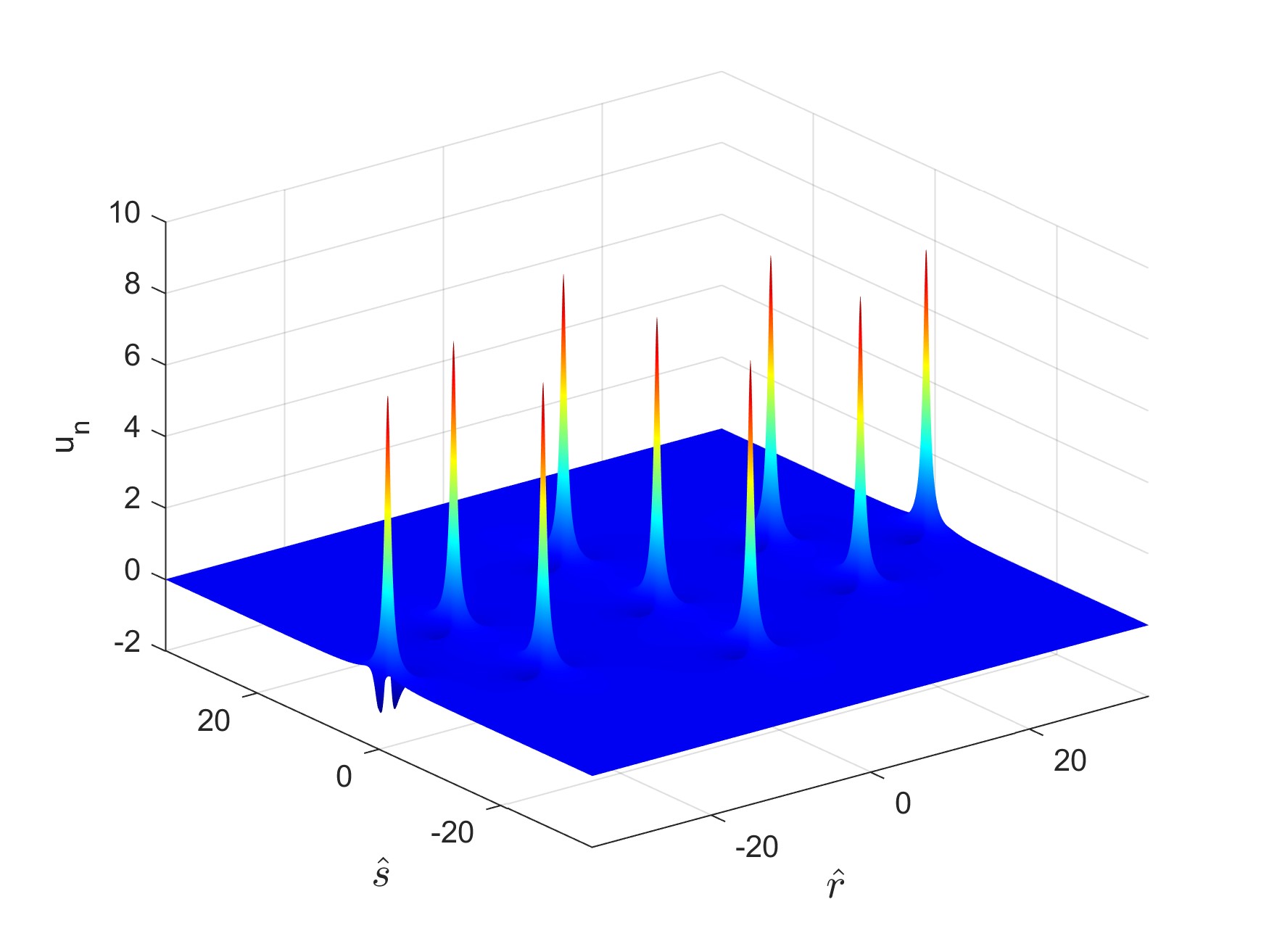} &
\includegraphics[height=0.220\textwidth,angle=0]{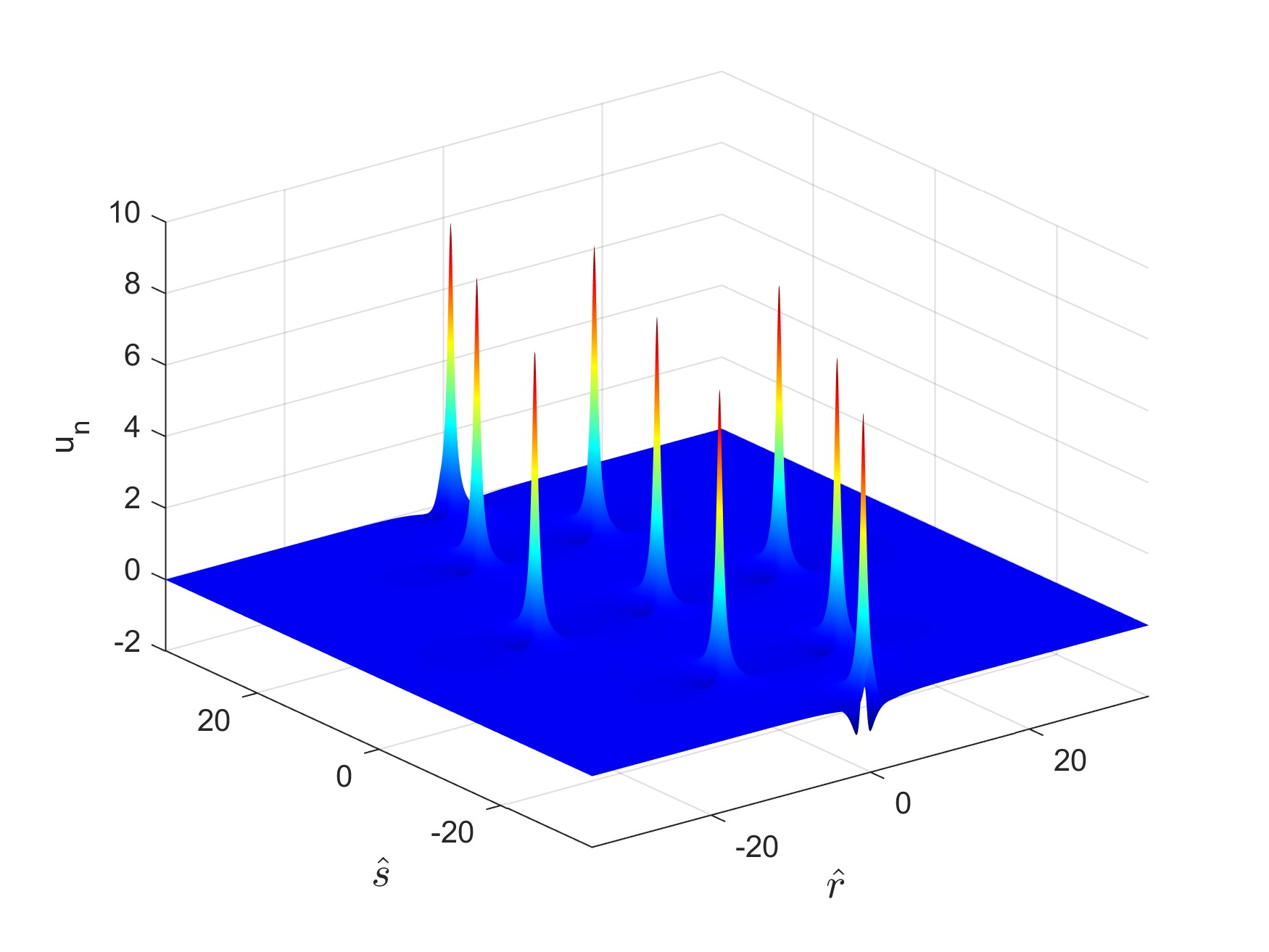} \\
(a) $T=-100$  & \quad  (b) $T=100$
\end{tabular}
\end{center}
\caption{
Higher-order lump solution $u_n$ with the parameters: $\alpha=0$, $\beta=1$ and $\lambda=(5,3,1)$.}\label{fig15}
\end{figure}

\begin{figure}
\begin{center}
\begin{tabular}{cc}
\includegraphics[height=0.220\textwidth,angle=0]{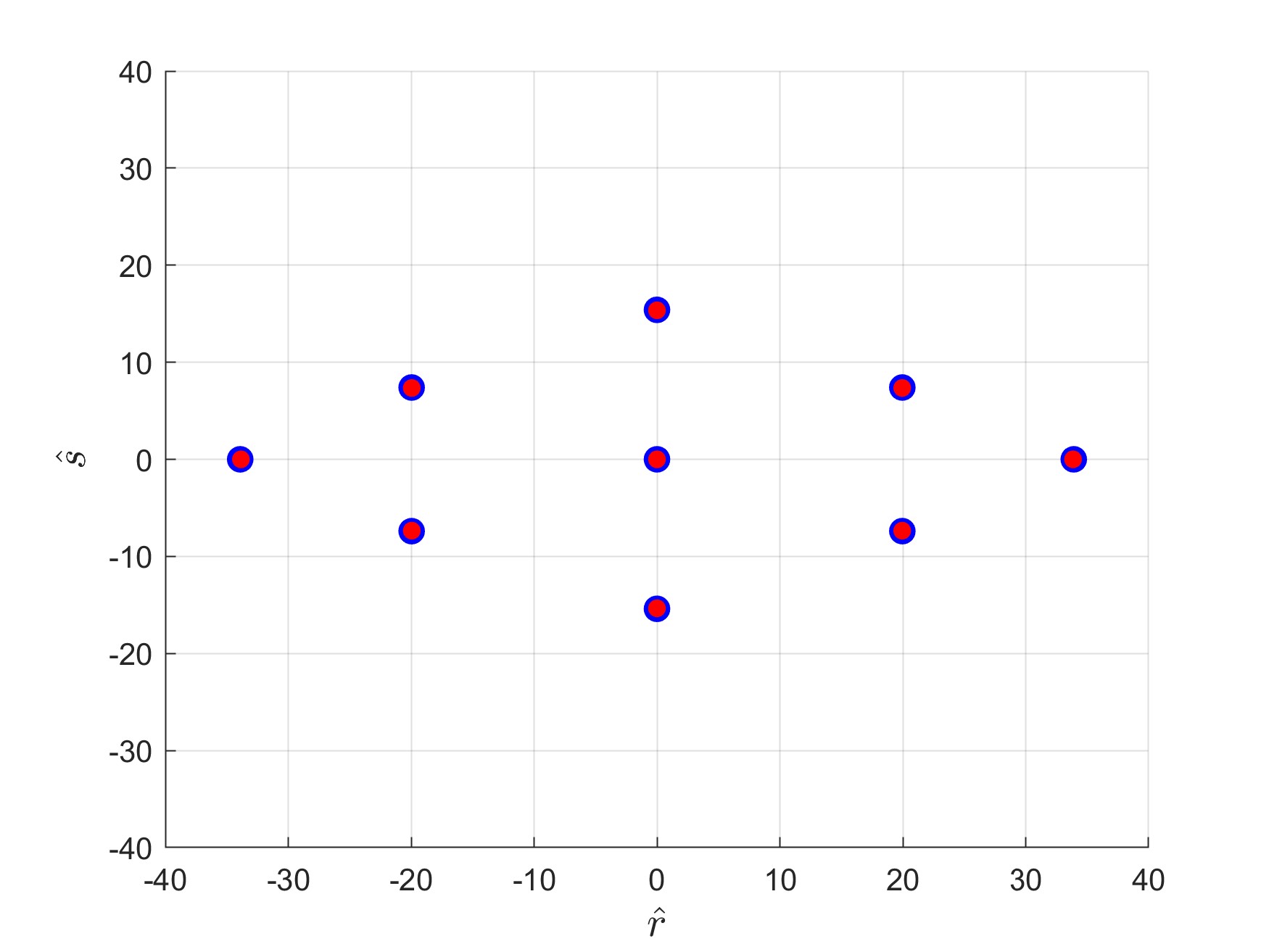} &
\includegraphics[height=0.220\textwidth,angle=0]{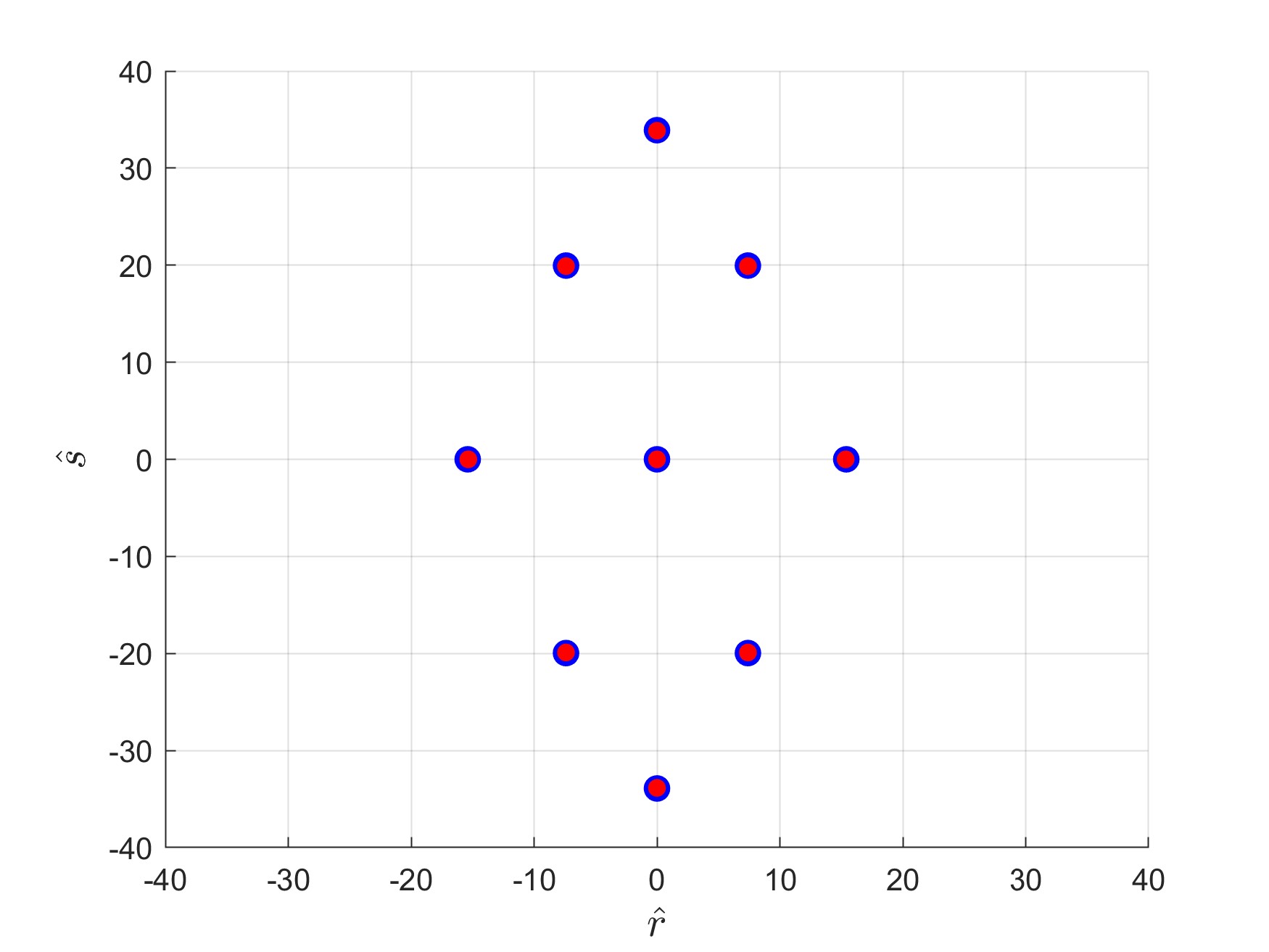} \\
(a) $T=-100$  & \quad  (b) $T=100$
\end{tabular}
\end{center}
\caption{
Center locations of the third-order lump solution in Fig. \ref{fig15}. Red dots: theoretical predictions from the roots of $\mathcal{R}_3(v)= 0$. Blue dots: exact center locations obtained numerically from the solution $u_n$.}\label{point-O1}
\end{figure}

\begin{figure}
\begin{center}
\begin{tabular}{cc}
\includegraphics[height=0.220\textwidth,angle=0]{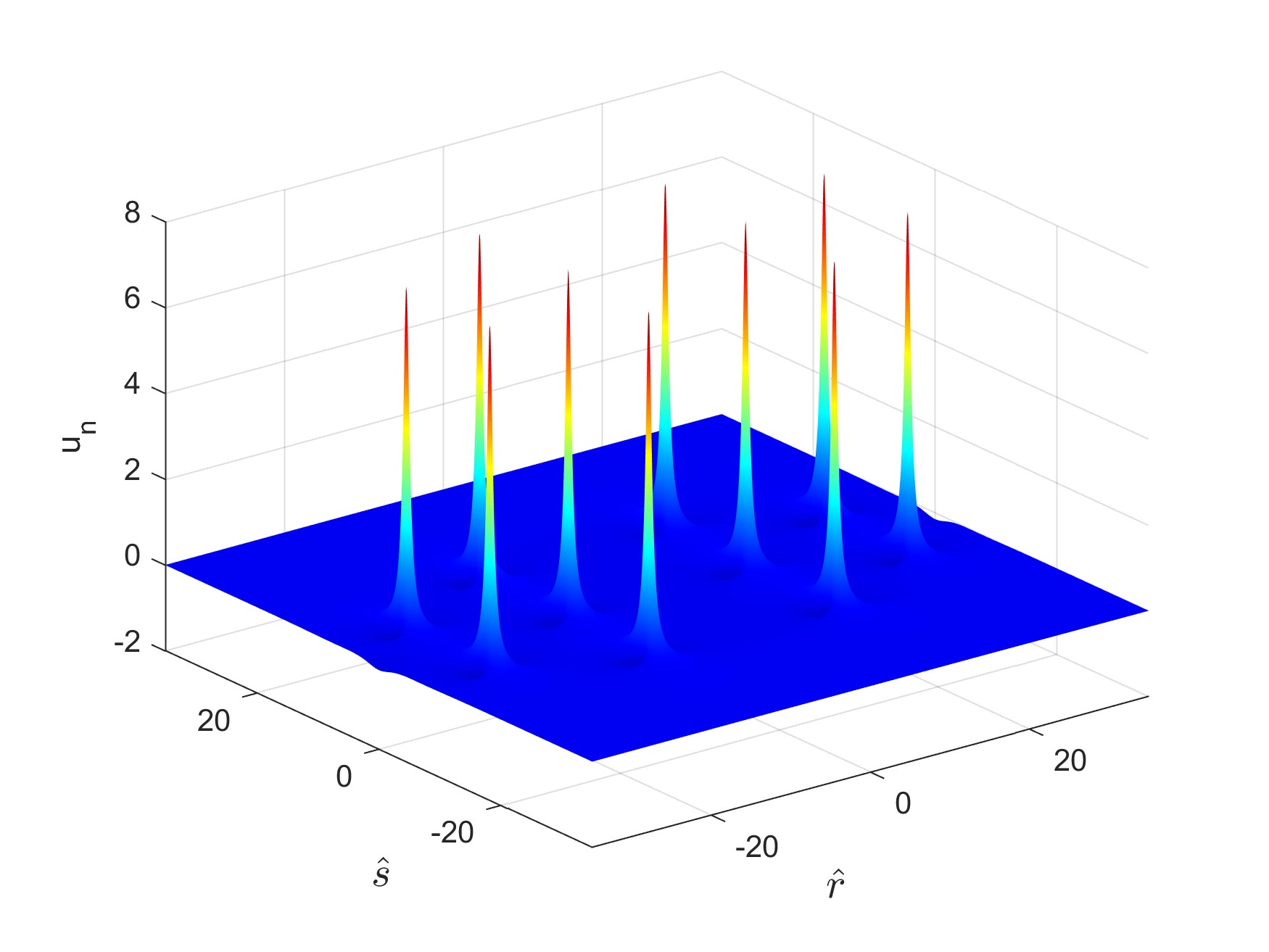} &
\includegraphics[height=0.220\textwidth,angle=0]{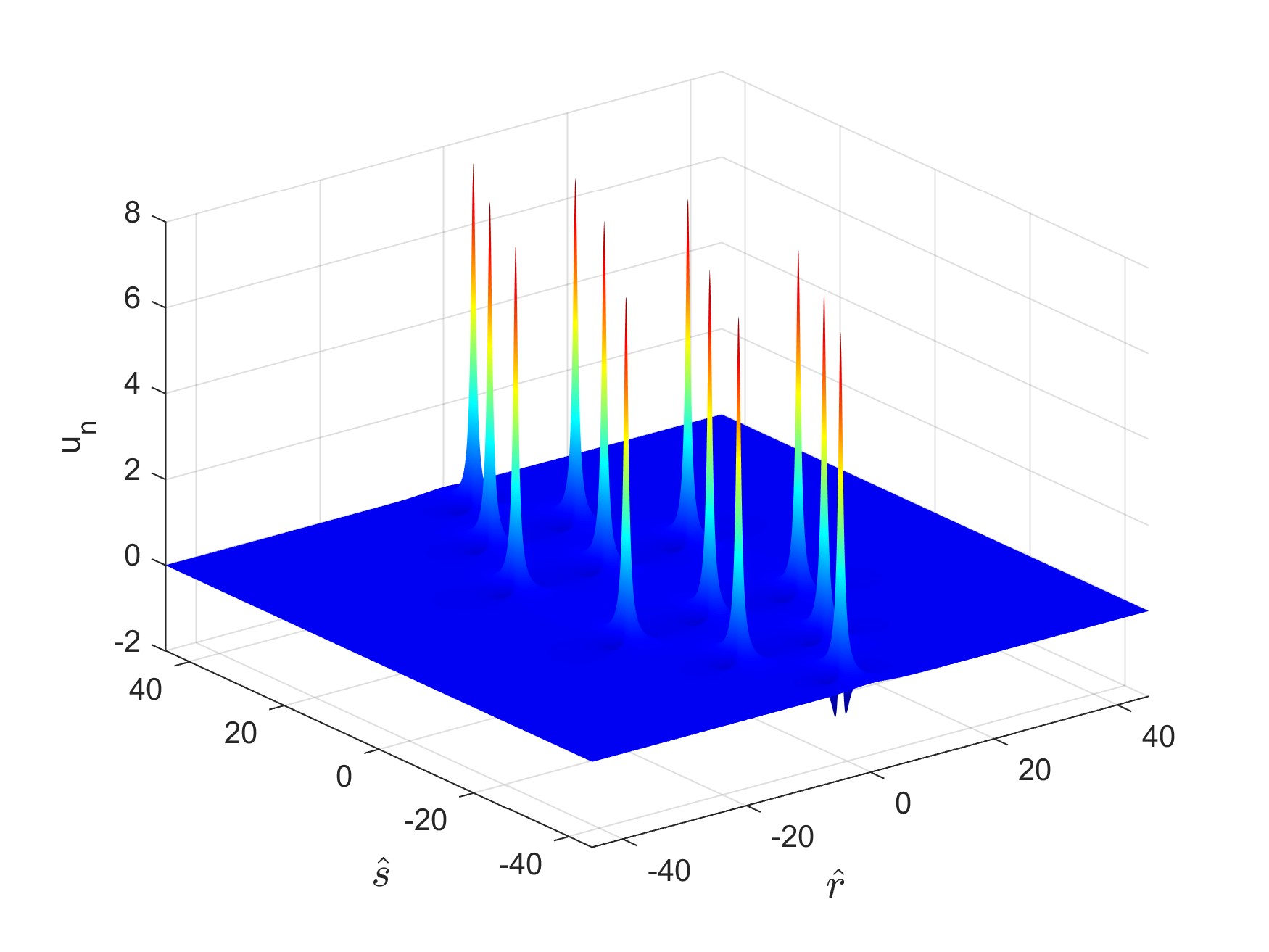} \\
(a) $T=-100$  & \quad  (b) $T=100$
\end{tabular}
\end{center}
\caption{
Higher-order lump solution $u_n$ with the parameters: $\alpha=0$, $\beta=1$ and $\lambda=(6,4,2)$.}\label{fig16}
\end{figure}

\begin{figure}
\begin{center}
\begin{tabular}{cc}
\includegraphics[height=0.220\textwidth,angle=0]{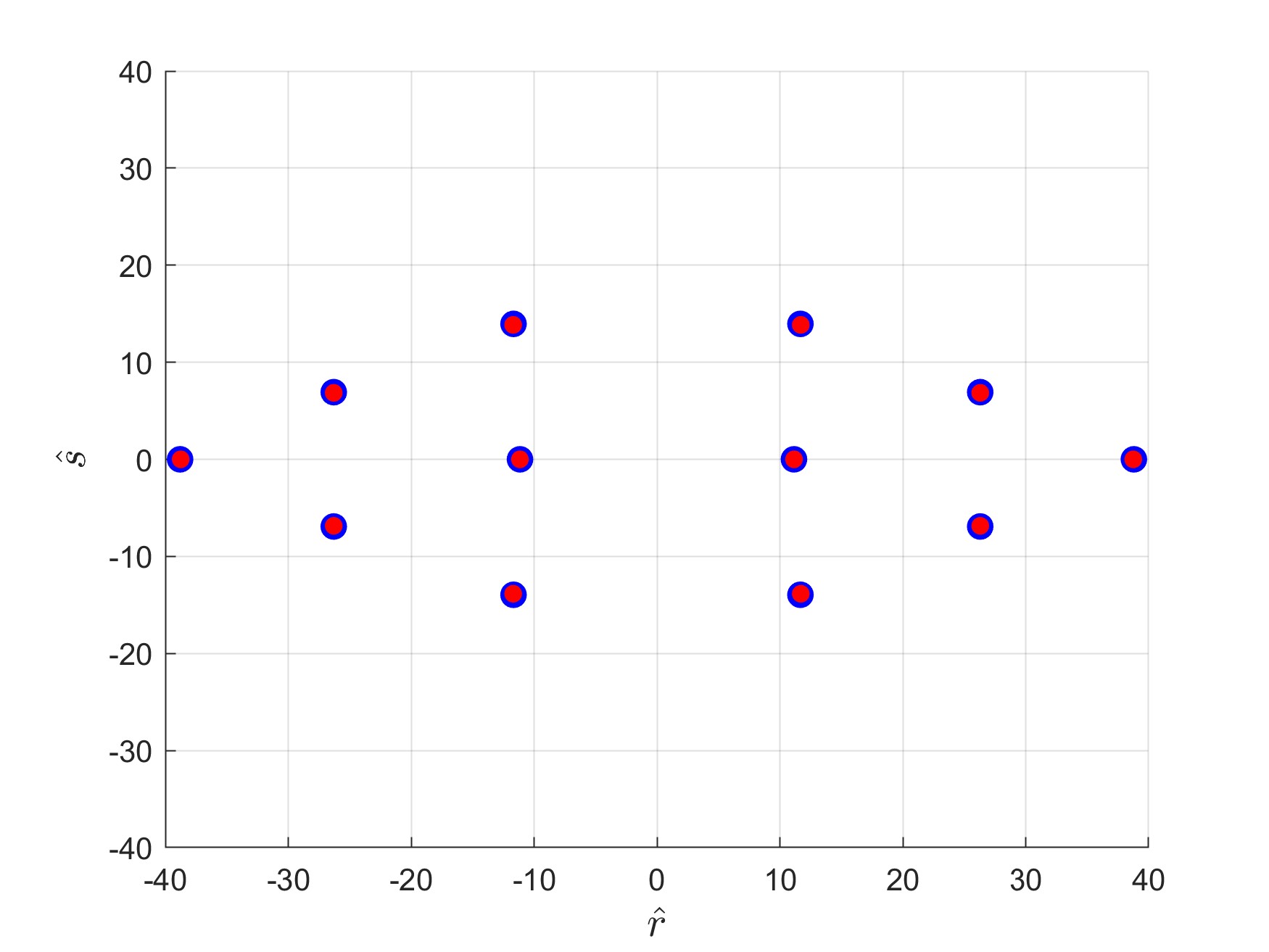} &
\includegraphics[height=0.220\textwidth,angle=0]{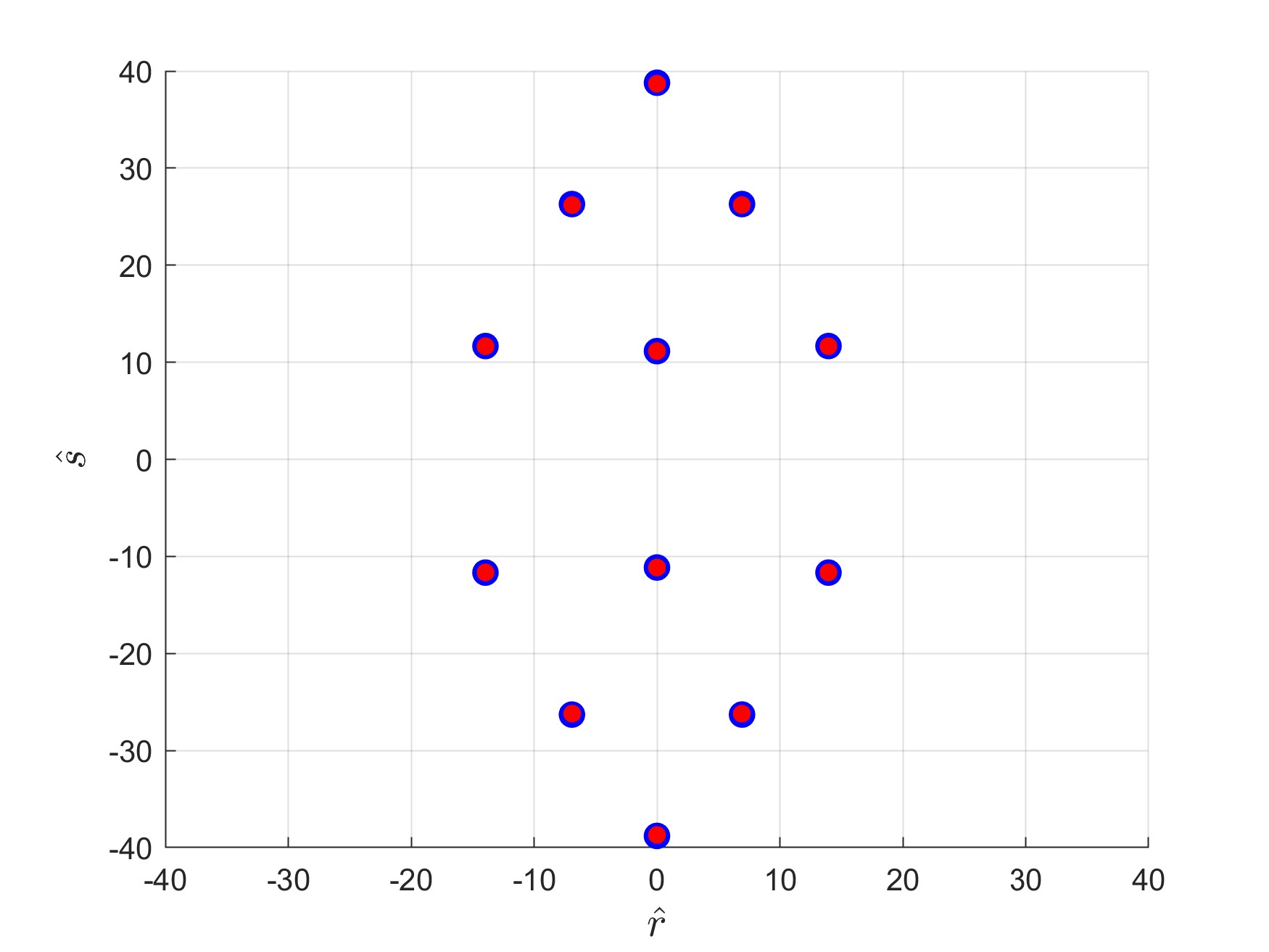} \\
(a) $T=-100$  & \quad  (b) $T=100$
\end{tabular}
\end{center}
\caption{
Center locations of the third-order lump solution in Fig. \ref{fig16}. Red dots: theoretical predictions from the roots of $\mathcal{Q}_4(v)= 0$. Blue dots: exact center locations obtained numerically from the solution $u_n$.}\label{point-O2}
\end{figure}

Following the argument in subsection~\ref{staircase}, one can show that $W_\lambda(\hat{\mathbf{x}})$ is independent of the variable $x_3$ for $\lambda = (2N-1, 2N-3, \dots, 1)$ or $\lambda = (2N, 2N-2, \dots, 2)$. To investigate the relation between lump patterns and the Okamoto polynomials, we take $\alpha=0$ and introduce a new coordinate transformation of the form
\begin{align}\label{rsT}
    T=\frac{-\beta^{2} x+t}{2 \beta},\quad \hat{r}=-2 \beta x-2 T,\quad \hat{s}=n.
\end{align}
Therefore, the variables $\hat{x}_1$, $x_2$ and $s_1$ take the form
\begin{align}\label{newrst}
    s_1=0,\quad \hat{x}_1=x_1=\hat{r}+\I\hat{s},\quad x_2=T.
\end{align}
The lump solution can then be rewritten as
\begin{align}
    u_n=\left(-\frac{1}{4}\frac{\partial^2}{\partial T^2}+\frac{\partial^2}{\partial \hat{r}^2}\right)\ln(\tau_n).
\end{align}
We next consider the asymptotic behavior of the lump pattern in the limit $|T|\to\infty$ with $|x_1|\sim|T|^{\frac{1}{2}}$. For special partitions such as $\lambda = (2N-1, 2N-3, \dots, 1)$ or $\lambda = (2N, 2N-2, \dots, 2)$, the symmetric function $W_\lambda(\hat{\mathbf{x}})$ is expressible in terms of the Okamoto polynomials. The zeros of these polynomials then determine the lump locations. For example, with $\lambda=(5,3,1)$ and parameters $\beta=1$, we have
\begin{align*}
    W_\lambda(\hat{\mathbf{x}})&=\frac{1}{2240} \hat{x}_{1}^{9}+\frac{1}{140} \hat{x}_{1}^{7} x_{2}+\frac{1}{40} \hat{x}_{1}^{5} x_{2}^{2}-\frac{1}{4} \hat{x}_{1} x_{2}^{4}+O(|T|^\frac{7}{2})\\
    &=\frac{T^\frac{9}{2}}{70\sqrt{2}}(v^9+8v^7+14v^5-35v)+O(|T|^\frac{7}{2})\\
    &=\frac{T^\frac{9}{2}}{70\sqrt{2}}\mathcal{R}_3(v)+O(|T|^\frac{7}{2}),
\end{align*}
where $v=\frac{\hat{x}_1}{\sqrt{2T}}$, and $\mathcal{R}_3(v)$ denotes the third-order Okamoto polynomial. Fig.~\ref{fig15} and \ref{point-O1} display the corresponding $9$-lump solutions and their center locations, respectively. Similarly, taking $\lambda=(6,4,2)$ with $\beta=1$ yields $12$-lump solutions, as shown in Fig.~\ref{fig16}. Their locations are determined by
\begin{align*}
    W_\lambda(\hat{\mathbf{x}})&=\frac{\hat{x}_1^{12}}{179200}+\frac{\hat{x}_1^{10}x_2}{6400}+\frac{13\hat{x}_1^8x_2^2}{8960}+\frac{\hat{x}_1^6x_2^3}{160}+\frac{\hat{x}_1^4x_2^4}{64}+\frac{\hat{x}_1^2x_2^5}{16}+\frac{x_2^6}{16}+O(|T|^5)\\
    &=\frac{T^6}{2800}(v^{12}+14v^{10}+65v^8+140v^6+175v^4+350v^2+175)+O(|T|^5)\\
    &=\frac{T^6}{2800}\mathcal{Q}_4(v)+O(|T|^5),
\end{align*}
where $v=\frac{\hat{x}_1}{\sqrt{2T}}$ and $\mathcal{Q}_4(v)$ represents another type of fourth-order Okamoto polynomial. The center locations of these $12$-lumps are shown in Fig.~\ref{point-O2}.

\begin{rmk}
    The Okamoto polynomials $\mathcal{Q}_N(v)$ and $\mathcal{R}_N(v)$ satisfy  the recursion relation \cite{Clarkson,Noumi}
    \begin{align*}
        &\mathcal{Q}_{n+1}\mathcal{Q}_{n-1}=\left(\frac{1}{2}D_v^2+v^2+2n-1\right)\mathcal{Q}_n\cdot\mathcal{Q}_n,\\
        &\mathcal{R}_{n+1}\mathcal{R}_{n-1}=\left(\frac{1}{2}D_v^2+v^2+2n\right)\mathcal{R}_n\cdot\mathcal{R}_n,
    \end{align*}
    with $\mathcal{Q}_0(v)=\mathcal{Q}_1(v)=1$ and $\mathcal{R}_0(v)=1$, $\mathcal{R}_1(v)=v$. The first Okamoto polynomials are
    \begin{align*}
        &\mathcal{Q}_2(v)=v^2+1,\quad \mathcal{R}_2(v)=v^4+2v^2-1,\\
        &\mathcal{Q}_3(v)=v^6+5v^4+5v^2+5,\\
        &\mathcal{R}_3(v)=v^9+8v^7+14v^5-35v,\\
        &\mathcal{Q}_4(v)=v^{12}+14v^{10}+65v^8+140v^6+175v^4+350v^2+175,\\
        &\mathcal{R}_4(v)=v^{16}+20v^{14}+140v^{12}+420v^{10}+350v^8-980v^6-4900v^4-4900v^2+1225.
    \end{align*}
\end{rmk}

\begin{figure}
\begin{center}
\begin{tabular}{cc}
\includegraphics[height=0.220\textwidth,angle=0]{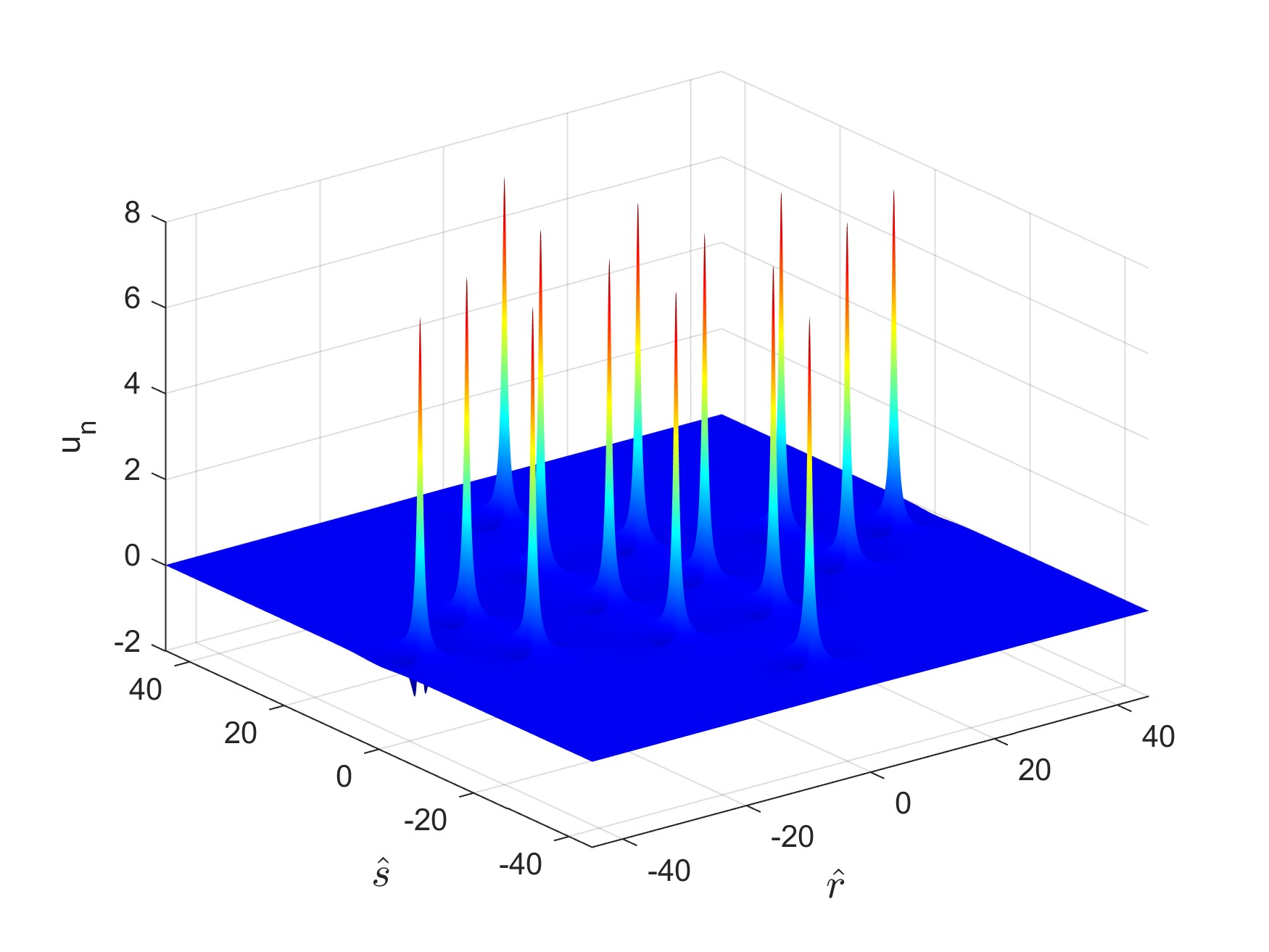} &
\includegraphics[height=0.220\textwidth,angle=0]{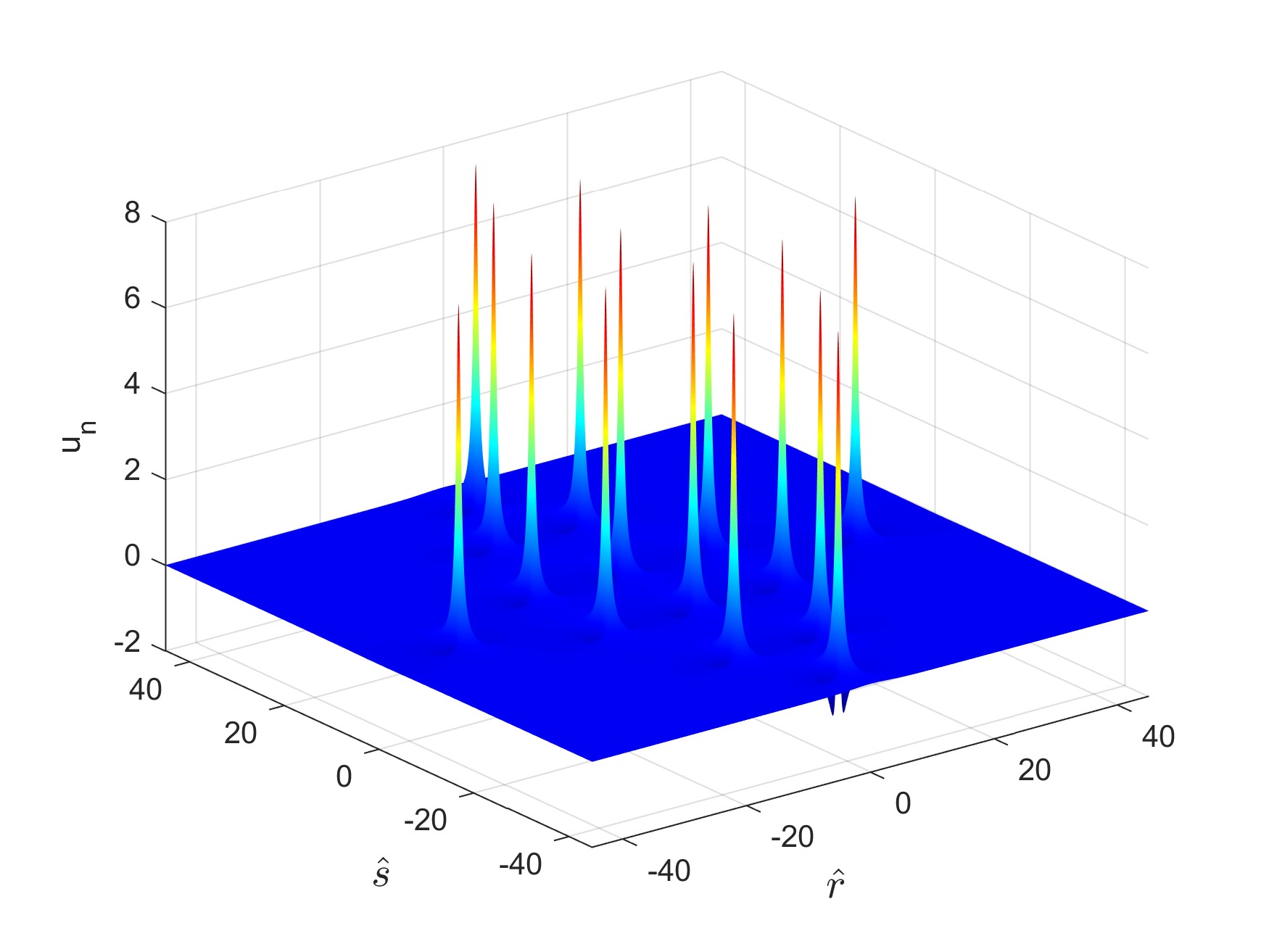} \\
(a) $T=-100$  & \quad  (b) $T=100$
\end{tabular}
\end{center}
\caption{
Higher-order lump solution $u_n$ with the parameters: $\alpha=0$, $\beta=1$ and $\lambda=(6,4,2,1^2)$.}\label{fig17}
\end{figure}

\begin{figure}
\begin{center}
\begin{tabular}{cc}
\includegraphics[height=0.220\textwidth,angle=0]{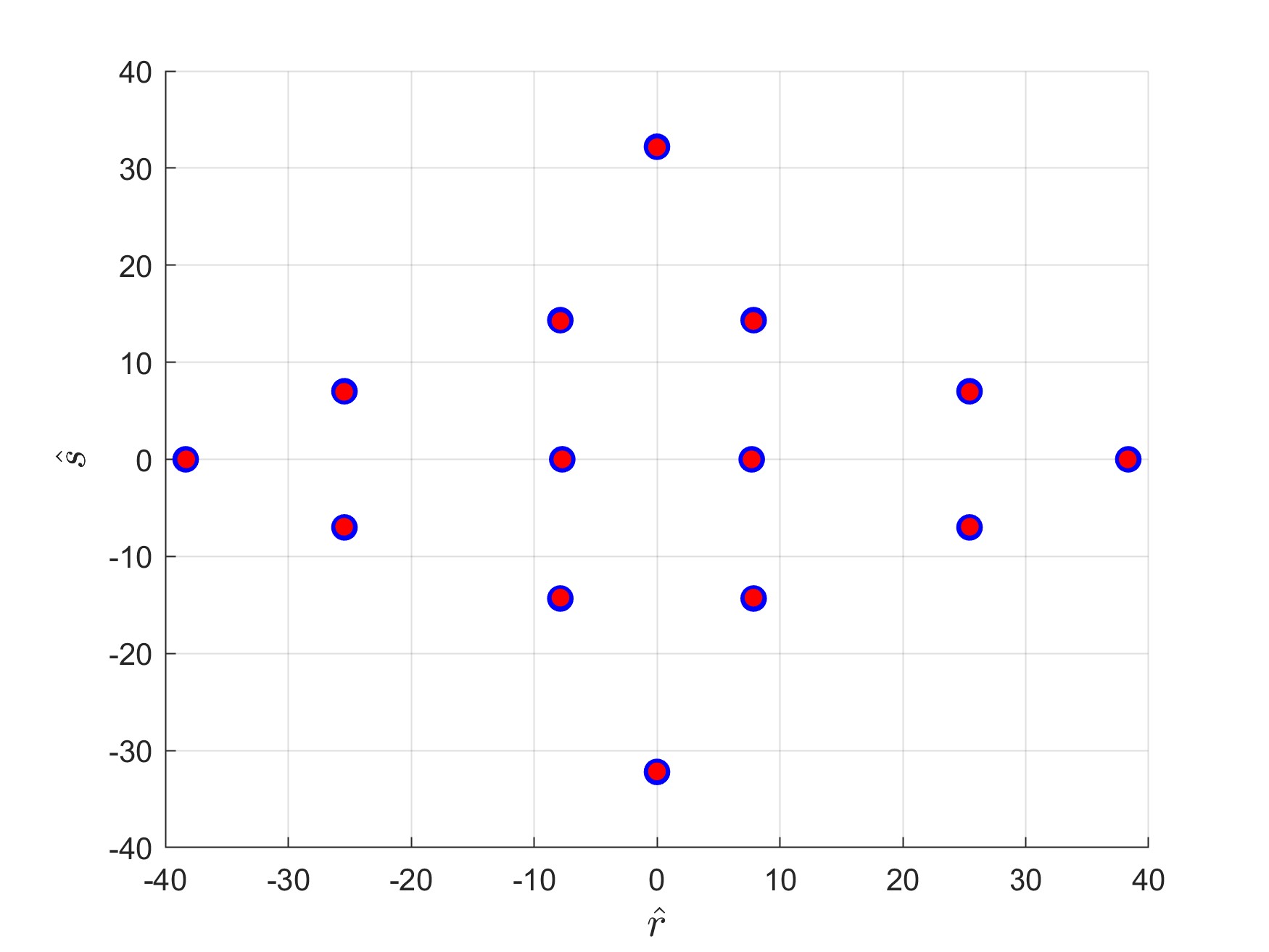} &
\includegraphics[height=0.220\textwidth,angle=0]{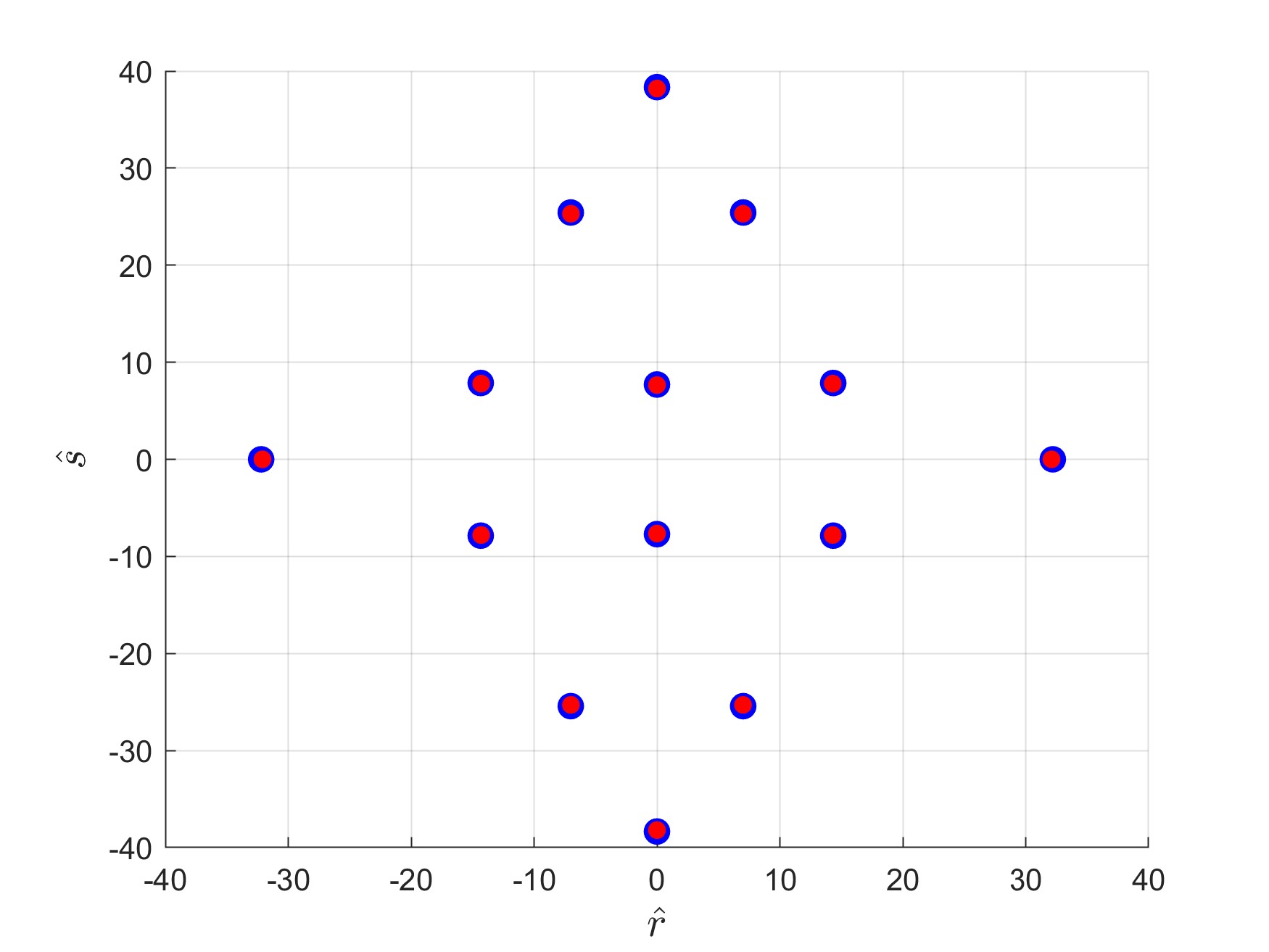} \\
(a) $T=-100$  & \quad  (b) $T=100$
\end{tabular}
\end{center}
\caption{
Center locations of the higher-order lump solution in Fig. \ref{fig17}. Red dots: theoretical predictions from the roots of $\mathcal{Q}_{3,2}(v)= 0$. Blue dots: exact center locations obtained numerically from the solution $u_n$.}\label{point-gO1}
\end{figure}

\begin{figure}
\begin{center}
\begin{tabular}{cc}
\includegraphics[height=0.220\textwidth,angle=0]{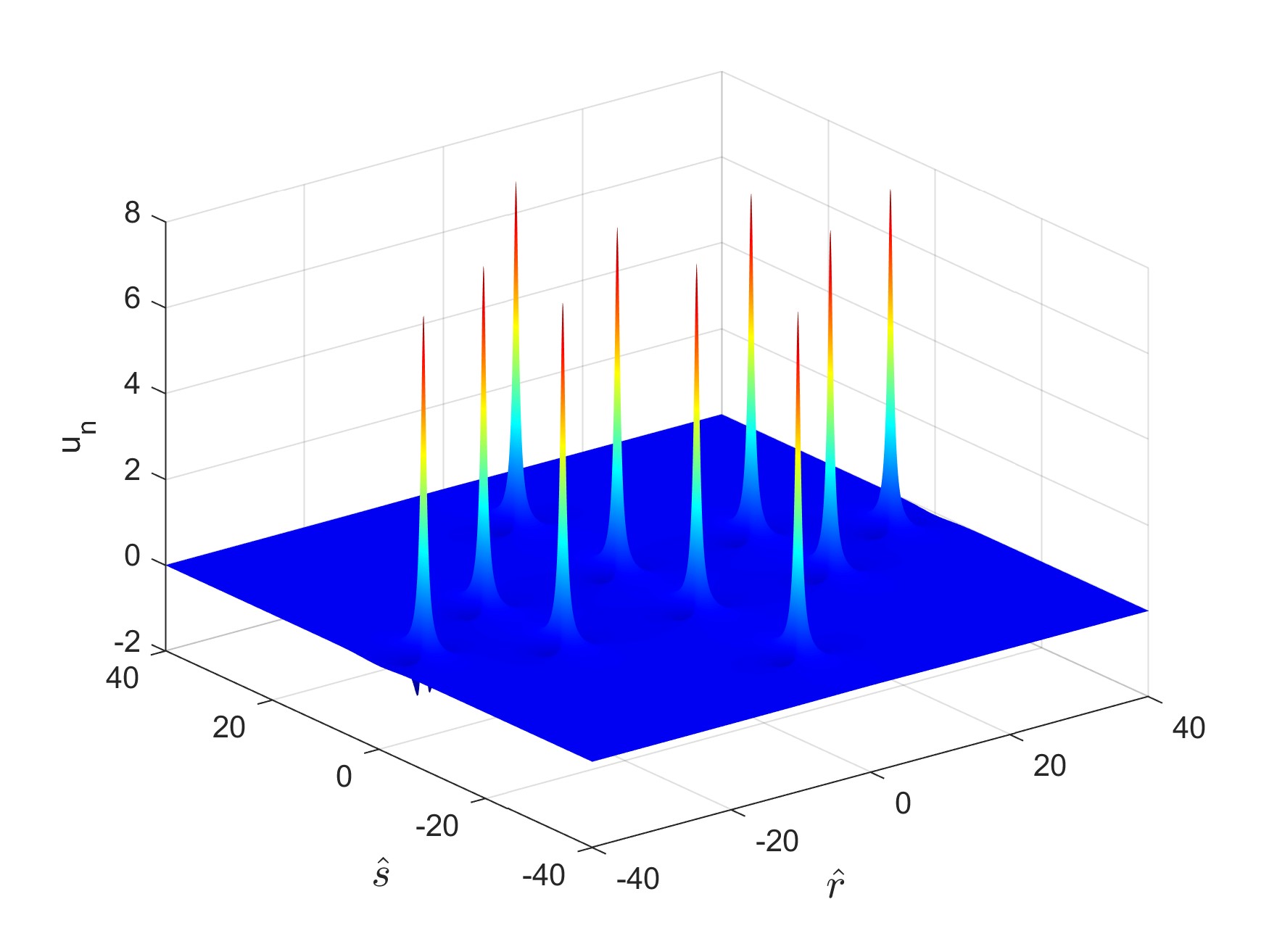} &
\includegraphics[height=0.220\textwidth,angle=0]{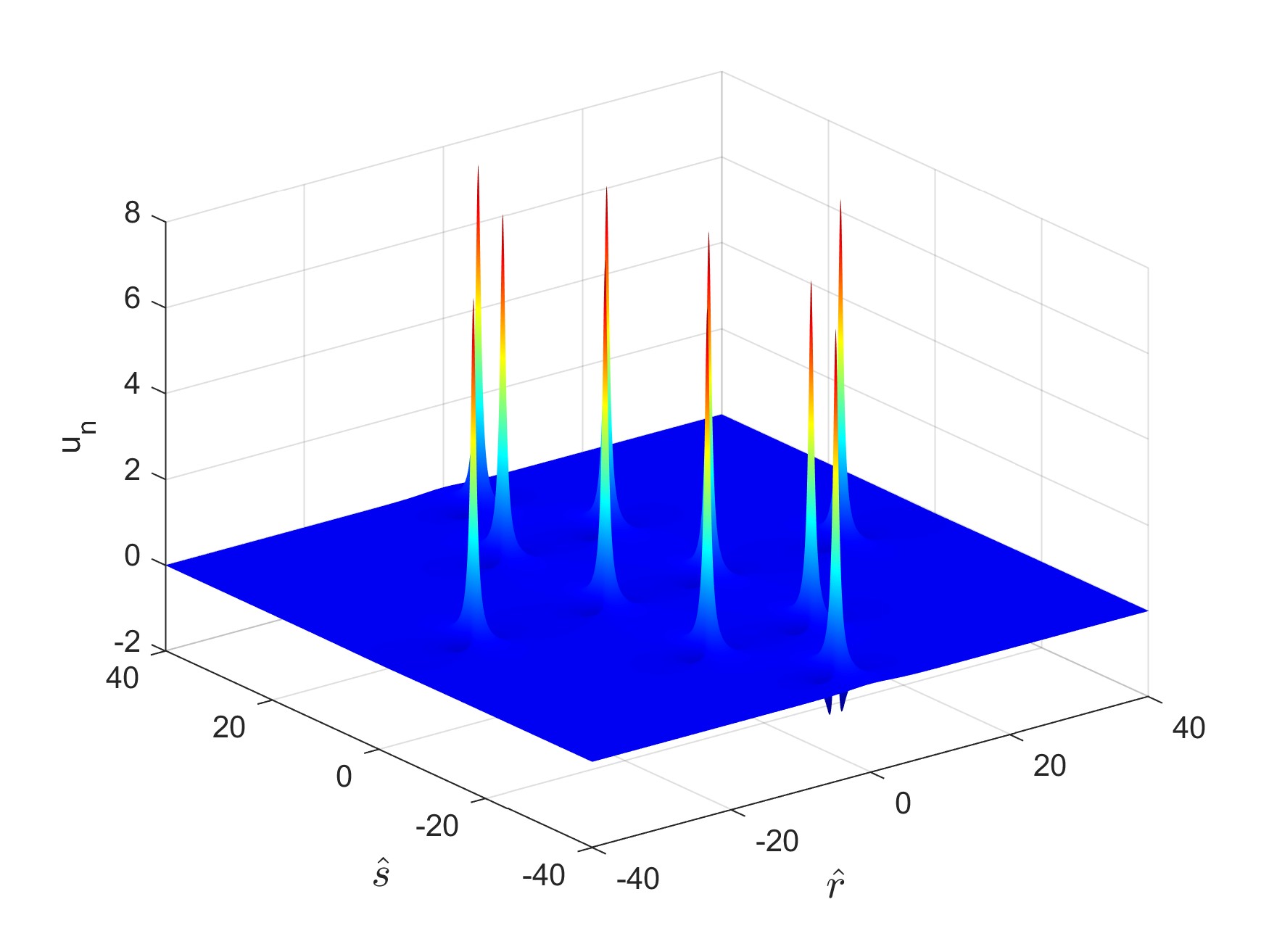} \\
(a) $T=-100$  & \quad  (b) $T=100$
\end{tabular}
\end{center}
\caption{
Higher-order lump solution $u_n$ with the parameters: $\alpha=0$, $\beta=1$ and $\lambda=(5,3,1^2)$.}\label{fig18}
\end{figure}

\begin{figure}
\begin{center}
\begin{tabular}{cc}
\includegraphics[height=0.220\textwidth,angle=0]{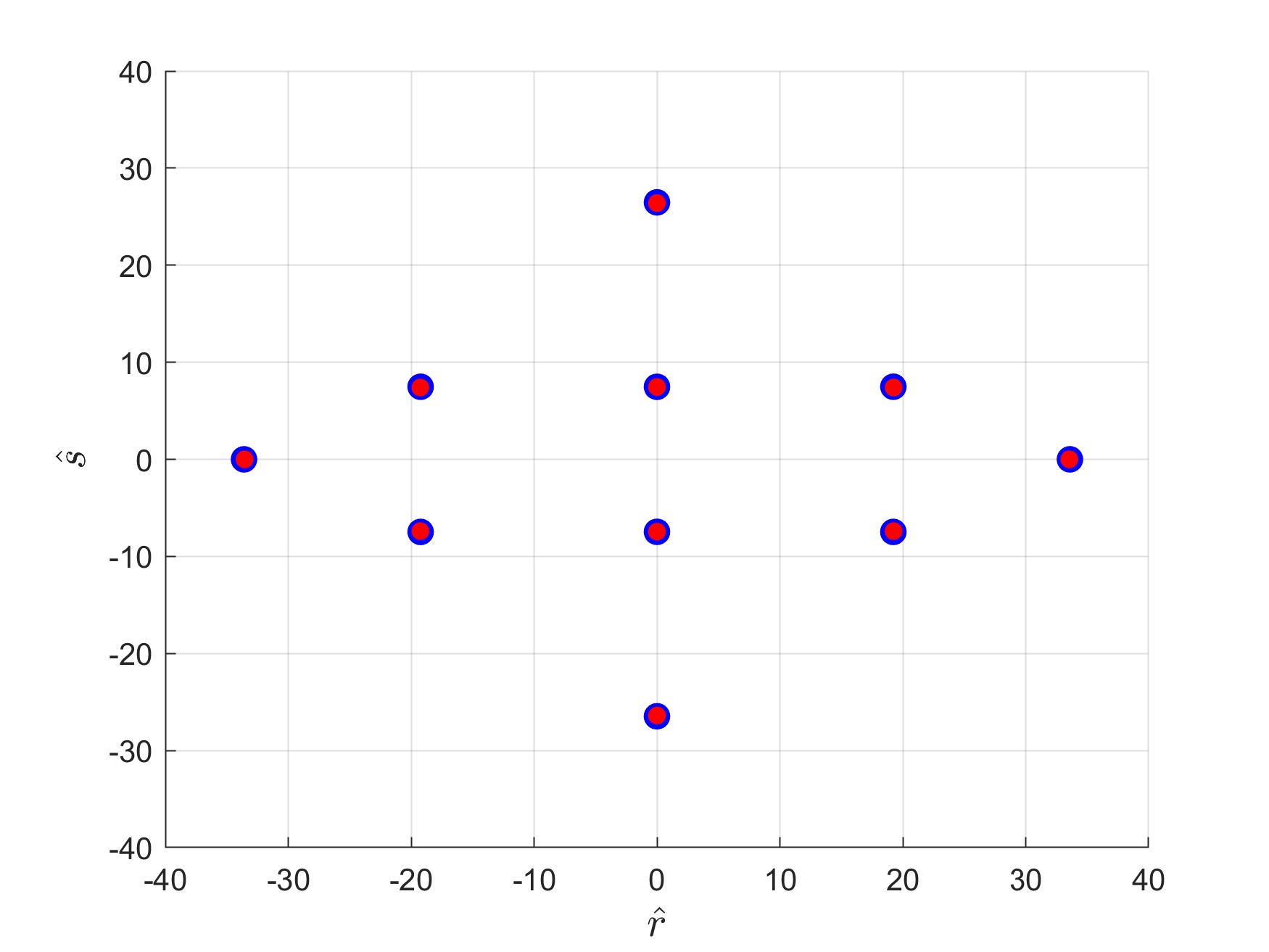} &
\includegraphics[height=0.220\textwidth,angle=0]{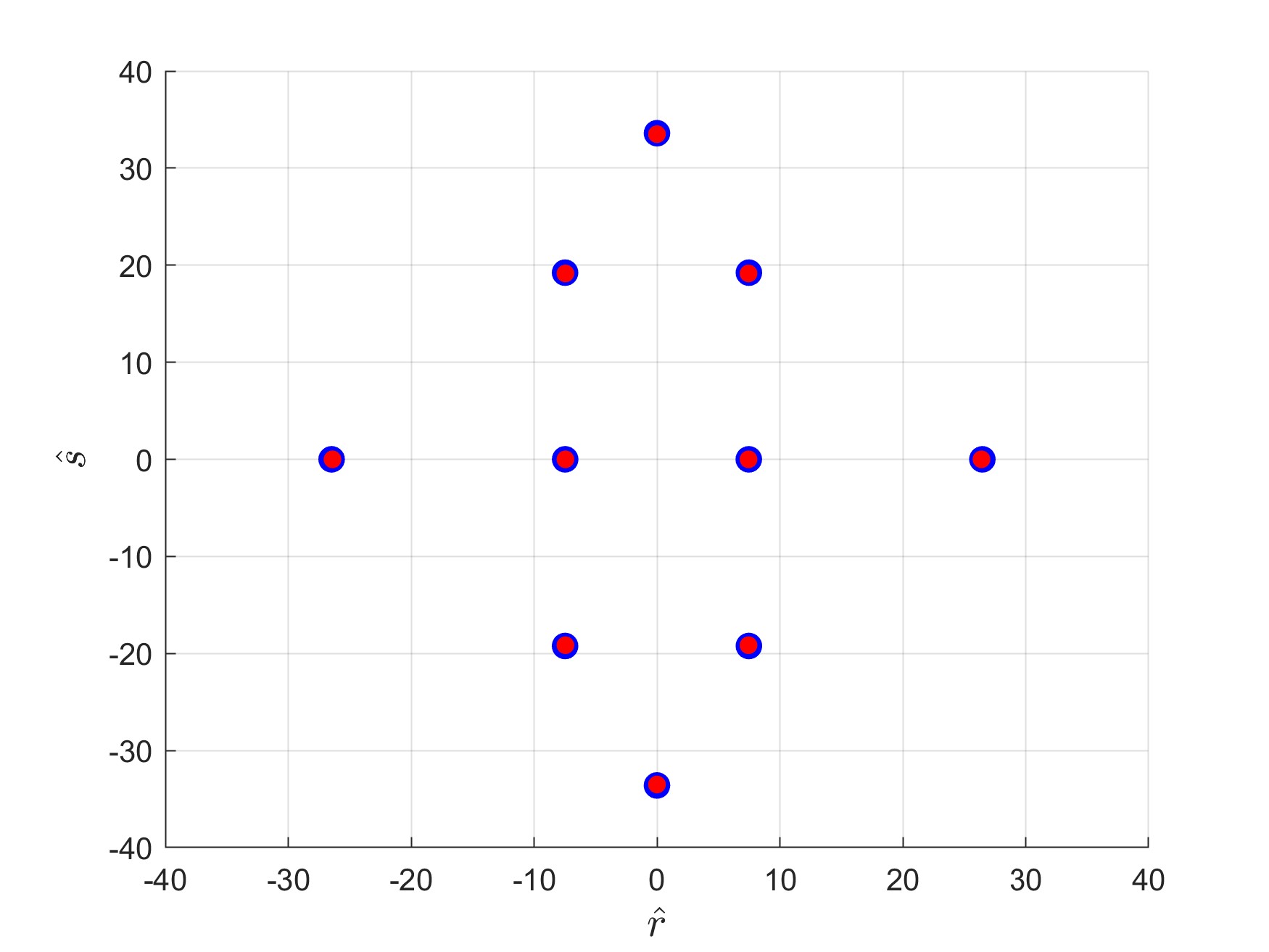} \\
(a) $T=-100$  & \quad  (b) $T=100$
\end{tabular}
\end{center}
\caption{
Center locations of the higher-order lump solution in Fig. \ref{fig18}. Red dots: theoretical predictions from the roots of $\mathcal{Q}_{-1,-2}(v)= 0$. Blue dots: exact center locations obtained numerically from the solution $u_n$.}\label{point-gO2}
\end{figure}

We consider a special class of integer partitions of the form
\begin{align*}
    \lambda(m,n) =
\begin{cases}
% (2m-2,\ 2m-4,\ \cdots,\ 2,\ 0), & m\geq 0,\ n=0, \\
% (2m-1,\ 2m-3,\ \cdots,\ 3,\ 1), & m\geq 0,\ n=1, \\
(n+2m-2, n+2m-4, \dots, n, (n-1)^2, \dots, 2^2, 1^2), & m\geq 0,\ n\geq2, \\
(-m-2n,\ -m-2n-2,\ \cdots,\ -m+2,\ (-m)^2,\ \cdots,\ 1^2), & m\leq0,\ n\leq0,
\end{cases}
\end{align*}
leads to the generalized Okamoto polynomials. Evidently, when $m\geq 0$ with $n = 0$ or $n = 1$, the generalized Okamoto polynomials reduce to the original Okamoto polynomials $\mathcal{Q}_m(v)$ and $\mathcal{R}_m(v)$, respectively. For instance, taking $m=3$, $n=2$ gives the partition $\lambda=(6,4,2,1^2)$, and the corresponding $14$-lump solutions are shown in Fig. \ref{fig17}. Fig. \ref{point-gO1} illustrates both the centers of the lumps and the roots of the symmetric function $W_\lambda(\hat{\mathbf{x}})$, which takes the form
\begin{align*}
    &W_\lambda(\hat{x}_1,x_2)\\
    =&\frac{1}{1120^2}(\hat{x}_1^{14}+14 \hat{x}_1^{12} x_{2}-84 \hat{x}_1^{10} x_{2}^{2}-1400 \hat{x}_1^{8} x_{2}^{3}-3920 \hat{x}_1^{6} x_{2}^{4}+7840 \hat{x}_1^{4} x_{2}^{5}-47040 \hat{x}_1^{2} x_{2}^{6}-31360 x_{2}^{7})\\
    =&\frac{128x_2^7}{1120^2}(v^{14}+7 v^{12}-21 v^{10}-175 v^{8}-245 v^{6}+245 v^{4}-735 v^{2}-245)\\
    =&\frac{128x_2^7}{1120^2}\mathcal{Q}_{3,2}(v),
\end{align*}
where $v=\frac{\hat{x}_1}{\sqrt{2x_2}}$, and $\mathcal{Q}_{3,2}(v)$ is generalized Okamoto polynomial. If we take $m=-1$ and $n=-2$, and the partition $\lambda=(5,3,1^2)$, the corresponding symmetric function $W_\lambda(\hat{\mathbf{x}})$ is expressed as
\begin{align*}
    &W_\lambda(\hat{x}_1,x_2)\\
    =&\frac{1}{640} \hat{x}_1^{8} x_{2}-\frac{3}{16} \hat{x}_1^{2} x_{2}^{4}-\frac{1}{160} \hat{x}_1^{6} x_{2}^{2}+\frac{1}{6400} \hat{x}_1^{10}-\frac{1}{16} \hat{x}_1^{4} x_{2}^{3}+\frac{1}{8} x_{2}^{5}\\
    =&\frac{x_2^5}{200}(v^{10}+5 v^{8}-10 v^{6}-50 v^{4}-75 v^{2}+25)\\
    =&\frac{x_2^5}{200}\mathcal{Q}_{-1,-2}(v),
\end{align*}
where $v=\frac{\hat{x}_1}{\sqrt{2x_2}}$, and $\mathcal{Q}_{-1,-2}(v)$ is another generalized Okamoto polynomial. Fig. \ref{fig18} and Fig. \ref{point-gO2} show the corresponding $10$-lump solutions and the distributions of the centers, respectively.
\begin{rmk}
    The generalized Okamoto polynomials $\mathcal{Q}_{m,n}(v)$ satisfies the recurrence relations \cite{Clarkson,Noumi}
    \begin{align*}
        \mathcal{Q}_{m + 1,n}\mathcal{Q}_{m - 1,n} = \left(\frac{1}{2}D_v^2 + v^2 + (2m + n - 1)\right)\mathcal{Q}_{m,n}\cdot \mathcal{Q}_{m,n},\\
        \mathcal{Q}_{m,n + 1}\mathcal{Q}_{m,n - 1} = \left(\frac{1}{2}D_v^2 + v^2 + (1 - m - 2n)\right)\mathcal{Q}_{m,n}\cdot \mathcal{Q}_{m,n},
    \end{align*}
    with
    \begin{align*}
        \mathcal{Q}_{0,0} = \mathcal{Q}_{1,0} = \mathcal{Q}_{0,1} = 1,\quad \mathcal{Q}_{1,1} = v.
    \end{align*}
    Some generalized Okamoto polynomials $\mathcal{Q}_{m,n}(v)$ are
    \begin{align*}
        &\mathcal{Q}_{2,1}=v^4+2v^2-1,\\
        &\mathcal{Q}_{3,0}=v^6+5v^4+5v^2+5,\\
        &\mathcal{Q}_{3,1}=v^9+8v^7+14v^5-35v,\\
        &\mathcal{Q}_{3,2}=v^{14}+7 v^{12}-21 v^{10}-175 v^{8}-245 v^{6}+245 v^{4}-735 v^{2}-245,\\
        &\mathcal{Q}_{-1,0}=v^2-1,\quad \mathcal{Q}_{-1,1}=v,\\
        &\mathcal{Q}_{-1,-1}=v^5-5v,\\
        &\mathcal{Q}_{-1,-2}=v^{10}+5 v^{8}-10 v^{6}-50 v^{4}-75 v^{2}+25.
    \end{align*}
\end{rmk}

Note that the pair $(m,n)$ labelling the generalized Okamoto polynomial
$\mathcal{Q}_{m,n}(v)$ here corresponds to $(m+n,n)$ in \cite{Noumi}, and
$\lambda=\lambda(m,n)$ denotes the associated partition. It then follows from
\cite{Noumi} that, with $W_\lambda$ evaluated at
$(x_1,x_2,x_3,\ldots)=(v,\tfrac12,0,\ldots)$,
\begin{equation*}
	W_{\lambda(m,n)}\left(v,\frac12,0,\ldots\right)
	=C_\lambda\,\mathcal{Q}_{m,n}(v),
	\qquad C_\lambda=W_\lambda(1,0,0,\ldots)\neq0 .
\end{equation*}
Setting $v=\hat{x}_1/\sqrt{2T}$ with $T\to\infty$,
% which corresponds to $T=A^{2}/2$ in the scaling used above, 
and using \eqref{W-homogeneity} together with the
truncated expansion of $\hat{x}_{2j+1}$, we arrive at
\begin{equation} \label{T-expansion}
	\begin{split}
		W_\lambda(\hat{\mathbf{x}})
		&=(2T)^{K/2}W_\lambda\left(v,\tfrac12,0,\ldots\right)
		+O\bigl(|T|^{(K-2)/2}\bigr)\\
		&=C_\lambda(2T)^{K/2}\mathcal{Q}_{m,n}(v)
		+O\bigl(|T|^{(K-2)/2}\bigr).
	\end{split}
\end{equation}
Consequently, the roots of $\mathcal{Q}_{m,n}(v)=0$ determine the asymptotic
positions of the individual lumps, and hence the lump configuration.

\begin{prop}\label{prop:Qzeros}
	All zeros of the generalized Okamoto polynomial $\mathcal{Q}_{m,n}(v)$ are
	simple, and its zero set is invariant under reflection in both the real and the
	imaginary axis; equivalently, $\mathcal{Q}_{m,n}$ is either even or odd in $v$.
	Moreover, $v=0$ is a zero if and only if $m$ and $n$ are both odd.
\end{prop}

\begin{figure}
\begin{center}
\begin{tabular}{ccc}
\includegraphics[height=0.220\textwidth,angle=0]{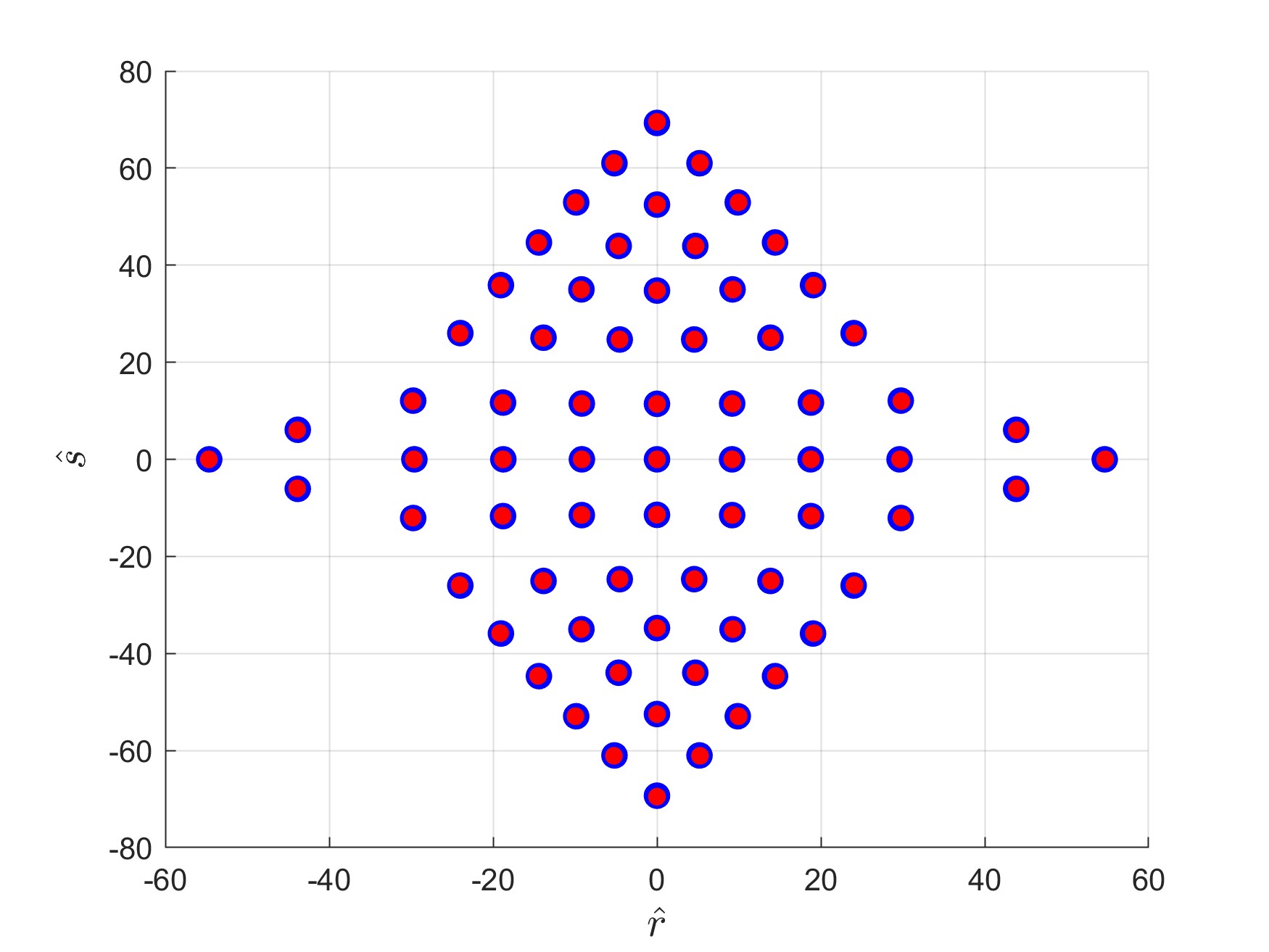} &
\includegraphics[height=0.220\textwidth,angle=0]{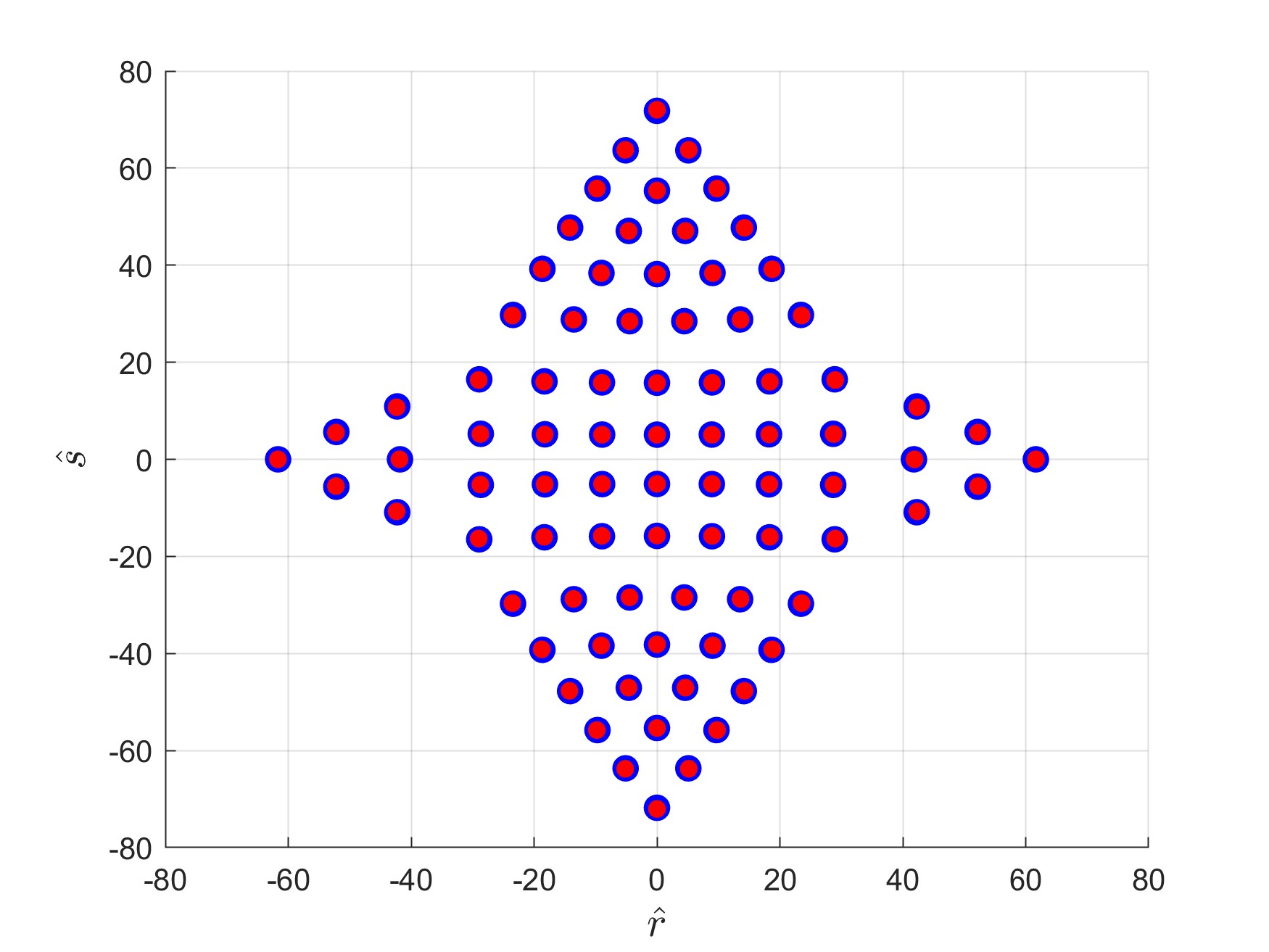} &
\includegraphics[height=0.220\textwidth,angle=0]{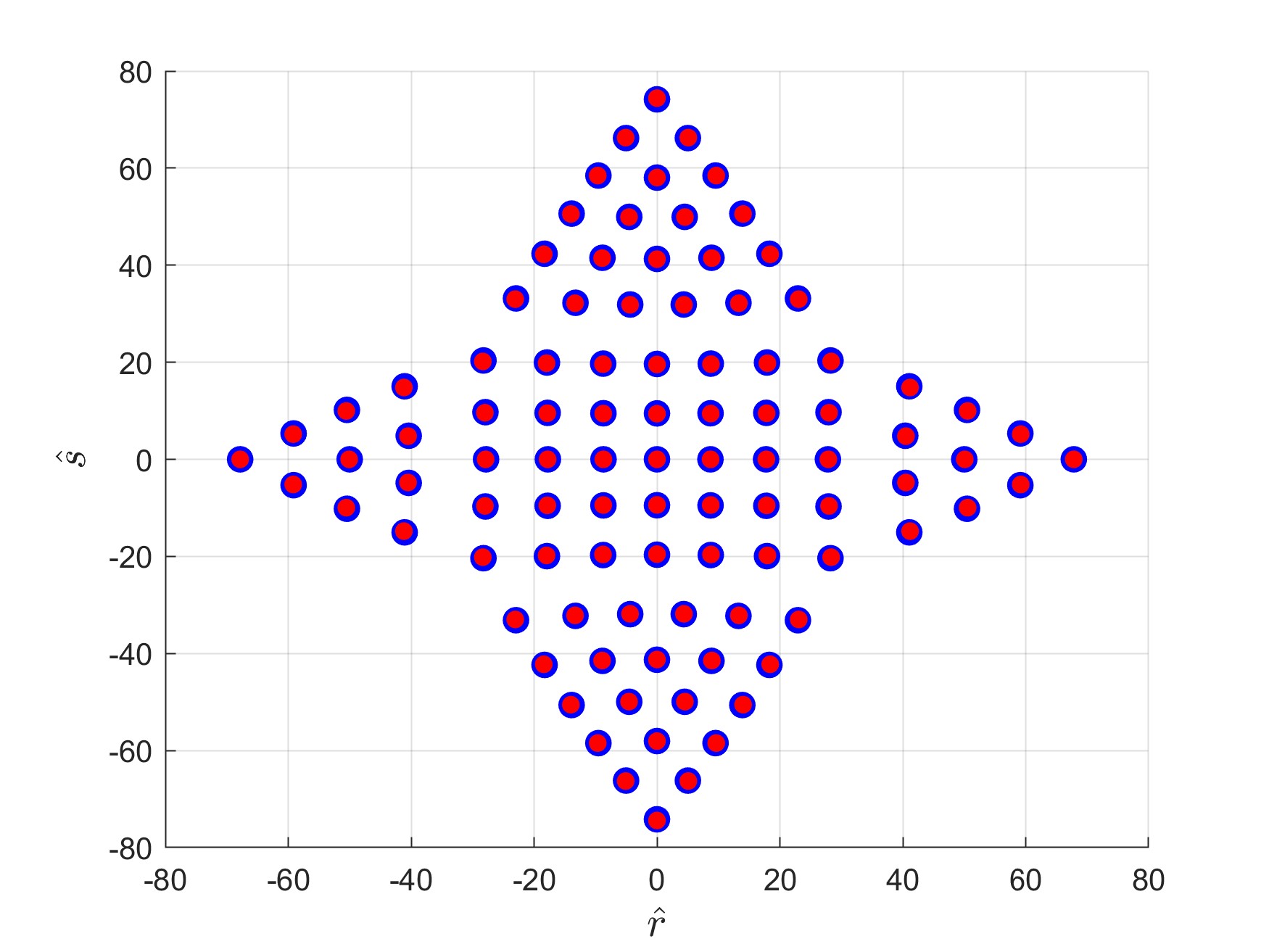} \\
(a) $\mathcal{Q}_{3,7}$, $T=-100$  & \quad  (b) $\mathcal{Q}_{4,7}$, $T=-100$ & \quad (c) $\mathcal{Q}_{5,7}$, $T=-100$\\
\includegraphics[height=0.220\textwidth,angle=0]{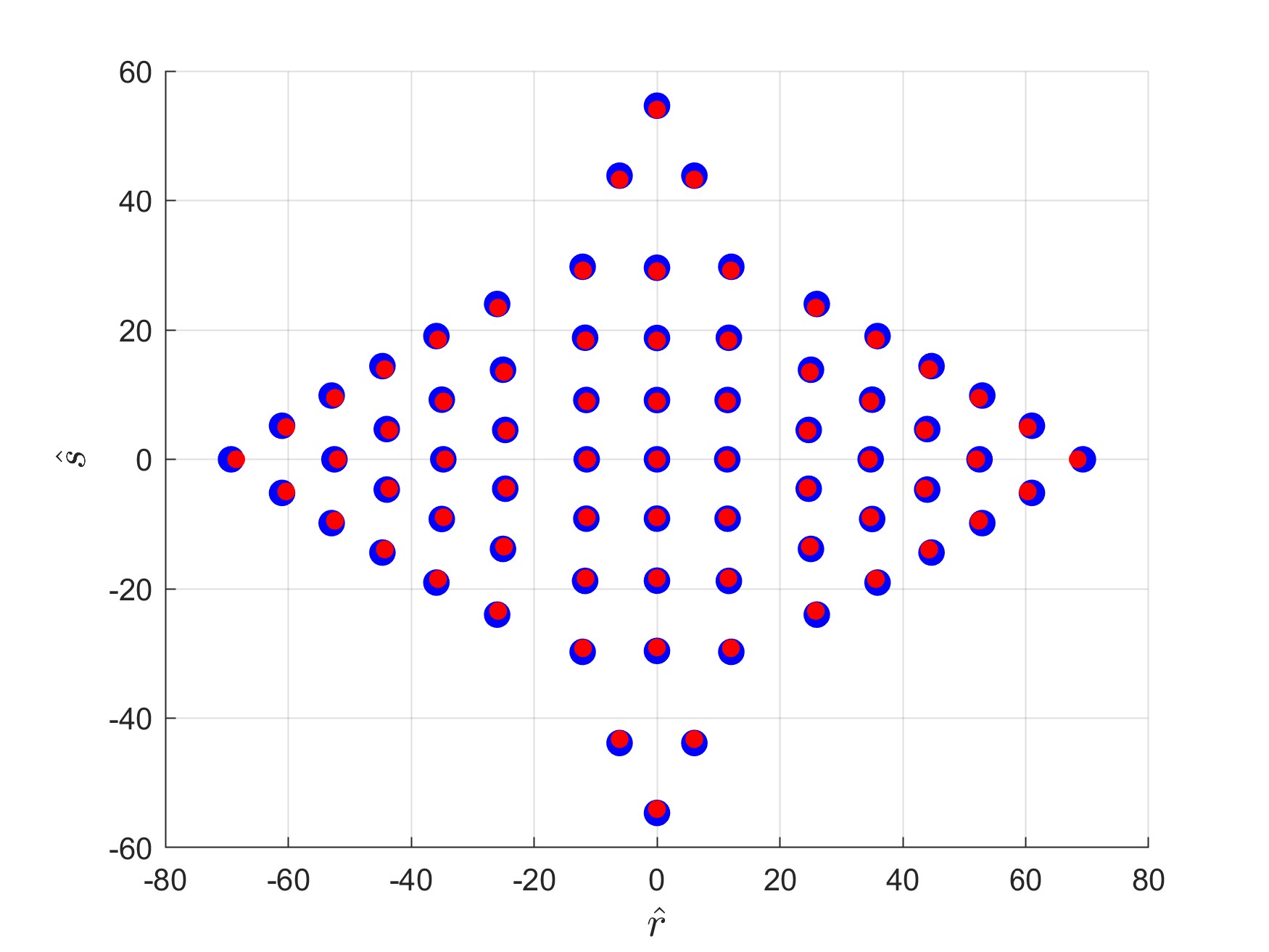} &
\includegraphics[height=0.220\textwidth,angle=0]{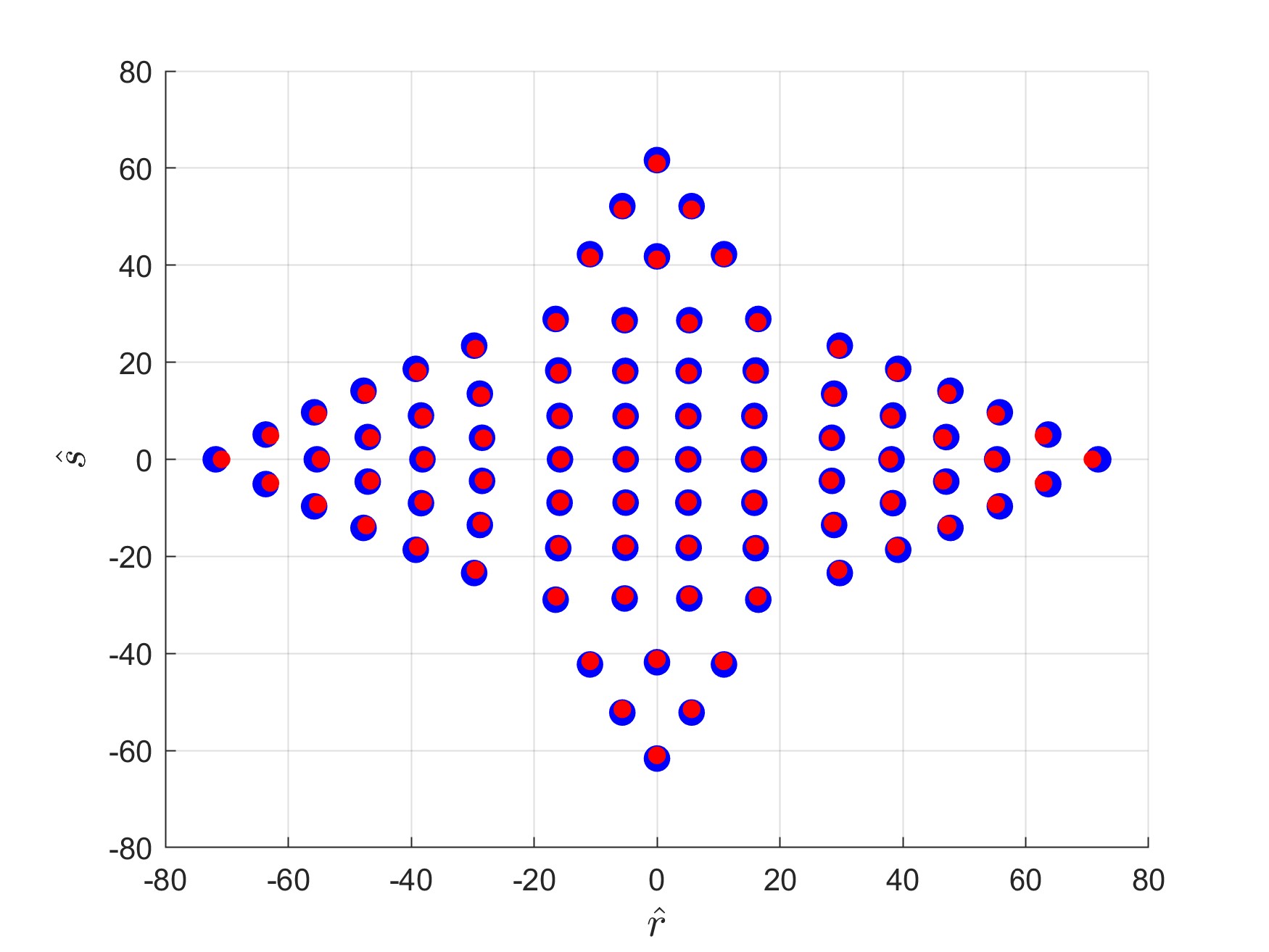} &
\includegraphics[height=0.220\textwidth,angle=0]{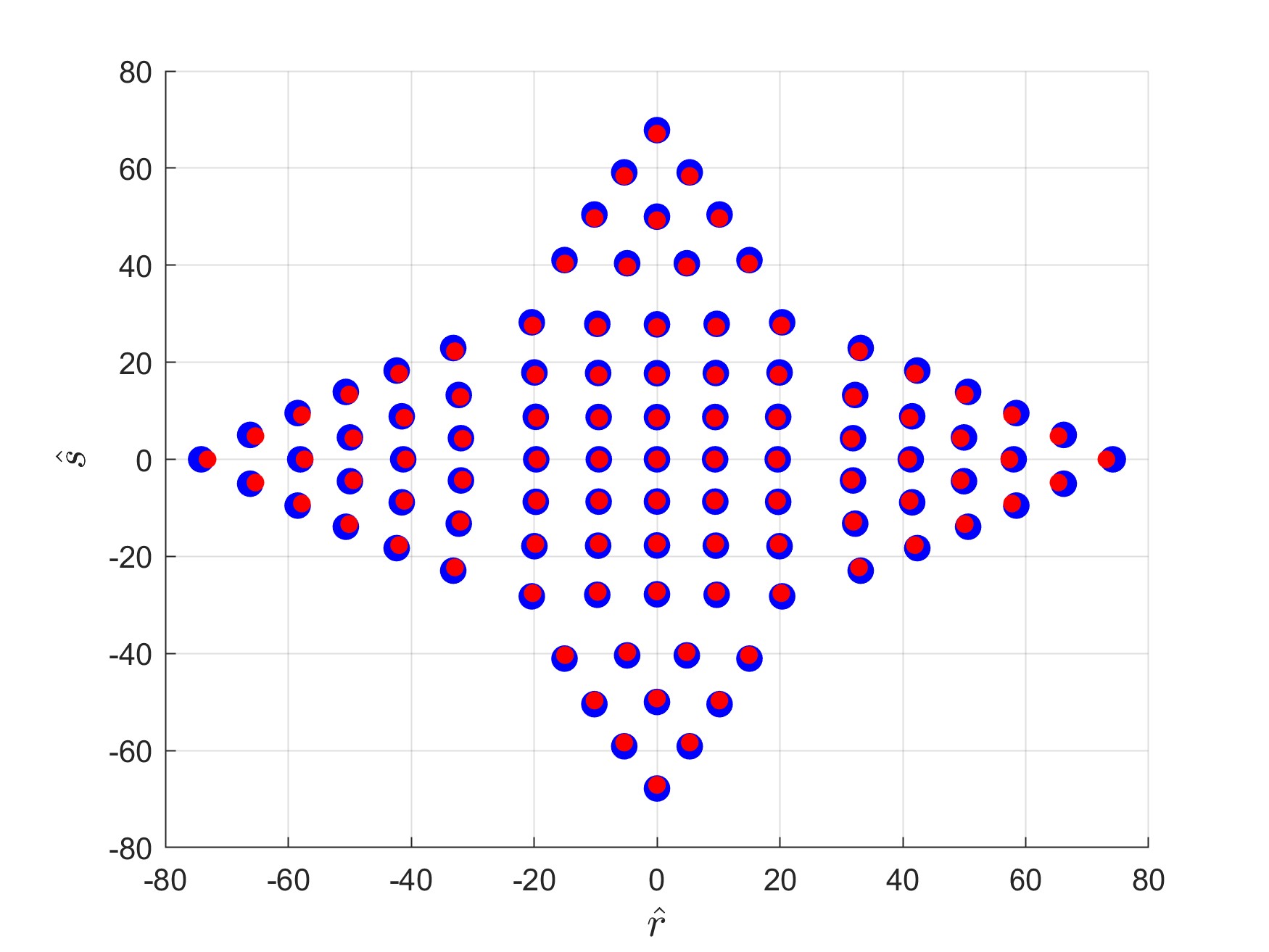} \\
(d) $\mathcal{Q}_{3,7}$, $T=100$  & \quad  (e) $\mathcal{Q}_{4,7}$, $T=100$ & \quad (f) $\mathcal{Q}_{5,7}$, $T=100$\\
\end{tabular}
\end{center}
\caption{
Center locations of higher-order lump solutions corresponding to the generalized Okamoto polynomial. Red dots: theoretical predictions from the roots of $\mathcal{Q}_{m,n}(v)= 0$. Blue dots: exact center locations obtained numerically from the solution $u_n$.}\label{point-gOnew}
\end{figure}

The proof of Proposition~\ref{prop:Qzeros} is given in \cite{Clarkson2009}.
To illustrate the zero distribution described there, we take
$(m,n)=(3,7),(4,7),(5,7)$, to which distinct partitions $\lambda=\lambda(m,n)$
correspond, and compare the predicted lump centers with those of the exact
solution at $T=\pm100$, where $|T|$ is large enough for the expansion in
\eqref{T-expansion} to be accurate. In Fig.~\ref{point-gOnew} the red dots mark the zeros
of $\mathcal{Q}_{m,n}(v)=0$ and the blue dots the centers of the lumps of the
exact solution $u_n$; the two sets coincide within the accuracy of the
asymptotics. Since $v=\hat{x}_1/\sqrt{2T}$ and $\hat{x}_1$ is affine in
$(\hat{r},\hat{s})$ with $\hat{x}_1=\hat{r}+\I\hat{s}$, each zero $v_0$
yields a predicted lump center satisfying $\hat{r}+\I\hat{s}=\sqrt{2T}\,v_0$.
Since $\sqrt{2T}$ is either real or purely imaginary, the symmetry described
in Proposition~\ref{prop:Qzeros} is preserved, so that the asymptotic
distribution of lump centers is symmetric with respect to both the
$\hat{r}$- and $\hat{s}$-axes.

To investigate the relationship between the patterns of lump solutions and the zeros of the polynomials associated with rational solutions of the fifth Painlev\'e equation, we introduce a new parameter $M$ and define the polynomials $p_j(v)$ through the generating function
\begin{align*}
    \sum_{j=0}^{\infty}p_j(v)\epsilon^j
    &=\exp(v\epsilon)(1-\epsilon)^M =\exp\left(
        v\epsilon-M\sum_{j=1}^{\infty}\frac{\epsilon^j}{j}
    \right),
\end{align*}
where $p_j(v)=0$ for $j<0$. Let $m$ be a nonnegative integer and $\ell$ a positive integer. Setting $M=m+\ell+\mu+1$, we obtain the following determinant representation of the generalized Laguerre polynomials:
\begin{align}\label{gLP-det}
    \mathcal{L}_{m,\ell}^{(\mu)}(v)
    =\mathfrak{c}_{m,\ell}\left|
    \begin{array}{cccc}
        p_{m+1}(v) & p_m(v) & \cdots & p_{m+2-\ell}(v) \\
        p_{m+2}(v) & p_{m+1}(v) & \cdots & p_{m+3-\ell}(v) \\
        \vdots & \vdots & \ddots & \vdots \\
        p_{m+\ell}(v) & p_{m+\ell-1}(v) & \cdots & p_{m+1}(v)
    \end{array}\right|,
\end{align}
where
\begin{align*}
    \mathfrak{c}_{m,\ell}
    =(-1)^{\ell(m+1)+\ell(\ell-1)/2}.
\end{align*}

\begin{theo}\label{prop:rectLag}
With the notation above, take $N=\ell$, $k_j=m+j$, $\alpha=0$ and $\beta\in\mathbb R\setminus\{0\}$ in Theorem~\ref{theo2}, and set
\begin{align*}
    \hat{a}_j=-\frac{M}{j}A^j,\qquad 1\leq j\leq m+\ell.
\end{align*}
Under the coordinate transformation \eqref{rsT}, let $T=0$. Then, as $A\to+\infty$, there is a local one-to-one correspondence between the center locations of the lump solutions and the simple zeros of the generalized Laguerre polynomial $\mathcal{L}_{m,\ell}^{(\mu)}(v)$. Specifically, for $\lambda=((m+1)^\ell)$, we have
\begin{align*}
    W_\lambda(\hat{\mathbf{x}})
    =A^{(m+1)\ell}\left(
    \mathfrak{c}_{m,\ell}^{-1}\mathcal{L}_{m,\ell}^{(\mu)}(v)
    +O(A^{-2})\right),
    \qquad v=\frac{\hat r+\I\hat s}{A}:=\frac{\hat{w}}{A}.
\end{align*}
Moreover, each simple zero $v_0$ of $\mathcal{L}_{m,\ell}^{(\mu)}(v)$ corresponds to a unique nearby lump center $(\hat r_c,\hat s_c)$ satisfying
\begin{align*}
    \hat r_c+\I\hat s_c=Av_0+O(A^{-1}).
\end{align*}
\end{theo}
\begin{proof}
Since $\alpha=0$, we have
\begin{align*}
    x_1=\hat{w}-MA,\qquad x_2=T-\frac{M}{2}A^2,
\end{align*}
and
\begin{align*}
    x_j=-\frac{M}{j}A^j+O(A),\qquad j\geq 3.
\end{align*}
Substituting these variables into the generating function of the Schur polynomial yields
\begin{align*}
    \exp\left(\sum_{j=1}^{\infty}x_j\left(\frac{\epsilon}{A}\right)^j\right)
    &=\exp\left(v\epsilon-M\sum_{j=1}^{\infty}\frac{\epsilon^j}{j}\right)+O(A^{-2})\\
    &=e^{v\epsilon}(1-\epsilon)^M+O(A^{-2}).
\end{align*}
Therefore, the Schur polynomial $S_j(\hat{\mathbf{x}})$ can be expressed in terms of the entries $p_j(v)$ of the determinant in the generalized Laguerre polynomial \eqref{gLP-det}. The symmetric function $W_\lambda(\hat{\mathbf{x}})$ in Theorem~\ref{theo3} takes the form
\begin{align*}
    W_\lambda(\hat{\mathbf{x}}) = A^K\left(\mathfrak{c}_{m,\ell}^{-1}\mathcal{L}_{m,\ell}^{(\mu)}(v)+ O(A^{-2}) \right).
\end{align*}
After expanding $\tau_n$ using the Cauchy--Binet formula, the two leading terms are $\mathcal{P}(0,\ 1,\ \dots,\ N-1)$ and $\mathcal{P}(0,\ 1,\ \dots,\ N-2,\ N)$, where
\begin{align*}
    &\mathcal{P}(0,\ 1,\ \dots,\ N-1)=W_\lambda(\hat{\mathbf{x}})+O(A^{K-2}),\\
    &\mathcal{P}(0,\ 1,\ \dots,\ N-2,\ N)=\partial_{x_1}W_\lambda(\hat{\mathbf{x}})+O(A^{K-2}).
\end{align*}
Analogously to the proof of Theorem~\ref{theo3}, we find that each simple zero $v_0$ of $\mathcal{L}_{m,\ell}^{(\mu)}(v)$ corresponds to a unique nearby center location $(\hat r_c,\hat s_c)$ of the fundamental lump solution, with
\begin{align*}
    \hat r_c+\I\hat s_c=Av_0+O(A^{-1}).
\end{align*}
The proof is completed.
\end{proof}

As an illustration, we consider the rectangular partition $\lambda=(3^3)$ with $\alpha=0$ and $\beta=1$. In this case, $m=2$, $\ell=3$, $K=9$ and $\mu=M-6$. The corresponding symmetric function takes the form
\begin{align*}
    W_\lambda(\hat{\mathbf{x}})
    &=\frac{\hat{x}_1^9}{8640}
    -\frac{\hat{x}_1^6x_3}{120}
    +\frac{\hat{x}_1^5x_2^2}{120}
    +\frac{\hat{x}_1^4x_5}{12}
    -\frac{\hat{x}_1^3x_2x_4}{3}
    +\frac{\hat{x}_1^2x_2^2x_3}{2}\\
    &\quad+\frac{\hat{x}_1}{4}
    \left(-x_2^4-4x_3x_5+4x_4^2\right)
    +x_2^2x_5-2x_2x_3x_4+x_3^3.
\end{align*}
Setting $T=0$ and $\hat{a}_j=-MA^j/j$ for $1\leq j\leq5$,
we obtain, as $A\to+\infty$,
\begin{align*}
    W_\lambda(\hat{\mathbf{x}})
    &=\frac{A^9}{8640}\Big[
    V^9+24M(V^6-6V^4)
    +18M^2(V^5-20V^3-2V)\\
    &\qquad\qquad
    -8M^3(45V^2+4)-135M^4V
    \Big]+O(A^7)\\
    &=A^9\left(\mathcal{L}_{2,3}^{(M-6)}(v)+O(A^{-2})\right),
\end{align*}
where $v=(\hat{r}+\I\hat{s})/A$ and $V=v-M$.

We now investigate how the lump pattern changes with the parameter $M$, fixing
$A=10$ in the numerical examples.

\begin{figure}
\begin{center}
\begin{tabular}{ccc}
\includegraphics[height=0.220\textwidth,angle=0]{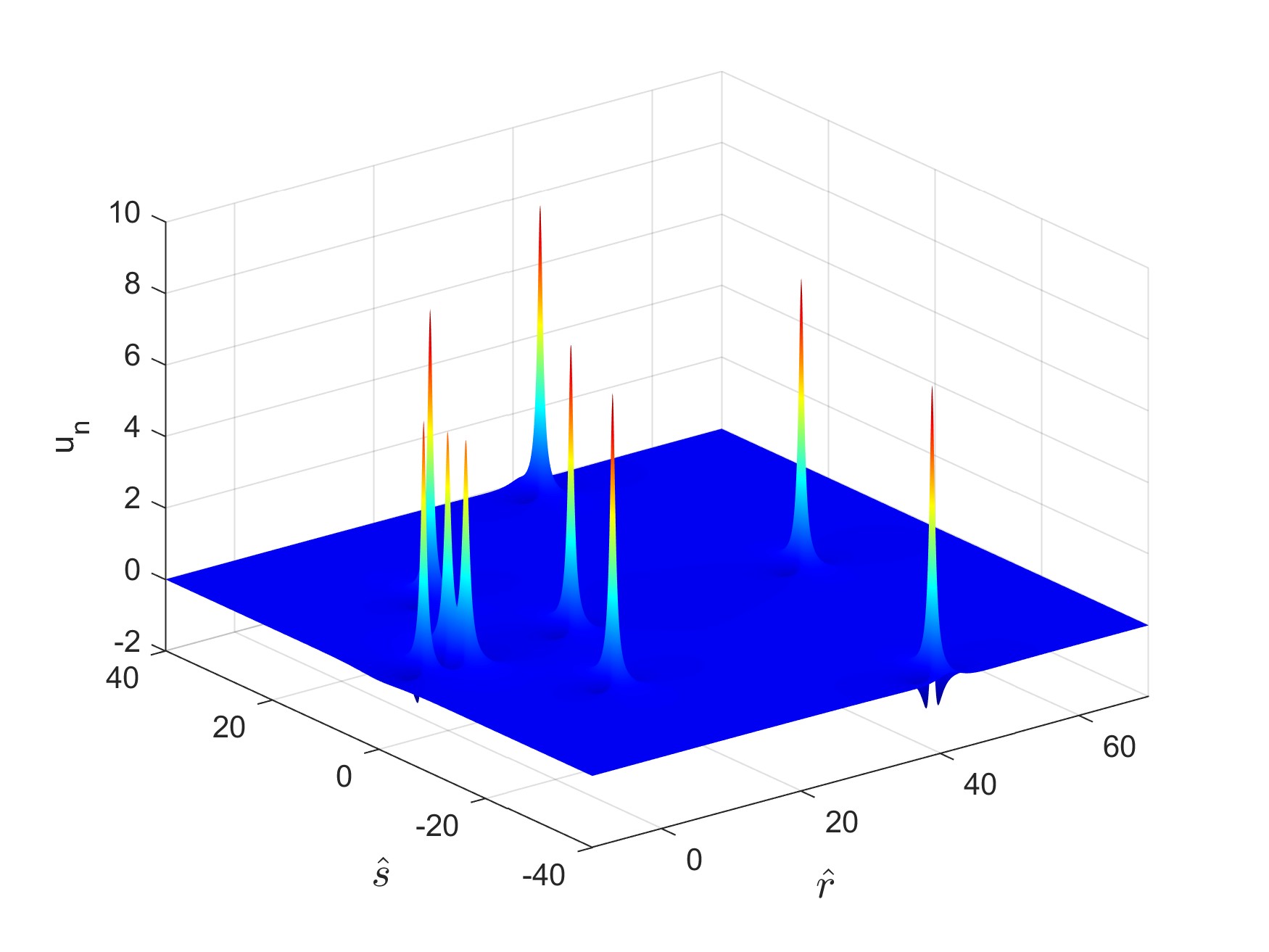} &
\includegraphics[height=0.220\textwidth,angle=0]{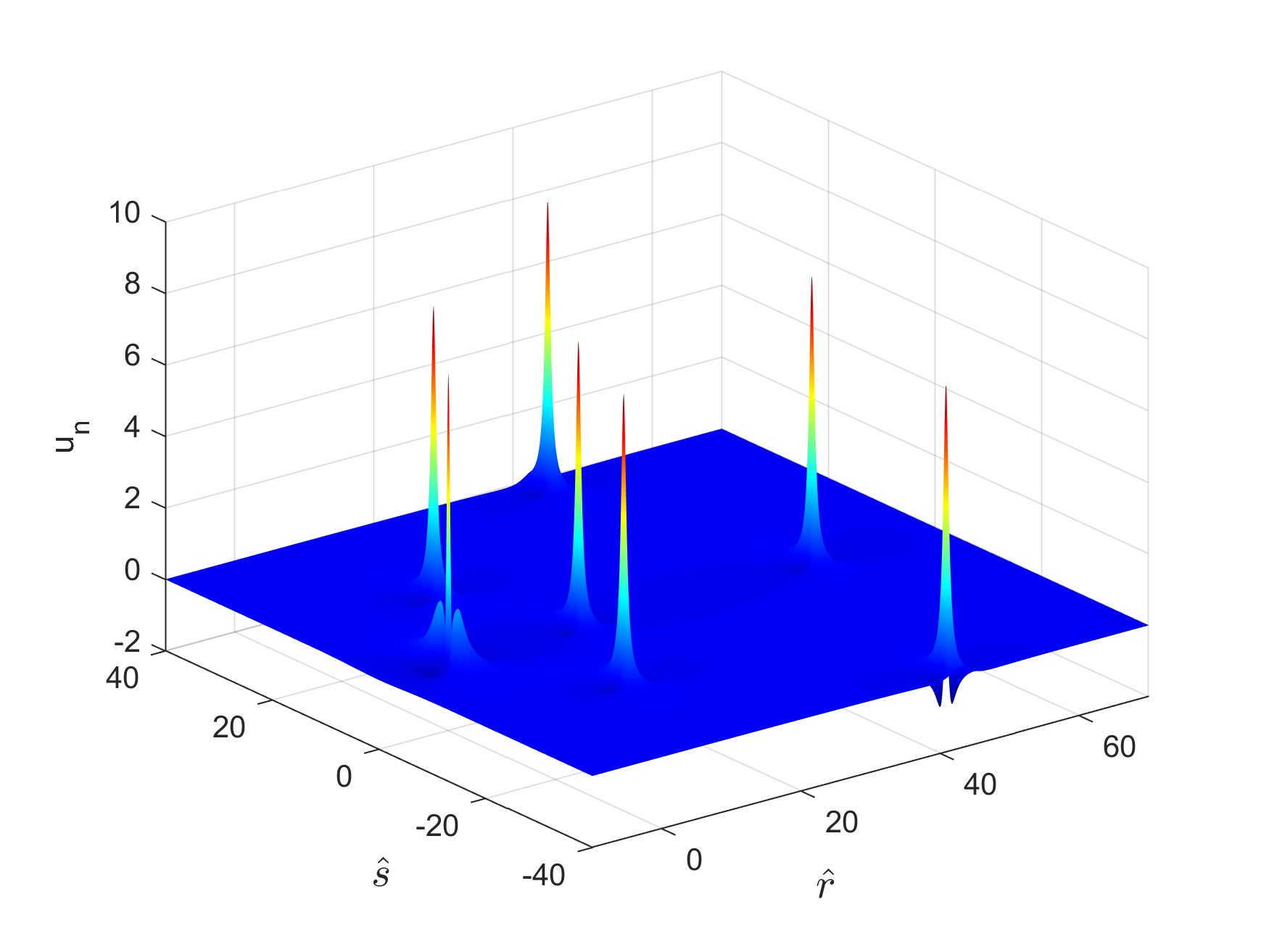} &
\includegraphics[height=0.220\textwidth,angle=0]{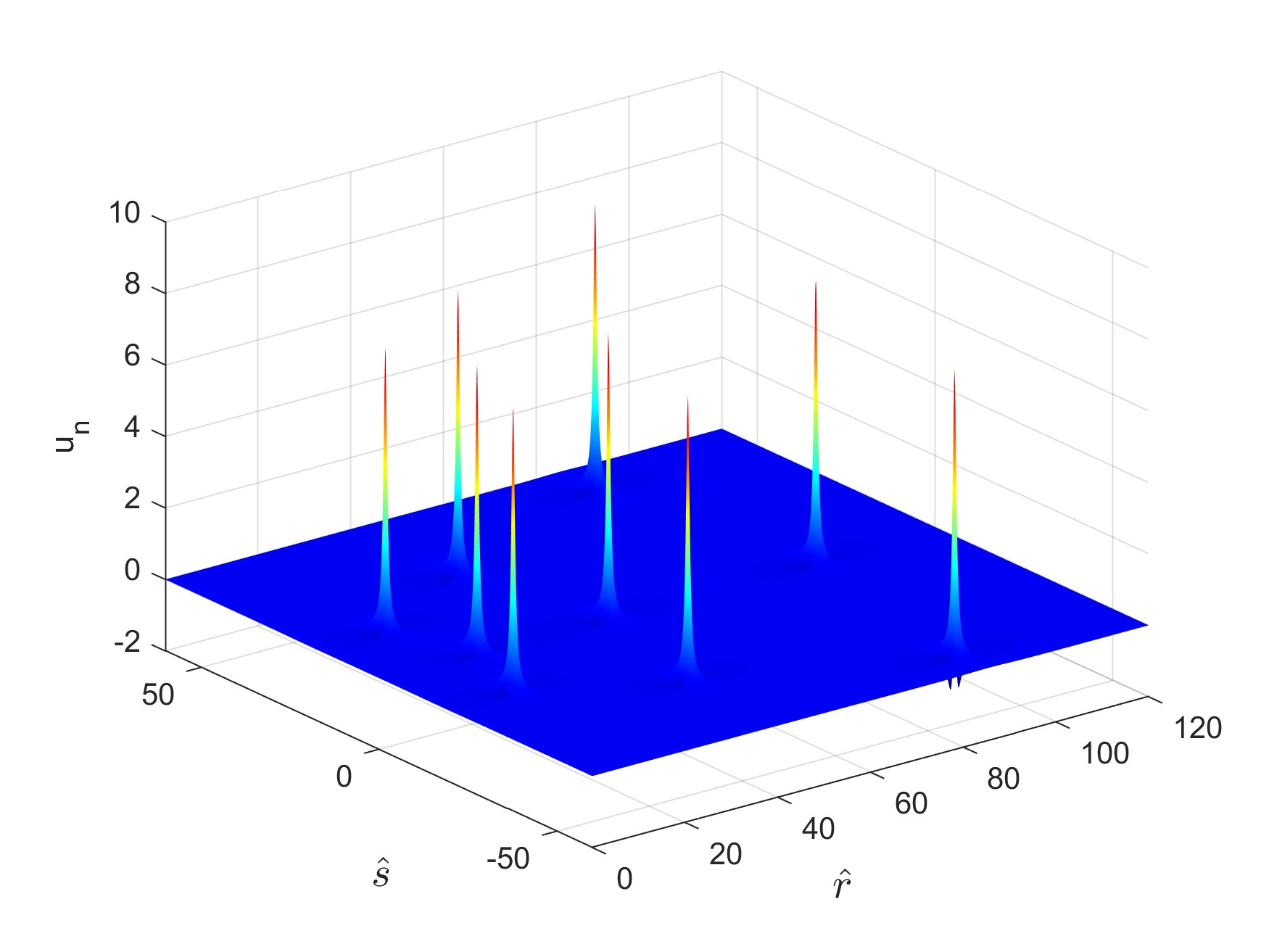} \\
(a) $A=10$, $M=1.9$  & \quad  (b) $A=10$, $M=2$  & \quad  (c) $A=10$, $M=5$
\end{tabular}
\end{center}
\caption{
Higher-order lump solution $u_n$ with the parameters: $\alpha=0$, $\beta=1$ and $\lambda=(3^3)$.}\label{fig19}
\end{figure}

\begin{figure}
\begin{center}
\begin{tabular}{ccc}
\includegraphics[height=0.220\textwidth,angle=0]{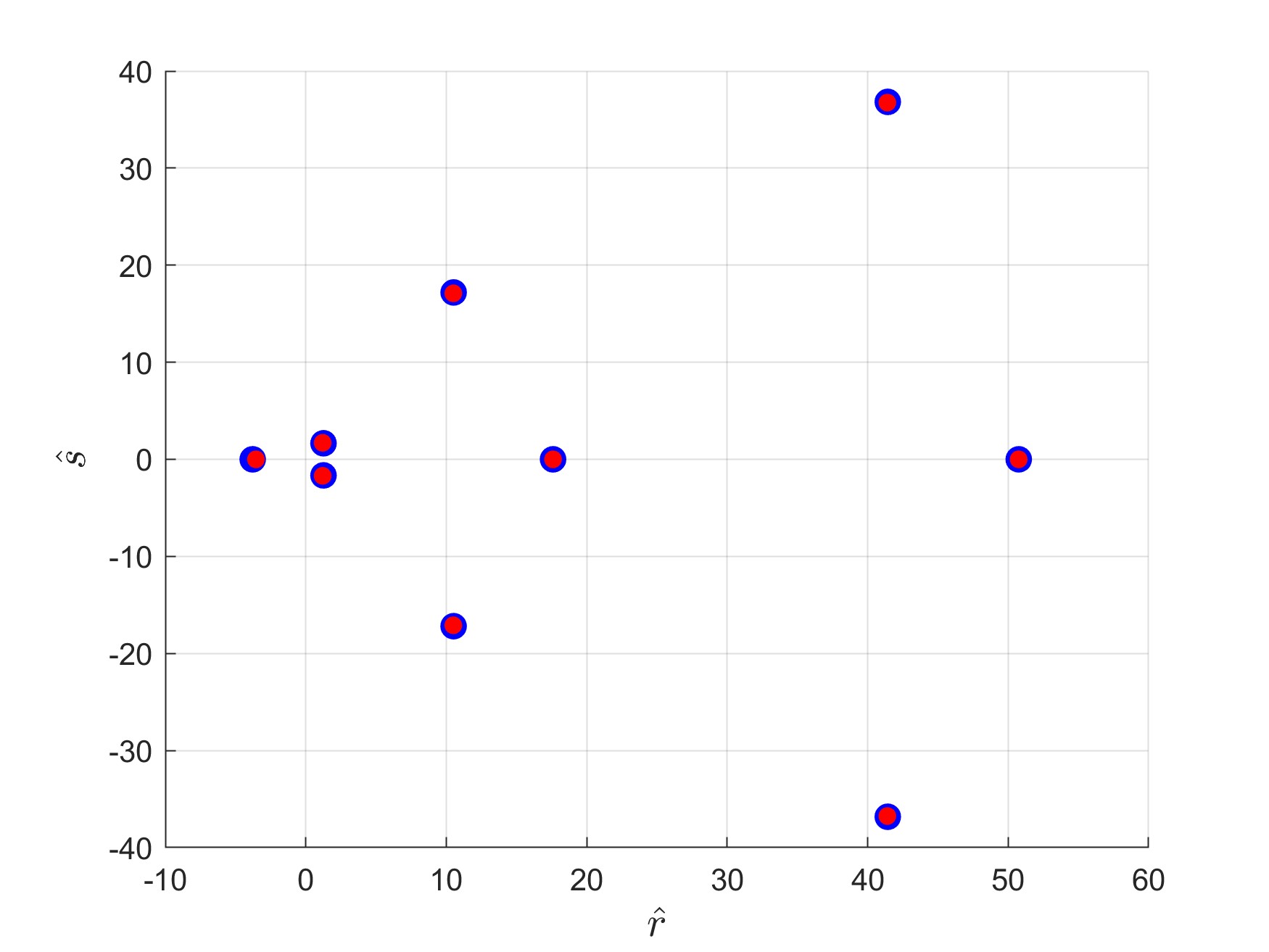} &
\includegraphics[height=0.220\textwidth,angle=0]{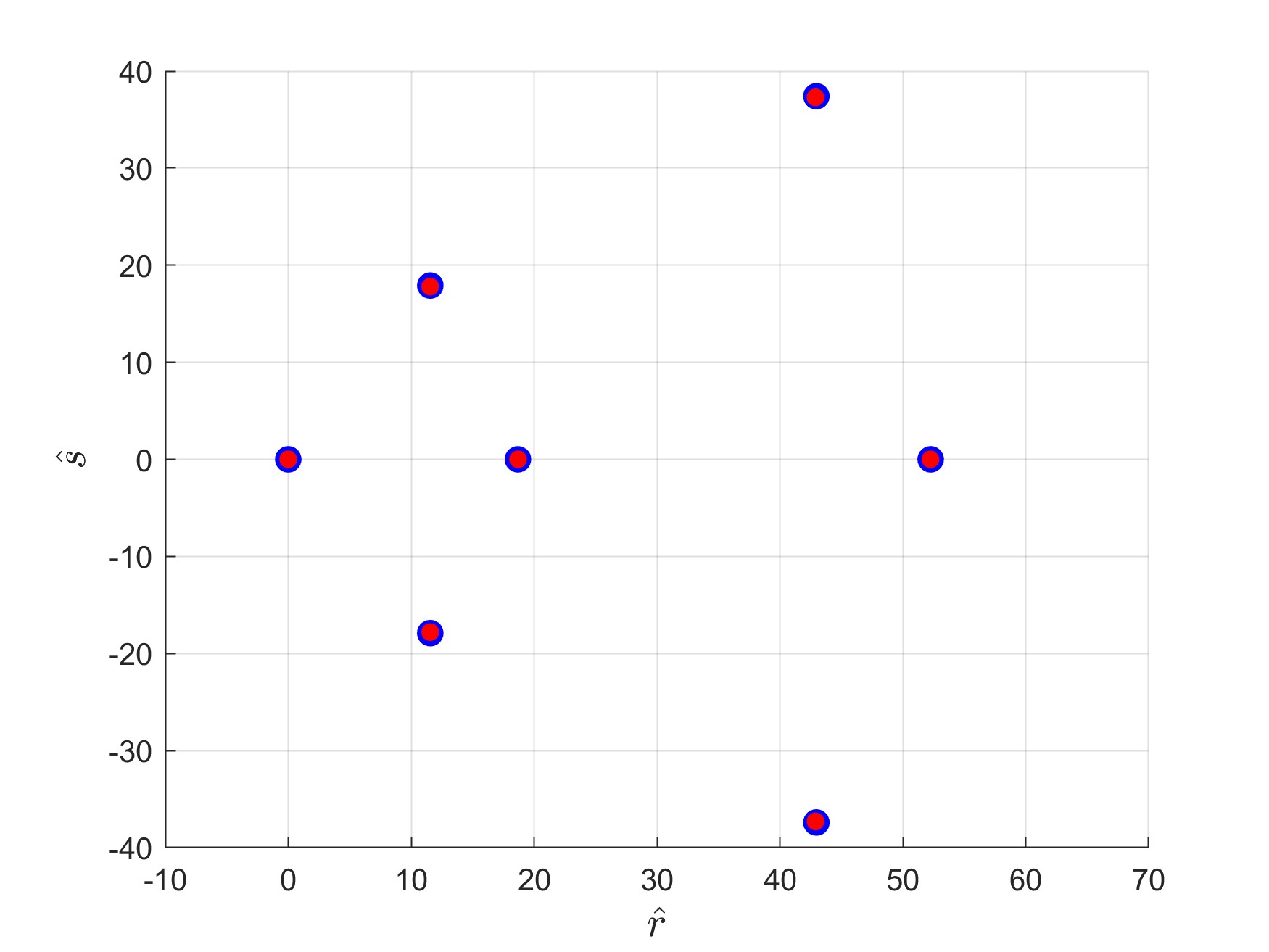} &
\includegraphics[height=0.220\textwidth,angle=0]{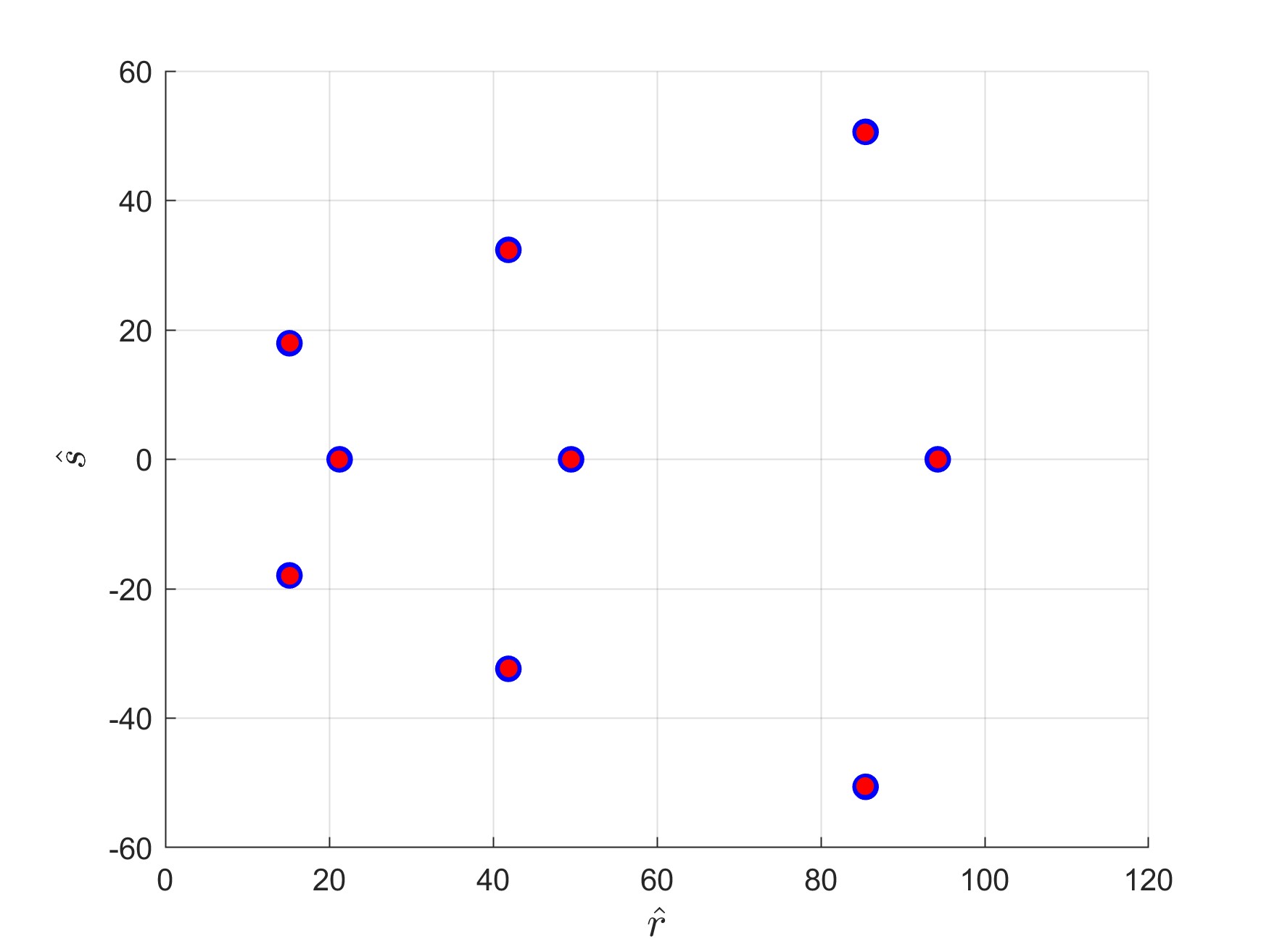} \\
(a) $A=10$, $M=1.9$  & \quad  (b) $A=10$, $M=2$  & \quad  (c) $A=10$, $M=5$
\end{tabular}
\end{center}
\caption{
Center locations of the third-order lump solution in Fig. \ref{fig19}.}\label{point-gL}
\end{figure}

We first take $M=1.9$, i.e. $m=2$, $\ell=3$ and $\mu=M-6=-4.1$. All nine zeros of
$\mathcal{L}_{2,3}^{(-4.1)}(v)$ are simple: six of them lie away from the origin
and the remaining three cluster near it. By Theorem~\ref{prop:rectLag}, these
three simple zeros give rise to three distinct fundamental lumps in an
approximately triangular arrangement, as shown in Figs.~\ref{fig19}(a)
and~\ref{point-gL}(a).

When $M$ increases to $2$ ($\mu=-4$), the three zeros near the origin coalesce
into a triple zero, and
\begin{align*}
	\mathcal{L}_{2,3}^{(-4)}(v)
	=\frac{v^3}{8640}\left(v^6-18v^5+144v^4-624v^3+1512v^2-2160v+1440\right)
\end{align*}
has six nonzero simple zeros and a triple zero at the origin. By
Theorem~\ref{prop:rectLag}, the six simple zeros determine the asymptotic center
locations of six fundamental lumps. Following a similar analysis to that for the
multiple zeros of the Umemura polynomials, one can also derive an asymptotic
expression for the lump solution near the triple zero at the origin as
$A\to+\infty$; we omit the details. The corresponding lump solution and its
center locations are shown in Figs.~\ref{fig19}(b) and~\ref{point-gL}(b).

Finally, for $M=5$ we have $\mu=-1$, and the generalized Laguerre polynomial
$\mathcal{L}_{2,3}^{(-1)}(v)$ possesses nine simple zeros. The resulting
nine-lump solution and its center locations are displayed in
Figs.~\ref{fig19}(c) and~\ref{point-gL}(c).

\begin{rmk}\label{gLP}
The generalized Laguerre polynomials $\mathcal{L}_{m,n}^{(\mu)}(v)$ associated with rational solutions of the fifth Painlev\'e equation are defined as follows \cite{Clarkson2024}:
\begin{align}\label{gLP-original}
    \mathcal{L}_{m,n}^{(\mu)}(v)
    =\det_{0\leq i,j\leq n-1}
    \left[
        \frac{d^{i+j}}{dv^{i+j}}
        L_{m+n}^{(\mu+1)}(v)
    \right],
\end{align}
where $L_k^{(\alpha)}(v)$ denotes the associated Laguerre polynomial, defined by
\begin{align*}
    L_k^{(\alpha)}(v)
    =\frac{v^{-\alpha}e^v}{k!}
    \frac{d^k}{dv^k}
    \left(v^{k+\alpha}e^{-v}\right).
\end{align*}
Equivalently, the generalized Laguerre polynomials can be expressed in the Wronskian form
\begin{align*}
    \mathcal{L}_{m,n}^{(\mu)}(v)
    =\operatorname{Wr}\left(
        L_{m+1}^{(n+\mu)}(v),
        L_{m+2}^{(n+\mu)}(v),
        \ldots,
        L_{m+n}^{(n+\mu)}(v)
    \right).
\end{align*}
The equivalence between \eqref{gLP-det} and \eqref{gLP-original} follows from the identity
\begin{align*}
    p_j(v)=(-1)^j
    L_j^{(m+n+\mu+1-j)}(v)
\end{align*}
and the differentiation formula
\begin{align*}
    \frac{d^r}{dv^r}L_k^{(\alpha)}(v)
    =(-1)^rL_{k-r}^{(\alpha+r)}(v),
\end{align*}
where $L_k^{(\alpha)}(v)=0$ for $k<0$.

The polynomial $\mathcal{L}_{m,n}^{(\mu)}(v)$ is of degree $n(m+1)$. For example, some low-degree generalized Laguerre polynomials are
\begin{align*}
    \begin{split}
    &\mathcal{L}_{0,1}^{(\mu)}(v)=\mu+2-v,\\
    &\mathcal{L}_{1,1}^{(\mu)}(v)
    =\frac{1}{2}\left[
        v^2-2(\mu+3)v+(\mu+2)(\mu+3)
    \right],\\
    &\mathcal{L}_{0,2}^{(\mu)}(v)
    =-\frac{1}{2}\left[
        v^2-2(\mu+3)v+(\mu+3)(\mu+4)
    \right],\\
    &\mathcal{L}_{1,2}^{(\mu)}(v)
    =-\frac{1}{12}\left[
        (v-\mu-4)^4
        +4(\mu+4)(v-\mu-4)
        +3(\mu+4)^2
    \right].
    \end{split}
\end{align*}
\end{rmk}

\section{Conclusion and discussion}\label{sec6}

In this paper, we have constructed Gram determinant representations of higher-order lump solutions for both the hyperbolic two-dimensional Toda lattice equation and its variant form, with matrix elements expressed in terms of Schur polynomials. This provides a unified representation for the lump solutions of both equations.

For the variant Toda lattice equation, we further investigated the relationship between lump patterns and integer partitions. By analyzing the zeros of certain symmetric functions, we characterized the locations of lump centers and connected them with the zero distributions of special polynomials associated with rational solutions of the second through fifth Painlev\'e equations, including the Yablonskii--Vorob'ev, Umemura, Wronskian--Hermite, Okamoto, generalized Okamoto and generalized Laguerre polynomials.

These results extend the study of higher-order lump patterns to the variant hyperbolic Toda lattice and reveal further connections between integrable lattice systems, integer partitions and Painlev\'e-related special polynomials. Several directions remain for future work, including lump solutions and their patterns in the variant elliptic Toda lattice equation, and further exploration of generalized Umemura polynomials and special polynomials associated with rational solutions of the sixth Painlev\'e equation, particularly their potential connections with higher-order lump patterns.

	\section*{\bf Acknowledgements}
	The work is supported by National Natural Science Foundation of
	China (Grant no. 12371251, 12175155)  and the Fundamental Research Funds for the Central Universities. \vskip .5cm

\section*{\bf  Declarations }

\section*{\bf Competing interests }
The authors declare that they have no competing financial interests. Additionally, there are no personal relationships or affiliations that could have influenced the work presented in this manuscript.

\section*{\bf Author contributions }
Two authors equally contributed to writing the paper.

\section*{\bf Data availability } 	No datasets were generated or utilized in this study.

\section*{\bf Conflict of interest }
The authors declare that they have no conflict of interest.

\section*{\bf Ethics approval and consent to participate }
There are no human or animal participants in this article and
informed consent is not applicable.

\section*{\bf Consent for publication}
The authors confirm the work described has not been published before.


\begin{thebibliography}{00}

        \bibitem{Onorato2013} M. Onorato, S. Residori, U. Bortolozzo, A. Montina, F. T. Arecchi. Rogue waves and their generating mechanisms in different physical contexts. Phys. Rep. 528 (2013) 47--89.

        \bibitem{Chabchoub2011} A. Chabchoub, N. P. Hoffmann, N. Akhmediev. Rogue wave observation in a water wave tank. Phys. Rev. Lett. 106 (2011) 204502.

        \bibitem{Solli2007} D. R. Solli, C. Ropers, P. Koonath, B. Jalali. Optical rogue waves. Nature 450 (2007) 1054--1057.
        
        \bibitem{Satsuma1979} J. Satsuma, M. J. Ablowitz. Two-dimensional lumps in nonlinear dispersive systems. J. Math. Phys. 20 (1979) 1496--1503.
        
        \bibitem{Manakov1977} S. V. Manakov, V. E. Zakharov, L. A. Bordag, A. R. Its, V. B. Matveev. Two-dimensional solitons of the Kadomtsev--Petviashvili equation and their interaction. Phys. Lett. A 63 (1977) 205--206.
        
        \bibitem{Ablowitz2000} M. J. Ablowitz, S. Chakravarty, A. D. Trubatch, J. Villarroel. A novel class of solutions of the non-stationary Schr\"odinger and the Kadomtsev--Petviashvili I equations. Phys. Lett. A 267 (2000) 132--146.

        \bibitem{Ma2015} W.-X. Ma. Lump solutions to the Kadomtsev--Petviashvili equation. Phys. Lett. A 379 (2015) 1975--1978.

        \bibitem{Chakravarty2022} S. Chakravarty, M. Zowada. Classification of KPI lumps. J. Phys. A: Math. Theor. 55 (2022) 215701.
        
        \bibitem{Chakravarty2023} S. Chakravarty, M. Zowada. Multi-lump wave patterns of KPI via integer partitions. Physica D 446 (2023) 133644.

        \bibitem{Yang2022} B. Yang, J. Yang. Pattern transformation in higher-order lumps of the Kadomtsev-Petviashvili I equation. J. Nonlinear Sci. 32 (2022) 52.

        \bibitem{Yang2025} B. Yang, J. Yang. Concentric-ring patterns of higher-order lumps in the Kadomtsev-Petviashvili I equation. Stud. Appl. Math. 154 (2025) e70000.

        \bibitem{Dieli2026} L. Dieli, D. Pierangeli, F. Baronio, S. Trillo, C. Conti. Observation of lump solitons. Phys. Rev. Lett. 136 (2026) 053804.

        \bibitem{Toda1967} M. Toda. Vibration of a chain with nonlinear interaction. J. Phys. Soc. Japan 22 (1967) 431--436.

        \bibitem{Mikhailov1981} A. V. Mikhailov, M. A. Olshanetsky, A. M. Perelomov. Two-dimensional generalized Toda lattice. Commun. Math. Phys. 79 (1981) 473--488.

        \bibitem{Hirota1988} R. Hirota, M. Ito, F. Kako. Two-dimensional Toda lattice equations. Prog. Theor. Phys. Suppl. 94 (1988) 42--58.

        \bibitem{Narita2003} K. Narita. Rational and N-breather solutions for the 2D Toda lattice equation. J. Math. Anal. Appl. 281 (2003) 757--760.

        \bibitem{Sun2020} Y.-L. Sun, W.-X. Ma, J.-P. Yu. Lump solutions of the 2D Toda equation. Math. Methods Appl. Sci. 43 (2020) 6276--6282.

        \bibitem{LiuWei2018} Y. Liu, J. Wei. Nondegeneracy of the traveling lump solution to the 2+1 Toda lattice. J. Math. Phys. 59 (2018) 101501.

        \bibitem{Liu2024} Y.-J. Liu, H. A. Wang, X.-K. Chang, X.-B. Hu, Y.-N. Zhang. Integrable variants of the Toda lattice. J. Nonlinear Sci. 34 (2024) 98.

        \bibitem{Yang2021a} B. Yang, J. Yang. Rogue wave patterns in the nonlinear Schr\"odinger equation. Physica D 419 (2021) 132850.

        \bibitem{Yang2021b} B. Yang, J. Yang. Universal rogue wave patterns associated with the Yablonskii-Vorob'ev polynomial hierarchy. Physica D 425 (2021) 132958.

        \bibitem{Yang2023} B. Yang, J. Yang. Rogue wave patterns associated with Okamoto polynomial hierarchies. Stud. Appl. Math. 151 (2023) 60--115.

        \bibitem{Yang2026} B. Yang, J. Yang. Rogue-wave and lump patterns associated with the third Painlev\'e equation. Physica D 497 (2026) 135375.

        \bibitem{Clarkson2024} P. A. Clarkson, C. Dunning. Rational solutions of the fifth Painlev\'e equation. Generalized Laguerre polynomials. Stud. Appl. Math. 152 (2024) 453--507.

        \bibitem{LiXieYuLeznov} S.-H. Li, W.-K. Xie, G.-F. Yu. High-order lump patterns of a variant Leznov lattice equation: Partition combinatorics, Schur polynomial formulation and polynomial-governed asymptotics. J. Differential Equations 492 (2027) 114982.
        \bibitem{Macdonald} I.G. Macdonald. Symmetric functions and Hall polynomials. Oxford university press, 1998.

        \bibitem{Kajiwara} K. Kajiwara, Y. Ohta. Determinant structure of the rational solutions for the Painlev\'e II equation. J. Math. Phys. 37 (1996) 4693.
        
        \bibitem{Clarkson2023} P. A. Clarkson, C. K. Law, C. H. Lin. A constructive proof for the Umemura polynomials of the third Painlev\'e equation. SIGMA 19 (2023) 080.

        \bibitem{Clarkson2009} P. A. Clarkson. Vortices and Polynomials. Stud. Appl. Math. 123 (2009) 37--62.

        \bibitem{Clarkson} P. A. Clarkson. The fourth Painlev\'e equation and associated special polynomials. J. Math. Phys. 44 (2003) 5350.

        \bibitem{Noumi} M. Noumi, Y. Yamada. Symmetries in the fourth Painlev\'e equation and Okamoto polynomials. Nagoya Math. J. 153 (1999) 53.

	\end{thebibliography}
\end{document}